\documentclass[11pt,a4paper]{article}

\usepackage[english]{babel}

\usepackage[a4paper,margin=2.5cm]{geometry}

\usepackage{amsmath,amssymb,amsthm,mathtools}

\usepackage{graphicx,booktabs,subcaption,float,xcolor,csquotes}
\usepackage{tikz}
\usetikzlibrary{arrows.meta,decorations.pathreplacing}
\usepackage{needspace}

\usepackage{algorithm}
\usepackage{algpseudocode}

\usepackage{setspace}

\usepackage{enumitem}

\usepackage{titling}
\usepackage[
  backend=biber,
  style=apa,
  doi=true,
  url=true,
  bibencoding=utf8
]{biblatex}
\usepackage[
  colorlinks=true,
  linkcolor=blue,
  citecolor=blue,
  urlcolor=blue,
  linktocpage=true,
  hypertexnames=false
]{hyperref}
\usepackage{xurl}
\usepackage{etoc}

\theoremstyle{definition}
\newtheorem{definition}{Definition}[section]
\theoremstyle{plain}
\newtheorem{proposition}[definition]{Proposition}
\newtheorem{theorem}[definition]{Theorem}
\newtheorem{lemma}[definition]{Lemma}
\newtheorem{corollary}[definition]{Corollary}
\theoremstyle{definition}
\newtheorem{assumption}{Assumption}
\theoremstyle{remark}

\DeclareRobustCommand{\dataset}[1]{\texttt{#1}}

\newcommand{\papertitle}{Partial Identification of the Concordance Index under Dependent Right Censoring}

\newcommand{\paperabstract}{%
  Inverse probability of censoring weighting (IPCW) estimates of the concordance index (C-index) rely on independent or conditionally independent censoring, which is hard to justify and which observed data generally cannot verify.
  When this assumption fails, model evaluation and selection based on IPCW estimates can be misleading.
  We evaluate and choose survival prediction models without restricting dependence between event and censoring times.
  For a fixed model, we derive sharp bounds on the truncated C-index and an exact algorithm computing their estimates in time of order the sample size times its logarithm.
  The endpoint estimators are consistent and jointly asymptotically normal, which yields a confidence interval for the identified set.
  To guard against large shortfalls in C-index from the best candidate, the regret rule minimizes an estimated conservative upper bound on worst-case regret.
  The population bound applies to every full-data distribution compatible with the observed-data distribution.
  In simulations, coverage of the identified set was near or above the nominal level in most settings, whereas IPCW interval coverage of the full-data C-index dropped under positive dependence.
  In another simulation, IPCW ranking did not select the model with the highest full-data C-index, even in a large reference sample.
  In AIDS Clinical Trials Group Study 175, where conditional independence is doubtful, IPCW ranking and the regret rule selected different models at two years.
  We recommend reporting estimated identified sets, their confidence intervals, and upper confidence limits for conservative regret bounds alongside IPCW estimates.
}

\newcommand{\paperkeywords}[1]{%
concordance index#1%
dependent censoring#1%
partial identification#1%
sharp bounds#1%
survival prediction
}

\title{\papertitle}

\author{%
  Yuji Komiyama\thanks{Corresponding author. Email: \texttt{komiyama.yuji.r2@dc.tohoku.ac.jp}}
  \qquad
  Yasumasa Matsuda\thanks{Email: \texttt{yasumasa.matsuda.a4@tohoku.ac.jp}}
  \\[0.4em]
  {\normalsize Graduate School of Economics and Management, Tohoku University, Japan}
}

\date{}

\begin{document}
\etocdepthtag.toc{main}

\maketitle

\begin{abstract}
\paperabstract
\end{abstract}


\section{Introduction}\label{sec:introduction}

Survival analysis studies the time until an event such as death or disease progression.
A central task is prediction: from an individual's covariates, a model predicts the risk of the event, and these predictions are used to tailor treatment and follow-up to the individual.
Prediction models range from the Cox proportional hazards model \parencite{1972Cox_RegressionModelsLifeTables} to machine-learning methods such as random survival forests \parencite{2008Ishwaran_RandomSurvivalForests} and DeepSurv \parencite{2018Katzman_DeepSurvPersonalized}.
Before such a model is used, its predictive performance has to be evaluated, and when several models are available, one of them has to be chosen.

Several measures are used to evaluate and choose survival prediction models.
The integrated Brier score measures the accuracy of predicted survival probabilities \parencite{1999Graf_AssessmentComparisonPrognostica}, and the concordance index (C-index) measures discrimination \parencite{1982Harrell_EvaluatingYieldMedical}.
The C-index is a standard measure for comparing survival prediction models, and we study the truncated version of \textcite{2011Uno_CstatisticsEvaluatingOverall}.
For two independently drawn individuals, it is the probability that the one with the higher predicted risk has the event first, conditional on the earlier event occurring before a prespecified time horizon $\tau$.

Under censoring, these measures are estimated under the assumption that censoring is independent of the event time, at least given the covariates.
The estimator of \textcite{2011Uno_CstatisticsEvaluatingOverall}, which weights observed comparisons by inverse probabilities of remaining uncensored (inverse probability of censoring weighting, IPCW), is consistent for the C-index defined by the latent event times of all individuals, including those hidden by censoring, which we call the full-data C-index, when censoring is independent of both the event time and the covariates.
\textcite{2013Gerds_ConditionalConcordance} relax this assumption to independence given the covariates, using weights from a correctly specified model for the conditional censoring distribution.
Subsequent work derives the asymptotic properties and efficient estimators of the C-index under this conditional independence \parencite{2016Wang_AddressingIssuesAssociated,2026Breum_EfficientNonparametricEstimators}.

However, the conditional independence on which these methods rely is hard to justify in practice.
It is doubtful when factors that the covariates do not capture affect both the event and censoring times.
For example, underlying disease severity can be difficult to quantify and may vary even among patients with the same recorded covariates.
Patients with more severe disease may die sooner and may also stop attending follow-up visits because they are too ill to travel.
Moreover, the observed data cannot show whether the assumption holds, because independent and dependent latent event and censoring times can generate the same distribution of the observed data \parencite{1975Tsiatis_NonidentifiabilityAspectProblem}.

If the assumption fails, model evaluation and selection based on IPCW estimates can be misleading, and the estimates do not show how far off they can be.
In that case, the IPCW estimates can converge to values that differ from the full-data C-indices, and these values can order the models differently from the full-data C-indices (Section~\ref{subsec:sim-model-selection}).
How far each of these values lies from the full-data C-index depends on the dependence between event and censoring times, which the observed data do not determine.
Confidence intervals for the IPCW estimates cover these values rather than the full-data C-indices, so they do not show how far a model chosen by its IPCW estimate can fall short of the best candidate.

When the conditional independence does not hold, a situation known as dependent censoring, several methods model the dependence between the event and censoring times instead.
These methods either fix the strength of the dependence or estimate it.
Methods that fix it specify the dependence through a copula, which links the marginal distributions of the event and censoring times, or through the coefficient of the event time in the censoring model, and repeat the analysis over a range of strengths as a sensitivity analysis \parencite{1995Zheng_EstimatesMarginalSurvival,2008Huang_RegressionSurvivalAnalysis,2016Wang_AddressingIssuesAssociated}.
Methods that estimate it fit a copula whose parameter is identified when the copula and both marginal distributions are parametric \parencite{2023Czado_DependentCensoringBased}, and use the fitted copula to build prediction models \parencite{2023Gharari_CopulabasedDeepSurvivala} or to evaluate them using a Brier score based on imputed event times \parencite{2026Lillelund_OvercomingDependentCensoring}.
These methods replace the independence assumption with an assumed form of the dependence, which the observed data also cannot verify.

In this paper, we evaluate and choose prediction models under dependent censoring without modeling or assuming the dependence.
To this end, we use partial identification \parencite{2003Manski_PartialIdentificationProbability,2010Tamer_PartialIdentificationEconometrics,2020Molinari_MicroeconometricsPartialIdentification}, which characterizes the set of values that the C-index takes over all full-data distributions that generate the observed-data distribution.
We derive sharp bounds on the C-index of a fixed prediction model, which give its worst and best cases over these full-data distributions, so that each model is evaluated by an interval rather than by a single value.
To choose among models from these intervals, we use the minimax-regret criterion \parencite{1951Savage_TheoryStatisticalDecision}, which has been used for treatment choice \parencite{2004Manski_StatisticalTreatmentRules,2009Stoye_PartialIdentificationRobust} and selects the option with the smallest worst-case shortfall from the best option.
Because our bounds concern one model at a time, we apply this criterion to a conservative upper bound on the worst-case shortfall, computed from the bounds of the individual models, and select the model that minimizes an estimate of this conservative regret bound.

To guard against large shortfalls in C-index when the dependence between event and censoring times is unknown, the regret rule selects the model with the smallest estimated conservative upper bound on worst-case regret.
For each candidate, the population bound limits its shortfall from the best candidate under every full-data distribution that generates the observed-data distribution.
The bound depends only on the observed-data distribution, so it can be estimated from the evaluation sample.

Partial identification has long been used in survival analysis, but, to our knowledge, it has not yet provided sharp bounds for the truncated C-index.
Under dependent censoring, bounds have been derived for marginal survival functions \parencite{1976Peterson_BoundsJointDistribution,1988Klein_BoundsNetSurvival}, regression parameters and covariate effects \parencite{2024Sakaguchi_PartialIdentificationInferencea,2026Willems_BoundsRegressionParametersa}, and the integrated Brier score of a prediction model \parencite{2026Komiyama_PartialIdentificationSurvival}.
These results do not extend to the C-index, which compares two individuals at a time: the unknown event time of a censored individual enters every pair that contains that individual, and concordance depends on the association between event times and risk scores, which bounds on marginal survival functions leave unspecified.
We derive these sharp bounds, compute their estimators exactly in $O(n\log n)$ time, and show that the estimators are jointly asymptotically normal, which yields a confidence interval for the identified set and an upper confidence limit for the conservative regret bound.

Our simulations show that, under dependent censoring, IPCW estimates need not reflect the full-data C-indices, and ranking models by them need not select the model with the highest full-data C-index.
In the first experiment, the IPCW interval covered the full-data C-index less often under positive dependence than under independent censoring, whereas our confidence interval covered the identified set at close to or above the nominal level in most settings.
In the second experiment, the ranking by IPCW estimates selected a model other than the one with the highest full-data C-index even in a large reference sample.

In an analysis of real data from AIDS Clinical Trials Group Study 175 (ACTG 175) \parencite{1996Hammer_TrialComparingNucleoside,2022Juraska_Speff2trialSemiparametricEfficient}, where the conditional independence is doubtful, the ranking by IPCW estimates and the regret rule selected different models at a two-year horizon.
In this trial, censoring before the end of the trial mostly followed discontinuation of the study treatment, which patients may stop because of toxicity or worsening health that the baseline covariates do not record, and these data have been analyzed as an example of dependent censoring \parencite{2002Scharfstein_EstimationFailureTime,2008Huang_RegressionSurvivalAnalysis,2021Deresa_SemiparametricModellingEstimation,2026Zhang_BootstrapAggregatedMethodofMoments}.
The two choices thus differ in what they rely on: the ranking by IPCW estimates relies on censoring being independent of both the event time and the covariates, whereas the regret rule does not, and its choice comes with an estimated upper bound on the shortfall from the best candidate.

The remainder of the paper is organized as follows.
Section~\ref{sec:partial-identification} defines the observed data and the truncated C-index and derives the sharp bounds.
Section~\ref{sec:estimation-inference} develops the estimators, confidence intervals, and selection rules based on the bounds.
Sections~\ref{sec:simulation} and~\ref{sec:real-data} report the simulation study and the ACTG 175 analysis, and Section~\ref{sec:discussion} discusses their implications and the limitations of the method.
Proofs are in the Appendix.

\section{Partial identification of the concordance index}\label{sec:partial-identification}
This section derives sharp bounds without restricting the dependence between event and censoring times.
We derive sharp bounds for the C-index of one fixed prediction model by optimizing over observationally equivalent full-data distributions.
Each individual's event time is the same in every pair containing that individual.
To define observational equivalence, we first define the information observed for each individual.

\subsection{Observed data and the identified set}\label{subsec:framework}
Let $T\ge0$ be each individual's event time, $C\ge0$ the censoring time, and $X\in\mathcal X$ the covariates.
We observe
\[
    Y=\min(T,C),\qquad \Delta=\mathbf1\{T\le C\},\qquad O=(Y,\Delta,X).
\]
An observed event gives $T=Y$, whereas censoring gives only $T>Y$.
The following continuity condition ensures that two independent individuals have distinct event times almost surely.
It excludes distributions that place positive probability on tied event times, which do not contribute to the C-index.
\begin{assumption}\label{assump:event-time-continuity}
    The marginal distribution of $T$ is continuous.
\end{assumption}

Censoring leaves the event times of censored individuals unobserved, so the observed-data distribution generally does not uniquely determine the full-data distribution without additional restrictions.
Let $Q$ denote the full-data distribution of $(T,C,X)$ and $P$ the observed-data distribution of
\[
    (Y,\Delta,X)=\bigl(\min(T,C),\mathbf1\{T\le C\},X\bigr).
\]
Full-data distributions are observationally equivalent if they generate the same observed-data distribution.
Let $\mathcal Q(P)$ denote the set of observationally equivalent full-data distributions that generate $P$ and satisfy Assumption~\ref{assump:event-time-continuity}.
We allow arbitrary dependence between $T$ and $C$ within each individual and assume that the full data $(T,C,X)$ are independent and identically distributed across individuals.

Across $\mathcal Q(P)$, we evaluate a fixed prediction model, whose risk scores have a continuous distribution.
The model outputs a measurable risk score $\widehat r(x)$, with larger values predicting earlier events.
Training is separate from evaluation, so $\widehat r$ is held fixed.
For independent individuals drawn from $Q$, write $R=\widehat r(X)$ and $R'=\widehat r(X')$.
The following continuity condition ensures that $R\ne R'$ almost surely for two independent individuals under every $Q\in\mathcal Q(P)$.
\begin{assumption}\label{assump:score-continuity}
    $P\{\widehat r(X)=r\}=0$ for every $r\in\mathbb R$.
\end{assumption}

The concordance index (C-index) measures whether the earlier event receives the higher score \parencite{1982Harrell_EvaluatingYieldMedical}.
We use the truncated C-index of \textcite{2011Uno_CstatisticsEvaluatingOverall}, with a fixed horizon $0<\tau<\infty$:
\begin{equation}\label{eq:truncated-cindex}
    \begin{aligned}
        A_\tau(t,t') & =\mathbf1\{t<t',\ t<\tau\},\qquad
        \operatorname C_\tau(Q)=\frac{N(Q)}{D(Q)},                                         \\
        N(Q)         & =\mathbb E_{Q\otimes Q}\!\left[A_\tau(T,T')\mathbf1\{R>R'\}\right], \\
        D(Q)         & =\mathbb E_{Q\otimes Q}[A_\tau(T,T')].
    \end{aligned}
\end{equation}
Only the earlier event must precede $\tau$.

To ensure that the C-index is well defined for every distribution in $\mathcal Q(P)$, we impose a positivity condition that can be assessed using observed data.
For two independent individuals drawn from $Q$ with event times $T$ and $T'$, the denominator $D(Q)$ in~\eqref{eq:truncated-cindex} is the probability that $T<T'$ and $T<\tau$.
The corresponding observations $O=(Y,\Delta,X)$ and $O'=(Y',\Delta',X')$ are independent and identically distributed draws from $P$.
For their realized values $o=(y,\delta,x)$ and $o'=(y',\delta',x')$, let $a_-(o,o')$ be the infimum of $A_\tau(t,t')$ over event times consistent with these observations:
\begin{equation}\label{eq:sure-possible-pairs}
    a_-(o,o')=
    \begin{cases}
        1, & \delta=1,\ y<\tau,\ \delta'=1,\ y<y',    \\
        1, & \delta=1,\ y<\tau,\ \delta'=0,\ y\le y', \\
        0, & \text{otherwise}.
    \end{cases}
\end{equation}
With $\underline d(P)=\mathbb E_{P\otimes P}[a_-(O,O')]$, every distribution in $\mathcal Q(P)$ satisfies
\begin{equation}\label{eq:completion-denominator-bounds}
    D(Q)\ge \underline d(P).
\end{equation}
The following positivity condition therefore makes the C-index defined throughout $\mathcal Q(P)$ and bounds the denominator away from zero uniformly over this class.
Since $a_-(O,O')$ depends only on observed data, the condition can be assessed using the empirical proportion of pairs for which $a_-(O_i,O_j)=1$, $i\ne j$.
We impose the population condition:
\begin{assumption}\label{assump:sure-pairs}
    The observed-data distribution satisfies $\underline d(P)>0$.
\end{assumption}

The C-index can differ across observationally equivalent full-data distributions.
Under Assumption~\ref{assump:sure-pairs}, define the identified set and its sharp endpoints directly in terms of the C-index:
\[
    \begin{aligned}
        \Theta_{\mathrm I}(P)               & =\{\operatorname C_\tau(Q):Q\in\mathcal Q(P)\},         \\
        \underline{\operatorname C}_\tau(P) & =\inf_{Q\in\mathcal Q(P)}\operatorname C_\tau(Q),\qquad
        \overline{\operatorname C}_\tau(P)=\sup_{Q\in\mathcal Q(P)}\operatorname C_\tau(Q).
    \end{aligned}
\]
These bounds are sharp: they are the largest lower bound and the smallest upper bound valid for every $Q\in\mathcal Q(P)$.
The endpoints need not be attained.
The identified set is an interval because mixtures of distributions in $\mathcal Q(P)$ remain in this set and give a continuous path of C-index values (Lemma~\ref{lem:identified-interval}).
Thus the closure of the identified set is determined by these endpoints.

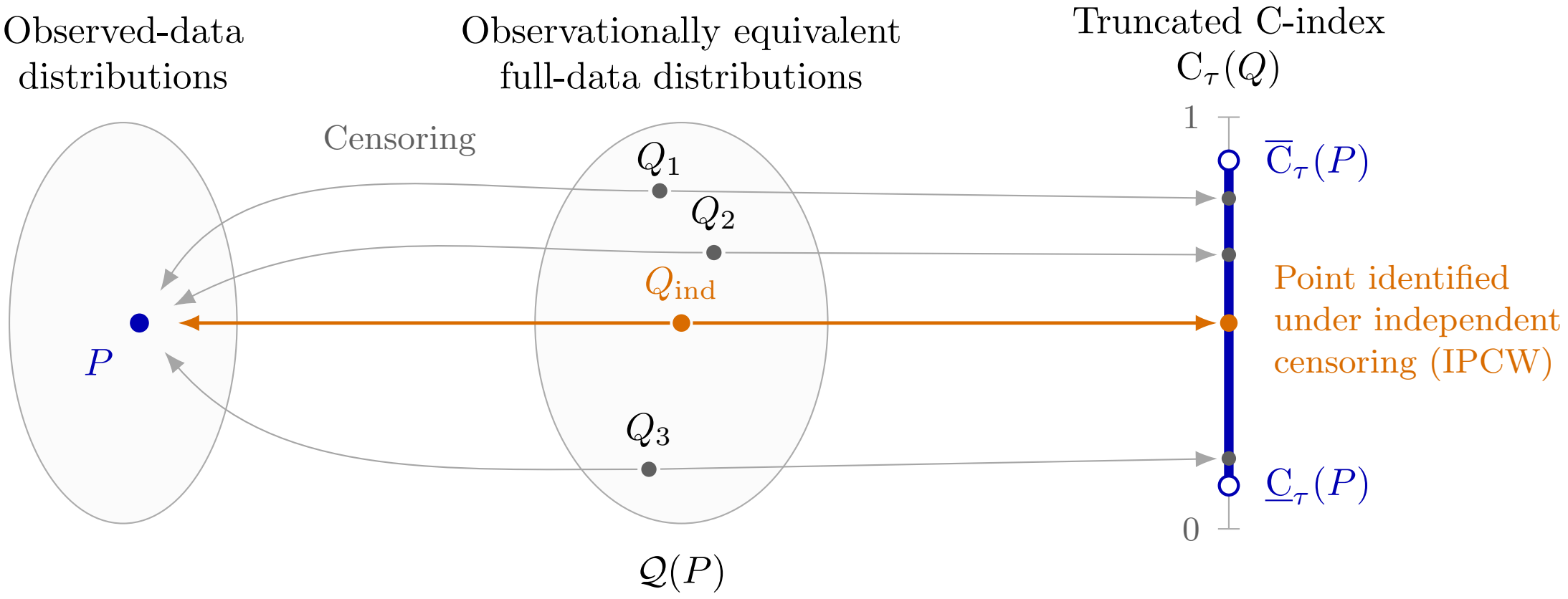
\begin{figure}[tbp]
    \centering\begin{tikzpicture}[x=1cm,y=1cm,font=\small,>={Latex[length=2mm]}]
  \draw[gray!65,fill=gray!3] (1.1,0) ellipse [x radius=1.05,y radius=1.85];
  \draw[gray!65,fill=gray!3] (6.25,0) ellipse [x radius=1.35,y radius=1.85];
  \node[align=center,anchor=south] at (1.1,2.03) {Observed-data\\distributions};
  \node[align=center,anchor=south] at (6.25,2.03) {Observationally equivalent\\full-data distributions};
  \node[align=center,anchor=south] at (11.3,2.03) {Truncated C-index\\$\operatorname C_\tau(Q)$};
  \node[anchor=north] at (6.25,-2.0) {$\mathcal Q(P)$};
  \node[font=\footnotesize,gray!75!black] at (3.65,1.68) {Censoring};

  \coordinate (P) at (1.25,0);
  \coordinate (Q1) at (6.05,1.22);
  \coordinate (Q2) at (6.55,0.65);
  \coordinate (QI) at (6.25,0);
  \coordinate (Q3) at (5.95,-1.35);

  \foreach \q/\angle in {Q1/57,Q2/27,Q3/-49}{
    \draw[->,gray!70,shorten <=3pt,shorten >=10pt]
      (\q) to[out=180,in=\angle] (P);
  }
  \draw[->,orange!85!black,line width=0.9pt,shorten <=3pt,shorten >=10pt] (QI)--(P);

  \draw[gray!65] (11.3,-1.9)--(11.3,1.9);
  \draw[gray!65] (11.2,-1.9)--(11.4,-1.9);
  \draw[gray!65] (11.2,1.9)--(11.4,1.9);
  \node[left,font=\footnotesize,gray!75!black] at (11.17,-1.9) {$0$};
  \node[left,font=\footnotesize,gray!75!black] at (11.17,1.9) {$1$};
  \draw[blue!70!black,line width=2.5pt] (11.3,-1.5)--(11.3,1.5);
  \draw[blue!70!black,fill=white,line width=0.8pt] (11.3,-1.5) circle (2.5pt);
  \draw[blue!70!black,fill=white,line width=0.8pt] (11.3,1.5) circle (2.5pt);
  \node[right,blue!70!black] at (11.5,1.5) {$\overline{\operatorname C}_\tau(P)$};
  \node[right,blue!70!black] at (11.5,-1.5) {$\underline{\operatorname C}_\tau(P)$};

  \foreach \q/\h in {Q1/1.15,Q2/0.63,Q3/-1.25}{
    \draw[->,gray!70,shorten <=3pt,shorten >=3pt] (\q)--(11.3,\h);
    \fill[gray!75!black] (11.3,\h) circle (1.9pt);
  }
  \draw[->,orange!85!black,line width=0.9pt,shorten <=3pt,shorten >=3pt] (QI)--(11.3,0);
  \fill[orange!85!black] (11.3,0) circle (2.3pt);
  \node[anchor=west,align=left,font=\footnotesize,orange!85!black] at (11.58,0)
      {Point identified\\under independent\\censoring (IPCW)};

  \foreach \q/\i/\gap in {Q1/1/0pt,Q2/2/2pt,Q3/3/2pt}{
    \fill[gray!75!black] (\q) circle (2pt);
    \node[above=\gap] at (\q) {$Q_{\i}$};
  }
  \fill[orange!85!black] (QI) circle (2.3pt);
  \node[above=2pt,orange!85!black] at (QI) {$Q_{\mathrm{ind}}$};
  \fill[blue!70!black] (P) circle (2.5pt);
  \node[below left=3pt,blue!70!black] at (P) {$P$};
\end{tikzpicture}
    \caption{Observational equivalence and partial identification. Several full-data distributions generate the same observed-data distribution $P$ and can yield different C-index values. The interval on the right is the closure of the identified set. Open circles mark potentially unattained endpoints. Orange highlights an observationally equivalent distribution $Q_{\mathrm{ind}}$ with independent censoring. Under independent censoring, the C-index is point identified when $Q_{\mathrm{ind}}(C>\tau)>0$. Under conditionally independent censoring, $C\perp T\mid X$, it is point identified when $Q(C>\tau\mid X)>0$ almost surely.
    The authors used OpenAI's Codex with the GPT-6.2-Sol model to assist with writing the TikZ code for this schematic.}
    \label{fig:identification-map}
\end{figure}

Figure~\ref{fig:identification-map} illustrates how observationally equivalent full-data distributions can generate the same $P$ while yielding different C-index values.
The left and middle parts show the correspondence between $P$ and the full-data distributions in $\mathcal Q(P)$, and the blue segment on the right is the closure of the identified set.

Under independent censoring and a positive probability of follow-up beyond $\tau$, the truncated C-index is point identified from $P$.
The distribution $Q_{\mathrm{ind}}\in\mathcal Q(P)$ highlighted in Figure~\ref{fig:identification-map} satisfies both conditions, namely $C\perp(T,X)$ and $Q_{\mathrm{ind}}(C>\tau)>0$.
The follow-up condition makes inverse censoring probabilities well defined for event times before $\tau$, and Assumption~\ref{assump:sure-pairs} gives $D(Q_{\mathrm{ind}})>0$.
The orange point shows the C-index obtained by inverse probability of censoring weighting (IPCW) \parencite{2011Uno_CstatisticsEvaluatingOverall}.
More generally, the C-index is point identified when $C\perp T\mid X$ and $Q(C>\tau\mid X)>0$ almost surely.
The weights then use the conditional censoring distribution given $X$ \parencite{2013Gerds_ConditionalConcordance}.
Sections~\ref{subsec:bound-function}--\ref{subsec:sharp-bounds} derive the bounds without either restriction.

\subsection{The bound function and pair contributions}\label{subsec:bound-function}
We first characterize the sharp lower bound
$\inf_{Q\in\mathcal Q(P)}N(Q)/D(Q)$.
Let $z\in[0,1]$ be a candidate lower bound.
Under Assumption~\ref{assump:sure-pairs},
$D(Q)\ge\underline d(P)>0$ throughout $\mathcal Q(P)$.
For each $Q\in\mathcal Q(P)$, we therefore have
\[
    N(Q)/D(Q)\ge z
    \quad\Longleftrightarrow\quad
    N(Q)-zD(Q)\ge0.
\]
Define the bound function
\begin{equation}\label{eq:sharp-root-function}
    H(z)=\inf_{Q\in\mathcal Q(P)}\{N(Q)-zD(Q)\},\qquad z\in[0,1].
\end{equation}
The sharp lower bound is therefore the largest $z\in[0,1]$ with $H(z)\ge0$.
Because $H$ is continuous and strictly decreasing, with $H(0)\ge0$ and $H(1)\le0$ (Lemma~\ref{lem:root-characterization}), the sharp lower bound is the unique solution of $H(z)=0$ on $[0,1]$.

To obtain the sharp upper bound, we apply the lower-bound calculation to the reversed score $-\widehat r$.
By Assumption~\ref{assump:score-continuity}, for every $Q\in\mathcal Q(P)$, the identity $\mathbf1\{-R>-R'\}=1-\mathbf1\{R>R'\}$ holds $Q\otimes Q$-almost surely.
To distinguish the original score from its reversal, we write the score explicitly as a second argument of $N$ and $\operatorname C_\tau$.
Substituting the identity into~\eqref{eq:truncated-cindex} gives, for each $Q\in\mathcal Q(P)$,
\[
    \operatorname C_\tau(Q;-\widehat r)
    =\frac{N(Q;-\widehat r)}{D(Q)}
    =\frac{D(Q)-N(Q;\widehat r)}{D(Q)}
    =1-\operatorname C_\tau(Q;\widehat r).
\]
Taking the supremum of $\operatorname C_\tau(Q;\widehat r)$ over $Q\in\mathcal Q(P)$ then gives
\[
    \sup_{Q\in\mathcal Q(P)}\operatorname C_\tau(Q;\widehat r)
    =1-\inf_{Q\in\mathcal Q(P)}\operatorname C_\tau(Q;-\widehat r).
\]
The infimum on the right is the sharp lower bound for the reversed score, given by the unique zero of the corresponding bound function.

To evaluate $H$, we distinguish individuals censored before $\tau$ from all others.
For these censored individuals, the data leave open both whether the event occurs before $\tau$ and, if so, when.
For all others, either the event time is observed before $\tau$, or the data imply $T\ge\tau$.
We call the former individuals \emph{early-censored} and the latter \emph{fixed}.
Write $I_{\mathrm{ec}}$ for the indicator of being early-censored and $p_{\mathrm{ec}}$ for its probability:
\[
    I_{\mathrm{ec}}(o)=\mathbf1\{\delta=0,y<\tau\},\qquad p_{\mathrm{ec}}=P(I_{\mathrm{ec}}=1).
\]
For a fixed individual, either $T=Y<\tau$ or $T\ge Y\ge\tau$.
Replacing $T$ by $Y$ therefore does not change $A_\tau$ in~\eqref{eq:truncated-cindex}: for every partner time $s$, $A_\tau(T,s)=A_\tau(Y,s)$ and $A_\tau(s,T)=A_\tau(s,Y)$.

For a given $Q$, we use this classification to decompose $N(Q)-zD(Q)$ into contributions from three pair types, namely pairs with two fixed individuals, one fixed and one early-censored individual, or two early-censored individuals.
For an ordered pair with event times $t,t'$ and scores $r,r'$, define its contribution by
\[
    \ell_z(t,r;t',r')=A_\tau(t,t')(\mathbf1\{r>r'\}-z)
\]
so that $N(Q)-zD(Q)=\mathbb E_{Q\otimes Q}[\ell_z(T,R;T',R')]$.
Because $Q\in\mathcal Q(P)$, a draw from $Q$ generates an observation $O$ with distribution $P$.
Splitting the expectation by pair type gives
\begin{equation}\label{eq:pair-type-decomposition}
    \begin{aligned}
        N(Q)-zD(Q)
         & =\mathbb E_{Q\otimes Q}\bigl[\{1-I_{\mathrm{ec}}(O)\}\{1-I_{\mathrm{ec}}(O')\}\ell_z(T,R;T',R')\bigr]                      \\
         & \quad+\mathbb E_{Q\otimes Q}\bigl[I_{\mathrm{ec}}(O)\{1-I_{\mathrm{ec}}(O')\}\{\ell_z(T,R;T',R')+\ell_z(T',R';T,R)\}\bigr] \\
         & \quad+\mathbb E_{Q\otimes Q}\bigl[I_{\mathrm{ec}}(O)I_{\mathrm{ec}}(O')\,\ell_z(T,R;T',R')\bigr],
    \end{aligned}
\end{equation}
where the middle term combines the two orders of a mixed pair because the two individuals are exchangeable.

\begin{itemize}[leftmargin=*]
    \item \textbf{Fixed--fixed pairs.}
          For observations $o=(y,\delta,x)$ and $o'=(y',\delta',x')$, put $r=\widehat r(x)$ and $r'=\widehat r(x')$.
          Replacing the event times by the observed times gives
          \begin{equation*}
              \ell_z^{\mathrm{FF}}(o,o')=
              \begin{cases}
                  \mathbf1\{r>r'\}-z,
                     & \begin{aligned}
                            & I_{\mathrm{ec}}(o)=I_{\mathrm{ec}}(o')=0, \\[-2pt]
                            & y<y',\ y<\tau,
                       \end{aligned} \\[3pt]
                  0, & \text{otherwise}.
              \end{cases}
          \end{equation*}
          On a fixed--fixed pair, $\ell_z(T,R;T',R')=\ell_z^{\mathrm{FF}}(O,O')$.
          Since $O$ and $O'$ are independent with distribution $P$, the first term of~\eqref{eq:pair-type-decomposition} equals $\mathbb E_{P\otimes P}[\ell_z^{\mathrm{FF}}(O,O')]$.

    \item \textbf{Mixed pairs.}
          For an early-censored observation $o=(y,0,x)$ with score $r=\widehat r(x)$, consider a candidate event time $t>y$.
          For a fixed partner $o'$, the combined contribution of the two orders of this mixed pair is
          \begin{equation}\label{eq:mixed-pair-contribution}
              \ell_z^{\mathrm{mix}}(t,r;o')=
              \begin{cases}
                  \mathbf1\{r>r'\}-z,
                     & I_{\mathrm{ec}}(o')=0,\ t<y',\ t<\tau,  \\[3pt]
                  \mathbf1\{r'>r\}-z,
                     & I_{\mathrm{ec}}(o')=0,\ y'<t,\ y'<\tau, \\[3pt]
                  0, & \text{otherwise}.
              \end{cases}
          \end{equation}
          The first two cases correspond to the early-censored and fixed members, respectively, having the earlier event before $\tau$.
          Since $O'$ is independent of $(T,O)$ and has distribution $P$, the second term of~\eqref{eq:pair-type-decomposition} equals
          \[
              \mathbb E_Q\bigl[I_{\mathrm{ec}}(O)\,\mathbb E_{O'\sim P}[\{1-I_{\mathrm{ec}}(O')\}\ell_z^{\mathrm{mix}}(T,R;O')]\bigr].
          \]

    \item \textbf{Pairs of early-censored individuals.}
          The numerator contribution is the probability that both individuals are early-censored and that $T<T'$, $T<\tau$, and $R>R'$.
          For $p_{\mathrm{ec}}>0$, write
          \[
              p_{\mathrm{pre}}(Q)=Q\{T<\tau\mid I_{\mathrm{ec}}(O)=1\}.
          \]
          Conditional on both individuals being early-censored, the ordered pair contributes to the denominator in two cases, $T<\tau\le T'$ and $T<T'<\tau$.
          By independence, exchangeability, and Assumption~\ref{assump:event-time-continuity}, these cases have conditional probabilities $p_{\mathrm{pre}}(Q)\{1-p_{\mathrm{pre}}(Q)\}$ and $p_{\mathrm{pre}}(Q)^2/2$, respectively.
          Multiplying the sum of these probabilities by $p_{\mathrm{ec}}^2$, the probability that both individuals are early-censored, gives the denominator contribution. Thus, for $p_{\mathrm{ec}}>0$, the third term of~\eqref{eq:pair-type-decomposition} equals
          \[
              \begin{aligned}
                   & (Q\otimes Q)\{I_{\mathrm{ec}}(O)=I_{\mathrm{ec}}(O')=1,\ T<T',\ T<\tau,\ R>R'\}           \\
                   & \qquad-zp_{\mathrm{ec}}^2\Bigl(p_{\mathrm{pre}}(Q)-\frac{p_{\mathrm{pre}}(Q)^2}{2}\Bigr).
              \end{aligned}
          \]
\end{itemize}

\subsection{Optimizing event-time placements}\label{subsec:optimizing-event-time-placements}
Having decomposed $N(Q)-zD(Q)$ into three pair contributions, we now seek its infimum over $Q\in\mathcal Q(P)$.
For an early-censored individual, the event time is unobserved and must be later than the observed censoring time.
Varying these unobserved event times can change which pairs contribute to $N(Q)$ and $D(Q)$, and hence the value of $N(Q)-zD(Q)$.
Taking the infimum over $Q\in\mathcal Q(P)$ therefore amounts to asking how small the objective can be when we vary where the unobserved event times are placed, subject to compatibility with the observed data.

If $p_{\mathrm{ec}}=0$, only fixed--fixed pairs contribute, and $H(z)=\mathbb E_{P\otimes P}[\ell_z^{\mathrm{FF}}(O,O')]$.
For $p_{\mathrm{ec}}>0$, we evaluate the infimum defining $H(z)$ in three steps.
\begin{enumerate}[label=\textbf{Step \arabic*.}, ref=Step~\arabic*, leftmargin=*, align=left]
    \item\label{item:numerator-bound}
          Find a lower bound on the numerator contribution from pairs of early-censored individuals for each $Q\in\mathcal Q(P)$.
    \item\label{item:fixed-fraction-optimization}
          Fix a candidate fraction $p_{\mathrm{pre}}$ of early-censored individuals with events before $\tau$ and minimize the resulting bound by making two choices.
          \begin{enumerate}[label=\textbf{(\arabic{enumi}\alph*)}, ref=Step~\arabic{enumi}\alph*, leftmargin=*, align=left]
              \item\label{item:choose-event-time} Choose the event time each individual would take if placed before $\tau$.
              \item\label{item:select-post-horizon-group} Choose which individuals have events at or after $\tau$, a fraction $1-p_{\mathrm{pre}}$ of the early-censored group.
          \end{enumerate}
    \item\label{item:fraction-minimization}
          Minimize the result over $p_{\mathrm{pre}}\in[0,1]$.
\end{enumerate}

In~\ref{item:numerator-bound}, we derive a lower bound on the numerator contribution from pairs of early-censored individuals.
Given a candidate event time for the first member of an ordered pair, we count a subset of the pairs that contribute for every event time consistent with the second member's observation.
Let $y$ and $r$ be the first member's censoring time and score, and let $t$ be a candidate event time with $y<t<\tau$.
If the second member was censored at $Y'>t$, then $T'>Y'>t$, so
$A_\tau(t,T')=1$ by~\eqref{eq:truncated-cindex}, and the pair contributes
to the numerator if $R'<r$.
The probability of drawing such a partner is given by the observed-data distribution $P$.
Thus, for every $Q\in\mathcal Q(P)$,
\begin{equation}\label{eq:early-censored-numerator-bound}
    \begin{aligned}
        \mathbb E_Q\bigl[I_{\mathrm{ec}}(O')A_\tau(t,T')\mathbf1\{r>R'\}\bigr]
         & =Q\{I_{\mathrm{ec}}(O')=1,\ T'>t,\ R'<r\} \\
         & \ge P\{I_{\mathrm{ec}}(O')=1,Y'>t,R'<r\}.
    \end{aligned}
\end{equation}
Averaging~\eqref{eq:early-censored-numerator-bound} over early-censored first individuals
with $T<\tau$, at $t=T$ and $r=R$, gives a lower bound on the numerator
contribution from pairs of early-censored individuals.
Substituting this bound into the third term of~\eqref{eq:pair-type-decomposition}
gives, for every $Q\in\mathcal Q(P)$,
\begin{equation}\label{eq:objective-lower-bound}
    \begin{aligned}
        N(Q)-zD(Q)
         & \ge\mathbb E_{P\otimes P}[\ell_z^{\mathrm{FF}}(O,O')]                                                                         \\
         & \quad+\mathbb E_Q\bigl[I_{\mathrm{ec}}(O)\,\mathbb E_{O'\sim P}[\{1-I_{\mathrm{ec}}(O')\}\ell_z^{\mathrm{mix}}(T,R;O')]\bigr] \\
         & \quad+\mathbb E_Q\bigl[I_{\mathrm{ec}}(O)\mathbf1\{T<\tau\}\,P\{I_{\mathrm{ec}}(O')=1,Y'>T,R'<R\}\bigr]                       \\
         & \quad-zp_{\mathrm{ec}}^2\Bigl(p_{\mathrm{pre}}(Q)-\frac{p_{\mathrm{pre}}(Q)^2}{2}\Bigr),
    \end{aligned}
\end{equation}
where the last term is zero when $p_{\mathrm{ec}}=0$.

We now minimize the right side of~\eqref{eq:objective-lower-bound} over $\mathcal Q(P)$.
The fixed--fixed contribution is constant over $\mathcal Q(P)$.
When $p_{\mathrm{ec}}>0$, the remaining terms are minimized first at a given fraction $p_{\mathrm{pre}}$ and then over that fraction:
\begin{equation}\label{eq:two-stage}
    \inf_{Q\in\mathcal Q(P)}\bigl\{\text{right side of~\eqref{eq:objective-lower-bound}}\bigr\}
    =\inf_{0\le p_{\mathrm{pre}}\le1}\ \inf_{\substack{Q\in\mathcal Q(P)\\ p_{\mathrm{pre}}(Q)=p_{\mathrm{pre}}}}\bigl\{\text{right side of~\eqref{eq:objective-lower-bound}}\bigr\}.
\end{equation}
In~\ref{item:fixed-fraction-optimization}, the last term of~\eqref{eq:objective-lower-bound} is constant at a fixed $p_{\mathrm{pre}}$.
The second and third terms are averages of contributions that depend only on each individual's event time and score, since partners enter through the observed-data distribution $P$.
Thus, in~\ref{item:choose-event-time}, we compute the infimum of each early-censored individual's contribution over admissible event times before $\tau$.
\ref{item:select-post-horizon-group} then moves the required fraction of individuals to $\tau$ or later.

To compare placements before $\tau$ with those at or after $\tau$,
we first write the combined contribution to the second and third terms
of~\eqref{eq:objective-lower-bound} for an early-censored individual
with score $r$ and candidate event time $t<\tau$ as
\begin{equation}\label{eq:position-criterion}
    L_z(t,r)=\mathbb E_{O'\sim P}[\{1-I_{\mathrm{ec}}(O')\}\ell_z^{\mathrm{mix}}(t,r;O')]
    +P\{I_{\mathrm{ec}}(O')=1,Y'>t,R'<r\}.
\end{equation}

In~\ref{item:choose-event-time}, we take the infimum of each early-censored
individual's contribution over event times $y<t<\tau$.
This infimum may be given by the limit of $L_z(t,r)$ as $t\downarrow y$ or $t\uparrow\tau$.
We define the endpoint values by these limits:
\[
    L_z(y,r)=\lim_{t\downarrow y}L_z(t,r),\qquad
    L_z(\tau,r)=\lim_{t\uparrow\tau}L_z(t,r).
\]
A partner censored at $Y'=y$ never satisfies $Y'>t$ for $t>y$, so the probability term in~\eqref{eq:early-censored-numerator-bound} uses $Y'>y$ at the lower endpoint.
With these endpoint values, the infimum can be written as
\begin{equation}\label{eq:pre-horizon-position-infimum}
    L_z^{\mathrm{pre}}(y,r)=\inf_{y\le t\le\tau}L_z(t,r).
\end{equation}

In~\ref{item:select-post-horizon-group}, we minimize the bound at fixed $p_{\mathrm{pre}}$
by choosing which early-censored individuals to place at or after $\tau$.
For each individual, we compare $L_z^{\mathrm{pre}}(y,r)$ with the contribution
when the event is placed at or after $\tau$.
This contribution is the same for every event time $t\ge\tau$, and we denote it by $L_z^{\mathrm{post}}(r)$.
A pair is counted in $D(Q)$ only when its earlier event occurs before $\tau$.
Thus, if this individual's event is placed at $t\ge\tau$, the pair is counted only when the partner's event occurs before $\tau$.
For this placement, the individual contributes zero to the numerator bound in~\eqref{eq:objective-lower-bound}, and any mixed-pair contribution comes from the second case of~\eqref{eq:mixed-pair-contribution}.
Since a fixed partner with $Y'<\tau$ has an observed event, placement at or after $\tau$ gives
\[
    L_z^{\mathrm{post}}(r)=\mathbb E_{O'\sim P}\bigl[\Delta'\mathbf1\{Y'<\tau\}\bigl(\mathbf1\{R'>r\}-z\bigr)\bigr].
\]
For a given $Q$, we can now write the sum of the second and third terms on the right-hand side of~\eqref{eq:objective-lower-bound} as an average of individual contributions, using the appropriate contribution according to whether $T<\tau$ or $T\ge\tau$:
\begin{equation}\label{eq:individual-contributions}
    \mathbb E_Q\bigl[I_{\mathrm{ec}}(O)\{\mathbf1\{T<\tau\}L_z(T,R)+\mathbf1\{T\ge\tau\}L_z^{\mathrm{post}}(R)\}\bigr].
\end{equation}
This separates the choice of an event time before $\tau$ from the choice of which individuals to place at or after $\tau$.

We represent the selection by a measurable set $S$ of early-censored
observations whose events are to be placed at or after $\tau$.
At fixed $p_{\mathrm{pre}}$, the set must satisfy
$P(O\in S)=p_{\mathrm{ec}}(1-p_{\mathrm{pre}})$.
Write $\mathcal Q_S(P)$ for the distributions in $\mathcal Q(P)$ that place precisely the early-censored observations in $S$ at or after $\tau$.
Using~\eqref{eq:individual-contributions} and the individual infima
from~\ref{item:choose-event-time}, we can write the infimum of the last three
terms of~\eqref{eq:objective-lower-bound} over $\mathcal Q_S(P)$ as
\[
    \begin{aligned}
         & \inf_{Q\in\mathcal Q_S(P)}\left\{
        \begin{aligned}
             & \mathbb E_Q\bigl[I_{\mathrm{ec}}(O)\,\mathbb E_{O'\sim P}[\{1-I_{\mathrm{ec}}(O')\}\ell_z^{\mathrm{mix}}(T,R;O')]\bigr] \\
             & \quad+\mathbb E_Q\bigl[I_{\mathrm{ec}}(O)\mathbf1\{T<\tau\}\,P\{I_{\mathrm{ec}}(O')=1,Y'>T,R'<R\}\bigr]                 \\
             & \quad-zp_{\mathrm{ec}}^2\Bigl(p_{\mathrm{pre}}(Q)-\frac{p_{\mathrm{pre}}(Q)^2}{2}\Bigr)
        \end{aligned}
        \right\}                                                                                                                       \\
         & \quad=\mathbb E_P\bigl[I_{\mathrm{ec}}(O)\{\mathbf1\{O\notin S\}L_z^{\mathrm{pre}}(Y,R)
        +\mathbf1\{O\in S\}L_z^{\mathrm{post}}(R)\}\bigr] -zp_{\mathrm{ec}}^2\Bigl(p_{\mathrm{pre}}-\frac{p_{\mathrm{pre}}^2}{2}\Bigr) \\
         & \quad=\mathbb E_P[I_{\mathrm{ec}}(O)L_z^{\mathrm{pre}}(Y,R)]
        +\mathbb E_P\bigl[\mathbf1\{O\in S\}\{L_z^{\mathrm{post}}(R)-L_z^{\mathrm{pre}}(Y,R)\}\bigr]                                   \\
         & \qquad-zp_{\mathrm{ec}}^2\Bigl(p_{\mathrm{pre}}-\frac{p_{\mathrm{pre}}^2}{2}\Bigr).
    \end{aligned}
\]
At fixed $p_{\mathrm{pre}}$, only the middle term depends on $S$.
This term accounts for replacing the infimum before $\tau$ with the
contribution at or after $\tau$ for observations in $S$.
The moving difference, which can be negative, is
\begin{equation}\label{eq:moving-difference}
    d_z(y,r)=L_z^{\mathrm{post}}(r)-L_z^{\mathrm{pre}}(y,r).
\end{equation}
Thus, to compute the infimum of the bound at fixed $p_{\mathrm{pre}}$,
it suffices to minimize $\mathbb E_P[\mathbf1\{O\in S\}d_z(Y,R)]$ over admissible sets $S$.
We therefore select the fraction $1-p_{\mathrm{pre}}$ of early-censored
individuals with the lowest values of $d_z(Y,R)$ and place their events
at or after $\tau$.

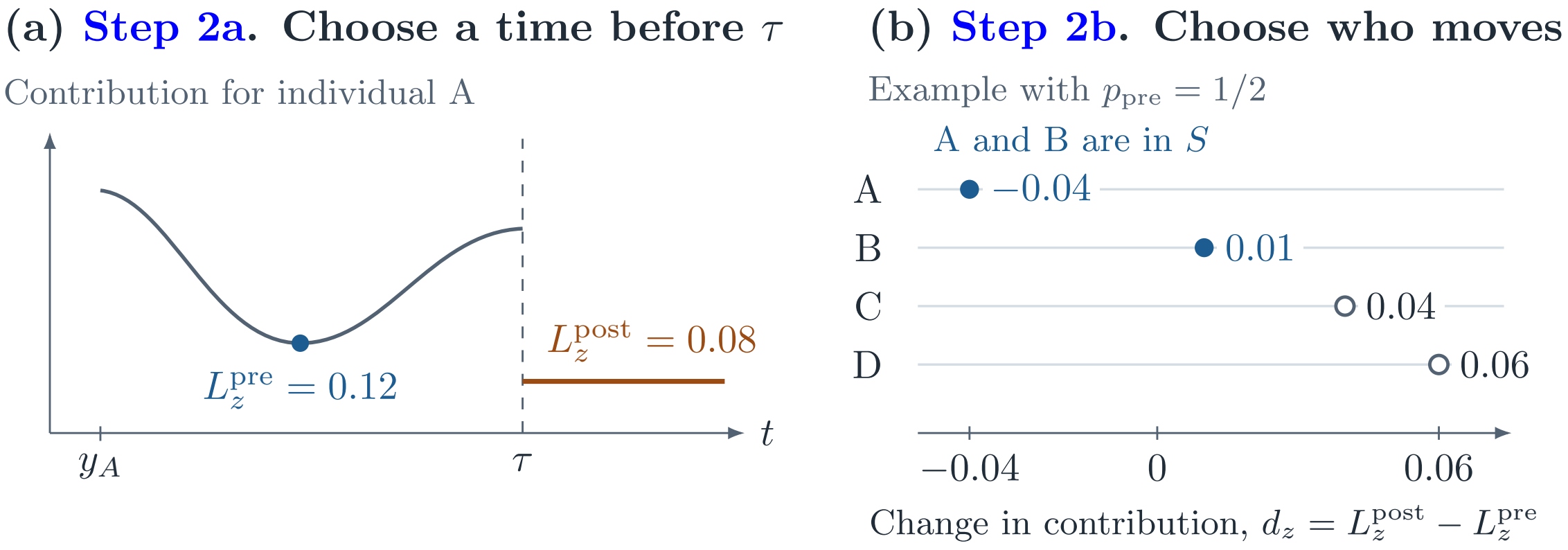
\begin{figure}[tbp]
    \centering
    \resizebox{\linewidth}{!}{\begingroup
\definecolor{stepTwoInk}{HTML}{202C38}
\definecolor{stepTwoMuted}{HTML}{536273}
\definecolor{stepTwoGuide}{HTML}{D5DDE4}
\definecolor{stepTwoPre}{HTML}{1C5C91}
\definecolor{stepTwoPost}{HTML}{9B4C14}
\begin{tikzpicture}[
    x=1cm,y=1cm,text=stepTwoInk,font=\small,
    heading/.style={font=\normalsize\bfseries,anchor=west},
    note/.style={font=\footnotesize,text=stepTwoMuted},
    axis/.style={draw=stepTwoMuted,line width=.5pt},
    edge/.style={axis,-{Latex[length=1.5mm]}},
    guide/.style={draw=stepTwoGuide,line width=.6pt}
]
    \node[heading] at (0,4.27) {(a) \ref{item:choose-event-time}. Choose a time before $\tau$};
    \node[note,anchor=west] at (0,3.72) {Contribution for individual A};

    \draw[edge] (.55,.68)--(6.74,.68) node[right] {$t$};
    \draw[edge] (.55,.68)--(.55,3.36);
    \draw[axis,dashed] (4.76,.68)--(4.76,3.30);
    \draw[axis] (1,.61)--(1,.74);
    \node[below] at (1,.63) {$y_A$};
    \node[below] at (4.76,.63) {$\tau$};

    \draw[stepTwoMuted,line width=.95pt]
        (1,2.84) .. controls (1.62,2.77) and (1.99,1.48) .. (2.78,1.48)
        .. controls (3.53,1.48) and (3.94,2.47) .. (4.76,2.50);
    \fill[stepTwoPre] (2.78,1.48) circle (2.2pt);
    \draw[stepTwoPost,line width=1.25pt] (4.76,1.14)--(6.56,1.14);
    \node[anchor=north,text=stepTwoPre] at (2.78,1.36) {$L_z^{\mathrm{pre}}=0.12$};
    \node[anchor=south,text=stepTwoPost] at (5.91,1.18) {$L_z^{\mathrm{post}}=0.08$};

    \begin{scope}[xshift=7.7cm]
        \node[heading] at (0,4.27) {(b) \ref{item:select-post-horizon-group}. Choose who moves};
        \node[note,anchor=west] at (0,3.72) {Example with $p_{\mathrm{pre}}=1/2$};
        \draw[edge] (.58,.68)--(5.87,.68);
        \foreach \x/\lab in {1.04/{-0.04},2.712/0,5.22/0.06}{
            \draw[axis] (\x,.62)--(\x,.74);
            \node[below] at (\x,.62) {$\lab$};
        }
        \node[font=\footnotesize] at (3.13,-.12)
            {Change in contribution, $d_z=L_z^{\mathrm{post}}-L_z^{\mathrm{pre}}$};
        \foreach \who/\y in {A/2.85,B/2.33,C/1.81,D/1.29}{
            \draw[guide] (.58,\y)--(5.80,\y);
            \node[anchor=east] at (.40,\y) {\who};
        }
        \foreach \x/\y/\val in {1.04/2.85/{-0.04},3.13/2.33/{0.01}}{
            \fill[stepTwoPre] (\x,\y) circle (2.4pt);
            \node[anchor=west,text=stepTwoPre,fill=white,inner sep=2pt] at ({\x+.11},\y) {$\val$};
        }
        \foreach \x/\y/\val in {4.384/1.81/{0.04},5.22/1.29/{0.06}}{
            \draw[draw=stepTwoMuted,fill=white,line width=.85pt] (\x,\y) circle (2.3pt);
            \node[anchor=west,fill=white,inner sep=2pt] at ({\x+.11},\y) {$\val$};
        }
        \node[font=\footnotesize,anchor=west,text=stepTwoPre] at (.58,3.30)
            {A and B are in $S$};
    \end{scope}
\end{tikzpicture}
\endgroup}
    \caption{Schematic illustration of~\ref{item:fixed-fraction-optimization} at a fixed $p_{\mathrm{pre}}$.
    (a) In~\ref{item:choose-event-time}, we find the infimum of the contribution
    over event times before $\tau$. For individual A, this is $0.12$.
    Placing A's event at or after $\tau$ gives a contribution of $0.08$,
    so the moving difference is $d_z=-0.04$.
    (b) In~\ref{item:select-post-horizon-group}, we select the fraction
    $1-p_{\mathrm{pre}}$ with the smallest moving differences.
    Each of A--D represents one quarter of the early-censored group.
    For $p_{\mathrm{pre}}=1/2$, A and B are selected for placement at or after $\tau$, i.e., their observations belong to $S$.
    The authors used OpenAI's Codex with the GPT-6.2-Sol model to assist with writing the TikZ code for this schematic.}
    \label{fig:post-horizon-selection}
\end{figure}

Figure~\ref{fig:post-horizon-selection} illustrates~\ref{item:fixed-fraction-optimization}
for $p_{\mathrm{pre}}=1/2$.
Panel (a) shows how individual A's contribution varies with its event time,
marking the infimum $L_z^{\mathrm{pre}}$ from~\ref{item:choose-event-time}
and the contribution $L_z^{\mathrm{post}}$ at or after $\tau$.
Panel (b) shows the selection in~\ref{item:select-post-horizon-group}.
A and B are selected because they have the two smallest moving differences.

For completeness, the selection rule minimizes the moving contribution
at fixed $p_{\mathrm{pre}}$ even when the conditional placement probability
$Q(T\ge\tau\mid O)$ can take values strictly between zero and one
(Lemma~\ref{lem:quantile-selection}).
The rule attains this minimum by assigning probability one to
early-censored observations in $S$ and zero to those outside $S$
for placement at or after $\tau$.

To evaluate the selection at a fixed fraction in~\ref{item:fixed-fraction-optimization}
and compare fractions in~\ref{item:fraction-minimization}, we express the minimum
moving contribution as a quantile integral over the lowest
$1-p_{\mathrm{pre}}$ fraction of the moving differences.
For $p_{\mathrm{ec}}>0$, define the conditional distribution and quantile
of the moving difference by
\begin{equation}\label{eq:conditional-moving-quantile}
    \begin{aligned}
        F_z(a)                  & =P\{d_z(Y,R)\le a\mid I_{\mathrm{ec}}(O)=1\}, \\
        \bigl(F_z\bigr)^{-1}(u) & =\inf\{a:F_z(a)\ge u\},\quad0<u<1.
    \end{aligned}
\end{equation}
Endpoint quantiles are defined by one-sided limits.
For a given $p_{\mathrm{pre}}$, we make the infimum over $\mathcal Q_S(P)$ as small as possible by choosing $S$ to contain the fraction $1-p_{\mathrm{pre}}$ of early-censored observations with the smallest values of $d_z(Y,R)$.
If several individuals have the same $d_z$ at the selection threshold, we select only as many of them as needed to reach the fraction $1-p_{\mathrm{pre}}$.
Conditional on being early-censored, represent the moving difference by a uniform rank $V\sim\operatorname{Unif}(0,1)$, ordering selected individuals first within tied values.
On this rank scale,
\[
    d_z(Y,R)=\bigl(F_z\bigr)^{-1}(V),
    \qquad
    \mathbf1\{O\in S\}=\mathbf1\{V\le1-p_{\mathrm{pre}}\}.
\]
The selection indicator therefore restricts the quantile integral to the lowest ranks:
\begin{equation}\label{eq:selected-moving-difference}
    \begin{aligned}
        \mathbb E_P[\mathbf1\{O\in S\}d_z(Y,R)]
         & =p_{\mathrm{ec}}\,\mathbb E_P[\mathbf1\{O\in S\}d_z(Y,R)\mid I_{\mathrm{ec}}(O)=1]    \\
         & =p_{\mathrm{ec}}\int_0^1\mathbf1\{v\le1-p_{\mathrm{pre}}\}\bigl(F_z\bigr)^{-1}(v)\,dv \\
         & =p_{\mathrm{ec}}\int_0^{1-p_{\mathrm{pre}}}\bigl(F_z\bigr)^{-1}(v)\,dv.
    \end{aligned}
\end{equation}

For $p_{\mathrm{ec}}>0$, \ref{item:fraction-minimization} minimizes the result of~\ref{item:fixed-fraction-optimization} over $p_{\mathrm{pre}}\in[0,1]$, as in~\eqref{eq:two-stage}.
Equivalently, we minimize over $u=1-p_{\mathrm{pre}}\in[0,1]$, the fraction of early-censored individuals moved to $\tau$ or later.
Using~\eqref{eq:selected-moving-difference}, the terms that depend on $u$ are
\[
    \begin{aligned}
        G_z(u)
         & =p_{\mathrm{ec}}\int_0^u\bigl(F_z\bigr)^{-1}(a)\,da
        -zp_{\mathrm{ec}}^2\Bigl((1-u)-\frac{(1-u)^2}{2}\Bigr) \\
         & =p_{\mathrm{ec}}\int_0^u\bigl(F_z\bigr)^{-1}(a)\,da
        +\frac{zp_{\mathrm{ec}}^2u^2}{2}-\frac{zp_{\mathrm{ec}}^2}{2}.
    \end{aligned}
\]
Thus the minimization in~\eqref{eq:two-stage} gives
\[
    \inf_{Q\in\mathcal Q(P)}\bigl\{\text{right side of~\eqref{eq:objective-lower-bound}}\bigr\} = \mathbb E_{P\otimes P}[\ell_z^{\mathrm{FF}}(O,O')] + \mathbb E_P[I_{\mathrm{ec}}(O)L_z^{\mathrm{pre}}(Y,R)] + \min_{0\le u\le1}G_z(u).
\]

\subsection{Sharp bounds}\label{subsec:sharp-bounds}
The following theorem shows that the two-stage minimization in Section~\ref{subsec:optimizing-event-time-placements} gives $H(z)$ and yields the sharp C-index bounds.
\begin{theorem}\label{thm:sharp-cindex-bounds}
    Suppose that Assumptions~\ref{assump:event-time-continuity}, \ref{assump:score-continuity}, and~\ref{assump:sure-pairs} hold, with Assumption~\ref{assump:event-time-continuity} imposed on every $Q\in\mathcal Q(P)$.
    Then the following statements hold.
    \begin{enumerate}[label=(\roman*)]
        \item \emph{Computation.}
              For every $z\in[0,1]$, $0\le y<\tau$, and $r\in\mathbb R$, the infimum defining $L_z^{\mathrm{pre}}(y,r)$ is attained on $[y,\tau]$ and equals $\inf_{y<t<\tau}L_z(t,r)$.
              For every $z\in[0,1]$, if $p_{\mathrm{ec}}>0$,
              \begin{equation}
                  \begin{aligned}
                      H(z)
                       & =\mathbb E_{P\otimes P}[\ell_z^{\mathrm{FF}}(O,O')]+\mathbb E_P\bigl[I_{\mathrm{ec}}(O)\,L_z^{\mathrm{pre}}(Y,R)\bigr] \\
                       & \quad+\min_{0\le p_{\mathrm{pre}}\le1}\biggl\{p_{\mathrm{ec}}\int_0^{1-p_{\mathrm{pre}}}\bigl(F_z\bigr)^{-1}(a)\,da
                      \\ &\hspace{34mm}-z p_{\mathrm{ec}}^2\Bigl(p_{\mathrm{pre}}-\frac{p_{\mathrm{pre}}^2}{2}\Bigr)\biggr\}.
                  \end{aligned}
                  \label{eq:separation}
              \end{equation}
              If $p_{\mathrm{ec}}=0$, then $H(z)=\mathbb E_{P\otimes P}[\ell_z^{\mathrm{FF}}(O,O')]$.
              In both cases, for each $z\in[0,1]$, the infimum over $\mathcal Q(P)$ of the right-hand side of~\eqref{eq:objective-lower-bound} equals $H(z)$.
              For each such $z$, there is a sequence of distributions in $\mathcal Q(P)$ along which both $N(Q)-zD(Q)$ and that right-hand side converge to $H(z)$.
              The function $H$ is continuous, concave, and strictly decreasing on $[0,1]$, with a unique root.
              This root equals the sharp lower endpoint $\underline{\operatorname C}_\tau(P)$ defined in Section~\ref{subsec:framework}.
              \par
              As in Section~\ref{subsec:bound-function}, we obtain the sharp upper endpoint by applying the lower-bound calculation above to the reversed score $-\widehat r$.
              The calculation gives the infimum in
              \begin{equation}
                  \overline{\operatorname C}_\tau(P)=1-\inf_{Q\in\mathcal Q(P)}\operatorname C_\tau(Q;-\widehat r).
                  \label{eq:upper-endpoint-score-reversal}
              \end{equation}
        \item \emph{Bounds.}
              The endpoints computed in part~(i) bound the C-index for every $Q\in\mathcal Q(P)$:
              \[
                  \underline{\operatorname C}_\tau(P)\le\operatorname C_\tau(Q)\le\overline{\operatorname C}_\tau(P).
              \]
        \item \emph{Sharpness and identified set.}
              The bounds in part~(ii) are sharp.
              The identified set of $\operatorname C_\tau$ is an interval whose closure is
              \[
                  [\underline{\operatorname C}_\tau(P),\overline{\operatorname C}_\tau(P)].
              \]
              Its endpoints need not be attained.
    \end{enumerate}
\end{theorem}

Proposition~\ref{prop:nonattained-endpoint} in Appendix~\ref{app:sharp-bounds-proof} gives an example in which the sharp lower endpoint in part~(iii) is not attained.

Section~\ref{sec:estimation-inference} estimates these bounds from a sample and constructs confidence intervals for the identified set.

\section{Estimation and inference}\label{sec:estimation-inference}
We estimate the sharp bounds in Theorem~\ref{thm:sharp-cindex-bounds} from an independent and identically distributed evaluation sample $O_1,\ldots,O_n\sim P$.
The risk function and horizon are fixed before evaluation.
We first describe the sample optimization, then state its asymptotic guarantees, construct confidence intervals for the identified set, and finally use the bounds to compare several prediction models.
All guarantees are pointwise in the fixed observed-data distribution.
\subsection{Estimators}\label{subsec:estimators}

We compute the endpoint estimators using a sample analogue of the bound function $H$ from Section~\ref{subsec:bound-function}.
Section~\ref{subsubsec:sample-criterion} constructs this analogue, $H_n$, from the evaluation sample and defines both estimators in terms of its roots.
To compute $H_n(z)$, Section~\ref{subsubsec:sample-placements} minimizes the average pair contribution over unobserved event times consistent with the sample, following the approach of Section~\ref{subsec:optimizing-event-time-placements}.
Theorem~\ref{thm:sample-separation} gives the minimum for each possible number of early-censored individuals with events at or after $\tau$.
Section~\ref{subsubsec:sample-endpoint-computation} shows that solving the resulting minimization problems once, at $z=0$, suffices for all $z$.
Proposition~\ref{prop:sample-direct-endpoint} gives the root of $H_n$ on $[0,1]$ as the minimum of finitely many C-index values, yielding the lower-bound estimate.
The upper-bound estimate is $1$ minus the lower-bound estimate computed with the reversed scores.

\subsubsection{Sample criterion and endpoint definitions}\label{subsubsec:sample-criterion}

As the finite-sample analogue of the computation in Theorem~\ref{thm:sharp-cindex-bounds}(i), we define the sample criterion by minimizing the average pair contribution over event-time vectors consistent with the evaluation sample.
Let $n\ge2$ be the size of the evaluation sample, and let $\mathcal T_n$ be the set of event-time vectors $t=(t_1,\ldots,t_n)$ consistent with the sample.
For each individual $i$, we set $t_i=Y_i$ if the event was observed and require $t_i>Y_i$ if the individual was censored.
We require all components before $\tau$ to be distinct.
Taking the infimum of the average over ordered pairs of distinct individuals gives the sample counterpart of $H$,
\begin{equation}\label{eq:inference-sample-criterion}
    H_n(z)=\inf_{t\in\mathcal T_n}\frac1{n(n-1)}\sum_{i\ne j}\ell_z(t_i,R_i;t_j,R_j),
    \qquad R_i=\widehat r(X_i),\quad z\in[0,1].
\end{equation}

We construct the lower- and upper-bound estimators $\widehat{\underline{\operatorname C}}_\tau$ and $\widehat{\overline{\operatorname C}}_\tau$ from the roots of $H_n$ computed with the original and reversed scores, respectively.
Both estimators are defined when $a_-(O_i,O_j)=1$ for some $i\ne j$, which guarantees a strictly positive C-index denominator for every $t\in\mathcal T_n$.
On this event, the lower-bound estimator is the unique root of $H_n$ on $[0,1]$ computed with the original score $\widehat r$.
Proposition~\ref{prop:sample-direct-endpoint} establishes the existence and uniqueness of this root.
Following Theorem~\ref{thm:sharp-cindex-bounds}(i), we define the upper-bound estimator by applying the same root computation to the reversed score $-\widehat r$.
Writing the input score as an argument, so that $\widehat{\underline{\operatorname C}}_\tau=\widehat{\underline{\operatorname C}}_\tau(\widehat r)$, we set
\[
    \widehat{\overline{\operatorname C}}_\tau
    =1-\widehat{\underline{\operatorname C}}_\tau(-\widehat r),
\]
where $\widehat{\underline{\operatorname C}}_\tau(-\widehat r)$ is the root of $H_n$ computed with $-R_i$ in place of $R_i$.
Since $a_-$ depends only on the observed times and event indicators, reversing the scores does not change this condition.

\subsubsection{Minimization over event-time placements}\label{subsubsec:sample-placements}

To compute $H_n(z)$, we derive a sample counterpart of the formula for $H(z)$ in~\eqref{eq:separation}.
We first compute the minimum contribution for each early-censored individual.
We then use the resulting minima to obtain the term in the sample pair sum corresponding to the lower quantile integral, and add the term from pairs of early-censored individuals in the denominator.
Finally, we minimize over the number of early-censored events placed at or after $\tau$, as~\eqref{eq:separation} minimizes over $p_{\mathrm{pre}}$.

To obtain the sample counterpart of $L_z^{\mathrm{pre}}$ for each early-censored individual, we first define the individual's contribution at a candidate event time.
Let $\mathcal M=\{i:I_{\mathrm{ec}}(O_i)=1\}$ be the set of indices of early-censored individuals and let $M=\#\mathcal M$, where $\#A$ denotes the cardinality of a finite set $A$.
Let $P_n$ be the empirical distribution of the $n$ observations.
For $i\in\mathcal M$ and $Y_i<t<\tau$, we define $L_{i,z}(t)$ by replacing $P$ with $P_n$ in~\eqref{eq:position-criterion} and evaluating the result at $(t,R_i)$.
\begin{equation}\label{eq:sample-individual-contribution}
    L_{i,z}(t)=\frac1n\sum_{j\ne i}\ell_z^{\mathrm{mix}}(t,R_i;O_j)+\frac1n\#\{j\in\mathcal M:Y_j>t,\ R_j<R_i\}.
\end{equation}
The sum omits the term for $j=i$, which is zero because $i$ is early-censored.

\begin{figure}[tbp]
    \centering\begingroup
\definecolor{blockink}{RGB}{45,49,54}
\definecolor{tailblock}{RGB}{35,83,127}
\begin{tikzpicture}[
    x=1.18cm,y=0.93cm,font=\small,text=blockink,
    axis/.style={-{Latex[length=1.8mm]},draw=blockink!70,line width=0.55pt},
    baseline/.style={draw=blockink!45,line width=0.45pt},
    boundary/.style={draw=blockink!35,densely dotted,line width=0.5pt},
    block brace/.style={decorate,decoration={brace,amplitude=4pt},draw=blockink!80,line width=0.55pt},
    feasible/.style={-{Latex[length=2.1mm,width=1.8mm]},draw=blockink!38,line width=2.4pt},
    tail interval/.style={draw=tailblock,line width=2.7pt}
]
    \def\eventX{3.55}
    \def\firstCensorX{1.25}
    \def\tailRow{-4.65}
    \def\lastCensorX{5.95}
    \draw[boundary] (\eventX,0)--(\eventX,\tailRow);
    \draw[boundary] (8.3,0)--(8.3,\tailRow);
    \draw[draw=tailblock!60,densely dotted,line width=0.6pt] (\lastCensorX,-3.55)--(\lastCensorX,\tailRow);
    \draw[axis] (0,0)--(9.1,0) node[right] {$t$};
    \foreach \leftEdge/\rightEdge/\block in {0/\eventX/1,\eventX/8.3/2} {
        \draw[block brace] ({\leftEdge+0.035},0.40)--({\rightEdge-0.035},0.40)
            node[midway,above=5pt] {$B_\block$};
    }
    \fill[blockink] (\eventX,0) circle (2pt);
    \node[below,fill=white,inner sep=2pt] at (\eventX,-0.065) {$b_1$};
    \foreach \x/\endpoint in {0/{b_0=0},8.3/{b_2=\tau}} {
        \draw[baseline] (\x,-0.075)--(\x,0.075);
        \node[below] at (\x,-0.025) {$\endpoint$};
    }

    \foreach \censorX/\i/\first/\row in {\firstCensorX/1/1/-1.35,5.05/2/2/-2.45,\lastCensorX/3/2/-3.55} {
        \draw[baseline] (0,\row)--(9.0,\row);
        \draw[feasible] (\censorX,\row)--(9.0,\row);
        \draw[white,line width=1.4pt] (\eventX,{\row-0.075})--(\eventX,{\row+0.075});
        \draw[fill=white,draw=blockink,line width=0.7pt] (\censorX,\row) circle (2.3pt);
        \node[below left,inner sep=3pt] at (\censorX,\row) {$Y_\i$};
        \node[anchor=east] at (-0.22,\row) {$\i$};
        \node[anchor=center] at (9.6,\row) {$\first$};
    }
    \node[anchor=east] at (-0.22,-0.75) {$i$};
    \node[anchor=center] at (9.6,-0.75) {$k_i^{\mathrm{first}}$};
    \node[above=4pt,font=\footnotesize] at (6.65,-1.35) {feasible event times};

    \foreach \censorX/\rightEdge/\block/\i in {\firstCensorX/\eventX/1/1,\lastCensorX/8.3/2/3} {
        \draw[tail interval] (\censorX,\tailRow)--(\rightEdge,\tailRow);
        \draw[fill=white,draw=tailblock,line width=0.65pt] (\censorX,\tailRow) circle (2.1pt);
        \draw[fill=white,draw=tailblock,line width=0.65pt] (\rightEdge,\tailRow) circle (2.1pt);
        \node[above=4pt,fill=white,inner sep=1.5pt,text=tailblock] at ({(\censorX+\rightEdge)/2},\tailRow)
            {$B_\block^{\mathrm{tail}}=(Y_\i,b_\block)$};
    }
    \node[anchor=east,font=\footnotesize] at (-0.22,\tailRow) {tail intervals};
\end{tikzpicture}
\endgroup
    \caption{Schematic of the blocks for a sample with one observed event time before $\tau$ ($n_{\mathrm{ee}}=1$) and three early-censored individuals ($M=3$). The observed event time $b_1$ separates the two blocks $B_1$ and $B_2$. Each row corresponds to an early-censored individual $i$: the open circle marks $Y_i$, the line to its right shows the feasible event times, and the right column gives $k_i^{\mathrm{first}}$. The bottom row shows the tail of each block. In $B_2$, the censoring times satisfy $Y_2<Y_3$, so the left endpoint of $B_2^{\mathrm{tail}}$ is $Y_3$.
    The authors used OpenAI's Codex with the GPT-6.2-Sol model to assist with writing the TikZ code for this schematic.}
    \label{fig:sample-blocks}
\end{figure}
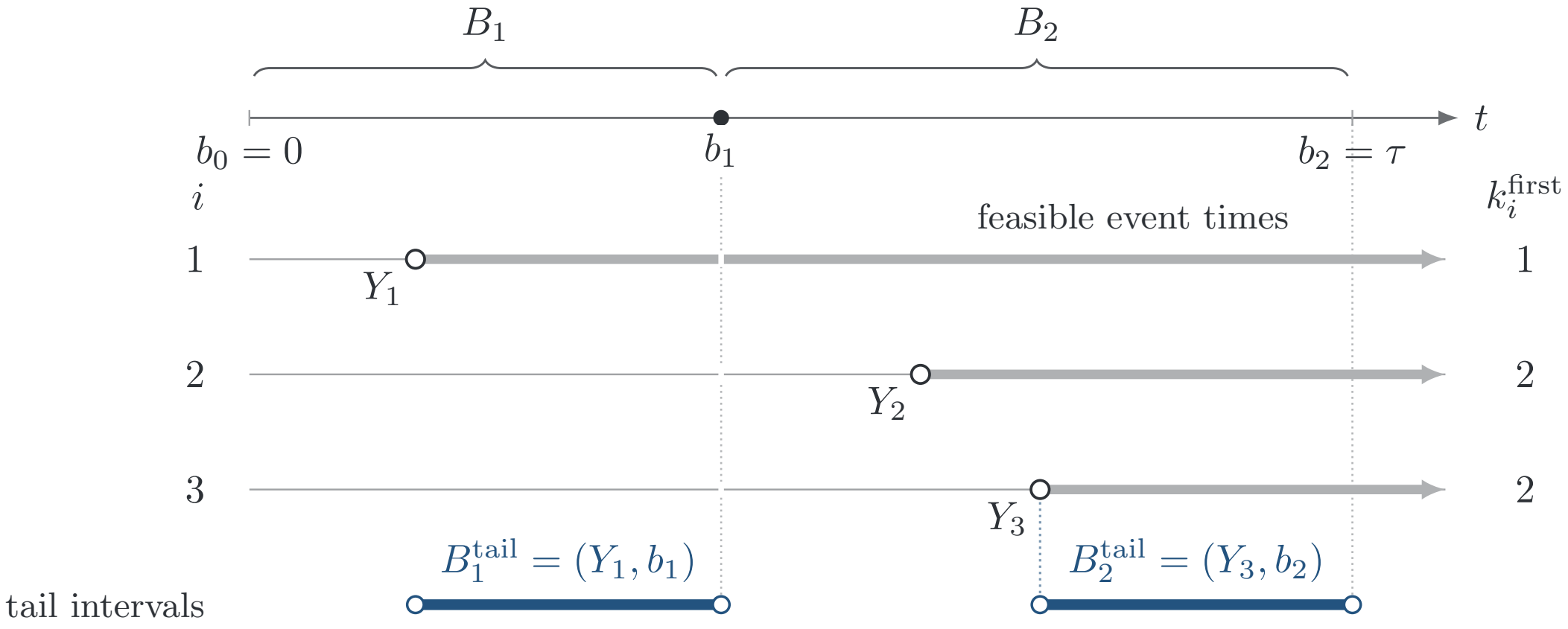

To minimize $L_{i,z}(t)$ over feasible event times before $\tau$, we divide $(0,\tau)$ at the observed event times and find the minimum within each block.
Let $n_{\mathrm{ee}}=\sum_{j=1}^n\Delta_j\mathbf1\{Y_j<\tau\}$ be the number of observed events before $\tau$ and write $b_1,\ldots,b_{n_{\mathrm{ee}}}$ for their times in increasing order.
Set $b_0=0$ and $b_{n_{\mathrm{ee}}+1}=\tau$, and define $B_k=(b_{k-1},b_k)$ for $k=1,\ldots,n_{\mathrm{ee}}+1$.
The distinctness condition in $\mathcal T_n$ excludes the observed event times as placements for early-censored events before $\tau$.
Within each block, the event order in every mixed pair is fixed, so the first term in~\eqref{eq:sample-individual-contribution} is constant.
As $t$ increases, the set counted in the second term can only shrink and is constant on the interval after all censoring times in $B_k$,
\begin{equation}\label{eq:sample-block-tail}
    B_k^{\mathrm{tail}}=\Bigl(\max\bigl(\{b_{k-1}\}\cup\{Y_j:j\in\mathcal M,\ Y_j\in B_k\}\bigr),\ b_k\Bigr).
\end{equation}
Let $k_i^{\mathrm{first}}=\min\{k:b_k>Y_i\}$.
For $k\ge k_i^{\mathrm{first}}$, the left endpoint of $B_k^{\mathrm{tail}}$ is at least $Y_i$, so each point in $B_k^{\mathrm{tail}}$ is a possible placement and minimizes $L_{i,z}(t)$ over $B_k\cap(Y_i,\infty)$.
Fig.~\ref{fig:sample-blocks} illustrates the blocks, $k_i^{\mathrm{first}}$ for each early-censored individual, and the tail intervals.

Taking the smallest of these blockwise minima gives $L_{i,z}^{\mathrm{pre}}$.
For $k\ge k_i^{\mathrm{first}}$, let
\begin{equation}\label{eq:sample-pre-minimum}
    \begin{aligned}
        L_{i,z}(k)             & =\min_{t\in B_k\cap(Y_i,\infty)}L_{i,z}(t),  \\
        L_{i,z}^{\mathrm{pre}} & =\min_{k\ge k_i^{\mathrm{first}}}L_{i,z}(k).
    \end{aligned}
\end{equation}
By the preceding paragraph, the minimum defining $L_{i,z}(k)$ is attained at every $t\in B_k^{\mathrm{tail}}$.
To compute $L_{i,z}(k)$, we express the second term in~\eqref{eq:sample-individual-contribution} through block indices.
For $t\in B_k^{\mathrm{tail}}$, no censoring time lies between $t$ and $b_k$, so a partner $j\in\mathcal M$ has $Y_j>t$ exactly when $Y_j\ge b_k$, that is, when $k<k_j^{\mathrm{first}}$.
Hence, for any $t\in B_k^{\mathrm{tail}}$,
\begin{equation}\label{eq:sample-block-costs}
    L_{i,z}(k)=\frac1n\sum_{j\ne i}\ell_z^{\mathrm{mix}}(t,R_i;O_j)+\frac1n\#\{j\in\mathcal M:k_j^{\mathrm{first}}>k,\ R_j<R_i\}.
\end{equation}
The second term in~\eqref{eq:sample-block-costs} counts the early-censored partners $j$ whose pair with $i$ is concordant wherever $j$ is placed.
If $i$ is placed in $B_k$ and $k<k_j^{\mathrm{first}}$, then $t_i<b_k\le Y_j<t_j$, so the pair is concordant whenever $R_i>R_j$.
Since $L_{i,z}(k)$ depends only on the observed data and not on the placements of the other early-censored individuals, the minimization in~\eqref{eq:sample-pre-minimum} can be carried out separately for each individual.

To compute the sample counterpart of the lower quantile integral in~\eqref{eq:separation}, we also need the sample counterparts of $L_z^{\mathrm{post}}(R_i)$ and of the moving difference in~\eqref{eq:moving-difference}.
Replacing $P$ with $P_n$ gives
\begin{equation}\label{eq:sample-moving-difference}
    \begin{aligned}
        L_{i,z}^{\mathrm{post}} & =\frac1n\sum_{j\ne i}\Delta_j\mathbf1\{Y_j<\tau\}(\mathbf1\{R_j>R_i\}-z), \\
        d_{i,z}                 & =L_{i,z}^{\mathrm{post}}-L_{i,z}^{\mathrm{pre}}.
    \end{aligned}
\end{equation}
For $m\in\{0,\ldots,M\}$, let $\mathcal M_m$ consist of the $m$ individuals in $\mathcal M$ with the smallest values of $d_{i,z}$, choosing the higher score among equal values.
When $M>0$, the fraction $m/M$ corresponds to $1-p_{\mathrm{pre}}$, and $n^{-1}\sum_{i\in\mathcal M_m}d_{i,z}$ is the sample counterpart of the lower quantile integral $p_{\mathrm{ec}}\int_0^{1-p_{\mathrm{pre}}}(F_z)^{-1}(a)\,da$ in~\eqref{eq:separation}.

The last term in~\eqref{eq:separation} comes from pairs of early-censored individuals in the denominator.
With distinct times before $\tau$, such a pair has $A_\tau=1$ in exactly one order if at least one event is before $\tau$.
When $m$ early-censored events are placed at or after $\tau$, these pairs therefore add $-z(\binom M2-\binom m2)$ to the pair sum, the sample counterpart of $-zp_{\mathrm{ec}}^2(p_{\mathrm{pre}}-p_{\mathrm{pre}}^2/2)$.
This term depends on $m$ but not on which individuals are chosen.

Adding these terms and the sum over pairs of fixed individuals gives a lower bound on the pair sum, because each early-censored individual's contribution is minimized separately.
For fixed $m$, only the sum of the selected moving differences depends on which individuals are placed at or after $\tau$, so choosing $\mathcal M_m$ minimizes this lower bound, and minimizing over $m$ corresponds to the minimization over $p_{\mathrm{pre}}$ in~\eqref{eq:separation}.
Theorem~\ref{thm:sample-separation} shows that the resulting lower bound is attained.
The attaining placement orders the individuals within each block by increasing score.
This order can be realized because $B_k^{\mathrm{tail}}$ is the same for every individual who can use $B_k$, so their event times can be chosen to be distinct and to follow any order within the block.

\Needspace{12\baselineskip}
\begin{theorem}\label{thm:sample-separation}
    Under Assumption~\ref{assump:score-continuity} and Assumption~\ref{assump:event-time-continuity}, the following statements hold with probability one.
    For $m\in\{0,\ldots,M\}$, let $\mathcal M_m$ consist of the $m$ individuals in $\mathcal M$ with the smallest values of $d_{i,z}$, choosing the higher score among equal values.
    Then, for every $z\in[0,1]$,
    \begin{equation}\label{eq:sample-separation}
        \begin{aligned}
             & \min_{t\in\mathcal T_n}\sum_{i\ne j}\ell_z(t_i,R_i;t_j,R_j)                              \\
             & =\sum_{i\ne j}\ell_z^{\mathrm{FF}}(O_i,O_j)+n\sum_{i\in\mathcal M}L_{i,z}^{\mathrm{pre}}
            +\min_{0\le m\le M}\biggl\{n\sum_{i\in\mathcal M_m}d_{i,z}-z\biggl(\binom M2-\binom{m}{2}\biggr)\biggr\}.
        \end{aligned}
    \end{equation}
    For each $m$, let $t^{(m)}\in\mathcal T_n$ be a vector that places the events of $\mathcal M_m$ at or after $\tau$, places every other individual $i\in\mathcal M$ in $B_k^{\mathrm{tail}}$ for the latest block $k$ minimizing $L_{i,z}(k)$, and orders the individuals in the same block by increasing score.
    Such a vector exists, its pair sum equals the terms outside the minimum in~\eqref{eq:sample-separation} plus the $m$th term in braces, and it is a minimizing vector for a minimizing $m$.
\end{theorem}

\subsubsection{Direct computation of the endpoint estimators}\label{subsubsec:sample-endpoint-computation}

For each fixed $m$, the vector $t^{(m)}$ in Theorem~\ref{thm:sample-separation} can be chosen to be the same for every $z\in[0,1]$, so $H_n$ is the minimum of $M+1$ affine functions of $z$.
By~\eqref{eq:mixed-pair-contribution}, for $t<\tau$,
\[
    \ell_z^{\mathrm{mix}}(t,R_i;O_j)=
    \begin{cases}
        0,                                  & j\in\mathcal M,    \\
        \ell_0^{\mathrm{mix}}(t,R_i;O_j)-z, & j\notin\mathcal M,
    \end{cases}
\]
so~\eqref{eq:sample-block-costs} gives
\[
    \begin{aligned}
        L_{i,z}(k) & =\frac1n\sum_{j\notin\mathcal M}\bigl\{\ell_0^{\mathrm{mix}}(t,R_i;O_j)-z\bigr\}+\frac1n\#\{j\in\mathcal M:k_j^{\mathrm{first}}>k,\ R_j<R_i\}                \\
                   & =\biggl(\frac1n\sum_{j\notin\mathcal M}\ell_0^{\mathrm{mix}}(t,R_i;O_j)+\frac1n\#\{j\in\mathcal M:k_j^{\mathrm{first}}>k,\ R_j<R_i\}\biggr)-\frac{z(n-M)}{n} \\
                   & =L_{i,0}(k)-\frac{z(n-M)}{n}.
    \end{aligned}
\]
Similarly,~\eqref{eq:sample-moving-difference} gives
\[
    \begin{aligned}
        L_{i,z}^{\mathrm{post}} & =\frac1n\sum_{j\ne i}\Delta_j\mathbf1\{Y_j<\tau\}\mathbf1\{R_j>R_i\}-\frac{zn_{\mathrm{ee}}}{n}=L_{i,0}^{\mathrm{post}}-\frac{zn_{\mathrm{ee}}}{n}, \\
        d_{i,z}                 & =L_{i,z}^{\mathrm{post}}-\min_{k\ge k_i^{\mathrm{first}}}L_{i,z}(k)=d_{i,0}+\frac{z(n-M-n_{\mathrm{ee}})}{n}.
    \end{aligned}
\]
The term involving $z$ is the same for every $k$ in $L_{i,z}(k)$ and for every $i$ in $d_{i,z}$, so
\[
    \mathop{\arg\min}_{k\ge k_i^{\mathrm{first}}}L_{i,z}(k)=\mathop{\arg\min}_{k\ge k_i^{\mathrm{first}}}L_{i,0}(k),
    \qquad
    d_{i,z}\le d_{j,z}\iff d_{i,0}\le d_{j,0}.
\]
Thus a vector $t^{(m)}$ chosen at $z=0$ is a vector $t^{(m)}$ of Theorem~\ref{thm:sample-separation} at every $z$, so its pair sum is an affine function of $z$.

\Needspace{10\baselineskip}
\begin{proposition}\label{prop:sample-direct-endpoint}
    Under the assumptions of Theorem~\ref{thm:sample-separation}, the following statements hold with probability one.
    For $m\in\{0,\ldots,M\}$, let $t^{(m)}\in\mathcal T_n$ be a vector in Theorem~\ref{thm:sample-separation} chosen at $z=0$, and let
    \[
        N_m=\sum_{i\ne j}A_\tau\bigl(t_i^{(m)},t_j^{(m)}\bigr)\mathbf1\{R_i>R_j\},
        \qquad
        D_m=\sum_{i\ne j}A_\tau\bigl(t_i^{(m)},t_j^{(m)}\bigr).
    \]
    \begin{enumerate}[label=(\roman*)]
        \item For every $z\in[0,1]$,
              \begin{equation}\label{eq:sample-configuration-lines}
                  n(n-1)H_n(z)=\min_{0\le m\le M}(N_m-zD_m).
              \end{equation}
        \item If the sample contains a pair with $a_-(O_i,O_j)=1$, $i\ne j$, then every $D_m$ is positive, $H_n$ has a unique root, and
              \begin{equation}\label{eq:sample-direct-endpoint}
                  \widehat{\underline{\operatorname C}}_\tau
                  =\min_{0\le m\le M}\frac{N_m}{D_m}.
              \end{equation}
    \end{enumerate}
\end{proposition}

Both endpoint estimates can be computed in $O(n\log n)$ operations.
Algorithm~\ref{alg:lower-endpoint-estimator} in Appendix~\ref{app:sample-computation} collects the steps above for the lower-bound estimate.
It visits the early-censored individuals and the observed events before $\tau$ once in increasing score order, and it keeps the part of $nL_{i,0}(k)$ that varies with $k$ in a segment tree with lazy range additions.
Each update over a range of blocks and each search for the latest minimizing block then takes $O(\log n)$ operations.
With sorting and a Fenwick tree~\parencite{1994Fenwick_NewDataStructure} for the concordant pairs of fixed individuals, the algorithm evaluates~\eqref{eq:sample-direct-endpoint} in $O(n\log n)$ operations (Proposition~\ref{prop:sample-algorithm}).
Subtracting from $1$ the lower-bound estimate computed with the reversed scores gives the upper-bound estimate in the same order of operations.

\subsection{Asymptotic properties}\label{subsec:asymptotics}
This subsection establishes the asymptotic properties of the endpoint estimators introduced in Section~\ref{subsec:estimators}.
Write $\underline\theta_0=\underline{\operatorname C}_\tau(P)$ and $\overline\theta_0=\overline{\operatorname C}_\tau(P)$ for the lower and upper bounds, and $\widehat{\underline\theta}=\widehat{\underline{\operatorname C}}_\tau$ and $\widehat{\overline\theta}=\widehat{\overline{\operatorname C}}_\tau$ for their estimators.
Consistency requires no assumptions beyond Assumptions~\ref{assump:event-time-continuity}--\ref{assump:sure-pairs} used for identification, whereas asymptotic normality requires additional regularity conditions.

Uniform convergence of the sample root criterion gives consistency of both endpoint estimators.
The population criterion $H$ decreases with slope at most $-\underline d(P)<0$, so a uniformly small error in $H_n$ moves its root only slightly.
The same argument applied to the reversed scores gives consistency of the upper-bound estimator.
By the strong law of large numbers, almost surely every sufficiently large sample contains a pair with a certain order, so both estimators are eventually defined.
\Needspace{8\baselineskip}
\begin{theorem}\label{thm:endpoint-consistency}
    Under Assumptions~\ref{assump:event-time-continuity}--\ref{assump:sure-pairs}, the following convergences hold almost surely:
    \[
        \begin{aligned}
             & \sup_{0\le z\le1}\bigl|H_n(z)-H(z)\bigr|\to0,                                     \\
             & \widehat{\underline\theta}\to\underline\theta_0,
            \qquad
            \widehat{\overline\theta}\to\overline\theta_0.
        \end{aligned}
    \]
\end{theorem}

\Needspace{8\baselineskip}
For asymptotic normality, we impose the following additional assumptions.
\begin{assumption}\label{assump:censoring-continuity}
    $P(Y=y,\,\Delta=0)=0$ for every $y<\tau$.
\end{assumption}
\begin{assumption}\label{assump:unique-position}
    For $P$-almost every $o=(y,\delta,x)$ with $I_{\mathrm{ec}}(o)=1$, the function $t\mapsto L_{\underline\theta_0}(t,r)$ with $r=\widehat r(x)$ has a unique minimizer $t^*(y,r)$ on $[y,\tau]$, where the values at the endpoints are the one-sided limits defined in Section~\ref{subsec:optimizing-event-time-placements}.
\end{assumption}
\begin{assumption}\label{assump:threshold-density}
    Assume $p_{\mathrm{ec}}>0$ and $\underline\theta_0\in(0,1)$. Using the objective $G_{\underline\theta_0}$ minimized in~\ref{item:fraction-minimization} of Section~\ref{subsec:optimizing-event-time-placements}, let
    \begin{equation*}
        p_{\mathrm{pre}}^*\in\operatorname*{arg\,min}_{0\le p_{\mathrm{pre}}\le1}
        G_{\underline\theta_0}(1-p_{\mathrm{pre}}).
    \end{equation*}
    Assume $0<p_{\mathrm{pre}}^*<1$ and that the conditional distribution of $d_{\underline\theta_0}(Y,R)$ given $I_{\mathrm{ec}}(O)=1$ has a continuous and positive density in a neighborhood of $d^{\mathrm{cut}}=\bigl(F_{\underline\theta_0}\bigr)^{-1}(1-p_{\mathrm{pre}}^*)$.
\end{assumption}

Assumption~\ref{assump:censoring-continuity} rules out atoms in observed censoring times before $\tau$, and Assumption~\ref{assump:unique-position} makes the optimal position before $\tau$ unique for almost every early-censored individual. In Assumption~\ref{assump:threshold-density}, strict convexity gives a unique optimal fraction $p_{\mathrm{pre}}^*$, and interiority assigns a positive fraction of early-censored individuals to each of the two time ranges, before $\tau$ and at or after $\tau$. The fraction $1-p_{\mathrm{pre}}^*$ assigned at or after $\tau$ consists of the individuals with the smallest moving differences $d_{\underline\theta_0}(Y,R)$. The density condition makes $F_{\underline\theta_0}$ continuously differentiable and strictly increasing near the cutoff that selects them.

Assumptions~\ref{assump:unique-position} and~\ref{assump:threshold-density} concern the observed-data distribution $P$ and quantities determined by $P$, but cannot be fully verified from a finite sample.

The asymptotic result is for a fixed observed-data distribution $P$ satisfying Assumptions~\ref{assump:event-time-continuity}--\ref{assump:threshold-density}.
Theorem~\ref{thm:endpoint-asymptotic-normality} gives the first-order expansion of the lower-bound estimator and the joint asymptotic distribution of both endpoint estimators.
The joint result applies when the regularity conditions hold for both prediction functions $\widehat r$ and $-\widehat r$.
\Needspace{8\baselineskip}
\begin{theorem}[Endpoint asymptotic normality]\label{thm:endpoint-asymptotic-normality}
    Suppose that Assumptions~\ref{assump:event-time-continuity}--\ref{assump:threshold-density} hold.
    Define the limiting order by placing early-censored individuals with $d_{\underline\theta_0}(y,r)<d^{\mathrm{cut}}$ after $\tau$, the remaining early-censored individuals just after $t^*(y,r)$, and fixed individuals at their observed times $y$, where $r=\widehat r(x)$.
    Individuals at a shared minimizing position are ordered by increasing risk score, and $t^*=\tau$ means placement just before the horizon.
    Let $A^*(o,o')=1$ if $o$ is placed before $\tau$ and precedes $o'$ in this limiting order, and $A^*(o,o')=0$ otherwise; this is the value of $A_\tau$ for the two individuals in this order.
    Write $r'=\widehat r(x')$.
    The optimal-order pair criterion and the corresponding denominator are
    \begin{equation}\label{eq:normality-kernel-definitions}
        \begin{aligned}
            \ell^*(o,o') & =A^*(o,o')(\mathbf1\{r>r'\}-\underline\theta_0),                                            \\
            D^*          & =\tfrac12\bigl[1-\{P(Y\ge\tau)+p_{\mathrm{ec}}(1-p_{\mathrm{pre}}^*)\}^2\bigr].
        \end{aligned}
    \end{equation}
    Write the individual influence on the lower endpoint directly as
    \[
        \operatorname{IF}^{\mathrm{lower}}(o)
        =\frac{\mathbb E[\ell^*(o,O')+\ell^*(O',o)]}{D^*}.
    \]
    Here IF stands for influence function: it adds the contributions of the two pair orders, takes the expectation over $O'\sim P$, and divides by the positive derivative magnitude $D^*$.
    Thus $\ell^*$ uses the same pair-evaluation notation as $\ell_z$, while IF measures an individual's effect on an endpoint estimator.
    The derivative of $H$ satisfies $H'(\underline\theta_0)=-D^*$, as established in Proposition~\ref{prop:bound-function-derivative}.
    \begin{enumerate}[label=(\roman*)]
        \item The lower-bound estimator satisfies
              \begin{equation}\label{eq:lower-endpoint-expansion}
                  \begin{aligned}
                       & \sqrt n\bigl(\widehat{\underline\theta}-\underline\theta_0\bigr)
                      =\frac1{\sqrt n}\sum_{i=1}^n\operatorname{IF}^{\mathrm{lower}}(O_i)+o_p(1)                           \\
                       & \hspace{20mm}\rightsquigarrow
                      N\bigl(0,\operatorname{Var}\{\operatorname{IF}^{\mathrm{lower}}(O)\}\bigr).
                  \end{aligned}
              \end{equation}
        \item If the same assumptions also hold with $\widehat r$ replaced by $-\widehat r$, define $\ell^*(o,o';-\widehat r)$ and $D^*(-\widehat r)$ by~\eqref{eq:normality-kernel-definitions} for that prediction function, using $1-\overline\theta_0$ in place of $\underline\theta_0$.
              The upper endpoint is one minus the lower endpoint for $-\widehat r$, so define
              \[
                  \operatorname{IF}^{\mathrm{upper}}(o)
                  =-\frac{\mathbb E[\ell^*(o,O';-\widehat r)+\ell^*(O',o;-\widehat r)]}{D^*(-\widehat r)}.
              \]
              Stack the two endpoint influences as
              \begin{equation*}
                  \operatorname{IF}(o)=\begin{pmatrix}
                      \operatorname{IF}^{\mathrm{lower}}(o) \\[1mm]
                      \operatorname{IF}^{\mathrm{upper}}(o)
                  \end{pmatrix},\qquad
                  \Sigma=\operatorname{Var}\{\operatorname{IF}(O)\}.
              \end{equation*}
              Then the endpoint estimators satisfy
              \begin{equation}\label{eq:joint-endpoint-normality}
                  \begin{aligned}
                       & \sqrt n\begin{pmatrix}
                                    \widehat{\underline\theta}-\underline\theta_0 \\[1mm]
                                    \widehat{\overline\theta}-\overline\theta_0
                                \end{pmatrix} \\
                       & \hspace{12mm}=\frac1{\sqrt n}\sum_{i=1}^n\operatorname{IF}(O_i)+o_p(1)
                      \rightsquigarrow N_2(0,\Sigma).
                  \end{aligned}
              \end{equation}
              In particular,
              \[
                  \Sigma_{12}=\operatorname{Cov}\{\operatorname{IF}^{\mathrm{lower}}(O),\operatorname{IF}^{\mathrm{upper}}(O)\}.
              \]
              The matrix $\Sigma$ may be singular.
    \end{enumerate}
\end{theorem}

If a limiting endpoint variance is zero, Theorem~\ref{thm:endpoint-asymptotic-normality} alone does not justify inference based on normal quantiles for that endpoint.
Section~\ref{subsec:confidence-intervals} therefore assumes that both endpoint variances are positive.

\subsection{Confidence intervals}\label{subsec:confidence-intervals}
Fix a nominal error probability $0<\alpha<1/2$.
We construct a confidence interval that covers the closure of the identified set with asymptotic probability $1-\alpha$.
The construction starts from estimates of the individual influences on each endpoint and uses their sample covariance matrix to estimate the joint covariance in Theorem~\ref{thm:endpoint-asymptotic-normality}(ii).
That joint limit and the estimated covariance determine how far to extend the estimated endpoints outward.
Standardizing the two endpoint errors requires both limiting variances to be positive, as specified in Assumption~\ref{assump:nondegenerate}.

First, we estimate the individual influences and the limiting variance for the lower endpoint.
The influence in the expansion~\eqref{eq:lower-endpoint-expansion} depends on the unknown limiting order, which we replace by a minimizing compatible event-time assignment at the estimated endpoint.
Specifically, when the lower-endpoint estimator is defined, let $\widehat t$ be a vector $t^{(m)}$ from Theorem~\ref{thm:sample-separation}, using the smallest $m$ that minimizes $N_m/D_m$ in~\eqref{eq:sample-direct-endpoint}.
This assignment attains $H_n(\widehat{\underline\theta})$ in~\eqref{eq:inference-sample-criterion}, and the estimators below are defined with this particular assignment.
Use the pair criterion $\ell_z$ from Section~\ref{subsec:bound-function} to define
\[
    \begin{aligned}
        \widehat\ell_{ij} & =\ell_{\widehat{\underline\theta}}(\widehat t_i,R_i;\widehat t_j,R_j),      \\
        \widehat D        & =\frac1{n(n-1)}\sum_{i\ne j}A_\tau(\widehat t_i,\widehat t_j),              \\
        \widehat{\operatorname{IF}}_i^{\mathrm{lower}}
                          & =\frac1{(n-1)\widehat D}\sum_{j\ne i}(\widehat\ell_{ij}+\widehat\ell_{ji}).
    \end{aligned}
\]
The sample variance of these influences estimates the asymptotic variance of the endpoint estimator:
\[
    \widehat{\underline\sigma}^2=\frac1n\sum_{i=1}^n
    \left(\widehat{\operatorname{IF}}_i^{\mathrm{lower}}
    -\frac1n\sum_{j=1}^n\widehat{\operatorname{IF}}_j^{\mathrm{lower}}\right)^2.
\]
Its nonnegative square root $\widehat{\underline\sigma}$ gives the estimated asymptotic standard error $\widehat{\underline\sigma}/\sqrt n$ of the lower-endpoint estimator.
\Needspace{8\baselineskip}
\begin{theorem}\label{thm:variance}
    Suppose that the assumptions of Theorem~\ref{thm:endpoint-asymptotic-normality}(i) hold.
    Then, in probability,
    \begin{equation}\label{eq:projection-consistency}
        \begin{aligned}
             & \frac1n\sum_{i=1}^n\left\{\widehat{\operatorname{IF}}_i^{\mathrm{lower}}
            -\operatorname{IF}^{\mathrm{lower}}(O_i)\right\}^2\to0,                                        \\
             & \widehat{\underline\sigma}^2\to\operatorname{Var}\{\operatorname{IF}^{\mathrm{lower}}(O)\}.
        \end{aligned}
    \end{equation}
\end{theorem}

Next, we estimate the upper-endpoint influences by applying the same definitions to the reversed scores $-R_i$.
The root is $\widehat{\underline{\operatorname C}}_\tau(-\widehat r)$ from Section~\ref{subsec:estimators}, and the assignment $\widehat t(-\widehat r)$ is chosen by the same rule applied to the reversed scores.
Denote the resulting pair evaluations and denominator by $\widehat\ell_{ij}(-\widehat r)$ and $\widehat D(-\widehat r)$, and define
\[
    \widehat{\operatorname{IF}}_i^{\mathrm{upper}}
    =-\frac1{(n-1)\widehat D(-\widehat r)}
    \sum_{j\ne i}\bigl\{\widehat\ell_{ij}(-\widehat r)+\widehat\ell_{ji}(-\widehat r)\bigr\}.
\]
The minus sign arises because the upper-bound estimator is one minus the lower-bound estimator for the reversed scores.
We then stack the two estimated influences for each individual and take their sample covariance:
\begin{equation}\label{eq:estimated-endpoint-covariance}
    \begin{aligned}
        \widehat{\operatorname{IF}}_i & =\begin{pmatrix}
                                             \widehat{\operatorname{IF}}_i^{\mathrm{lower}} \\[1mm]
                                             \widehat{\operatorname{IF}}_i^{\mathrm{upper}}
                                         \end{pmatrix},\qquad
        \overline{\widehat{\operatorname{IF}}}=\frac1n\sum_{i=1}^n\widehat{\operatorname{IF}}_i,        \\
        \widehat\Sigma                & =\frac1n\sum_{i=1}^n
        (\widehat{\operatorname{IF}}_i-\overline{\widehat{\operatorname{IF}}})
        (\widehat{\operatorname{IF}}_i-\overline{\widehat{\operatorname{IF}}})^\top.
    \end{aligned}
\end{equation}
\begin{corollary}\label{cor:endpoint-covariance-consistency}
    Under the assumptions of Theorem~\ref{thm:endpoint-asymptotic-normality}(ii),
    \[
        \widehat\Sigma\xrightarrow{p}\Sigma.
    \]
\end{corollary}

Finally, we use the joint limit~\eqref{eq:joint-endpoint-normality} and the covariance estimator~\eqref{eq:estimated-endpoint-covariance} to construct the confidence interval.
Theorem~\ref{thm:sharp-cindex-bounds}(iii) identifies $[\underline\theta_0,\overline\theta_0]$ as the closure of the identified set.
Let $\underline\sigma^2,\overline\sigma^2$ be the diagonal entries of $\Sigma$ and $\rho$ its correlation when both variances are positive.
\begin{assumption}\label{assump:nondegenerate}
    Both endpoint variances are positive: $\underline\sigma^2>0$ and $\overline\sigma^2>0$.
\end{assumption}
The first diagonal entry of $\widehat\Sigma$ equals $\widehat{\underline\sigma}^2$.
Define the estimated upper-endpoint standard deviation and the estimated correlation from the same covariance matrix:
\[
    \widehat{\overline\sigma}=\sqrt{\widehat\Sigma_{22}},\qquad
    \widehat\rho=\frac{\widehat\Sigma_{12}}
    {\sqrt{\widehat\Sigma_{11}\widehat\Sigma_{22}}}.
\]
The estimated correlation is defined when both estimated variances are positive, an event whose probability tends to one by Corollary~\ref{cor:endpoint-covariance-consistency} and Assumption~\ref{assump:nondegenerate}.
Let $(\underline Z,\overline Z)$ be a bivariate normal vector with zero means, unit variances, and correlation $\rho$, where $\rho=\pm1$ is allowed, and let $c_{1-\alpha}(\rho)$ be the $1-\alpha$ quantile of $\max\{\underline Z,-\overline Z\}$.
The restriction $\alpha<1/2$ makes this critical value positive.
For subsequent one-sided limits, let $z_\gamma$ denote the $\gamma$ quantile of the standard normal distribution.
\Needspace{8\baselineskip}
\begin{proposition}\label{prop:set-ci}
    Under the assumptions of Theorem~\ref{thm:endpoint-asymptotic-normality}(ii) and Assumption~\ref{assump:nondegenerate}, the interval
    \[
        \mathcal{C}_n
        =
        \biggl[\widehat{\underline\theta}-c_{1-\alpha}(\widehat\rho)\frac{\widehat{\underline\sigma}}{\sqrt n},\
        \widehat{\overline\theta}+c_{1-\alpha}(\widehat\rho)\frac{\widehat{\overline\sigma}}{\sqrt n}\biggr]
    \]
    is used when both endpoint estimators are defined and both estimated variances are positive. Set $\mathcal C_n=\varnothing$ on the remaining samples. Then
    $P\bigl([\underline\theta_0,\overline\theta_0]\subset\mathcal C_n\bigr)\to1-\alpha$.
\end{proposition}

By Proposition~\ref{prop:set-ci}, $\mathcal{C}_n$ covers the closure of the identified set in Theorem~\ref{thm:sharp-cindex-bounds}(iii) with asymptotic probability $1-\alpha$ for each fixed observed-data distribution satisfying the assumptions of Proposition~\ref{prop:set-ci}.

\label{end:theory}

\subsection{Comparing prediction models}\label{subsec:model-comparison}
In practice, the bounds are computed for several candidate models, and the question is which model to use.
Under dependent censoring, each model's C-index is identified only up to an interval, and the intervals of two models can overlap.
Ranking the models then requires a rule that states how the unknown dependence between event and censoring times is treated.
Consider fixed prediction functions $\widehat r_1,\ldots,\widehat r_J$ with $J\ge2$, evaluated on the same sample with the same horizon $\tau$, each satisfying Assumption~\ref{assump:score-continuity}.
For model $j$, write $\operatorname C_{\tau,j}(Q)$ for its truncated C-index and $\underline{\operatorname C}_{\tau,j}(P)$ and $\overline{\operatorname C}_{\tau,j}(P)$ for the endpoints of Theorem~\ref{thm:sharp-cindex-bounds}.
All models share the same full-data distribution $Q$, but each endpoint is optimized separately over $\mathcal Q(P)$.

If one model's lower endpoint exceeds another's upper endpoint, its C-index is higher for every $Q\in\mathcal Q(P)$. When the intervals overlap, the endpoints alone need not determine which model to prefer. For this case, we use the minimax-regret criterion of statistical decision theory \parencite{1951Savage_TheoryStatisticalDecision}. \textcite{2004Manski_StatisticalTreatmentRules} used this criterion for treatment choice, and \textcite{2009Stoye_PartialIdentificationRobust} used it to choose treatments from partially identified outcomes. The criterion compares how far each model could fall short of the best candidate.

To compare model $j$ with its competitors, we start from regret, the shortfall in C-index from the highest C-index among the candidates under a common full-data distribution $Q$:
\[
    \operatorname{Reg}_j(Q)=\max_{1\le k\le J}\operatorname C_{\tau,k}(Q)-\operatorname C_{\tau,j}(Q)\ \ge0.
\]
Its sharp worst case over $\mathcal Q(P)$ requires optimizing the difference of two C-indices over a common distribution, which lies beyond the single-model bounds of this paper.
The endpoints of the separate models still give an upper bound:
\begin{equation}\label{eq:regret-upper-bound}
    \overline{\operatorname{Reg}}_j(P)=\max\Bigl\{0,\ \max_{1\le k\le J,\,k\ne j}\bigl\{\overline{\operatorname C}_{\tau,k}(P)-\underline{\operatorname C}_{\tau,j}(P)\bigr\}\Bigr\}.
\end{equation}
\Needspace{6\baselineskip}
\begin{proposition}\label{prop:regret-bound}
    Suppose that Assumption~\ref{assump:sure-pairs} holds and that Assumption~\ref{assump:score-continuity} holds for each $\widehat r_j$.
    Then $\operatorname{Reg}_j(Q)\le\overline{\operatorname{Reg}}_j(P)$ for every $Q\in\mathcal Q(P)$ and every $j$.
\end{proposition}
The regret rule selects $j^{\mathrm{regret}}\in\operatorname*{arg\,min}_{1\le j\le J}\overline{\operatorname{Reg}}_j(P)$.
The rule uses this upper bound as a conservative measure of worst-case regret.
The bound can exceed the sharp worst case because the two endpoints in each competitor gap are optimized separately over $\mathcal Q(P)$, whereas the two C-indices in $\operatorname{Reg}_j(Q)$ are evaluated under a common $Q$.

Neither the regret rule nor the ranking by IPCW estimates necessarily selects the model with the highest full-data C-index.
The ranking can vary across compatible full-data distributions.
Overlapping intervals can leave the comparison unresolved from the endpoints alone even when the ordering is the same for every common distribution $Q\in\mathcal Q(P)$.
The IPCW ranking orders the models by the probability limits of their IPCW estimates, which equal the full-data C-indices under the independence assumptions in Section~\ref{sec:introduction}; when these assumptions fail, the two orders can differ.
The regret rule does not aim at the full-data ranking either.
It selects a model by the upper bound on the worst-case regret, a criterion defined over all of $\mathcal Q(P)$.
In the reference sample of Section~\ref{subsec:sim-model-selection}, the regret rule selects the model with the highest full-data C-index, whereas the IPCW ranking selects another model.
This outcome depends on the data-generating distribution and the candidate scores.

The regret rule is designed to guard against large shortfalls in C-index by using a conservative bound that applies to every full-data distribution in $\mathcal Q(P)$.
The IPCW estimate of a model's C-index is consistent under the independence assumptions, whereas the bounds give the infimum and supremum of the C-index over $\mathcal Q(P)$ without these assumptions.
At the population level, the model that minimizes the conservative regret bound has regret at most $\min_{1\le j\le J}\overline{\operatorname{Reg}}_j(P)$ for every $Q\in\mathcal Q(P)$ (Proposition~\ref{prop:regret-bound}).
For a model $j$ ranked first by IPCW, $\overline{\operatorname{Reg}}_j(P)$ also bounds its shortfall from the best candidate across $\mathcal Q(P)$.

In a sample, the regret rule minimizes the estimated conservative upper bound on worst-case regret.
We compute this estimate by substituting the endpoint estimates into~\eqref{eq:regret-upper-bound}.
We account for sampling uncertainty by constructing simultaneous confidence limits for all models' endpoints.
For model $j$, let $\widehat{\underline\sigma}_j$ and $\widehat{\overline\sigma}_j$ be the estimated asymptotic standard deviations of $\sqrt n$ times the lower- and upper-endpoint estimation errors, computed as in Section~\ref{subsec:confidence-intervals}.
For $0<\alpha<1$, let $c_{\alpha,J}=z_{1-\alpha/(2J)}$. On samples with at least one ordered pair of distinct individuals satisfying $a_-=1$, define the Bonferroni limits
\begin{equation}\label{eq:bonferroni-limits}
    \underline L_j=\widehat{\underline{\operatorname C}}_{\tau,j}-c_{\alpha,J}\frac{\widehat{\underline\sigma}_j}{\sqrt n},
    \qquad
    \overline U_j=\widehat{\overline{\operatorname C}}_{\tau,j}+c_{\alpha,J}\frac{\widehat{\overline\sigma}_j}{\sqrt n}.
\end{equation}
\Needspace{8\baselineskip}
\begin{proposition}\label{prop:simultaneous-limits}
    Suppose that, for every $j$, the assumptions of Theorem~\ref{thm:endpoint-asymptotic-normality}(ii) and Assumption~\ref{assump:nondegenerate} hold for $\widehat r_j$.
    Let $\mathcal E_n$ be the event that the limits are defined and satisfy $\underline L_j\le\underline{\operatorname C}_{\tau,j}(P)$ and $\overline{\operatorname C}_{\tau,j}(P)\le\overline U_j$ for all $j$.
    For fixed $P$ and $J$, $\liminf_{n\to\infty}P(\mathcal E_n)\ge1-\alpha$.
    On $\mathcal E_n$, for every $j$ and $Q\in\mathcal Q(P)$,
    \[
        \operatorname{Reg}_j(Q)\le\overline{\operatorname{Reg}}_j(P)
        \le\max\Bigl\{0,\ \max_{1\le k\le J,\,k\ne j}\bigl(\overline U_k-\underline L_j\bigr)\Bigr\}.
    \]
\end{proposition}
The limits in Proposition~\ref{prop:simultaneous-limits} hold simultaneously for every model, so they also apply to the model selected by the regret rule and to the model ranked first by IPCW.
The proposition uses only the marginal asymptotic normality of each endpoint estimator and the consistency of its estimated standard deviation.
By contrast, the plug-in estimator of $\overline{\operatorname{Reg}}_j(P)$ need not be asymptotically normal when more than one competitor attains the largest gap in~\eqref{eq:regret-upper-bound} or when that largest gap equals zero.
We therefore use the Bonferroni limits~\eqref{eq:bonferroni-limits}, which avoid deriving the joint limiting distribution across competitors.

\section{Simulation study}\label{sec:simulation}
The simulation study consists of two experiments.
First, we examine how well the asymptotic results of Section~\ref{sec:estimation-inference} approximate the finite-sample behavior of the endpoint estimators and the confidence interval $\mathcal{C}_n$ for a single fixed risk score, varying the dependence between the event and censoring times and the proportion censored before $\tau$ (Section~\ref{subsec:sim-endpoint-estimation}).
Second, we illustrate that, under a data-generating process with dependent censoring, ranking three fixed risk scores by Uno's IPCW estimates can select a model other than the one with the highest full-data C-index, and we compare it with the regret rule (Section~\ref{subsec:sim-model-selection}).
The authors used Anthropic's Claude Code with the Claude Opus 5.5 model and OpenAI's Codex with the GPT-6.2-Sol model to assist with writing and revising the Python scripts for both experiments, and the reported results were computed by running these scripts.

\subsection{Finite-sample behavior of the endpoint estimators}\label{subsec:sim-endpoint-estimation}

We generate latent event and censoring times so that the strength of dependent censoring and the amount of censoring before the horizon $\tau$ can be varied separately.
We draw independent covariates $X^{(1)}\sim N(0,1)$ and $X^{(2)}\sim\mathrm{Bernoulli}(0.5)$, and write $X=(X^{(1)},X^{(2)})$.
The event time follows a Weibull proportional hazards model with linear predictor $\eta(X)=0.8X^{(1)}+0.5X^{(2)}$ and conditional survival function $Q(T>t\mid X)=\exp\{-0.08\,t^{1.4}e^{\eta(X)}\}$.
The censoring time has conditional survival function $Q(C>t\mid X)=\exp\{-\lambda_Ct^{1.2}\}$, which does not depend on $X$.
Given $X$, the uniforms that generate $T$ and $C$ are linked by a Gaussian copula with Kendall's $\tau_C$.
For $\tau_C>0$, individuals with long event times tend to have long censoring times; $\tau_C=0$ gives censoring that is independent of $(T,X)$.
The horizon $\tau$ is the $0.75$ quantile of $T$, and $\lambda_C$ is calibrated so that the early-censoring probability $p_{\mathrm{ec}}$ of Section~\ref{subsec:bound-function} takes a prescribed value.
The simulation grid crosses $\tau_C\in\{-0.6,-0.3,0,0.3,0.6\}$, $p_{\mathrm{ec}}\in\{0.10,0.30,0.50\}$, and $n\in\{250, 500, 1{,}000\}$, with $1{,}000$ replications in each of the $45$ cells.

For a fixed risk score, the full-data C-index and the population endpoints of the identified set are different population values: the former requires the latent event times, whereas the latter are determined by the observed-data distribution alone.
We use the true linear predictor as the fixed risk score, $\widehat r(X)=\eta(X)$, and compare its estimates with both population values.
The score is continuous, so Assumption~\ref{assump:score-continuity} holds.
The full-data C-index $\operatorname C_\tau(Q)=0.701$ is the same in every cell, because it depends only on the distribution of $(T,X)$.
The population endpoints $\underline{\operatorname C}_\tau(P)$ and $\overline{\operatorname C}_\tau(P)$ are functionals of the distribution $P$ of $(Y,\Delta,X)$.
Each reference value is averaged over $64$ samples of size $10^6$; the Monte Carlo standard errors are at most $6\times10^{-5}$.

We evaluate the endpoint estimators by their bias, $\mathcal{C}_n$ by whether it covers the whole identified set, and the IPCW interval by whether it covers the full-data C-index.
In each replication, we compute the endpoint estimates, their standard errors and correlation, and $\mathcal{C}_n$ with $c_{1-\alpha}(\widehat\rho)$ and $\alpha=0.05$.
For comparison we compute the estimator of \textcite{2011Uno_CstatisticsEvaluatingOverall} with a bootstrap normal interval ($500$ resamples, censoring distribution re-estimated in each).
The bias is taken relative to the population endpoints, and $\mathcal{C}_n$ covers the identified set when it contains the entire interval $[\underline{\operatorname C}_\tau(P),\overline{\operatorname C}_\tau(P)]$.
With $1{,}000$ replications, the Monte Carlo standard error of a coverage near $0.95$ is $0.007$.

Both endpoint estimators have small bias that decreases with the sample size, but the upper-endpoint estimator stays biased upward (Table~\ref{tab:sim-endpoint-diagnostics}).
The absolute bias is below $0.007$ in every cell.
The absolute bias is smaller at $n=1{,}000$ than at $n=250$ in all $15$ censoring settings for the lower endpoint and in $13$ for the upper endpoint.
For example, at $\tau_C=0.6$ and $p_{\mathrm{ec}}=0.50$, the lower-endpoint bias changes from $-0.0035$ to $-0.0015$ and the upper-endpoint bias from $0.0040$ to $0.0017$ as $n$ increases from $250$ to $1{,}000$.
This decrease is in line with the consistency of both endpoint estimators (Theorem~\ref{thm:endpoint-consistency}).
The upper-endpoint bias is nonetheless positive in $44$ of the $45$ main cells and remains larger in magnitude than the lower-endpoint bias in $13$ of the $15$ settings at $n=1{,}000$.

\begin{table}[tbp]
    \centering\footnotesize
    \setlength{\tabcolsep}{5pt}
    \caption{Bias of the lower and upper endpoint estimators across the $15$ censoring settings. Here $\tau_C$ is Kendall's tau of the Gaussian copula and $p_{\mathrm{ec}}$ is the early-censoring probability. Each entry is the mean estimate over $1{,}000$ replications minus the corresponding population endpoint, in C-index units. The column subheadings give the sample size $n$.}
    \label{tab:sim-endpoint-diagnostics}
    \begin{tabular}{rrrrrrrr}
\toprule
 & & \multicolumn{3}{c}{Lower endpoint bias} & \multicolumn{3}{c}{Upper endpoint bias} \\
\cmidrule(lr){3-5}\cmidrule(lr){6-8}
$\tau_C$ & $p_{\mathrm{ec}}$ & 250 & 500 & 1{,}000 & 250 & 500 & 1{,}000 \\
\midrule
$-$0.6 & 0.10 & $-$0.0007 & +0.0001 & $-$0.0001 & +0.0013 & +0.0010 & +0.0006 \\
$-$0.3 & 0.10 & $-$0.0008 & $-$0.0005 & $-$0.0001 & +0.0010 & +0.0008 & +0.0005 \\
0.0 & 0.10 & +0.0001 & +0.0002 & +0.0000 & +0.0020 & +0.0014 & +0.0006 \\
0.3 & 0.10 & $-$0.0009 & +0.0001 & +0.0001 & +0.0005 & +0.0015 & +0.0007 \\
0.6 & 0.10 & $-$0.0010 & $-$0.0001 & +0.0008 & $-$0.0004 & +0.0007 & +0.0006 \\
\addlinespace
$-$0.6 & 0.30 & $-$0.0008 & +0.0002 & +0.0005 & +0.0037 & +0.0033 & +0.0021 \\
$-$0.3 & 0.30 & $-$0.0011 & $-$0.0016 & +0.0002 & +0.0044 & +0.0023 & +0.0018 \\
0.0 & 0.30 & $-$0.0005 & $-$0.0012 & $-$0.0004 & +0.0043 & +0.0026 & +0.0016 \\
0.3 & 0.30 & $-$0.0030 & $-$0.0009 & $-$0.0012 & +0.0033 & +0.0022 & +0.0012 \\
0.6 & 0.30 & $-$0.0013 & $-$0.0009 & $-$0.0005 & +0.0027 & +0.0016 & +0.0010 \\
\addlinespace
$-$0.6 & 0.50 & $-$0.0023 & $-$0.0012 & $-$0.0011 & +0.0062 & +0.0046 & +0.0029 \\
$-$0.3 & 0.50 & $-$0.0024 & $-$0.0019 & $-$0.0004 & +0.0049 & +0.0037 & +0.0022 \\
0.0 & 0.50 & $-$0.0034 & $-$0.0009 & $-$0.0010 & +0.0049 & +0.0032 & +0.0018 \\
0.3 & 0.50 & $-$0.0040 & $-$0.0019 & $-$0.0005 & +0.0038 & +0.0023 & +0.0019 \\
0.6 & 0.50 & $-$0.0035 & $-$0.0020 & $-$0.0015 & +0.0040 & +0.0019 & +0.0017 \\
\bottomrule
\end{tabular}

\end{table}

The nominal $95\%$ interval $\mathcal{C}_n$ of Proposition~\ref{prop:set-ci} is slightly conservative on average in this experiment, mainly because it seldom misses the identified set at the upper endpoint (Table~\ref{tab:sim-coverage-and-length}).
Across the $45$ main cells, set coverage averages $96.17\%$ and reaches at least $95\%$ in $42$ cells.
The lowest coverage is $93.3\%$, at $n=250$, $\tau_C=0.6$, and $p_{\mathrm{ec}}=0.10$.
The interval fails to contain the identified set if its lower confidence limit exceeds the population lower endpoint or its upper confidence limit falls below the population upper endpoint.
Across the main settings, failure occurs in $2.50\%$ of replications at the lower endpoint and in $1.33\%$ at the upper endpoint, and at both endpoints in just two of $45{,}000$ replications.
The positive bias that remains at the upper endpoint (Table~\ref{tab:sim-endpoint-diagnostics}) shifts the upper confidence limit outward, contributing to the slight overcoverage in these samples.

Removing the upper-endpoint bias brings set coverage close to the nominal level, so the overcoverage reflects this bias rather than the standard errors or the critical value.
As a diagnostic, we subtracted from each upper-endpoint estimate the Monte Carlo mean bias in its cell and recomputed $\mathcal{C}_n$ with the same standard errors and critical value.
This correction uses the population endpoint and is therefore not available in practice.
Average set coverage over the $45$ cells then decreased from $96.17\%$ to $95.50\%$.
The number of cells with coverage of at least $96.4\%$, about two Monte Carlo standard errors above $95\%$, decreased from $21$ to $7$.
Subtracting the mean biases at both endpoints gave an average of $95.18\%$, with one such cell.

The length of $\mathcal{C}_n$ consists of sampling margins, which shrink as $n$ grows, and the estimated set, which approaches a population width that grows with the early-censoring probability (Table~\ref{tab:sim-coverage-and-length}).
Increasing the sample size from $250$ to $1{,}000$ reduces the mean confidence interval length more than the mean estimated set length in all $15$ censoring settings.
For example, at $\tau_C=0$ and $p_{\mathrm{ec}}=0.30$, the mean confidence interval length decreases from $0.2664$ to $0.2219$, and the mean estimated set length decreases from $0.1838$ to $0.1809$.
The confidence interval adds sampling margins of order $n^{-1/2}$ to the estimated set (Proposition~\ref{prop:set-ci}).
By consistency of the endpoint estimators, the estimated set length converges to the fixed population width in each censoring setting.
This population width depends on the censoring setting: both mean lengths increase with $p_{\mathrm{ec}}$ at every fixed $n$ and $\tau_C$ in the grid.
For example, at $n=1{,}000$ and $\tau_C=0$, the mean estimated set length increases from $0.0571$ at $p_{\mathrm{ec}}=0.10$ to $0.3357$ at $p_{\mathrm{ec}}=0.50$.

\begin{table}[tbp]
    \centering\footnotesize
    \setlength{\tabcolsep}{3pt}
    \caption{Coverage and interval lengths for the identified set, and coverage of the full-data C-index by the inverse probability of censoring weighting (IPCW) interval. Here $\tau_C$ is Kendall's tau of the Gaussian copula and $p_{\mathrm{ec}}$ is the early-censoring probability. Set coverage is the proportion of $1{,}000$ replications in which the nominal $95\%$ confidence interval $\mathcal{C}_n$ contains both population endpoints. Mean CI length is the average width of $\mathcal{C}_n$. Mean set length is the average difference between the estimated upper and lower endpoints. IPCW coverage is the proportion in which the $95\%$ bootstrap normal interval contains the full-data C-index $\operatorname C_\tau(Q)=0.701$. The column subheadings give the sample size $n$.}
    \label{tab:sim-coverage-and-length}
    \begin{tabular}{rrrrrrrrrrrrrr}
\toprule
 & & \multicolumn{3}{c}{Set coverage} & \multicolumn{3}{c}{Mean CI length} & \multicolumn{3}{c}{Mean set length} & \multicolumn{3}{c}{IPCW coverage} \\
\cmidrule(lr){3-5}\cmidrule(lr){6-8}\cmidrule(lr){9-11}\cmidrule(lr){12-14}
$\tau_C$ & $p_{\mathrm{ec}}$ & 250 & 500 & 1{,}000 & 250 & 500 & 1{,}000 & 250 & 500 & 1{,}000 & 250 & 500 & 1{,}000 \\
\midrule
$-$0.6 & 0.10 & 0.955 & 0.947 & 0.955 & 0.1286 & 0.1046 & 0.0885 & 0.0519 & 0.0507 & 0.0505 & 0.949 & 0.944 & 0.929 \\
$-$0.3 & 0.10 & 0.952 & 0.951 & 0.963 & 0.1317 & 0.1079 & 0.0913 & 0.0540 & 0.0535 & 0.0529 & 0.950 & 0.947 & 0.959 \\
0.0 & 0.10 & 0.955 & 0.964 & 0.958 & 0.1364 & 0.1128 & 0.0959 & 0.0585 & 0.0578 & 0.0571 & 0.949 & 0.960 & 0.952 \\
0.3 & 0.10 & 0.951 & 0.958 & 0.959 & 0.1413 & 0.1179 & 0.1009 & 0.0630 & 0.0629 & 0.0621 & 0.932 & 0.911 & 0.895 \\
0.6 & 0.10 & 0.933 & 0.952 & 0.948 & 0.1479 & 0.1249 & 0.1078 & 0.0704 & 0.0705 & 0.0696 & 0.773 & 0.600 & 0.294 \\
\addlinespace
$-$0.6 & 0.30 & 0.953 & 0.968 & 0.960 & 0.2596 & 0.2339 & 0.2154 & 0.1776 & 0.1762 & 0.1747 & 0.940 & 0.918 & 0.890 \\
$-$0.3 & 0.30 & 0.966 & 0.952 & 0.958 & 0.2618 & 0.2358 & 0.2163 & 0.1794 & 0.1778 & 0.1755 & 0.952 & 0.937 & 0.944 \\
0.0 & 0.30 & 0.957 & 0.965 & 0.964 & 0.2664 & 0.2408 & 0.2219 & 0.1838 & 0.1827 & 0.1809 & 0.942 & 0.951 & 0.954 \\
0.3 & 0.30 & 0.979 & 0.975 & 0.963 & 0.2741 & 0.2462 & 0.2285 & 0.1916 & 0.1884 & 0.1877 & 0.897 & 0.808 & 0.694 \\
0.6 & 0.30 & 0.972 & 0.958 & 0.958 & 0.2817 & 0.2565 & 0.2390 & 0.2021 & 0.2006 & 0.1996 & 0.257 & 0.036 & 0.000 \\
\addlinespace
$-$0.6 & 0.50 & 0.971 & 0.967 & 0.962 & 0.4399 & 0.4111 & 0.3912 & 0.3522 & 0.3493 & 0.3476 & 0.959 & 0.939 & 0.949 \\
$-$0.3 & 0.50 & 0.971 & 0.973 & 0.971 & 0.4306 & 0.4030 & 0.3819 & 0.3429 & 0.3413 & 0.3383 & 0.949 & 0.951 & 0.922 \\
0.0 & 0.50 & 0.966 & 0.964 & 0.972 & 0.4284 & 0.3984 & 0.3790 & 0.3411 & 0.3370 & 0.3357 & 0.946 & 0.951 & 0.963 \\
0.3 & 0.50 & 0.969 & 0.973 & 0.963 & 0.4287 & 0.3992 & 0.3796 & 0.3424 & 0.3387 & 0.3369 & 0.816 & 0.697 & 0.423 \\
0.6 & 0.50 & 0.968 & 0.965 & 0.972 & 0.4331 & 0.4051 & 0.3874 & 0.3510 & 0.3475 & 0.3467 & 0.051 & 0.002 & 0.000 \\
\bottomrule
\end{tabular}

\end{table}

Under positive dependence, the IPCW interval loses much of its coverage of the full-data C-index, whereas $\mathcal{C}_n$ keeps covering the identified set in the same cells (Table~\ref{tab:sim-coverage-and-length}).
When $\tau_C=0$, IPCW coverage ranges from $94.2\%$ to $96.3\%$ across sample sizes and early-censoring probabilities.
At $\tau_C=0.3$ and $0.6$, it is lower than at $\tau_C=0$ for every combination of $n$ and $p_{\mathrm{ec}}$ in the grid.
At $\tau_C=0.6$ and $p_{\mathrm{ec}}\ge0.30$, it is at most $25.7\%$.
In the $18$ cells with $\tau_C\ge0.3$, the set coverage of $\mathcal{C}_n$ ranges from $93.3\%$ to $97.9\%$.
The IPCW bootstrap interval targets the single full-data C-index $\operatorname C_\tau(Q)$, while the set coverage of $\mathcal{C}_n$ requires the interval to contain both population endpoints.

\subsection{Model selection by Uno's IPCW ranking and the regret rule}\label{subsec:sim-model-selection}

This experiment shows that, when the conditional independence fails, ranking models by Uno's IPCW estimates can select a model other than the one with the highest full-data C-index.
We use a setting in which censoring depends on the event time given the covariates and its rate differs across three groups, and compare this ranking with the regret rule of Section~\ref{subsec:model-comparison}.
We draw $G$ uniformly from $\{0,1,2\}$ and $Z\sim N(0,1)$ independently, and set $X=(G,Z)$.
Conditional on $X$, the event and censoring times have exponential margins with respective rates
\[
    \lambda_T(X)=(0.3+0.1G)\exp(0.3Z),
    \qquad
    \lambda_C(X)=0.25+0.50\,\mathbf{1}\{G\ne 1\}.
\]
A Gaussian copula with conditional Kendall's $\tau_C=0.50$ links the two margins, and the C-index horizon is $\tau=1$.

The three candidate models differ only in the order their scores assign to the three groups.
Their fixed scores are:
\begin{itemize}
    \item M1: $\widehat r_1(X)=G+0.25\tanh(Z)$;
    \item M2: $\widehat r_2(X)=2\,\mathbf{1}\{G=1\}+\mathbf{1}\{G=2\}+0.25\tanh(Z)$;
    \item M3: $\widehat r_3(X)=\mathbf{1}\{G=0\}+2\,\mathbf{1}\{G=2\}+0.25\tanh(Z)$.
\end{itemize}

In a large reference sample, Uno's IPCW ranking selects M2 rather than M1, the model with the highest full-data C-index, whereas the regret rule selects M1.
The reference sample is one sample of size $1{,}000{,}000$ generated from this distribution.
In the reference sample, we compute the full-data C-index, Uno's IPCW estimate, and the endpoint estimates of each model, and the conservative regret bounds~\eqref{eq:regret-upper-bound} from these endpoints.
Table~\ref{tab:sim-model-selection} shows that M2 has the highest IPCW value and M1 has the smallest conservative regret bound.
M1 also has the highest full-data C-index.

\begin{table}[tbp]
    \centering\small
    \caption{Model evaluation in the reference sample of size $1{,}000{,}000$. Boldface identifies the highest full-data C-index, the highest estimate from Uno's inverse probability of censoring weighting (IPCW) method, and the smallest conservative regret bound.}
    \label{tab:sim-model-selection}
    \begin{tabular}{lrrrr}
        \toprule
        Model & Full-data C-index & Uno IPCW          & Identified interval          & Regret bound      \\
        \midrule
        M1    & $\mathbf{0.5831}$ & $0.6013$          & $[0.3818,\,0.7241]$          & $\mathbf{0.2964}$ \\
        M2    & $0.5566$          & $\mathbf{0.6099}$ & $[0.3911,\,0.6782]$          & $0.3330$          \\
        M3    & $0.5540$          & $0.5212$          & $[0.4123,\,0.6703]$          & $0.3118$          \\
        \bottomrule
    \end{tabular}
\end{table}

In finite samples, each rule selects its reference-sample model more often as $n$ grows, so Uno's IPCW ranking moves away from the full-data best model M1, whereas the regret rule moves toward it.
We generate $1{,}000$ samples at each of $n=250$, $1{,}000$, and $4{,}000$ from the same distribution and apply the two rules, with the endpoint estimates, to the same three scores.
Table~\ref{tab:sim-selection-rates} reports how often each rule selects each model.
At $n=4{,}000$, Uno's IPCW ranking selects M1 in only $21.3\%$ of samples, whereas the regret rule selects M1 in $94.9\%$.
At $n=250$, the regret rule selects M1 and M3 about equally often.

\begin{table}[tbp]
    \centering\small
    \caption{Percentage of samples in which each rule selects each model, based on $1{,}000$ samples at each sample size $n$. M1 has the highest full-data C-index. In the reference sample, ranking by Uno's inverse probability of censoring weighting (IPCW) estimates selects M2, and the regret rule selects M1.}
    \label{tab:sim-selection-rates}
    \begin{tabular}{lrrrr}
        \toprule
        Rule               & $n$    & M1     & M2     & M3     \\
        \midrule
        Uno's IPCW ranking & $250$  & $39.9$ & $59.4$ & $0.7$  \\
                           & $1{,}000$ & $37.0$ & $63.0$ & $0.0$  \\
                           & $4{,}000$ & $21.3$ & $78.7$ & $0.0$  \\
        \addlinespace
        Regret rule        & $250$  & $39.2$ & $21.2$ & $39.6$ \\
                           & $1{,}000$ & $66.5$ & $6.8$  & $26.7$ \\
                           & $4{,}000$ & $94.9$ & $0.1$  & $5.0$  \\
        \bottomrule
    \end{tabular}
\end{table}

The regret rule selects the full-data best model in this setting, but this reflects the data-generating process and the candidate scores rather than a property of the rule.
Neither rule aims at the full-data ranking (Section~\ref{subsec:model-comparison}).
For example, when censoring is independent of the event times and covariates and the full-data best model is unique, Uno's IPCW ranking selects that model with probability approaching one, whereas the regret rule need not.
What holds for every data-generating process is the guarantee in Section~\ref{subsec:model-comparison}: the regret of the model selected by the regret rule is at most the smallest conservative regret bound.

\section{Application to the ACTG 175 trial}\label{sec:real-data}

We apply Uno's IPCW ranking and the regret rule to data from the ACTG 175 trial, in which the conditional independence assumed by IPCW is doubtful.
We analyzed the public \dataset{ACTG175} data, which contain records for 2,139 participants and are distributed in the R package \texttt{speff2trial} \parencite{1996Hammer_TrialComparingNucleoside,2022Juraska_Speff2trialSemiparametricEfficient}.
The original trial randomized 2,467 adults with HIV infection and CD4 counts between 200 and 500 per cubic millimeter to zidovudine or didanosine alone or to combination therapy.
We pooled the four arms and used the recorded time to the first occurrence of a decline in CD4 count of at least $50\%$, progression to AIDS, or death.
Follow-up that ended before the event was censored, and the main evaluation horizon was 730 days (two years).

In these data, censoring before the end of the trial mostly follows discontinuation of the study treatment, so censoring may depend on the event time even given the baseline covariates.
Administrative censoring begins at about day 840 because patients entered the trial at different times.
Before day 730, 175 of the 1,071 evaluation patients had the event and 100 were censored. Of those censored, 97 had come off the study treatment before week 96.
Patients may stop the study treatment because of toxicity or worsening health and then leave follow-up \parencite{2008Huang_RegressionSurvivalAnalysis,2026Zhang_BootstrapAggregatedMethodofMoments}.
Such changes in health occur after randomization, are not recorded in the baseline covariates, and can also shorten the time to the event.
The conditional independence assumed by IPCW may therefore not hold.
The data do not record why follow-up ended, and this interpretation rests on the timing of censoring and the treatment-discontinuation indicator.
These data have been analyzed as an example of dependent censoring by withdrawal \parencite{2002Scharfstein_EstimationFailureTime,2008Huang_RegressionSurvivalAnalysis,2021Deresa_SemiparametricModellingEstimation,2026Zhang_BootstrapAggregatedMethodofMoments}.

We compared three risk scores of increasing complexity, fitted on a training sample and evaluated on a separate evaluation sample.
We formed the training sample ($n=1{,}068$) and evaluation sample ($n=1{,}071$) for the two-year analysis, stratified by observed event, censoring before day 840, when administrative censoring begins, and later censoring.
The three scores were:
\begin{itemize}
    \item M1: a Cox model with $\log(\mathrm{CD4}+1)$ and $\log\mathrm{CD8}$ at baseline;
    \item M2: a Cox model that added age, weight, Karnofsky score, symptoms, prior antiretroviral therapy, and an indicator for assignment to zidovudine alone;
    \item M3: a DeepSurv model \parencite{2018Katzman_DeepSurvPersonalized} that also used hemophilia, same-sex sexual activity, intravenous drug use, additional measures of prior antiretroviral therapy, race, and sex.
\end{itemize}
We tuned DeepSurv by Uno's C-index at 730 days using a stratified 80/20 split of the training sample and refitted it on the full training sample.
In the evaluation sample, we broke ties by drawing each recorded age $a$ uniformly from $[a,a+1)$ years and the T-cell counts within half a count of their recorded values, with a lower bound of zero, and by adding uniform noise on $[0,0.01)$ days to each follow-up time.
The authors used Anthropic's Claude Code with the Claude Opus 5.5 model and OpenAI's Codex with the GPT-6.2-Sol model to assist with writing and revising the scripts for this analysis, and the reported results were computed by running these scripts.

Uno's IPCW ranking and the regret rule selected different models at 730 days and at most of the other horizons we examined.
At 730 days, M2 ranked first by Uno's IPCW point estimate, which exceeded M3's by $0.0099$, and the regret rule selected M3 (Table~\ref{tab:actg-selection}).
To assess how the selection varied with the evaluation horizon, we kept the fitted models and evaluation sample fixed and repeated the evaluation on a grid of $30$ horizons from $183$ to $1{,}053$ days in $30$-day increments.
On this grid, Uno's IPCW ranking always selected M2, while the regret rule selected M3 at $19$ horizons.
For M3, the difference between M2's estimated upper endpoint ($0.7244$) and M3's estimated lower endpoint ($0.5899$) gave the smallest estimated conservative regret bound, $0.1345$, compared with $0.1437$ for M2.

The regret rule's choice comes with a guarantee that the IPCW ranking lacks: whatever the dependence between event and censoring times, the C-index of M3 falls at most about $0.22$ below that of the best candidate at the $95\%$ level.
This value is the simultaneous $95\%$ upper confidence limit for M3's conservative regret bound, which bounds the shortfall under every full-data distribution compatible with the observed data (Propositions~\ref{prop:regret-bound} and~\ref{prop:simultaneous-limits}), and it is the smallest among the three models (Table~\ref{tab:actg-selection}).
Interpreting M2's lead in Uno's IPCW estimate as evidence of a higher full-data C-index relies on the assumption that censoring is independent of both the event time and the covariates.
The estimated identified sets for M2 and M3 overlap, leaving their full-data ordering unresolved by these separate bounds.
The guarantee is conservative: the bound optimizes the endpoints of each model separately, so no compatible distribution need attain it.

\begin{table}[tbp]
    \centering\small
    \setlength{\tabcolsep}{3pt}
    \caption{Evaluation of three scores in AIDS Clinical Trials Group Study 175 at 730 days ($n=1{,}071$).
    Uno IPCW is Uno's inverse probability of censoring weighting estimate.
    Its nominal $95\%$ confidence interval uses a normal approximation with a standard error from $1{,}000$ bootstrap resamples of the evaluation sample.
    For the identified set, CI denotes the nominal $95\%$ confidence interval $\mathcal{C}_n$.
    For the conservative regret bound, UCL denotes the $95\%$ upper confidence limit based on simultaneous confidence limits for the endpoints.
    Boldface identifies the highest IPCW point estimate and the smallest estimated conservative regret bound.}
    \label{tab:actg-selection}
    \begin{tabular}{@{}lcccccc@{}}
        \toprule
              & \multicolumn{2}{c}{Uno IPCW} & \multicolumn{2}{c}{Identified set} & \multicolumn{2}{c}{Conservative regret} \\
        \cmidrule(lr){2-3}\cmidrule(lr){4-5}\cmidrule(l){6-7}
        Score & Estimate & $95\%$ CI & Estimate & $95\%$ CI & Bound & $95\%$ UCL \\
        \midrule
        M1 (Cox) & $0.6373$ & $[0.5962,\,0.6783]$ & $[0.5471,\,0.6792]$ & $[0.5079,\,0.7146]$ & $0.1773$ & $0.2673$ \\
        M2 (Cox) & $\mathbf{0.6901}$ & $[0.6503,\,0.7298]$ & $[0.5729,\,0.7244]$ & $[0.5332,\,0.7588]$ & $0.1437$ & $0.2340$ \\
        M3 (DeepSurv) & $0.6802$ & $[0.6388,\,0.7216]$ & $[0.5899,\,0.7166]$ & $[0.5511,\,0.7508]$ & $\mathbf{0.1345}$ & $0.2239$ \\
        \bottomrule
    \end{tabular}
\end{table}

\section{Discussion}\label{sec:discussion}

We developed methods for evaluating and comparing fixed prediction models without assuming independent censoring.
For a single model, we derived sharp bounds on the truncated C-index and gave an exact algorithm for computing the endpoint estimates.
We established consistency of the endpoint estimators and used their joint asymptotic normality under additional conditions to construct a confidence interval for the identified set.
For model selection, we proposed a rule that minimizes an estimated conservative upper bound on the worst-case shortfall in C-index from the best candidate.

The simulations showed that dependent censoring can undermine inference and model ranking based on Uno's IPCW estimates.
In the first experiment, the confidence interval for the identified set generally maintained coverage near or above its nominal level, while the IPCW interval had low coverage of the full-data C-index under strong positive dependence and frequent early censoring (Section~\ref{subsec:sim-endpoint-estimation}).
In the second experiment, Uno's IPCW ranking missed the model with the highest full-data C-index even in the reference sample of one million, illustrating that a larger evaluation sample need not correct the ranking under dependent censoring (Section~\ref{subsec:sim-model-selection}).
The ACTG 175 analysis illustrates how to bound the loss from a model choice when the separate C-index bounds leave the full-data ranking unresolved.
At 730 days, Uno's IPCW ranking selected a Cox model, and the regret rule selected DeepSurv.
For DeepSurv, the asymptotic $95\%$ upper confidence limit for the shortfall from the best candidate was approximately $0.224$ C-index units (Section~\ref{sec:real-data}).

For model evaluation, we recommend reporting the estimated identified set and its confidence interval alongside Uno's estimate.
The width of the identified set reflects how much the C-index can vary even if the observed-data distribution is known.
The confidence interval accounts for the additional uncertainty from estimating the set in a finite sample.
A lower confidence limit above a benchmark such as $0.5$ supports the conclusion that the model's C-index exceeds the benchmark across all such distributions at the stated asymptotic confidence level.
For model selection, we recommend reporting each rule's choice together with an upper confidence limit for its conservative regret bound.
Simultaneous endpoint limits for all candidates give these limits for both selected models, bounding how far each can fall short of the best candidate at the stated asymptotic confidence level (Proposition~\ref{prop:simultaneous-limits}).

The reported intervals and regret bounds have three limitations.
First, the theory assumes continuous risk scores and event times.
In ACTG 175, we perturbed follow-up times and selected predictors to break ties, so the estimated sets refer to the resulting observed-data distribution (Section~\ref{sec:real-data}).
Perturbing predictors can also change the ordering of scores that were already distinct.
Second, the coverage guarantees are asymptotic for a fixed observed-data distribution.
The normal approximation requires conditions on the observed censoring times and endpoint optimization, and the confidence limits require positive asymptotic variances for both endpoint estimators (Sections~\ref{subsec:asymptotics} and~\ref{subsec:confidence-intervals}).
Third, the regret bound can overstate the worst-case shortfall because it combines endpoints optimized separately for each model.

Future work could extend the identification analysis and develop decision rules for model selection.
On the identification side, two extensions are to allow tied scores and to allow the ordering of individuals by predicted risk to change over follow-up, as in the time-dependent concordance index of \textcite{2005Antolini_TimeDependentDiscrimination}.
The sample selection rule studied here minimizes an estimated conservative upper bound on worst-case regret.
Deriving sharp bounds on C-index differences under a common full-data distribution would give the sharp worst-case regret for each candidate.
A further question in statistical decision theory is which rules based on a finite evaluation sample minimize worst-case expected regret, with the C-index shortfall from the best candidate averaged over repeated samples.

\section*{Data availability}
The ACTG 175 data analyzed in Section~\ref{sec:real-data} are publicly available as the \dataset{ACTG175} data set in the R package \texttt{speff2trial} (version 1.0.5) on CRAN \parencite{2022Juraska_Speff2trialSemiparametricEfficient}.
The simulated data in Section~\ref{sec:simulation} were generated by the authors and can be regenerated from the simulation code.
The code for the simulations and the real-data analysis will be made publicly available in a GitHub repository upon acceptance.

\section*{Funding}
This research did not receive any specific grant from funding agencies in the public, commercial, or not-for-profit sectors.

\section*{Declaration of generative AI and AI-assisted technologies in the manuscript preparation process}
The authors used Anthropic's Claude Code and OpenAI's Codex to support drafting and revising the manuscript, including the abstract, and developing and checking mathematical arguments and proofs.
The authors used OpenAI's Codex with the GPT-6.2-Sol model to assist with writing the TikZ code for the four schematic figures (Figures~\ref{fig:identification-map}, \ref{fig:post-horizon-selection}, \ref{fig:sample-blocks}, and~\ref{fig:completion}).
The authors reviewed and revised the material and take full responsibility for the published article.

\printbibliography[title={References},heading=bibintoc]

\clearpage
\suppressfloats[t]
\appendix
\counterwithin{equation}{section}
\counterwithin{figure}{section}
\counterwithin{table}{section}
\captionsetup[figure]{name=Fig.}
\etocdepthtag.toc{appendix}

\pdfbookmark[0]{Appendix}{appendix-front}
\begin{center}
    {\LARGE\bfseries Appendix for\par}
    \medskip
    {\Large\bfseries \papertitle\par}
\end{center}

This appendix contains proofs and computational details for the results in the main paper.
Appendix~\ref{app:proofs-partial-identification} develops the representation of event times compatible with the observed data and proves the sharp bounds for the C-index.
Appendix~\ref{app:proofs-inference} gives the exact sample formulas and implementation details, establishes the asymptotic properties of the endpoint estimators, and proves the results on confidence intervals and model comparison.

\begingroup
    \etocsettagdepth{main}{none}
    \etocsettagdepth{appendix}{subsection}
    \tableofcontents
\endgroup

\section{Proofs and additional identification results}\label{app:proofs-partial-identification}

\subsection{Representation by completions}\label{subsubsec:completion-representation}

The sharp bounds are defined over $\mathcal Q(P)$, but working directly with full-data distributions is inconvenient in the proofs.
A distribution $Q$ also specifies the censoring time and its dependence on $(T,X)$, although $N$ and $D$ depend only on the distribution of $(T,X)$.
Among full-data distributions with a continuous event-time marginal, $\mathcal Q(P)$ consists of those that generate $P$.
A completion retains the observed-data distribution and assigns an event-time distribution to each observed value.
Compatibility with $P$ then reduces to a support condition on the assigned distributions.
We use this condition to check compatibility when constructing completions that approach the bounds (Lemma~\ref{lem:approximating-completions}) and when mixing completions (Lemma~\ref{lem:identified-interval}).
It also lets us integrate pointwise bounds over compatible times (\eqref{eq:completion-denominator-bounds} and Lemma~\ref{lem:completion-bound}).

We first specify the event times consistent with an observation $o=(y,\delta,x)$:
\begin{equation}\label{eq:compatible-event-times}
    I(o)=\begin{cases}\{y\},&\delta=1,\\(y,\infty),&\delta=0.\end{cases}
\end{equation}
Every observationally equivalent full-data distribution satisfies $T\in I(O)$ almost surely.

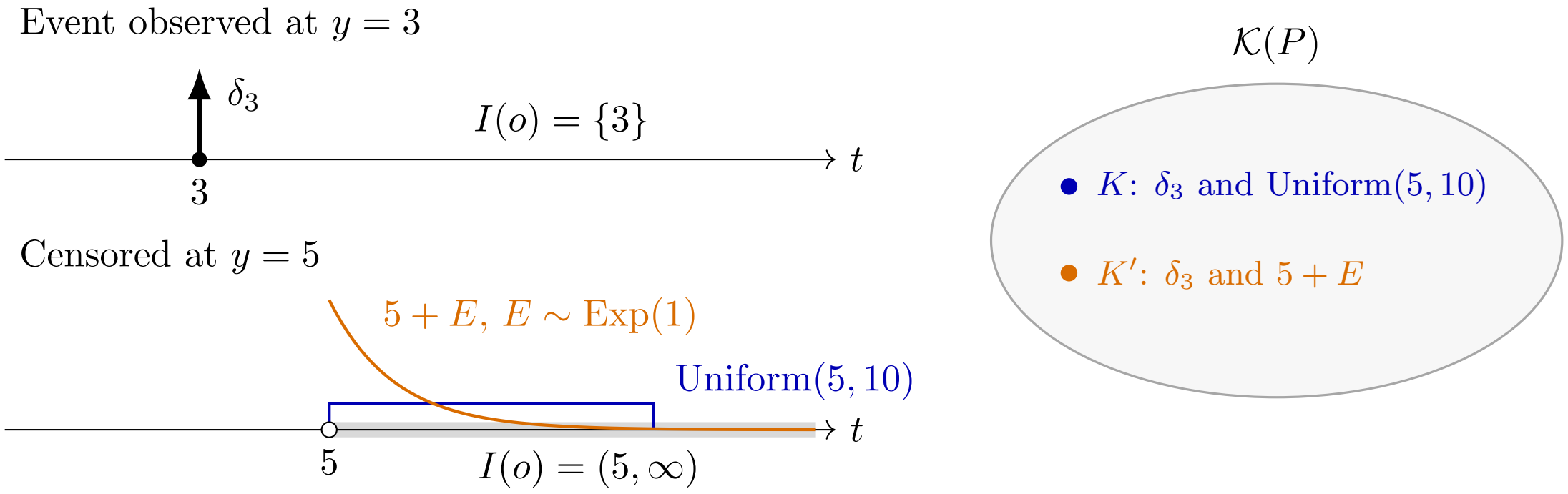
\begin{figure}[tbp]
    \centering\begin{subfigure}{\textwidth}
    \centering
    \begin{tikzpicture}[x=0.6cm,y=1cm,font=\small]
        \node[anchor=west] at (0,3.75) {Event observed at $y=3$};
        \draw[->] (0,2.5)--(12.8,2.5) node[right] {$t$};
        \draw[very thick,-{Latex}] (3,2.5)--(3,3.35);
        \fill (3,2.5) circle (2pt);
        \node[below] at (3,2.45) {$3$};
        \node[right] at (3.2,3.1) {$\delta_3$};
        \node[right] at (7,2.85) {$I(o)=\{3\}$};
        \node[anchor=west] at (0,1.6) {Censored at $y=5$};
        \draw[line width=4pt,gray!30] (5,0)--(12.5,0);
        \draw[->] (0,0)--(12.8,0) node[right] {$t$};
        \draw[blue!70!black,thick] (5,0)--(5,0.24)--(10,0.24)--(10,0);
        \draw[orange!85!black,thick,domain=5:12.5,samples=80] plot (\x,{1.2*exp(-(\x-5))});
        \draw[fill=white] (5,0) circle (2pt);
        \node[below] at (5,-0.05) {$5$};
        \node[below] at (9,-0.05) {$I(o)=(5,\infty)$};
        \node[right,blue!70!black] at (10.1,0.45) {$\operatorname{Uniform}(5,10)$};
        \node[right,orange!85!black] at (5.6,1.05) {$5+E$, $E\sim\operatorname{Exp}(1)$};
        \draw[gray!70,fill=gray!6,line width=0.6pt] (19.6,1.75) ellipse [x radius=4.4,y radius=1.45];
        \node[anchor=south] at (19.6,3.25) {$\mathcal K(P)$};
        \fill[blue!70!black] (16.4,2.25) circle (2.2pt);
        \node[anchor=west,font=\footnotesize,blue!70!black] at (16.6,2.25) {$K$: $\delta_3$ and $\operatorname{Uniform}(5,10)$};
        \fill[orange!85!black] (16.4,1.45) circle (2.2pt);
        \node[anchor=west,font=\footnotesize,orange!85!black] at (16.6,1.45) {$K'$: $\delta_3$ and $5+E$};
    \end{tikzpicture}
    \caption{Individual level. The points $K$ and $K'$ on the right are two completions in $\mathcal K(P)$, each a probability kernel that assigns a distribution to every observed value. Both kernels assign $\delta_3$ when the event is observed at time $3$. For the censored observation, the blue and orange curves show $K_o$ and $K'_o$, respectively, and the gray interval marks $I(o)$.}
\end{subfigure}

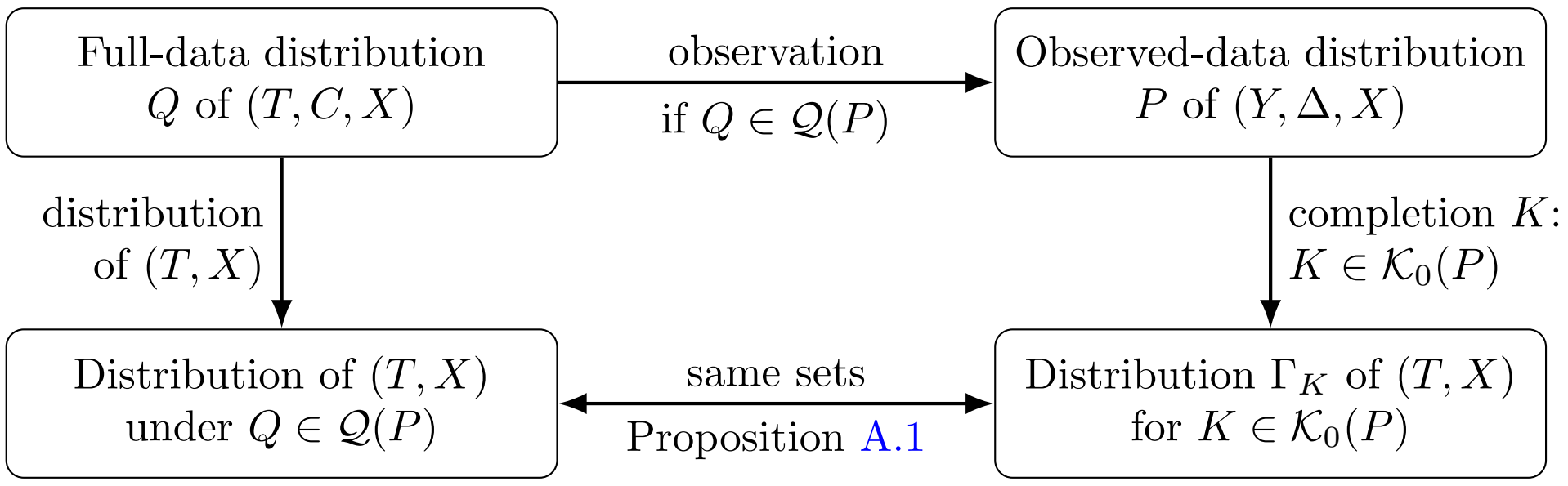
\vspace{1em}

\begin{subfigure}{\textwidth}
    \centering
    \begin{tikzpicture}[
            font=\small,
            box/.style={draw,rounded corners,align=center,text width=4.2cm,minimum height=1.2cm},
            arr/.style={-{Latex},thick}
        ]
        \node[box] (Q) at (0,2.6) {Full-data distribution\\ $Q$ of $(T,C,X)$};
        \node[box] (P) at (8,2.6) {Observed-data distribution\\ $P$ of $(Y,\Delta,X)$};
        \node[box] (TX) at (0,0) {Distribution of $(T,X)$\\ under \mbox{$Q\in\mathcal Q(P)$}};
        \node[box] (QK) at (8,0) {Distribution $\Gamma_K$ of $(T,X)$\\ for \mbox{$K\in\mathcal K_0(P)$}};
        \draw[arr] (Q)--(P)
            node[midway,above] {observation}
            node[midway,below] {if $Q\in\mathcal Q(P)$};
        \draw[arr] (Q)--(TX) node[midway,left,align=right] {distribution\\ of $(T,X)$};
        \draw[arr] (P)--(QK) node[midway,right,align=left] {completion $K$:\\ $K\in\mathcal K_0(P)$};
        \draw[{Latex}-{Latex},thick] (TX)--(QK)
            node[midway,above] {same sets}
            node[midway,below] {Proposition~\ref{prop:completion}};
    \end{tikzpicture}
    \caption{Distribution level. Full-data distributions in $\mathcal Q(P)$ and completions in $\mathcal K_0(P)$ produce the same distributions of $(T,X)$.}
\end{subfigure}
    \caption{Completion representation. An observed value determines $I(o)$, and $K$ chooses a distribution on it. Completions in $\mathcal K_0(P)$ and full-data distributions in $\mathcal Q(P)$ generate the same distributions of $(T,X)$.
    The authors used OpenAI's Codex with the GPT-6.2-Sol model to assist with writing the TikZ code for this schematic.}
    \label{fig:completion}
\end{figure}

A \emph{completion} is a probability kernel $K=\{K_o\}$ from observed values to event times subject to a support condition.
For each observed value $o$, $K_o$ is a probability distribution of the event time.
For each measurable set $B$ of event times, $o\mapsto K_o(B)$ is measurable.
The support condition is
\[
    K_o\bigl(I(o)\bigr)=1\qquad\text{for $P$-almost every $o$}.
\]
This additional condition ensures that event times drawn from $K_o$ are compatible with the observed time $y$ and event indicator $\delta$.
The measurability in $o$ makes integrals over the observed data, such as $\int K_o(B)\,P(do)$, well defined.
Denote the class of completions by $\mathcal K(P)$.
For example, if an event is observed at time $3$, the assigned distribution is $K_o=\delta_3$, the point mass at $3$.
If censoring is observed at time $5$, $K_o$ may be any distribution that assigns probability one to $(5,\infty)$.
Fig.~\ref{fig:completion}(a) distinguishes the compatible range from the choice of a distribution on it.

Given $P$, each completion $K$ induces a joint distribution $\Gamma_K$ of $(T,X)$.
To draw from $\Gamma_K$, first draw $O\sim P$ and then $T\sim K_O$, taking the covariate $X$ from $O$.
For each measurable set $B$ of possible $(T,X)$ pairs, the probability under $\Gamma_K$ is
\begin{equation}\label{eq:completion-distribution}
    \Gamma_K(B)=\iint\mathbf1\{(t,x)\in B\}\,K_o(dt)P(do),
\end{equation}
where $x$ is the covariate component of $o=(y,\delta,x)$.
Unlike $Q$, this distribution contains no censoring time.
To match the continuity requirement in Assumption~\ref{assump:event-time-continuity}, let $\mathcal K_0(P)$ consist of the completions $K\in\mathcal K(P)$ for which $\Gamma_K$ has a continuous event-time marginal.
The following correspondence, illustrated in Fig.~\ref{fig:completion}(b), shows that optimizing over completions loses no observationally equivalent distribution relevant to the target.
\Needspace{8\baselineskip}
\begin{proposition}\label{prop:completion}
    \begin{enumerate}[label=(\roman*)]
        \item For every $Q\in\mathcal Q(P)$, there exists $K\in\mathcal K_0(P)$ such that the distribution of $(T,X)$ under $Q$ equals $\Gamma_K$.
        \item For every $K\in\mathcal K_0(P)$, there exists $Q\in\mathcal Q(P)$ such that the distribution of $(T,X)$ under $Q$ equals $\Gamma_K$.
    \end{enumerate}
\end{proposition}

\begin{proof}[Proof of Proposition~\ref{prop:completion}]

    \emph{Part (i).}
    We show that the conditional distribution of $T$ given the observed data under $Q$ is a completion by checking the measurability in $o$ and the support condition in the definition of $\mathcal K(P)$.
    Let $Q\in\mathcal Q(P)$ and $O=(\min(T,C),\mathbf 1\{T\le C\},X)$.
    Because $T$ is real valued, Theorem~6.3 of \textcite{2002Kallenberg_FoundationsModernProbability} gives a regular conditional distribution $K=\{K_o\}$ of $T$ given $O$.
    For each observed value $o$, $K_o$ is a probability distribution of the event time, and $o\mapsto K_o(B)$ is measurable for every measurable set $B$ of event times.
    For the support condition, if $\Delta=1$, then $T\le C$ and $T=Y$; if $\Delta=0$, then $T>C=Y$.
    Thus $T\in I(O)$ holds $Q$-almost surely.
    Averaging the conditional probability of this event over $O$, whose distribution under $Q$ is $P$, gives
    \[
        1=Q\{T\in I(O)\}=\int K_o\bigl(I(o)\bigr)\,P(do).
    \]
    Since $K_o(I(o))\le1$, this integral equals one only if $K_o(I(o))=1$ for $P$-almost every $o$.
    Hence $K\in\mathcal K(P)$.

    The distribution $\Gamma_K$ given by this completion coincides with the distribution of $(T,X)$ under $Q$.
    Because $X$ is a component of $O$, integrating the conditional distribution of $T$ over $O$ gives, for every measurable set $B$,
    \[
        Q\{(T,X)\in B\}
        =
        \int K_o\bigl(\{t:(t,x)\in B\}\bigr)\,P(do)
        =
        \Gamma_K(B),
    \]
    where $o=(y,\delta,x)$.
    Since $Q\in\mathcal Q(P)$ has a continuous event-time marginal, so does $\Gamma_K$; hence $K\in\mathcal K_0(P)$.
    This proves part (i).

    \emph{Part (ii).}
    For the converse to part (i), we now construct an observationally equivalent full-data distribution from any $K\in\mathcal K_0(P)$ by drawing $T$ from it and setting the censoring time from the observed data alone.
    Let $K\in\mathcal K_0(P)$.
    Draw $O=(Y,\Delta,X)$ from $P$ and then $T$ from $K_O$, and set $C=Y$ if $\Delta=0$ and $C=Y+1$ if $\Delta=1$.
    Since $K_O(I(O))=1$ almost surely, $T>Y=C$ when $\Delta=0$, and $T=Y<C$ when $\Delta=1$.
    In both cases, $\min(T,C)=Y$ and $\mathbf 1\{T\le C\}=\Delta$, so the distribution $Q$ of $(T,C,X)$ generates $P$.
    This construction makes $C$ depend on $T$ through $O$, which is allowed because we impose no restriction on the dependence between event and censoring times.
    By construction the distribution of $(T,X)$ under $Q$ is $\Gamma_K$, whose event-time marginal is continuous because $K\in\mathcal K_0(P)$.
    Hence $Q\in\mathcal Q(P)$.
\end{proof}

By Proposition~\ref{prop:completion}, we can evaluate the numerator and denominator under the joint distribution $\Gamma_K$ of $(T,X)$.
Draw $O$ and $O'$ independently from $P$.
Conditional on those observations, draw $T$ and $T'$ independently from $K_O$ and $K_{O'}$, respectively, and take $X$ and $X'$ from their corresponding observations.
This gives
\begin{align}
    N(K) & =\iiiint A_\tau(t,t')\mathbf1\{\widehat r(x)>\widehat r(x')\}
    K_o(dt)K_{o'}(dt')P(do)P(do'),\label{eq:numerator-completion}                               \\
    D(K) & =\iiiint A_\tau(t,t')K_o(dt)K_{o'}(dt')P(do)P(do').\label{eq:denominator-completion}
\end{align}
The correspondence preserves the values of $N$ and $D$ in both directions, so the denominator bound~\eqref{eq:completion-denominator-bounds} gives $D(K)\ge\underline d(P)$ for every $K\in\mathcal K_0(P)$.
Under Assumption~\ref{assump:sure-pairs}, this lower bound is positive, and the identified set is $\{N(K)/D(K):K\in\mathcal K_0(P)\}$.

In~\eqref{eq:numerator-completion} and~\eqref{eq:denominator-completion}, the same distribution $K_o$ enters every pair containing an individual with observation $o$.
The proofs of the bounds in Section~\ref{subsec:sharp-bounds} retain this requirement.
Optimizing over separate event-time choices for each pair relaxes the requirement and gives valid outer bounds, which may be wider than the sharp bounds.

\subsection{Proof of the sharp bounds}\label{app:sharp-bounds-proof}

Proposition~\ref{prop:completion} equates optimization over full-data distributions with optimization over completions because $N$ and $D$ depend only on the distribution of $(T,X)$.
Part~(i) also guarantees that $\mathcal K_0(P)$ is nonempty, since the observed-data distribution $P$ in the model is generated by a full-data distribution satisfying Assumption~\ref{assump:event-time-continuity}.
Consequently, the function defined in~\eqref{eq:sharp-root-function} satisfies
\begin{equation}\label{eq:completion-root-equivalence}
    H(z)=\inf_{Q\in\mathcal Q(P)}\{N(Q)-zD(Q)\}
    =\inf_{K\in\mathcal K_0(P)}\{N(K)-zD(K)\}.
\end{equation}
The same correspondence applies when $\widehat r$ is replaced by $-\widehat r$.
The proofs use the completion representation of these criteria.
For the results in this subsection following Lemma~\ref{lem:root-characterization}, we impose the assumptions of Theorem~\ref{thm:sharp-cindex-bounds}.
Table~\ref{tab:sharp-bounds-lemma-map} shows where each lemma enters the main-text argument.

\begin{table}[tb]
    \centering\footnotesize
    \caption{Lemmas supporting the derivation and characterization of the sharp C-index bounds in the main text.}
    \label{tab:sharp-bounds-lemma-map}
    \renewcommand{\arraystretch}{1.12}
    \begin{tabular}{@{}lp{.26\linewidth}p{.55\linewidth}@{}}
        \toprule
        \textbf{Lemma} & \textbf{Main-text location}                                                                                                       & \textbf{Role in the proof} \\
        \midrule
        \ref{lem:root-characterization}
                       & \raggedright Section~\ref{subsec:bound-function}\newline Theorem~\ref{thm:sharp-cindex-bounds}(i)
                       & \raggedright Establishes continuity, concavity, and strict decrease of $H$, and identifies its unique zero as the sharp lower endpoint. \tabularnewline
        \ref{lem:optimal-positions}
                       & \raggedright Section~\ref{subsec:optimizing-event-time-placements}, \ref{item:choose-event-time}\newline Theorem~\ref{thm:sharp-cindex-bounds}(i)
                       & \raggedright Establishes attainment of $L_z^{\mathrm{pre}}$, the one-sided limits defining $L_z$ at $y$ and $\tau$, measurability of $L_z^{\mathrm{pre}}$ and the largest minimizer, and measurability and boundedness of $d_z$. \tabularnewline
        \ref{lem:quantile-selection}
                       & \raggedright Section~\ref{subsec:optimizing-event-time-placements}, \ref{item:select-post-horizon-group}\newline Theorem~\ref{thm:sharp-cindex-bounds}(i), \eqref{eq:separation}
                       & \raggedright Bounds the weighted expectation of the moving differences below by a quantile integral for any placement probabilities at or after $\tau$ with a fixed mean, and shows that selecting the smallest moving differences attains it. \tabularnewline
        \ref{lem:completion-bound}
                       & \raggedright Theorem~\ref{thm:sharp-cindex-bounds}(i), \eqref{eq:separation}
                       & \raggedright Bounds each admissible completion's criterion below in terms of its fraction of events before $\tau$, then minimizes the bound over that fraction to obtain a lower bound on $H(z)$. The same argument bounds the right-hand side of~\eqref{eq:objective-lower-bound} below by that of~\eqref{eq:separation}. \tabularnewline
        \ref{lem:score-ordering}
                       & \raggedright Theorem~\ref{thm:sharp-cindex-bounds}(i), \eqref{eq:separation}
                       & \raggedright Gives the order of minimizing positions and selection that Lemma~\ref{lem:approximating-completions} needs for the early-censored numerator contribution to converge to its lower bound. \tabularnewline
        \ref{lem:approximating-completions}
                       & \raggedright Theorem~\ref{thm:sharp-cindex-bounds}(i), \eqref{eq:separation}
                       & \raggedright Constructs admissible completions approaching the lower bound of Lemma~\ref{lem:completion-bound} for each fixed fraction, then minimizes over the fraction to obtain the formula for $H(z)$. These completions also give the sequence of distributions in Theorem~\ref{thm:sharp-cindex-bounds}(i). \tabularnewline
        \ref{lem:score-reversal}
                       & \raggedright Section~\ref{subsec:bound-function}\newline Theorem~\ref{thm:sharp-cindex-bounds}(i)--(ii), \eqref{eq:upper-endpoint-score-reversal}
                       & \raggedright Gives the upper endpoint as one minus the lower endpoint for the reversed score. \tabularnewline
        \ref{lem:identified-interval}
                       & \raggedright Section~\ref{subsec:framework}\newline Theorem~\ref{thm:sharp-cindex-bounds}(iii)
                       & \raggedright Shows that the identified set is an interval whose closure has the stated endpoints. \tabularnewline
        \bottomrule
    \end{tabular}
\end{table}

\begin{lemma}[Root characterization]\label{lem:root-characterization}
    Under Assumption~\ref{assump:sure-pairs}, the function $H$ defined in~\eqref{eq:sharp-root-function} is finite and concave on $[0,1]$ and satisfies, for $0\le z_1<z_2\le1$,
    \begin{equation}\label{eq:root-decrease}
        -(z_2-z_1)\le H(z_2)-H(z_1)
        \le-\underline d(P)(z_2-z_1).
    \end{equation}
    In particular, $H$ is $1$-Lipschitz continuous and strictly decreasing, with $H(0)\ge0$ and $H(1)\le0$.
    Its unique zero $z^*\in[0,1]$ satisfies
    \[
        z^*=\inf_{Q\in\mathcal Q(P)}\frac{N(Q)}{D(Q)}.
    \]
\end{lemma}
\begin{proof}\phantomsection\label{proof:root-characterization}
    By~\eqref{eq:completion-root-equivalence}, we can evaluate $H$ over the nonempty class $\mathcal K_0(P)$.
    For $z\in[0,1]$, the bounds $0\le N(K)\le D(K)\le1$ put each objective value $N(K)-zD(K)$ in $[-z,1-z]$, so $H$ is finite.
    At $z=0$ and $z=1$, the same bounds give
    \[
        H(0)=\inf_{K\in\mathcal K_0(P)}N(K)\ge0,
        \qquad
        H(1)=\inf_{K\in\mathcal K_0(P)}\{N(K)-D(K)\}\le0.
    \]

    To show concavity, fix $z_1,z_2\in[0,1]$ and $\lambda\in[0,1]$.
    The objective for each $K\in\mathcal K_0(P)$ is affine in $z$, so
    \[
        \begin{aligned}
            N(K)-\{\lambda z_1+(1-\lambda)z_2\}D(K)
             & =\lambda\{N(K)-z_1D(K)\}+(1-\lambda)\{N(K)-z_2D(K)\}\\
             & \ge\lambda H(z_1)+(1-\lambda)H(z_2).
        \end{aligned}
    \]
    Taking the infimum over $K$ on the left gives the concavity inequality for $H$.

    For $0\le z_1<z_2\le1$, the denominator bounds give two-sided estimates for $H(z_2)-H(z_1)$.
    Appendix~\ref{subsubsec:completion-representation} and Assumption~\ref{assump:sure-pairs} give $0<\underline d(P)\le D(K)\le1$ for every $K\in\mathcal K_0(P)$, with the upper bound following because $D(K)$ is a probability.
    Since
    \[
        N(K)-z_2D(K)=N(K)-z_1D(K)-(z_2-z_1)D(K),
    \]
    these bounds imply
    \[
        \begin{aligned}
            N(K)-z_1D(K)-(z_2-z_1)
             & \le N(K)-z_2D(K)\\
             & \le N(K)-z_1D(K)-\underline d(P)(z_2-z_1).
        \end{aligned}
    \]
    Taking infima over $K\in\mathcal K_0(P)$ gives~\eqref{eq:root-decrease}, since the terms subtracted from $N(K)-z_1D(K)$ in the two bounds are independent of $K$.

    Equation~\eqref{eq:root-decrease} gives $|H(z_2)-H(z_1)|\le|z_2-z_1|$ for all $z_1,z_2\in[0,1]$, so $H$ is $1$-Lipschitz continuous.
    For $z_1<z_2$, the upper bound on $H(z_2)-H(z_1)$ is strictly negative because $\underline d(P)>0$.
    Thus $H$ is strictly decreasing and has at most one zero.

    To identify the zero, we evaluate $H$ at the sharp lower bound.
    By Proposition~\ref{prop:completion},
    \[
        \underline{\operatorname C}_\tau(P)=\inf_{K\in\mathcal K_0(P)}\frac{N(K)}{D(K)}.
    \]
    This bound lies in $[0,1]$ because $0\le N(K)\le D(K)$ and $D(K)>0$ for every $K\in\mathcal K_0(P)$.
    For every such $K$,
    \[
        N(K)-\underline{\operatorname C}_\tau(P)D(K)
        =D(K)\biggl\{\frac{N(K)}{D(K)}-\underline{\operatorname C}_\tau(P)\biggr\}
        \ge0,
    \]
    so $H\{\underline{\operatorname C}_\tau(P)\}\ge0$.
    By the definition of the infimum, choose a sequence $K_m\in\mathcal K_0(P)$ with $N(K_m)/D(K_m)\to\underline{\operatorname C}_\tau(P)$.
    Since $D(K_m)\le1$,
    \[
        \begin{aligned}
            0\le H\{\underline{\operatorname C}_\tau(P)\}
             & \le D(K_m)\biggl\{\frac{N(K_m)}{D(K_m)}-\underline{\operatorname C}_\tau(P)\biggr\} \\
             & \le\frac{N(K_m)}{D(K_m)}-\underline{\operatorname C}_\tau(P)\to0.
        \end{aligned}
    \]
    Therefore $H\{\underline{\operatorname C}_\tau(P)\}=0$.
    Strict decrease makes this zero unique, so $z^*=\underline{\operatorname C}_\tau(P)$.
\end{proof}

\begingroup
\setlength{\emergencystretch}{3em}
\begin{lemma}[Existence and measurability of optimal positions]\label{lem:optimal-positions}
    For every $z\in[0,1]$, $0\le y<\tau$, and $r\in\mathbb R$, the infimum defining $L_z^{\mathrm{pre}}(y,r)$ in~\eqref{eq:pre-horizon-position-infimum} is attained on $[y,\tau]$.
    The function $L_z(\cdot,r)$ is right continuous at every $t$ with $0\le t<\tau$, and the left limit defining $L_z(\tau,r)$ exists.
    For each fixed $z$, the largest minimizer
    \begin{equation}\label{eq:largest-minimizer}
        t_z^*(y,r)=\max\operatorname*{arg\,min}_{y\le t\le\tau}L_z(t,r)
    \end{equation}
    and the minimum value $L_z^{\mathrm{pre}}(y,r)$ are measurable functions of $(y,r)$.
    The functions $L_z^{\mathrm{pre}}$, $L_z^{\mathrm{post}}$, and $d_z$ are measurable and bounded.
\end{lemma}
\begin{proof}
    To prove attainment, we first show that the mixed term of $L_z$ in~\eqref{eq:position-criterion} is continuous in $t$ for fixed $r$.
    For a partner with $I_{\mathrm{ec}}(O')=0$ and $Y'<\tau$, the earlier member of the pair switches as the candidate time $s$ crosses $Y'$.
    In~\eqref{eq:mixed-pair-contribution}, the integrand equals $\mathbf1\{r>R'\}-z$ for $s<Y'$, zero at $s=Y'$, and $\mathbf1\{R'>r\}-z$ for $Y'<s<\tau$.
    For all other partners, the integrand is constant on $[0,\tau)$.
    Thus, at a given $t\in[0,\tau)$, a discontinuity requires $I_{\mathrm{ec}}(O')=0$ and $Y'=t$.
    Such a partner has $\Delta'=1$ because $t<\tau$.
    Since $Y'=T'$ when $\Delta'=1$, Assumption~\ref{assump:event-time-continuity} gives $P\{Y'=t,\Delta'=1\}=0$.
    Thus $\ell_z^{\mathrm{mix}}(s,r;O')\to\ell_z^{\mathrm{mix}}(t,r;O')$ almost surely as $s\to t$ within $[0,\tau)$.
    Since $\lvert\ell_z^{\mathrm{mix}}(s,r;O')\rvert\le1$, bounded convergence gives
    \[
        \lim_{\substack{s\to t\\s\in[0,\tau)}}\mathbb E_{O'\sim P}
            [\ell_z^{\mathrm{mix}}(s,r;O')]
        =\mathbb E_{O'\sim P}[\ell_z^{\mathrm{mix}}(t,r;O')].
    \]
    The integrand also has a left limit at $\tau$ for every $O'$.
    Bounded convergence therefore gives the left limit of the mixed term at $\tau$, which defines its value there as in Section~\ref{subsec:optimizing-event-time-placements}.
    This left limit is not the value $L_z^{\mathrm{post}}(r)$ of a placement at or after $\tau$: a partner with $I_{\mathrm{ec}}(O')=0$ and $Y'\ge\tau$ contributes $\mathbf1\{r>R'\}-z$ to the former and nothing to the latter.

    The probability term in~\eqref{eq:position-criterion} is lower semicontinuous in $t$ for fixed $r$, so adding it to this continuous mixed term still gives a function that attains its minimum.
    It is nonincreasing and right continuous for $t<\tau$, since the events $\{Y'>s\}$ increase to $\{Y'>t\}$ as $s\downarrow t$.
    At $\tau$ its value is $\lim_{s\uparrow\tau}P\{I_{\mathrm{ec}}(O')=1,Y'>s,R'<r\}=0$, because $I_{\mathrm{ec}}(O')=1$ implies $Y'<\tau$.
    Together with the continuity of the mixed term, this shows that $L_z(\cdot,r)$ is right continuous at every $t<\tau$ and that its left limit $L_z(\tau,r)$ at $\tau$ exists.
    Since the mixed term is continuous, the lower limit of $L_z(s,r)$ as $s\to t$ within $[y,\tau]$ equals the mixed term at $t$ plus the lower limit of the probability term.
    By lower semicontinuity, the latter is at least the probability term at $t$, so for every $t\in[y,\tau]$,
    \[
        L_z(t,r)\le\liminf_{\substack{s\to t\\s\in[y,\tau]}}L_z(s,r).
    \]
    On the compact interval $[y,\tau]$, a lower semicontinuous function attains its minimum.
    The minimizer set is the set where $L_z(\cdot,r)$ is at most this minimum, so it is closed by lower semicontinuity and hence compact; its largest element therefore exists.

    The minimum is measurable because it can be computed from countably many times.
    For every fixed $t<\tau$, $L_z(t,\cdot)$ is measurable by Fubini's theorem, because the integrands in~\eqref{eq:position-criterion} are jointly measurable in $(r,O')$.
    The function $L_z(\tau,\cdot)$ is then measurable as the pointwise limit of $L_z(s_n,\cdot)$ along any sequence $s_n\uparrow\tau$.
    For $y\le t<\tau$, take rational times $q_n\in(t,\tau)$ with $q_n\downarrow t$.
    The right continuity shown in the preceding paragraph gives $L_z(q_n,r)\to L_z(t,r)$, so
    \[
        L_z^{\mathrm{pre}}(y,r)
        =\min\left[L_z(\tau,r),\inf_{\substack{q\in\mathbb Q\\y\le q<\tau}}L_z(q,r)\right].
    \]
    For each $q\in\mathbb Q\cap[0,\tau)$, the map taking $(y,r)$ to $L_z(q,r)$ if $y\le q$ and to $+\infty$ otherwise is measurable.
    The countable infimum of these maps and its minimum with $L_z(\tau,r)$ are therefore measurable.

    \Needspace{5\baselineskip}
    The largest minimizer is measurable because its upper level sets are determined by the minimum values.
    For each $a\in[0,\tau]$, both the original and restricted minima are attained, giving
    \[
        \{(y,r):t_z^*(y,r)\ge a\}
        =\biggl\{(y,r):
        \min_{\max\{y,a\}\le t\le\tau}L_z(t,r)=L_z^{\mathrm{pre}}(y,r)\biggr\}.
    \]
    The restricted minimum is measurable by the same rational approximation, with $y$ replaced by $\max\{y,a\}$; when $a=\tau$, it equals $L_z(\tau,r)$.
    Thus the upper level sets of $t_z^*$ are measurable.
    Since $t_z^*$ takes values in $[0,\tau]$, these sets determine its measurability.

    Lemma~\ref{lem:quantile-selection} uses the conditional distribution of $d_z(Y,R)$, so we finally show that the moving difference and its two components are measurable and bounded.
    The function $L_z^{\mathrm{post}}$ is measurable by Fubini's theorem as for $L_z(t,\cdot)$ above, and $L_z^{\mathrm{pre}}$ was shown to be measurable; hence $d_z$ is measurable by~\eqref{eq:moving-difference}.
    Because $I_{\mathrm{ec}}(o)=1$ implies $y<\tau$, products such as $I_{\mathrm{ec}}(O)L_z^{\mathrm{pre}}(Y,R)$ and $I_{\mathrm{ec}}(O)d_z(Y,R)$ are set to zero when $I_{\mathrm{ec}}(O)=0$, and they are measurable functions of $O$.
    For the bounds, the mixed term and $L_z^{\mathrm{post}}(r)$ in Section~\ref{subsec:optimizing-event-time-placements} are expectations under $O'\sim P$ of quantities in $[-1,1]$, while the probability term lies in $[0,1]$.
    This gives $-1\le L_z(t,r)\le2$ on $[y,\tau]$, including the one-sided limit values at $y$ and $\tau$.
    Minimizing over this interval and using~\eqref{eq:moving-difference} gives
    \[
        -1\le L_z^{\mathrm{pre}}(y,r)\le2,\qquad
        -1\le L_z^{\mathrm{post}}(r)\le1,\qquad
        -3\le d_z(y,r)\le2.\qedhere
    \]
\end{proof}

\Needspace{8\baselineskip}
\begin{lemma}[Quantile selection of the after-horizon group]\label{lem:quantile-selection}
    Suppose $p_{\mathrm{ec}}>0$, fix $z\in[0,1]$ and $p_{\mathrm{pre}}\in[0,1]$, and let $d_z$ be the moving difference of Lemma~\ref{lem:optimal-positions}.
    Consider any full-data distribution $Q$ that generates $P$.
    If the mean of the placement probability $Q(T\ge\tau\mid O)$ among early-censored individuals is $1-p_{\mathrm{pre}}$, that is,
    $\mathbb E[I_{\mathrm{ec}}(O)Q(T\ge\tau\mid O)]=p_{\mathrm{ec}}(1-p_{\mathrm{pre}})$, then
    \begin{equation}\label{eq:weighted-quantile-lower-bound}
        \mathbb E[I_{\mathrm{ec}}(O)Q(T\ge\tau\mid O)d_z(Y,R)]
        \ge p_{\mathrm{ec}}\int_0^{1-p_{\mathrm{pre}}}
        (F_z)^{-1}(u)\,du.
    \end{equation}
    There is a measurable set $S^*$ of early-censored observations with probability $p_{\mathrm{ec}}(1-p_{\mathrm{pre}})$ such that $\mathbb E[I_{\mathrm{ec}}(O)\mathbf1\{O\in S^*\}d_z(Y,R)]$ equals the right-hand side of~\eqref{eq:weighted-quantile-lower-bound}.
    The set $S^*$ selects the smallest moving differences and, among equal differences, the highest scores; it plays the role of the set $S$ in Section~\ref{subsec:optimizing-event-time-placements}.
\end{lemma}
\begin{proof}
    We first express expectations of functions of the moving difference over the early-censored group through quantiles.
    By Lemma~\ref{lem:optimal-positions}, $d_z$ is bounded and measurable.
    The generalized inverse of the distribution of $d_z(Y,R)$ conditional on $I_{\mathrm{ec}}(O)=1$ transforms a uniform variable on $(0,1)$ into that distribution, so for any Borel measurable function $g$ bounded on the range of the moving difference,
    \begin{equation}\label{eq:quantile-expectation}
        \mathbb E[I_{\mathrm{ec}}(O)g\{d_z(Y,R)\}]
        =p_{\mathrm{ec}}\int_0^1 g\{(F_z)^{-1}(u)\}\,du.
    \end{equation}

    This quantile representation first settles the endpoint fractions.
    If $p_{\mathrm{pre}}=1$ or $0$, the placement probability is respectively zero or one almost surely within the early-censored group; both the bound and its attainment follow immediately.
    Use the empty set when $p_{\mathrm{pre}}=1$ and the entire early-censored group when $p_{\mathrm{pre}}=0$.

    For the remaining fractions $0<p_{\mathrm{pre}}<1$, rewrite the quantile integral using a cutoff and the positive part $\{x\}_+=\max\{x,0\}$.
    For the fixed $z$ and $p_{\mathrm{pre}}$, let
    $d^{\mathrm{cut}}=(F_z)^{-1}(1-p_{\mathrm{pre}})$.
    Since the quantile function is nondecreasing, the positive part of the difference from the cutoff is
    \[
        \bigl\{d^{\mathrm{cut}}-(F_z)^{-1}(u)\bigr\}_+
        =
        \begin{cases}
            d^{\mathrm{cut}}-(F_z)^{-1}(u), & 0<u\le 1-p_{\mathrm{pre}}, \\
            0,                              & 1-p_{\mathrm{pre}}<u<1.
        \end{cases}
    \]
    Thus the integral of the difference over the lower interval equals the integral of its positive part over $(0,1)$.
    Using the quantile representation in~\eqref{eq:quantile-expectation} with $g(x)=\{d^{\mathrm{cut}}-x\}_+$ gives
    \begin{equation}\label{eq:lower-quantile-positive-part}
        \begin{aligned}
             & p_{\mathrm{ec}}\int_0^{1-p_{\mathrm{pre}}}(F_z)^{-1}(u)\,du \\
             & =p_{\mathrm{ec}}(1-p_{\mathrm{pre}})d^{\mathrm{cut}}
            -p_{\mathrm{ec}}\int_0^{1-p_{\mathrm{pre}}}
            \bigl[d^{\mathrm{cut}}-(F_z)^{-1}(u)\bigr]\,du                 \\
             & =p_{\mathrm{ec}}(1-p_{\mathrm{pre}})d^{\mathrm{cut}}
            -p_{\mathrm{ec}}\int_0^1
            \bigl\{d^{\mathrm{cut}}-(F_z)^{-1}(u)\bigr\}_+\,du             \\
             & =p_{\mathrm{ec}}(1-p_{\mathrm{pre}})d^{\mathrm{cut}}
            -p_{\mathrm{ec}}\mathbb E\!\left[
                \{d^{\mathrm{cut}}-d_z(Y,R)\}_+
            \mid I_{\mathrm{ec}}(O)=1\right]                               \\
             & =p_{\mathrm{ec}}(1-p_{\mathrm{pre}})d^{\mathrm{cut}}
            -\mathbb E\!\left[I_{\mathrm{ec}}(O)
                \{d^{\mathrm{cut}}-d_z(Y,R)\}_+\right],
        \end{aligned}
    \end{equation}
    where the passage from the quantile integral to the conditional expectation follows from
    \[
        \begin{aligned}
            \int_0^1 \mathbf 1\!\left\{(F_z)^{-1}(u)\le x\right\}\,du
             & =\int_0^1 \mathbf 1\{u\le F_z(x)\}\,du \\
             & =F_z(x)
            =\mathbb P\!\left\{d_z(Y,R)\le x\mid I_{\mathrm{ec}}(O)=1\right\}.
        \end{aligned}
    \]
    The last equality in~\eqref{eq:lower-quantile-positive-part} uses $p_{\mathrm{ec}}=\mathbb P\{I_{\mathrm{ec}}(O)=1\}$.

    To prove~\eqref{eq:weighted-quantile-lower-bound}, we first bound the weighted contribution of each early-censored observation.
    Subtracting $d^{\mathrm{cut}}$ from each moving difference changes the weighted expectation by a fixed amount, because the mean placement probability is fixed.
    We therefore bound the product of $d_z(Y,R)-d^{\mathrm{cut}}$ and the probability $Q(T\ge\tau\mid O)$.

    When $d_z(Y,R)<d^{\mathrm{cut}}$, multiplying $Q(T\ge\tau\mid O)\le1$ by the negative difference gives
    \[
        \begin{aligned}
            Q(T\ge\tau\mid O)\{d_z(Y,R)-d^{\mathrm{cut}}\}
             & \ge 1\cdot\{d_z(Y,R)-d^{\mathrm{cut}}\} \\
             & =-\{d^{\mathrm{cut}}-d_z(Y,R)\}         \\
             & =-\{d^{\mathrm{cut}}-d_z(Y,R)\}_+.
        \end{aligned}
    \]
    When $d_z(Y,R)\ge d^{\mathrm{cut}}$, multiplying $Q(T\ge\tau\mid O)\ge0$ by the nonnegative difference gives
    \[
        \begin{aligned}
            Q(T\ge\tau\mid O)\{d_z(Y,R)-d^{\mathrm{cut}}\}
             & \ge 0\cdot\{d_z(Y,R)-d^{\mathrm{cut}}\} \\
             & =0                                      \\
             & =-\{d^{\mathrm{cut}}-d_z(Y,R)\}_+.
        \end{aligned}
    \]

    After multiplying the pointwise inequality by $I_{\mathrm{ec}}(O)$ and taking expectations, the mean condition and~\eqref{eq:lower-quantile-positive-part} give
    \[
        \begin{aligned}
             & \mathbb E[I_{\mathrm{ec}}(O)Q(T\ge\tau\mid O)d_z(Y,R)]             \\
             & =d^{\mathrm{cut}}\mathbb E[I_{\mathrm{ec}}(O)Q(T\ge\tau\mid O)]    \\
             & \quad+\mathbb E\!\left[I_{\mathrm{ec}}(O)Q(T\ge\tau\mid O)
            \{d_z(Y,R)-d^{\mathrm{cut}}\}\right]                                  \\
             & \ge d^{\mathrm{cut}}\mathbb E[I_{\mathrm{ec}}(O)Q(T\ge\tau\mid O)]
            -\mathbb E\!\left[I_{\mathrm{ec}}(O)
            \{d^{\mathrm{cut}}-d_z(Y,R)\}_+\right]                                \\
             & =p_{\mathrm{ec}}(1-p_{\mathrm{pre}})d^{\mathrm{cut}}
            -\mathbb E\!\left[I_{\mathrm{ec}}(O)
            \{d^{\mathrm{cut}}-d_z(Y,R)\}_+\right]                                \\
             & =p_{\mathrm{ec}}\int_0^{1-p_{\mathrm{pre}}}(F_z)^{-1}(u)\,du.
        \end{aligned}
    \]
    This proves~\eqref{eq:weighted-quantile-lower-bound}.
    Thus, for fixed $p_{\mathrm{pre}}$, the same quantile lower bound
    holds even when placement at or after $\tau$ is probabilistic.

    We now show that there is a measurable set $S^*$ of early-censored
    observations whose event times we place at or after $\tau$, such that
    $P(O\in S^*)=p_{\mathrm{ec}}(1-p_{\mathrm{pre}})$ and
    $\mathbb E_P[I_{\mathrm{ec}}(O)\mathbf 1\{O\in S^*\}d_z(Y,R)]$ equals
    the right-hand side of~\eqref{eq:weighted-quantile-lower-bound}.
    Consider any set $S$ of early-censored observations satisfying
    $P(O\in S)=p_{\mathrm{ec}}(1-p_{\mathrm{pre}})$.
    To identify which sets $S$ give equality, we check when the weighted
    expectation of the moving difference minus the quantile integral is zero.
    Since $S$ contains only early-censored observations,
    $I_{\mathrm{ec}}(O)\mathbf 1\{O\in S\}=\mathbf 1\{O\in S\}$.
    Thus $\mathbb E_P[I_{\mathrm{ec}}(O)\mathbf 1\{O\in S\}]=P(O\in S)$,
    where $\mathbb E_P$ denotes expectation under the observed-data law $P$.
    Using the last equality in~\eqref{eq:lower-quantile-positive-part}
    to rewrite the quantile integral, we subtract it from the selected
    expectation.
    The difference is
    \[
        \begin{aligned}
             & \mathbb E_P[I_{\mathrm{ec}}(O)\mathbf 1\{O\in S\}d_z(Y,R)]
            -p_{\mathrm{ec}}\int_0^{1-p_{\mathrm{pre}}}(F_z)^{-1}(u)\,du        \\
             & \quad=\Bigl[d^{\mathrm{cut}}P(O\in S)
            +\mathbb E_P\!\left[I_{\mathrm{ec}}(O)\mathbf 1\{O\in S\}
            \{d_z(Y,R)-d^{\mathrm{cut}}\}\right]\Bigr]                          \\
             & \qquad-\Bigl[p_{\mathrm{ec}}(1-p_{\mathrm{pre}})d^{\mathrm{cut}}
            -\mathbb E_P\!\left[I_{\mathrm{ec}}(O)
            (d^{\mathrm{cut}}-d_z(Y,R))_+\right]\Bigr]                          \\
             & \quad=\mathbb E_P\!\left[I_{\mathrm{ec}}(O)
            \bigl\{\mathbf 1\{O\in S\}(d_z(Y,R)-d^{\mathrm{cut}})
            +(d^{\mathrm{cut}}-d_z(Y,R))_+\bigr\}\right]                        \\
             & \quad=\mathbb E_P\!\Bigl[I_{\mathrm{ec}}(O)
            \bigl\{\mathbf 1\{O\notin S\}(d^{\mathrm{cut}}-d_z(Y,R))_+        +\mathbf 1\{O\in S\}(d_z(Y,R)-d^{\mathrm{cut}})_+\bigr\}\Bigr].
        \end{aligned}
    \]
    For the last equality, let $x=d_z(Y,R)-d^{\mathrm{cut}}$ and
    $w=\mathbf 1\{O\in S\}$. Using $x=x_+-(-x)_+$ gives
    \[
        \begin{aligned}
            wx+(-x)_+ & = w\{x_+-(-x)_+\}+(-x)_+ \\
                      & = (1-w)(-x)_+ + wx_+.
        \end{aligned}
    \]
    Here $1-w=\mathbf 1\{O\notin S\}$. The term with $1-w$ is positive
    when an observation below the cutoff is left out. The term with $w$
    is positive when an observation above the cutoff is included.
    To make the difference zero, we put every early-censored observation
    with $d_z(Y,R)<d^{\mathrm{cut}}$ in $S^*$.
    We leave every early-censored observation with
    $d_z(Y,R)>d^{\mathrm{cut}}$ out of $S^*$.
    For an early-censored observation with $d_z(Y,R)=d^{\mathrm{cut}}$,
    its contribution to the difference is zero whether or not it is
    included in $S^*$. To reach $P(O\in S^*)=p_{\mathrm{ec}}(1-p_{\mathrm{pre}})$
    after including all early-censored observations with
    $d_z(Y,R)<d^{\mathrm{cut}}$, we must include early-censored observations
    with $d_z(Y,R)=d^{\mathrm{cut}}$ whose total probability is
    \begin{equation}\label{eq:remaining-selection-probability}
        p_{\mathrm{ec}}(1-p_{\mathrm{pre}})
        -P\{I_{\mathrm{ec}}(O)=1,\ d_z(Y,R)<d^{\mathrm{cut}}\}.
    \end{equation}

    To complete $S^*$, we first check that the remaining probability
    in~\eqref{eq:remaining-selection-probability} is between zero and
    the total probability of the early-censored observations with
    $d_z(Y,R)=d^{\mathrm{cut}}$.
    Equivalently, the target $p_{\mathrm{ec}}(1-p_{\mathrm{pre}})$ must
    lie between the probability of selecting all early-censored
    observations with $d_z(Y,R)<d^{\mathrm{cut}}$ and the probability
    of selecting all early-censored observations with
    $d_z(Y,R)\le d^{\mathrm{cut}}$.
    By the definition of the generalized inverse
    $d^{\mathrm{cut}}=(F_z)^{-1}(1-p_{\mathrm{pre}})$, the fraction of
    the early-censored group strictly below the cutoff is at most
    $1-p_{\mathrm{pre}}$, and the fraction at or below the cutoff is
    at least $1-p_{\mathrm{pre}}$. Multiplying by $p_{\mathrm{ec}}$ gives
    \begin{equation}\label{eq:selection-probability-bracket}
        \begin{aligned}
            P\{I_{\mathrm{ec}}=1,d_z<d^{\mathrm{cut}}\}
             & \le p_{\mathrm{ec}}(1-p_{\mathrm{pre}})             \\
             & \le P\{I_{\mathrm{ec}}=1,d_z\le d^{\mathrm{cut}}\}.
        \end{aligned}
    \end{equation}
    Subtracting $P\{I_{\mathrm{ec}}(O)=1,\ d_z(Y,R)<d^{\mathrm{cut}}\}$
    from all three expressions in~\eqref{eq:selection-probability-bracket}
    gives the following bounds on the remaining probability
    in~\eqref{eq:remaining-selection-probability}
    \[
        0
        \le p_{\mathrm{ec}}(1-p_{\mathrm{pre}})
        -P\{I_{\mathrm{ec}}(O)=1,\ d_z(Y,R)<d^{\mathrm{cut}}\}
        \le P\{I_{\mathrm{ec}}(O)=1,\ d_z(Y,R)=d^{\mathrm{cut}}\}.
    \]

    It remains to choose which early-censored observations with
    $d_z(Y,R)=d^{\mathrm{cut}}$ to include in $S^*$. The observations
    we include must have total probability equal to the quantity
    in~\eqref{eq:remaining-selection-probability}.
    A score threshold lets us adjust the probability of the subset
    we include. For a given threshold $r_0$, we include observations
    in this group with $R>r_0$, giving the selected probability
    \[
        P\{I_{\mathrm{ec}}(O)=1,\ d_z(Y,R)=d^{\mathrm{cut}},\ R>r_0\}.
    \]
    This probability is continuous in $r_0$ because $P(R=r_0)=0$
    for every $r_0\in\mathbb R$ by Assumption~\ref{assump:score-continuity}.
    Since $R$ is real-valued, $\mathbf 1\{R>r_0\}$ tends to $1$ as
    $r_0\to-\infty$ and to $0$ as $r_0\to\infty$. Applying the bounded
    convergence theorem to the indicator of
    $\{I_{\mathrm{ec}}(O)=1,\ d_z(Y,R)=d^{\mathrm{cut}},\ R>r_0\}$ gives
    \[
        \begin{aligned}
            \lim_{r_0\to-\infty}
            P\{I_{\mathrm{ec}}(O)=1,\ d_z(Y,R)=d^{\mathrm{cut}},\ R>r_0\}
             & =P\{I_{\mathrm{ec}}(O)=1,\ d_z(Y,R)=d^{\mathrm{cut}}\}, \\
            \lim_{r_0\to\infty}
            P\{I_{\mathrm{ec}}(O)=1,\ d_z(Y,R)=d^{\mathrm{cut}},\ R>r_0\}
             & =0.
        \end{aligned}
    \]
    Since the probability in~\eqref{eq:remaining-selection-probability}
    lies between these limits, there is a threshold
    $r^{\mathrm{cut}}\in[-\infty,\infty]$ that gives exactly that
    probability.
    Define
    \begin{equation}\label{eq:selected-set}
        \begin{aligned}
            S^*
            ={} & \{I_{\mathrm{ec}}=1,d_z<d^{\mathrm{cut}}\}    \\
                & \cup\{I_{\mathrm{ec}}=1,d_z=d^{\mathrm{cut}},
            R>r^{\mathrm{cut}}\}.
        \end{aligned}
    \end{equation}

    The set just constructed is measurable, has the required probability, and has weight one below the cutoff and zero above it.
    These weights attain the pointwise bound; on the boundary, $d_z-d^{\mathrm{cut}}=0$, so equality holds whether or not an observation is selected.
    This proves
    \begin{equation}\label{eq:selected-quantile-attainment}
        \mathbb E[I_{\mathrm{ec}}(O)\mathbf1\{O\in S^*\}
                d_z(Y,R)]
        =p_{\mathrm{ec}}\int_0^{1-p_{\mathrm{pre}}}(F_z)^{-1}(u)\,du.
    \end{equation}
\end{proof}

\begin{lemma}[A lower bound for every admissible completion]\label{lem:completion-bound}
      Suppose $p_{\mathrm{ec}}>0$ and fix $z\in[0,1]$.
      For $K\in\mathcal K_0(P)$, let
      \[
            p_{\mathrm{pre}}(K)=\frac1{p_{\mathrm{ec}}}\int I_{\mathrm{ec}}(o)K_o([0,\tau))\,P(do)
      \]
      be the fraction of early-censored individuals whose events $K$ places before $\tau$.
      Then
      \begin{equation}\label{eq:fraction-completion-bound}
            \begin{aligned}
                  N(K)-zD(K)\ge{} & \mathbb E_{P\otimes P}[\ell_z^{\mathrm{FF}}(O,O')]
                  +\mathbb E_P[I_{\mathrm{ec}}(O)L_z^{\mathrm{pre}}(Y,R)]                               \\
                                  & +p_{\mathrm{ec}}\int_0^{1-p_{\mathrm{pre}}(K)}(F_z)^{-1}(u)\,du     \\
                                  & -zp_{\mathrm{ec}}^2\{p_{\mathrm{pre}}(K)-p_{\mathrm{pre}}(K)^2/2\}.
            \end{aligned}
      \end{equation}
      Hence the right-hand side of~\eqref{eq:separation} is a lower bound for $H(z)$.
\end{lemma}
\begin{proof}
      Fix $K\in\mathcal K_0(P)$.
      To bound $N(K)-zD(K)$ below by an expression that depends on $K$ only through $p_{\mathrm{pre}}(K)$, we first decompose it into the three pair contributions of~\eqref{eq:pair-type-decomposition}: fixed--fixed, mixed, and early-censored--early-censored pairs.
      Draw $(O,T)$ and $(O',T')$ independently from $P(do)K_o(dt)$, as in~\eqref{eq:numerator-completion} and~\eqref{eq:denominator-completion}, and split their pair criterion according to the values of the two early-censoring indicators.
      For a fixed individual, replacing the event time by the observed time does not change $A_\tau$ in either order, so the fixed--fixed contribution is $\mathbb E_{P\otimes P}[\ell_z^{\mathrm{FF}}(O,O')]$.
      For a mixed pair, exchangeability lets us take the early-censored individual first.
      Adding the two orders and conditioning on $(O,T)$ gives the mixed contribution
      \[
            \mathbb E_{P(do)K_o(dt)}\bigl[I_{\mathrm{ec}}(O)\,
            \mathbb E_{O'\sim P}[\{1-I_{\mathrm{ec}}(O')\}\ell_z^{\mathrm{mix}}(T,R;O')]\bigr].
      \]
      For $T\ge\tau$, the inner expectation equals $L_z^{\mathrm{post}}(R)$ by the second case of~\eqref{eq:mixed-pair-contribution}.

      Of the two contributions of early-censored pairs, we first compute the denominator contribution, which depends on $K$ only through $p_{\mathrm{pre}}(K)$.
      By the definition of $\mathcal K_0(P)$, two independent event times coincide with probability zero.
      Hence, for an early-censored pair, $A_\tau$ equals one in exactly one of the two orders unless both times are at least $\tau$, in which case it equals zero in both orders.
      Both individuals are early-censored with probability $p_{\mathrm{ec}}^2$, and both are early-censored with events at or after $\tau$ with probability $\{p_{\mathrm{ec}}(1-p_{\mathrm{pre}}(K))\}^2$.
      By exchangeability, each order carries half of the difference between these two probabilities:
      \[
            \mathbb E[I_{\mathrm{ec}}(O)I_{\mathrm{ec}}(O')A_\tau(T,T')]
            =\frac12\bigl[p_{\mathrm{ec}}^2-\{p_{\mathrm{ec}}(1-p_{\mathrm{pre}}(K))\}^2\bigr]
            =p_{\mathrm{ec}}^2\{p_{\mathrm{pre}}(K)-p_{\mathrm{pre}}(K)^2/2\}.
      \]
      Multiplied by $-z$, this gives the last term of~\eqref{eq:fraction-completion-bound}.

      With the denominator contribution expressed through $p_{\mathrm{pre}}(K)$, we turn to~\ref{item:numerator-bound} and bound the numerator contribution of early-censored pairs below by an average over the first individual, as in~\eqref{eq:early-censored-numerator-bound}.
      If $I_{\mathrm{ec}}(O')=1$, then $T'>Y'$ almost surely by~\eqref{eq:compatible-event-times}.
      Thus, when $T<\tau$, $Y'>T$, and $R'<R$, we have $T'>Y'>T$, so $A_\tau(T,T')\mathbf1\{R>R'\}=1$.
      Conditioning on $(O,T)$ therefore bounds this numerator contribution below by
      \[
            \mathbb E_{P(do)K_o(dt)}\!\left[I_{\mathrm{ec}}(O)\mathbf1\{T<\tau\}
                  P\{I_{\mathrm{ec}}(O')=1,Y'>T,R'<R\}\right],
      \]
      where the inner probability is taken over the independent partner $O'\sim P$ with $T$ and $R$ held fixed.

      To complete~\ref{item:numerator-bound}, we add this numerator bound to the mixed contribution, which gives a sum of individual contributions.
      For $T<\tau$, the sum of the two integrands is $L_z(T,R)$ by~\eqref{eq:position-criterion}.
      For $T\ge\tau$, the numerator bound vanishes, and the sum is $L_z^{\mathrm{post}}(R)$.
      Together with the fixed--fixed and denominator terms, this gives the bound~\eqref{eq:objective-lower-bound} with $K$ in place of $Q$, with its second and third terms combined as in~\eqref{eq:individual-contributions}.

      We now apply~\ref{item:choose-event-time} to each early-censored individual.
      For $Y<T<\tau$, $L_z(T,R)\ge L_z^{\mathrm{pre}}(Y,R)$ by~\eqref{eq:pre-horizon-position-infimum}.
      For $T\ge\tau$, $L_z^{\mathrm{post}}(R)=L_z^{\mathrm{pre}}(Y,R)+d_z(Y,R)$ by~\eqref{eq:moving-difference}.
      Hence the individual contribution is at least $L_z^{\mathrm{pre}}(Y,R)+\mathbf1\{T\ge\tau\}d_z(Y,R)$.
      Since $T$ is drawn from $K_O$ given $O$, conditioning on $O$ replaces $\mathbf1\{T\ge\tau\}$ by $K_O([\tau,\infty))$.
      Consequently
      \begin{equation}\label{eq:combined-completion-bound}
            \begin{aligned}
                  N(K)-zD(K)\ge{} & \mathbb E_{P\otimes P}[\ell_z^{\mathrm{FF}}(O,O')]
                  +\mathbb E_P[I_{\mathrm{ec}}(O)L_z^{\mathrm{pre}}(Y,R)]                               \\
                                  & +\mathbb E_P[I_{\mathrm{ec}}(O)K_O([\tau,\infty))d_z(Y,R)]          \\
                                  & -zp_{\mathrm{ec}}^2\{p_{\mathrm{pre}}(K)-p_{\mathrm{pre}}(K)^2/2\}.
            \end{aligned}
      \end{equation}

      For~\ref{item:select-post-horizon-group}, we bound the remaining weighted expectation of the moving differences in~\eqref{eq:combined-completion-bound} from below by a quantile integral, after checking the weight condition of Lemma~\ref{lem:quantile-selection}.
      For the full-data distribution $Q$ constructed from $K$ in Proposition~\ref{prop:completion}, $Q(T\ge\tau\mid O)=K_O([\tau,\infty))$ almost surely.
      Since each $K_o$ is a probability measure on $[0,\infty)$, $K_o([\tau,\infty))=1-K_o([0,\tau))$.
      Integrating this identity over early-censored observations, and using $\int I_{\mathrm{ec}}(o)\,P(do)=p_{\mathrm{ec}}$ and the definition of $p_{\mathrm{pre}}(K)$, gives
      \[
            \mathbb E_P[I_{\mathrm{ec}}(O)K_O([\tau,\infty))]
            =p_{\mathrm{ec}}-\int I_{\mathrm{ec}}(o)K_o([0,\tau))\,P(do)
            =p_{\mathrm{ec}}\{1-p_{\mathrm{pre}}(K)\},
      \]
      which is the weight condition of Lemma~\ref{lem:quantile-selection} with $p_{\mathrm{pre}}=p_{\mathrm{pre}}(K)$.
      That lemma bounds the third term of~\eqref{eq:combined-completion-bound} below by the quantile integral in~\eqref{eq:fraction-completion-bound}, which proves~\eqref{eq:fraction-completion-bound}.

      It remains to prove the last assertion, which corresponds to~\ref{item:fraction-minimization}.
      The right-hand side of~\eqref{eq:fraction-completion-bound} depends on $K$ only through $p_{\mathrm{pre}}(K)\in[0,1]$.
      Since $d_z$ is bounded by Lemma~\ref{lem:optimal-positions}, the quantile integral is continuous in its upper limit, and the last term is a polynomial in the fraction.
      Hence the fraction-dependent terms attain their minimum over $[0,1]$, and this minimum is at most their value at $p_{\mathrm{pre}}(K)$.
      The right-hand side of~\eqref{eq:separation} is therefore a lower bound for $N(K)-zD(K)$ for every $K\in\mathcal K_0(P)$.
      Taking the infimum over $K\in\mathcal K_0(P)$ and using~\eqref{eq:completion-root-equivalence} shows that it is a lower bound for $H(z)$.
\end{proof}

Lemma~\ref{lem:completion-bound} shows that $H(z)$ is at least the right-hand side of~\eqref{eq:separation}.
Lemma~\ref{lem:approximating-completions} proves the reverse inequality by constructing admissible completions that approach this bound.
The next lemma prepares that construction by ordering the minimizing positions of~\ref{item:choose-event-time} and the selection of~\ref{item:select-post-horizon-group} by score.

\begin{lemma}[Score ordering of optimal placements]\label{lem:score-ordering}
      Suppose $p_{\mathrm{ec}}>0$, fix $z\in[0,1]$ and $p_{\mathrm{pre}}\in[0,1]$, and let $S^*$ be the set of Lemma~\ref{lem:quantile-selection}, given by~\eqref{eq:selected-set} when $0<p_{\mathrm{pre}}<1$.
      For scores $r>r'$ and $0\le t<t'\le\tau$,
      \begin{equation}\label{eq:position-score-order}
            L_z(t',r)-L_z(t,r)\le L_z(t',r')-L_z(t,r').
      \end{equation}
      For the same scores and every $0\le t\le\tau$,
      \begin{equation}\label{eq:after-tau-score-order}
            L_z^{\mathrm{post}}(r)-L_z(t,r)\le L_z^{\mathrm{post}}(r')-L_z(t,r').
      \end{equation}

      Inequalities~\eqref{eq:position-score-order} and~\eqref{eq:after-tau-score-order} imply an ordering of both minimizing positions and selection.
      Let $o=(y,0,x)$ and $o'=(y',0,x')$ be early-censored observations with scores $r=\widehat r(x)$ and $r'=\widehat r(x')$, and let $t_z^*$ be the largest minimizer in~\eqref{eq:largest-minimizer}.
      If $r>r'$ and $y'\le t_z^*(y,r)$, then
      \begin{equation}\label{eq:compatible-placement-order}
            o\notin S^*
            \quad\Longrightarrow\quad
            o'\notin S^*,\qquad
            t_z^*(y',r')\le t_z^*(y,r).
      \end{equation}
\end{lemma}
\begin{proof}
      We prove the two score inequalities in turn, each by showing that the difference of $L_z$ values it compares is nonincreasing in the score.
      Throughout, expectations and probabilities are taken over the partner $O'\sim P$, with the candidate times and the score held fixed.
      We begin with~\eqref{eq:position-score-order} for $0\le t<t'<\tau$.
      The criterion~\eqref{eq:position-criterion} is the sum of an expectation over fixed partners and a probability over early-censored partners,
      \[
            \mathbb E_{O'\sim P}[\{1-I_{\mathrm{ec}}(O')\}\ell_z^{\mathrm{mix}}(t,r;O')]
            \quad\text{and}\quad
            P\{I_{\mathrm{ec}}(O')=1,Y'>t,R'<r\}.
      \]
      When the event moves from $t$ to $t'$, only two groups of partners change their contributions:
      \begin{itemize}
            \item fixed partners with $t<Y'<t'$, in the expectation: by~\eqref{eq:mixed-pair-contribution}, such a pair contributes $\mathbf1\{r>R'\}-z$ before the move and $\mathbf1\{R'>r\}-z$ after it, so $-z$ cancels;
            \item early-censored partners with $t<Y'\le t'$, in the probability: the event $Y'>t$ becomes $Y'>t'$, so these partners are no longer counted.
      \end{itemize}
      For a fixed partner, $Y'=t$ or $Y'=t'$ below $\tau$ requires an observed event, so it has probability zero by Assumption~\ref{assump:event-time-continuity}.
      Hence
      \[
            \begin{aligned}
                  L_z(t',r)-L_z(t,r)
                   & =\mathbb E_{O'\sim P}\!\left[\{1-I_{\mathrm{ec}}(O')\}
                  \{\ell_z^{\mathrm{mix}}(t',r;O')-\ell_z^{\mathrm{mix}}(t,r;O')\}\right]      \\
                   & \quad-P\{I_{\mathrm{ec}}(O')=1,t<Y'\le t',R'<r\}                          \\
                   & =\mathbb E_{O'\sim P}\!\left[\{1-I_{\mathrm{ec}}(O')\}\mathbf1\{t<Y'<t'\}
                  (\mathbf1\{R'>r\}-\mathbf1\{r>R'\})\right]                                   \\
                   & \quad-P\{I_{\mathrm{ec}}(O')=1,t<Y'\le t',R'<r\}.
            \end{aligned}
      \]
      For each value of $R'$, the factor $\mathbf1\{R'>r\}-\mathbf1\{r>R'\}$ is nonincreasing in $r$, and the event $\{R'<r\}$ grows with $r$.
      Thus $L_z(t',r)-L_z(t,r)$ is nonincreasing in $r$, and evaluating it at $r>r'$ proves~\eqref{eq:position-score-order} for $t'<\tau$.

      We next prove~\eqref{eq:after-tau-score-order} for $0\le t<\tau$ by the same calculation, now comparing placement at $t$ with placement at or after $\tau$.
      By the definition of $L_z^{\mathrm{post}}$ in Section~\ref{subsec:optimizing-event-time-placements}, placement at or after $\tau$ counts only fixed partners with $Y'<\tau$, as in the second case of~\eqref{eq:mixed-pair-contribution}, and no early-censored partners.
      Compared with placement at $t$, the partners fall into four groups:
      \begin{itemize}
            \item fixed partners with $Y'<t$ contribute $\mathbf1\{R'>r\}-z$ in both placements, so they cancel;
            \item fixed partners with $t<Y'<\tau$ change from $\mathbf1\{r>R'\}-z$ to $\mathbf1\{R'>r\}-z$, as in the previous paragraph;
            \item fixed partners with $Y'\ge\tau$ contribute $\mathbf1\{r>R'\}-z$ at $t$ and nothing at or after $\tau$;
            \item early-censored partners with $Y'>t$, counted at $t$ by the probability $P\{I_{\mathrm{ec}}(O')=1,Y'>t,R'<r\}$, are no longer counted.
      \end{itemize}
      As before, a fixed partner with $Y'=t$ has probability zero.
      Hence
      \[
            \begin{aligned}
                  L_z^{\mathrm{post}}(r)-L_z(t,r)
                   & =L_z^{\mathrm{post}}(r)-\mathbb E_{O'\sim P}[\{1-I_{\mathrm{ec}}(O')\}\ell_z^{\mathrm{mix}}(t,r;O')] \\
                   & \quad-P\{I_{\mathrm{ec}}(O')=1,Y'>t,R'<r\}                                                           \\
                   & =\mathbb E_{O'\sim P}\!\left[\{1-I_{\mathrm{ec}}(O')\}\mathbf1\{t<Y'<\tau\}
                  (\mathbf1\{R'>r\}-\mathbf1\{r>R'\})\right]                                                              \\
                   & \quad+\mathbb E_{O'\sim P}\!\left[\{1-I_{\mathrm{ec}}(O')\}\mathbf1\{Y'\ge\tau\}
                  (z-\mathbf1\{r>R'\})\right]                                                                             \\
                   & \quad-P\{I_{\mathrm{ec}}(O')=1,Y'>t,R'<r\}.
            \end{aligned}
      \]
      Each term on the right is nonincreasing in $r$, since $\mathbf1\{r>R'\}$ is nondecreasing in $r$ and the event $\{R'<r\}$ grows with $r$.
      Thus $L_z^{\mathrm{post}}(r)-L_z(t,r)$ is nonincreasing in $r$, and evaluating it at $r>r'$ proves~\eqref{eq:after-tau-score-order} for $t<\tau$.

      It remains to extend both inequalities to the position $\tau$.
      The value $L_z(\tau,r)=\lim_{s\uparrow\tau}L_z(s,r)$ is a left limit, which exists by Lemma~\ref{lem:optimal-positions}.
      Letting $t'\uparrow\tau$ in~\eqref{eq:position-score-order} with $t$ fixed, and $t\uparrow\tau$ in~\eqref{eq:after-tau-score-order}, preserves both inequalities.
      Hence~\eqref{eq:position-score-order} also holds for $t'=\tau$, and~\eqref{eq:after-tau-score-order} for $t=\tau$.

      We now prove the position inequality in~\eqref{eq:compatible-placement-order} under the condition $y'\le t_z^*(y,r)$, using~\eqref{eq:position-score-order}.
      Suppose, to the contrary, that $t_z^*(y',r')>t_z^*(y,r)$.
      The smaller position $t_z^*(y,r)$ is at least $y$, and at least $y'$ by the condition; the larger position is at most $\tau$.
      Hence both positions lie in both minimization intervals $[y,\tau]$ and $[y',\tau]$.
      Applying~\eqref{eq:position-score-order} with $t=t_z^*(y,r)$ and $t'=t_z^*(y',r')$, and then the optimality of $t_z^*(y',r')$ for the lower score on $[y',\tau]$, gives
      \[
            \begin{aligned}
                   & L_z(t_z^*(y',r'),r)-L_z(t_z^*(y,r),r)                 \\
                   & \quad\le L_z(t_z^*(y',r'),r')-L_z(t_z^*(y,r),r')\le0.
            \end{aligned}
      \]
      The left side is also nonnegative, because $t_z^*(y,r)$ minimizes $L_z(\cdot,r)$ on $[y,\tau]$ and $t_z^*(y',r')$ lies in that interval.
      Hence the left side is zero, and $t_z^*(y',r')$ also minimizes $L_z(\cdot,r)$ on $[y,\tau]$.
      Since $t_z^*(y',r')>t_z^*(y,r)$, this contradicts the definition of $t_z^*(y,r)$ as the largest minimizer in~\eqref{eq:largest-minimizer}.
      Thus $t_z^*(y',r')\le t_z^*(y,r)$.

      Under the same condition, we compare the moving differences in~\eqref{eq:moving-difference}, using~\eqref{eq:after-tau-score-order} at $t=t_z^*(y,r)$.
      This position lies in $[y',\tau]$, so it is an admissible position for $o'$, and $L_z^{\mathrm{pre}}(y',r')\le L_z(t_z^*(y,r),r')$.
      Since $L_z^{\mathrm{pre}}(y,r)=L_z(t_z^*(y,r),r)$ by~\eqref{eq:largest-minimizer},
      \begin{equation}\label{eq:selected-difference-order}
            \begin{aligned}
                  d_z(y,r)
                   & =L_z^{\mathrm{post}}(r)-L_z(t_z^*(y,r),r)             \\
                   & \le L_z^{\mathrm{post}}(r')-L_z(t_z^*(y,r),r')        \\
                   & \le L_z^{\mathrm{post}}(r')-L_z^{\mathrm{pre}}(y',r')
                  =d_z(y',r'),
            \end{aligned}
      \end{equation}
      where the first inequality is~\eqref{eq:after-tau-score-order}.

      Finally, we derive the selection order in~\eqref{eq:compatible-placement-order} from~\eqref{eq:selected-difference-order}.
      Let $0<p_{\mathrm{pre}}<1$, and let $d^{\mathrm{cut}}$ and $r^{\mathrm{cut}}$ be the thresholds in~\eqref{eq:selected-set}.
      The set $S^*$ contains $o'$ only if $d_z(y',r')<d^{\mathrm{cut}}$, or $d_z(y',r')=d^{\mathrm{cut}}$ and $r'>r^{\mathrm{cut}}$.
      In the first case, $d_z(y,r)\le d_z(y',r')<d^{\mathrm{cut}}$.
      In the second case, either $d_z(y,r)<d^{\mathrm{cut}}$, or $d_z(y,r)=d^{\mathrm{cut}}$ and $r>r'>r^{\mathrm{cut}}$.
      In both cases $o\in S^*$, so $o'\in S^*$ implies $o\in S^*$; its contrapositive is the selection implication in~\eqref{eq:compatible-placement-order}.
      When $p_{\mathrm{pre}}=0$, every early-censored observation is in $S^*$, and when $p_{\mathrm{pre}}=1$, none is, so the implication holds trivially.
      This proves~\eqref{eq:compatible-placement-order}.
\end{proof}

With the order of Lemma~\ref{lem:score-ordering}, we now construct the admissible completions that prove the reverse of the inequality in Lemma~\ref{lem:completion-bound}.
For each fixed fraction $p_{\mathrm{pre}}$, these completions place events as~\ref{item:choose-event-time} and~\ref{item:select-post-horizon-group} prescribe, and their criterion approaches the bound of Lemma~\ref{lem:completion-bound} at that fraction.

\begin{lemma}[Admissible completions approaching the bound]\label{lem:approximating-completions}
    Suppose $p_{\mathrm{ec}}>0$, fix $z\in[0,1]$ and $p_{\mathrm{pre}}\in[0,1]$, and let $S^*$ be the set of Lemma~\ref{lem:quantile-selection}.
    There are completions $K_\delta\in\mathcal K_0(P)$, $0<\delta<1$, with $p_{\mathrm{pre}}(K_\delta)=p_{\mathrm{pre}}$ in the notation of Lemma~\ref{lem:completion-bound}, such that
    \begin{equation}\label{eq:attaining-limit}
        \begin{aligned}
            \lim_{\delta\downarrow0}\{N(K_\delta)-zD(K_\delta)\}
            ={} & \mathbb E_{P\otimes P}[\ell_z^{\mathrm{FF}}(O,O')]
            +\mathbb E_P[I_{\mathrm{ec}}(O)L_z^{\mathrm{pre}}(Y,R)]            \\
                & +p_{\mathrm{ec}}\int_0^{1-p_{\mathrm{pre}}}(F_z)^{-1}(u)\,du
            -zp_{\mathrm{ec}}^2(p_{\mathrm{pre}}-p_{\mathrm{pre}}^2/2).
        \end{aligned}
    \end{equation}
    Hence, for each fixed fraction, the bound~\eqref{eq:fraction-completion-bound} of Lemma~\ref{lem:completion-bound} is sharp, and $H(z)$ equals the right-hand side of~\eqref{eq:separation}.
\end{lemma}
\begin{proof}
    To construct $K_\delta$, we assign an event time $T_\delta$ to each observation, using the largest minimizer $t_z^*$ of Lemma~\ref{lem:optimal-positions} for~\ref{item:choose-event-time} and the set $S^*$ for~\ref{item:select-post-horizon-group}.
    Let $F_R(r)=P(R\le r)$ be the cumulative distribution function of the score, and let $U_1$, $U_2$, and $U_3$ be independent uniform random variables on $(0,1)$, independent of $O$.
    For an observed event we set $T_\delta=Y$, and for censoring at $Y\ge\tau$ we set $T_\delta=Y+U_2$.
    For an early-censored observation in $S^*$, which~\ref{item:select-post-horizon-group} places at or after $\tau$, we set $T_\delta=\tau+U_2$.
    For every other early-censored observation, we set
    \begin{equation}\label{eq:approximating-time}
        T_\delta=\min\{t_z^*(Y,R),\tau-3\delta\}+\delta F_R(R)+\delta^2U_1,
    \end{equation}
    and redraw it as $T_\delta=Y+(\tau-Y)U_3$ if this value is at most $Y$.
    In~\eqref{eq:approximating-time}, the cap $\tau-3\delta$ keeps the time below $\tau$, the term $\delta F_R(R)$ orders observations that share a minimizing position by score, and the term $\delta^2U_1$ removes atoms.
    Let $K_{\delta,o}$ be the conditional distribution of $T_\delta$ given $O=o$, and let $K_\delta=\{K_{\delta,o}\}$.

    We next check that $K_\delta\in\mathcal K_0(P)$ and $p_{\mathrm{pre}}(K_\delta)=p_{\mathrm{pre}}$.
    Since $t_z^*$ and $S^*$ are measurable by Lemmas~\ref{lem:optimal-positions} and~\ref{lem:quantile-selection}, $T_\delta$ is a measurable function of $O$ and $(U_1,U_2,U_3)$, so $o\mapsto K_{\delta,o}(B)$ is measurable for every Borel set $B$.
    The support condition with~\eqref{eq:compatible-event-times} holds because $T_\delta=Y$ for observed events and $T_\delta>Y$ for censoring: $Y+U_2>Y$, $\tau+U_2>\tau>Y$, the value~\eqref{eq:approximating-time} is used only when it exceeds $Y$, and the redraw lies in $(Y,\tau)$.
    For a censored $o$, $K_{\delta,o}$ has no atoms because of $U_1$, $U_2$, and $U_3$.
    For an observed event at $y$, $K_{\delta,o}$ is the point mass at $y$, but $P\{Y=a,\Delta=1\}=0$ for every $a$ by Assumption~\ref{assump:event-time-continuity}.
    Hence the event-time marginal under $P(do)K_{\delta,o}(dt)$ is continuous, and $K_\delta\in\mathcal K_0(P)$.
    For the fraction, the value~\eqref{eq:approximating-time} is at most $\tau-3\delta+\delta+\delta^2<\tau$, and the redraw is below $\tau$, whereas observations in $S^*$ have $T_\delta>\tau$.
    Thus $K_{\delta,o}([0,\tau))=\mathbf1\{o\notin S^*\}$ for early-censored $o$.
    Since $P(O\in S^*)=p_{\mathrm{ec}}(1-p_{\mathrm{pre}})$ by Lemma~\ref{lem:quantile-selection}, the definition of $p_{\mathrm{pre}}(K)$ in Lemma~\ref{lem:completion-bound} gives
    \[
        p_{\mathrm{pre}}(K_\delta)
        =\frac1{p_{\mathrm{ec}}}\int I_{\mathrm{ec}}(o)\mathbf1\{o\notin S^*\}\,P(do)
        =\frac{p_{\mathrm{ec}}-p_{\mathrm{ec}}(1-p_{\mathrm{pre}})}{p_{\mathrm{ec}}}
        =p_{\mathrm{pre}}.
    \]

    To compute the limit of the criterion, we first find the limiting order of the event times of unselected early-censored observations.
    Fix such an observation and its auxiliary variables.
    Once $\delta<(\tau-Y)/3$, we have $\tau-3\delta>Y$; since $t_z^*(Y,R)\ge Y$ and $\delta^2U_1>0$, the value~\eqref{eq:approximating-time} then exceeds $Y$, so the redraw is not used for all sufficiently small $\delta$.
    For such $\delta$, $T_\delta$ converges to $t_z^*(Y,R)$ from above when $t_z^*(Y,R)<\tau$, and to $\tau$ from below when $t_z^*(Y,R)=\tau$.
    Now let $(O,U_1)$ and $(O',U_1')$ be two independent such observations with their auxiliary variables, drawn as in~\eqref{eq:numerator-completion}.
    If $t_z^*(Y,R)\ne t_z^*(Y',R')$, these limits order the two event times for all sufficiently small $\delta$.
    If the two positions coincide, the two minima in~\eqref{eq:approximating-time} coincide for all sufficiently small $\delta$, and
    \[
        T_\delta-T'_\delta=\delta\{F_R(R)-F_R(R')\}+\delta^2(U_1-U'_1).
    \]
    By Assumption~\ref{assump:score-continuity}, $F_R(R)$ and $F_R(R')$ are independent uniform random variables, so they differ almost surely; since $F_R$ is nondecreasing, $F_R(R)<F_R(R')$ then implies $R<R'$.
    The first term therefore determines the sign for small $\delta$.
    Hence, almost surely on the event that both observations are early-censored and not in $S^*$,
    \begin{equation}\label{eq:completed-time-order}
        \begin{aligned}
            \mathbf1\{T_\delta<T'_\delta\}\longrightarrow{} &
            \mathbf1\{t_z^*(Y,R)<t_z^*(Y',R')\}                                                                     \\
                                                            & +\mathbf1\{t_z^*(Y,R)=t_z^*(Y',R')\}\mathbf1\{R<R'\}.
        \end{aligned}
    \end{equation}

    We now show that the numerator contribution of early-censored pairs converges to the probability that~\ref{item:numerator-bound} retains in~\eqref{eq:early-censored-numerator-bound}, evaluated at the minimizing positions.
    With $(O,T_\delta)$ and $(O',T'_\delta)$ drawn independently as in~\eqref{eq:numerator-completion}, this contribution is $\mathbb E[I_{\mathrm{ec}}(O)I_{\mathrm{ec}}(O')A_\tau(T_\delta,T'_\delta)\mathbf1\{R>R'\}]$.
    We claim that, almost surely,
    \begin{equation*}
        \begin{aligned}
             & I_{\mathrm{ec}}(O)I_{\mathrm{ec}}(O')A_\tau(T_\delta,T'_\delta)\mathbf1\{R>R'\} \\
             & \quad\longrightarrow
            I_{\mathrm{ec}}(O)\mathbf1\{O\notin S^*\}\,I_{\mathrm{ec}}(O')\mathbf1\{Y'>t_z^*(Y,R),\ R'<R\}.
        \end{aligned}
    \end{equation*}
    Score continuity excludes $R=R'$, and both sides are zero when $R<R'$.
    For two early-censored observations with $R>R'$, the four selection cases are as follows.
    \begin{itemize}
        \item If $O\in S^*$, then $T_\delta>\tau$, so $A_\tau(T_\delta,T'_\delta)=0$; the right side is also zero.
        \item If $O\notin S^*$ and $O'\in S^*$, then $T_\delta<\tau<T'_\delta$, so the left side is one for every $\delta$.
              By~\eqref{eq:compatible-placement-order} of Lemma~\ref{lem:score-ordering}, $Y'\le t_z^*(Y,R)$ would make $O'$ unselected, so $Y'>t_z^*(Y,R)$ and the right side is also one.
        \item If neither is in $S^*$ and $Y'>t_z^*(Y,R)$, then $t_z^*(Y,R)<Y'<\tau$, so $T_\delta<Y'<T'_\delta$ for all sufficiently small $\delta$, and both sides are one.
        \item If neither is in $S^*$ and $Y'\le t_z^*(Y,R)$, then $t_z^*(Y',R')\le t_z^*(Y,R)$ by~\eqref{eq:compatible-placement-order}.
              Since $R'<R$, \eqref{eq:completed-time-order} gives $T'_\delta<T_\delta$ for all sufficiently small $\delta$, so both sides are zero.
    \end{itemize}
    The last case includes $Y'=t_z^*(Y,R)$, which can have positive probability; this is why Lemma~\ref{lem:score-ordering} uses the weak inequality.
    By bounded convergence, the numerator contribution converges to
    \[
        \mathbb E_P\bigl[I_{\mathrm{ec}}(O)\mathbf1\{O\notin S^*\}\,
            P\{I_{\mathrm{ec}}(O')=1,Y'>t_z^*(Y,R),R'<R\}\bigr],
    \]
    where the inner probability is taken over $O'\sim P$ with $O$ held fixed.
    The inner probability is the second term of~\eqref{eq:position-criterion} at $t=t_z^*(Y,R)$; it is zero when $t_z^*(Y,R)=\tau$, because early-censored partners have $Y'<\tau$.
    Thus the pairs that~\eqref{eq:early-censored-numerator-bound} does not count, those with $Y'\le T_\delta<T'_\delta$, contribute nothing in the limit.

    To obtain~\eqref{eq:attaining-limit}, we combine this limit with the other contributions in the decomposition used in the proof of Lemma~\ref{lem:completion-bound}.
    The fixed--fixed contribution equals $\mathbb E_{P\otimes P}[\ell_z^{\mathrm{FF}}(O,O')]$ for every $\delta$, as in that proof.
    Since $p_{\mathrm{pre}}(K_\delta)=p_{\mathrm{pre}}$, the denominator equality in that proof shows that the early-censored denominator contribution is $p_{\mathrm{ec}}^2(p_{\mathrm{pre}}-p_{\mathrm{pre}}^2/2)$ for every $\delta$; multiplied by $-z$, it gives the last term of~\eqref{eq:attaining-limit}.
    For the mixed contribution, conditioning on $(O,T_\delta)$ gives the inner expectation $\mathbb E_{O'\sim P}[\{1-I_{\mathrm{ec}}(O')\}\ell_z^{\mathrm{mix}}(T_\delta,R;O')]$.
    For $O\in S^*$, it equals $L_z^{\mathrm{post}}(R)$ for every $\delta$, because $T_\delta>\tau$.
    For $O\notin S^*$, it converges to its value at $t_z^*(Y,R)$, by the continuity of the mixed term below $\tau$ and its left limit at $\tau$ in Lemma~\ref{lem:optimal-positions}.
    Adding the numerator limit, using bounded convergence, and then~\eqref{eq:position-criterion} and~\eqref{eq:largest-minimizer}, the mixed and early-censored numerator contributions together converge to
    \[
        \begin{aligned}
             & \mathbb E_P\bigl[I_{\mathrm{ec}}(O)\bigl\{\mathbf1\{O\notin S^*\}L_z^{\mathrm{pre}}(Y,R)
            +\mathbf1\{O\in S^*\}L_z^{\mathrm{post}}(R)\bigr\}\bigr]                                    \\
             & \quad=\mathbb E_P[I_{\mathrm{ec}}(O)L_z^{\mathrm{pre}}(Y,R)]
            +\mathbb E_P[I_{\mathrm{ec}}(O)\mathbf1\{O\in S^*\}d_z(Y,R)]                                \\
             & \quad=\mathbb E_P[I_{\mathrm{ec}}(O)L_z^{\mathrm{pre}}(Y,R)]
            +p_{\mathrm{ec}}\int_0^{1-p_{\mathrm{pre}}}(F_z)^{-1}(u)\,du,
        \end{aligned}
    \]
    where the first equality uses $L_z^{\mathrm{post}}=L_z^{\mathrm{pre}}+d_z$ from~\eqref{eq:moving-difference}, and the second is~\eqref{eq:selected-quantile-attainment}.
    Adding the fixed--fixed and denominator contributions gives~\eqref{eq:attaining-limit}.

    It remains to deduce the two assertions after~\eqref{eq:attaining-limit}.
    For each fixed fraction, Lemma~\ref{lem:completion-bound} bounds $N(K)-zD(K)$ below by the right-hand side of~\eqref{eq:attaining-limit} for every $K\in\mathcal K_0(P)$ with $p_{\mathrm{pre}}(K)=p_{\mathrm{pre}}$, and $K_\delta$ approaches this bound; hence the bound is sharp.
    For $H(z)$, we minimize over the fraction, as in~\ref{item:fraction-minimization}.
    As in the proof of Lemma~\ref{lem:completion-bound}, the fraction-dependent terms are continuous on $[0,1]$ because $d_z$ is bounded, so we can choose
    \begin{equation}\label{eq:optimal-fraction}
        p_{\mathrm{pre},z}^*\in\operatorname*{arg\,min}_{0\le p_{\mathrm{pre}}\le1}
        \left\{p_{\mathrm{ec}}\int_0^{1-p_{\mathrm{pre}}}(F_z)^{-1}(u)\,du
        -zp_{\mathrm{ec}}^2(p_{\mathrm{pre}}-p_{\mathrm{pre}}^2/2)\right\}.
    \end{equation}
    With $p_{\mathrm{pre}}=p_{\mathrm{pre},z}^*$, the right-hand side of~\eqref{eq:attaining-limit} equals the right-hand side of~\eqref{eq:separation}.
    By~\eqref{eq:completion-root-equivalence}, $H(z)\le N(K_\delta)-zD(K_\delta)$ for every $\delta$, and letting $\delta\downarrow0$ gives
    \[
        H(z)\le\text{the right-hand side of~\eqref{eq:separation}}.
    \]
    Lemma~\ref{lem:completion-bound} gives the reverse inequality, so equality holds, which proves~\eqref{eq:separation}.
\end{proof}

Lemmas~\ref{lem:root-characterization} and~\ref{lem:approximating-completions} identify the sharp lower endpoint as the unique zero of $H$ and compute $H$.
As in Section~\ref{subsec:bound-function}, the next lemma obtains the sharp upper endpoint by applying this lower-endpoint calculation to the reversed score $-\widehat r$.

\begin{lemma}[Score reversal and the sharp upper endpoint]\label{lem:score-reversal}
    For $K\in\mathcal K_0(P)$, let $N(K;-\widehat r)$ denote the numerator~\eqref{eq:numerator-completion} with $\widehat r$ replaced by $-\widehat r$.
    Every $K\in\mathcal K_0(P)$ satisfies $N(K;-\widehat r)=D(K)-N(K)$, and the sharp upper endpoint is given by~\eqref{eq:upper-endpoint-score-reversal}.
\end{lemma}
\begin{proof}
    We first show that reversing the score replaces $N(K)$ by $D(K)-N(K)$ for every $K\in\mathcal K_0(P)$.
    Fix $K$ and draw $(T,X)$ and $(T',X')$ independently from $\Gamma_K$ in~\eqref{eq:completion-distribution}, as in~\eqref{eq:numerator-completion}, with $R=\widehat r(X)$ and $R'=\widehat r(X')$.
    By~\eqref{eq:completion-distribution}, the covariate distribution under $\Gamma_K$ is that under $P$.
    Hence, for each fixed value of $R'$, the event $R=R'$ has probability zero by Assumption~\ref{assump:score-continuity}, and averaging over $R'$ gives $(\Gamma_K\otimes\Gamma_K)(R=R')=0$.
    Thus $\mathbf1\{-R>-R'\}=1-\mathbf1\{R>R'\}$ holds $\Gamma_K\otimes\Gamma_K$-almost surely.
    Multiplying this identity by $A_\tau(T,T')$ and taking expectations under $\Gamma_K\otimes\Gamma_K$, \eqref{eq:numerator-completion} and~\eqref{eq:denominator-completion} give
    \[
        N(K;-\widehat r)
        =\mathbb E_{\Gamma_K\otimes\Gamma_K}[A_\tau(T,T')]
        -\mathbb E_{\Gamma_K\otimes\Gamma_K}[A_\tau(T,T')\mathbf1\{R>R'\}]
        =D(K)-N(K).
    \]

    To compare the two ratios for the same completion, we divide this identity by $D(K)$.
    By~\eqref{eq:completion-denominator-bounds} and Proposition~\ref{prop:completion}, $D(K)\ge\underline d(P)>0$, and neither $D(K)$ nor $\underline d(P)$ involves the score.
    Hence $N(K;-\widehat r)/D(K)=1-N(K)/D(K)$ for every $K\in\mathcal K_0(P)$.
    Since $x\mapsto1-x$ reverses order, taking the infimum over $K$ gives
    \[
        \inf_{K\in\mathcal K_0(P)}\frac{N(K;-\widehat r)}{D(K)}
        =1-\sup_{K\in\mathcal K_0(P)}\frac{N(K)}{D(K)}.
    \]
    The assumptions of Theorem~\ref{thm:sharp-cindex-bounds} also hold for $-\widehat r$: Assumptions~\ref{assump:event-time-continuity} and~\ref{assump:sure-pairs} do not involve the score, and $P\{-\widehat r(X)=r\}=P\{\widehat r(X)=-r\}=0$ for every $r$.
    Therefore Lemma~\ref{lem:root-characterization} applies with $-\widehat r$ in place of $\widehat r$, and so do Lemmas~\ref{lem:optimal-positions}--\ref{lem:approximating-completions} when $p_{\mathrm{ec}}>0$, since reversing the score changes neither $I_{\mathrm{ec}}$ nor $p_{\mathrm{ec}}$.
    In particular, by Lemma~\ref{lem:root-characterization} and Proposition~\ref{prop:completion}, the infimum on the left is the unique zero of the bound function defined with $-\widehat r$.
    When $p_{\mathrm{ec}}>0$, Lemma~\ref{lem:approximating-completions} computes this function; when $p_{\mathrm{ec}}=0$, only fixed--fixed pairs contribute to it.

    Finally, we express both sides through full-data distributions to obtain~\eqref{eq:upper-endpoint-score-reversal}.
    Proposition~\ref{prop:completion} preserves the distribution of $(T,X)$ in both directions, and this correspondence also applies with $-\widehat r$, as noted after~\eqref{eq:completion-root-equivalence}.
    Hence the definition of the sharp upper endpoint in Section~\ref{subsec:framework} and the previous display give
    \[
        \overline{\operatorname C}_\tau(P)
        =\sup_{Q\in\mathcal Q(P)}\operatorname C_\tau(Q)
        =\sup_{K\in\mathcal K_0(P)}\frac{N(K)}{D(K)}
        =1-\inf_{K\in\mathcal K_0(P)}\frac{N(K;-\widehat r)}{D(K)}
        =1-\inf_{Q\in\mathcal Q(P)}\operatorname C_\tau(Q;-\widehat r).
    \]
    The last expression is the right-hand side of~\eqref{eq:upper-endpoint-score-reversal}.
    None of these steps requires the supremum or the infimum to be attained.
\end{proof}

Lemmas~\ref{lem:root-characterization} and~\ref{lem:score-reversal} give the two sharp endpoints.
The next lemma shows that every value strictly between them is the C-index of some $Q\in\mathcal Q(P)$.

\begin{lemma}[Interval property of the identified set]\label{lem:identified-interval}
    The identified set $\Theta_{\mathrm I}(P)$ is a nonempty interval with closure
    $[\underline{\operatorname C}_\tau(P),\overline{\operatorname C}_\tau(P)]$.
    This conclusion does not require either endpoint to be attained.
\end{lemma}
\begin{proof}
    We first express $\Theta_{\mathrm I}(P)$ as the set of C-index values generated by admissible completions.
    By Proposition~\ref{prop:completion}, $N$ and $D$ take the same values under a full-data distribution and the corresponding completion, and $D(K)\ge\underline d(P)>0$ for every $K\in\mathcal K_0(P)$ by~\eqref{eq:completion-denominator-bounds}.
    Hence
    \[
        \Theta_{\mathrm I}(P)=\left\{\frac{N(K)}{D(K)}:K\in\mathcal K_0(P)\right\}.
    \]
    Since $\mathcal K_0(P)$ is nonempty by Proposition~\ref{prop:completion}(i) and $0\le N(K)\le D(K)$, we have $\varnothing\ne\Theta_{\mathrm I}(P)\subseteq[0,1]$.
    It remains to show that $\Theta_{\mathrm I}(P)$ contains every value between any two of its elements.

    Fix two values in $\Theta_{\mathrm I}(P)$ and completions $K^0,K^1\in\mathcal K_0(P)$ that yield them.
    For $\lambda\in[0,1]$, let $K_o^\lambda=(1-\lambda)K_o^0+\lambda K_o^1$.
    For each measurable set $B$ of event times, $o\mapsto K_o^\lambda(B)$ is a linear combination of two measurable functions with fixed weights, and each $K_o^\lambda$ is a probability distribution, so $K^\lambda$ is a probability kernel.
    Since $K_o^0(I(o))=K_o^1(I(o))=1$ for $P$-almost every $o$, with $I(o)$ in~\eqref{eq:compatible-event-times}, also $K_o^\lambda(I(o))=1$ for $P$-almost every $o$.
    Substituting $K^\lambda$ into~\eqref{eq:completion-distribution} gives $\Gamma_{K^\lambda}=(1-\lambda)\Gamma_{K^0}+\lambda\Gamma_{K^1}$.
    Both $\Gamma_{K^0}$ and $\Gamma_{K^1}$ assign probability zero to $\{T=a\}$ for every $a$, so $\Gamma_{K^\lambda}$ does too.
    Hence the event-time marginal of $\Gamma_{K^\lambda}$ is continuous, and $K^\lambda\in\mathcal K_0(P)$.

    To show that the C-index varies continuously along this mixture, we expand $N(K^\lambda)$ and $D(K^\lambda)$.
    In~\eqref{eq:numerator-completion} and~\eqref{eq:denominator-completion}, the integrands and $P(do)P(do')$ do not depend on $\lambda$, and the product of the two kernel factors is
    \[
        \begin{aligned}
            K_o^\lambda(dt)K_{o'}^\lambda(dt')
            ={} & (1-\lambda)^2K_o^0(dt)K_{o'}^0(dt')                                  \\
                & +\lambda(1-\lambda)\{K_o^0(dt)K_{o'}^1(dt')+K_o^1(dt)K_{o'}^0(dt')\}
            +\lambda^2K_o^1(dt)K_{o'}^1(dt').
        \end{aligned}
    \]
    Hence $N(K^\lambda)$ and $D(K^\lambda)$ are polynomials of degree at most two in $\lambda$.
    Since $D(K^\lambda)\ge\underline d(P)>0$ for every $\lambda\in[0,1]$, the ratio $N(K^\lambda)/D(K^\lambda)$ is continuous on $[0,1]$, and it equals the two chosen values at $\lambda=0$ and $\lambda=1$.
    By the intermediate value theorem, every value between them equals $N(K^\lambda)/D(K^\lambda)$ for some $\lambda$, and therefore lies in $\Theta_{\mathrm I}(P)$ by the first paragraph.
    Thus $\Theta_{\mathrm I}(P)$ is an interval.

    Finally, we identify the closure.
    Since $\Theta_{\mathrm I}(P)$ is a nonempty bounded interval, its closure is $[\inf\Theta_{\mathrm I}(P),\sup\Theta_{\mathrm I}(P)]$.
    By the definition of the sharp endpoints in Section~\ref{subsec:framework}, $\inf\Theta_{\mathrm I}(P)=\underline{\operatorname C}_\tau(P)$ and $\sup\Theta_{\mathrm I}(P)=\overline{\operatorname C}_\tau(P)$, which proves the closure.
    Both endpoints belong to the closure as limits of values in $\Theta_{\mathrm I}(P)$, whether or not they are attained; Proposition~\ref{prop:nonattained-endpoint} gives an example in which the lower endpoint is not attained.
\end{proof}

\Needspace{14\baselineskip}
\begin{proof}[Proof of Theorem~\ref{thm:sharp-cindex-bounds}]
    We prove the three parts in order, beginning with the individual minimization in~\ref{item:choose-event-time}, which the formula for $H(z)$ in part~(i) uses.
    Fix $z\in[0,1]$, $0\le y<\tau$, and $r\in\mathbb R$.
    Lemma~\ref{lem:optimal-positions} shows that the infimum defining $L_z^{\mathrm{pre}}(y,r)$ is attained on $[y,\tau]$.
    It remains to show that this minimum equals $\inf_{y<t<\tau}L_z(t,r)$.
    Since $(y,\tau)\subset[y,\tau]$, the minimum is at most this infimum.
    Conversely, Section~\ref{subsec:optimizing-event-time-placements} defines $L_z(y,r)$ and $L_z(\tau,r)$ as the limits of $L_z(t,r)$ as $t\downarrow y$ and $t\uparrow\tau$, and these limits exist by Lemma~\ref{lem:optimal-positions}.
    Hence both endpoint values are at least $\inf_{y<t<\tau}L_z(t,r)$, and the minimum over $[y,\tau]$ equals this infimum.

    Using these individual minima, we next obtain the formula for $H(z)$ when $p_{\mathrm{ec}}>0$.
    Lemma~\ref{lem:completion-bound} bounds $N(K)-zD(K)$ below for each admissible completion $K$ and shows that the right-hand side of~\eqref{eq:separation} is a lower bound for $H(z)$.
    Lemma~\ref{lem:approximating-completions} constructs, for each fixed fraction, admissible completions approaching this bound, using the exact quantile selection of Lemma~\ref{lem:quantile-selection} and the placement order of Lemma~\ref{lem:score-ordering}.
    That lemma concludes that $H(z)$ equals the right-hand side of~\eqref{eq:separation}, which proves~\eqref{eq:separation}.

    Still assuming $p_{\mathrm{ec}}>0$, we show that the right-hand side of~\eqref{eq:objective-lower-bound} has infimum $H(z)$ over $\mathcal Q(P)$ by squeezing it between $H(z)$ and $N(Q)-zD(Q)$.
    For each $Q\in\mathcal Q(P)$, let $K$ be the conditional distribution of $T$ given $O$ under $Q$, as in the proof of Proposition~\ref{prop:completion}(i).
    Then $K\in\mathcal K_0(P)$, and $(O,T)$ has the same distribution under $Q$ as when $O\sim P$ and $T$ is drawn from $K_O$.
    The right-hand side of~\eqref{eq:objective-lower-bound} depends on $Q$ only through this distribution, so it equals the bound obtained for $K$ in the proof of Lemma~\ref{lem:completion-bound}.
    The arguments for~\ref{item:choose-event-time}, \ref{item:select-post-horizon-group}, and~\ref{item:fraction-minimization} in that proof bound it below by the right-hand side of~\eqref{eq:separation}, which equals $H(z)$ by the previous paragraph.
    Hence
    \begin{equation}\label{eq:lower-bound-squeeze}
        N(Q)-zD(Q)\ge\bigl\{\text{right-hand side of~\eqref{eq:objective-lower-bound}}\bigr\}\ge H(z)
        \qquad\text{for every }Q\in\mathcal Q(P).
    \end{equation}
    For the reverse direction, apply Lemma~\ref{lem:approximating-completions} with $p_{\mathrm{pre}}=p_{\mathrm{pre},z}^*$ in~\eqref{eq:optimal-fraction}, and let $\delta_m=1/(m+1)$ for $m\ge1$.
    Proposition~\ref{prop:completion}(ii) constructs from $K_{\delta_m}$ a distribution $Q_m\in\mathcal Q(P)$ by drawing $O\sim P$ and then $T$ from $K_{\delta_m}$ given $O$.
    Thus $N(Q_m)-zD(Q_m)=N(K_{\delta_m})-zD(K_{\delta_m})$, and this converges to $H(z)$ by~\eqref{eq:attaining-limit} and~\eqref{eq:separation}.
    By~\eqref{eq:lower-bound-squeeze}, the right-hand side of~\eqref{eq:objective-lower-bound} at $Q_m$ also converges to $H(z)$.
    Therefore both quantities converge to $H(z)$ along $(Q_m)$, and the infimum of the right-hand side of~\eqref{eq:objective-lower-bound} over $\mathcal Q(P)$ equals $H(z)$.

    It remains to treat $p_{\mathrm{ec}}=0$, where no individual is early-censored.
    Then $I_{\mathrm{ec}}(O)=0$ holds $P$-almost surely, and hence $Q$-almost surely for every $Q\in\mathcal Q(P)$, because $O$ has distribution $P$ under $Q$.
    The second and third terms of~\eqref{eq:pair-type-decomposition} contain the factor $I_{\mathrm{ec}}(O)$ and vanish, and the first term equals $\mathbb E_{P\otimes P}[\ell_z^{\mathrm{FF}}(O,O')]$ as in Section~\ref{subsec:bound-function}.
    Hence $N(Q)-zD(Q)=\mathbb E_{P\otimes P}[\ell_z^{\mathrm{FF}}(O,O')]$ for every $Q\in\mathcal Q(P)$, and taking the infimum in~\eqref{eq:sharp-root-function} gives $H(z)=\mathbb E_{P\otimes P}[\ell_z^{\mathrm{FF}}(O,O')]$.
    The right-hand side of~\eqref{eq:objective-lower-bound} equals the same constant, because its second and third terms contain $I_{\mathrm{ec}}(O)$ and its last term is zero when $p_{\mathrm{ec}}=0$.
    Its infimum over $\mathcal Q(P)$ is therefore $H(z)$.
    The class $\mathcal Q(P)$ is nonempty because $P$ is generated by a full-data distribution satisfying Assumption~\ref{assump:event-time-continuity}.
    For any $Q^\circ\in\mathcal Q(P)$, the constant sequence $Q_m=Q^\circ$ has both quantities equal to $H(z)$ for every $m$.

    With $H$ computed in both cases, we identify the lower endpoint through its root.
    Under Assumption~\ref{assump:sure-pairs}, Lemma~\ref{lem:root-characterization} shows that $H$ is continuous, concave, and strictly decreasing on $[0,1]$ and has a unique root $z^*=\inf_{Q\in\mathcal Q(P)}N(Q)/D(Q)$.
    Since $\operatorname C_\tau(Q)=N(Q)/D(Q)$, this infimum is the sharp lower endpoint $\underline{\operatorname C}_\tau(P)$ defined in Section~\ref{subsec:framework}.

    For the upper endpoint, Lemma~\ref{lem:score-reversal} gives~\eqref{eq:upper-endpoint-score-reversal}.
    We evaluate the infimum on its right-hand side by applying the preceding calculation to $-\widehat r$.
    The assumptions of the theorem hold for $-\widehat r$, as shown in the proof of Lemma~\ref{lem:score-reversal}, and reversing the score changes neither $I_{\mathrm{ec}}$ nor $p_{\mathrm{ec}}$.
    Hence, with $-\widehat r$ in place of $\widehat r$, the bound function is given by~\eqref{eq:separation} if $p_{\mathrm{ec}}>0$ and by the fixed--fixed term if $p_{\mathrm{ec}}=0$.
    By Lemma~\ref{lem:root-characterization}, its unique root is $\inf_{Q\in\mathcal Q(P)}\operatorname C_\tau(Q;-\widehat r)$, and subtracting this root from one gives $\overline{\operatorname C}_\tau(P)$.
    This completes the proof of part~(i).

    Part~(ii) and the sharpness in part~(iii) follow from the definitions of the endpoints computed in part~(i).
    Section~\ref{subsec:framework} defines $\underline{\operatorname C}_\tau(P)$ and $\overline{\operatorname C}_\tau(P)$ as the infimum and the supremum of $\operatorname C_\tau(Q)$ over $\mathcal Q(P)$.
    Hence $\underline{\operatorname C}_\tau(P)\le\operatorname C_\tau(Q)\le\overline{\operatorname C}_\tau(P)$ for every $Q\in\mathcal Q(P)$, which is part~(ii).
    As an infimum and a supremum, they are the largest lower bound and the smallest upper bound valid for every $Q\in\mathcal Q(P)$, so the bounds in part~(ii) are sharp.

    For the remaining assertions of part~(iii), Lemma~\ref{lem:identified-interval} shows that the identified set $\Theta_{\mathrm I}(P)$ is an interval whose closure is $[\underline{\operatorname C}_\tau(P),\overline{\operatorname C}_\tau(P)]$.
    Proposition~\ref{prop:nonattained-endpoint} gives an example in which the sharp lower endpoint is not attained, so the endpoints need not be attained.
\end{proof}

The following example complements the preceding proof by showing that a sharp lower endpoint can be an infimum without being a minimum.

\begin{proposition}[An unattained sharp lower endpoint]\label{prop:nonattained-endpoint}
    Let $\tau=1$, $X=R$, and $\widehat r(x)=x$.
    Let $P$ be the mixture assigning probability $1/2$ to each of
    \[
        (Y,\Delta,R)=(S,1,2+S),\qquad
        (Y,\Delta,R)=(0,0,V),
    \]
    where $S$ and $V$ are independent and uniformly distributed on $(0,1)$.
    This observed-data distribution satisfies Assumptions~\ref{assump:sure-pairs} and~\ref{assump:score-continuity}, and $\mathcal Q(P)$ is nonempty.
    Its sharp lower endpoint is $\underline{\operatorname C}_1(P)=0$, but $\operatorname C_1(Q)>0$ for every $Q\in\mathcal Q(P)$.
\end{proposition}
\begin{proof}
    We first verify Assumptions~\ref{assump:score-continuity} and~\ref{assump:sure-pairs} for $P$ and then construct $Q_\varepsilon\in\mathcal Q(P)$ for each $0<\varepsilon<1$.
    The risk score $R$ is an equal mixture of uniform distributions on $(2,3)$ and $(0,1)$, so $P\{R=r\}=0$ for every $r\in\mathbb R$.
    For $\underline d(P)$, consider an ordered pair of independent observations in~\eqref{eq:sure-possible-pairs}.
    Both cases with $a_-(O,O')=1$ require $\Delta=1$, so the first individual has an observed event at $Y=S<1=\tau$.
    If the second individual is censored, then $Y'=0<Y$, so the second case fails.
    If the second individual also has an observed event, the first case requires $S<S'$, which has probability $1/2$ for independent uniform $S$ and $S'$.
    Hence $\underline d(P)=(1/2)^2(1/2)=1/8>0$.
    To construct $Q_\varepsilon$, take $(T,C,X)=(S,2,2+S)$ in the observed-event component and $(T,C,X)=(\varepsilon V,0,V)$ in the censored component, with the same mixture weights.
    In the first component, $T=S<2=C$ gives $(Y,\Delta)=(S,1)$; in the second, $T=\varepsilon V>0=C$ gives $(Y,\Delta)=(0,0)$.
    Thus $Q_\varepsilon$ generates exactly $P$.
    Its event-time marginal is an equal mixture of uniform distributions on $(0,1)$ and $(0,\varepsilon)$, hence continuous, so $Q_\varepsilon$ satisfies Assumption~\ref{assump:event-time-continuity} and belongs to $\mathcal Q(P)$.

    Next we compute $N(Q_\varepsilon)$ and $D(Q_\varepsilon)$ in~\eqref{eq:truncated-cindex} with $\tau=1$ to show that the sharp lower endpoint is zero.
    Every event time under $Q_\varepsilon$ is less than $1$ and the event-time marginal is continuous, so $A_1(T,T')=\mathbf1\{T<T'\}$ almost surely, and exchangeability of two independent individuals gives $D(Q_\varepsilon)=1/2$.
    For the numerator, the event time is strictly increasing in the risk score within each component, since $T=R-2$ in the first and $T=\varepsilon R$ in the second.
    Hence no pair within a component has both $T<T'$ and $R>R'$.
    In a mixed pair, the observed-event individual has the higher score, because its score exceeds $2$ while the censored individual's score is below $1$.
    Thus only ordered pairs with $\Delta=1$ and $\Delta'=0$ contribute, which occur with probability $1/4$, and such a pair contributes exactly when $T<T'$, that is, when $S<\varepsilon V$.
    Since $S$ and $V$ are independent,
    \[
        N(Q_\varepsilon)=\frac14\Pr(S<\varepsilon V)
        =\frac14\int_0^1\varepsilon v\,dv=\frac{\varepsilon}{8}.
    \]
    Hence $\operatorname C_1(Q_\varepsilon)=\varepsilon/4$.
    Since $\operatorname C_1(Q)\ge0$ for every $Q\in\mathcal Q(P)$, we have $0\le\underline{\operatorname C}_1(P)\le\varepsilon/4$ for every $0<\varepsilon<1$, and letting $\varepsilon\downarrow0$ gives $\underline{\operatorname C}_1(P)=0$.

    Having shown that the sharp lower endpoint is zero, we now show that it is not attained, that is, $\operatorname C_1(Q)>0$ for every $Q\in\mathcal Q(P)$.
    Fix $Q\in\mathcal Q(P)$.
    To bound $N(Q)$ below, we keep only the ordered pairs with $\Delta=1$ and $\Delta'=0$, which have probability $(1/2)(1/2)=1/4$ under $Q\otimes Q$.
    Because $Q$ generates $P$, on $\{\Delta=1\}$ we have $T=Y=S$, so $T$ given $\Delta=1$ is uniform on $(0,1)$; on $\{\Delta=0\}$ we have $T>C=Y=0$ almost surely.
    For such a pair, $R>2>R'$ and $T<1$, so $A_1(T,T')\mathbf1\{R>R'\}=\mathbf1\{T<T'\}$.
    Conditional on $\Delta=1$, $\Delta'=0$, and $T'$, the first individual's event time is still uniform on $(0,1)$ by independence across individuals, so $\mathbf1\{T<T'\}$ has conditional expectation $\min\{T',1\}$.
    Averaging over $T'$ given $\Delta'=0$ gives
    \[
        N(Q)\ge(Q\otimes Q)\{\Delta=1,\Delta'=0\}\,\mathbb E_Q[\min\{T',1\}\mid\Delta'=0]
        =\frac14\mathbb E_Q[\min\{T,1\}\mid\Delta=0].
    \]
    The last expectation is positive because $\min\{T,1\}>0$ almost surely on $\{\Delta=0\}$.
    Together with $D(Q)\ge\underline d(P)=1/8$ from~\eqref{eq:completion-denominator-bounds}, this gives $\operatorname C_1(Q)>0$, so no distribution in $\mathcal Q(P)$ attains the sharp lower endpoint.
\end{proof}

\endgroup

\section{Computation and proofs for inference}\label{app:proofs-inference}
This appendix establishes the sample computation and the asymptotic guarantees used for inference on the identified set.
Section~\ref{app:sample-computation} proves the exact sample formula in Theorem~\ref{thm:sample-separation} and the ratio formula for the lower-bound estimator in Proposition~\ref{prop:sample-direct-endpoint}, and explains how to implement Algorithm~\ref{alg:lower-endpoint-estimator}.
Section~\ref{app:asymptotic-details} proves consistency and joint asymptotic normality of the endpoint estimators.
Section~\ref{app:confidence-proofs} proves consistency of the variance and covariance estimators, confidence-interval coverage, and the results for comparing models.

\subsection{Exact sample formulas and computation}\label{app:sample-computation}

This subsection proves the results of Section~\ref{subsec:estimators} on the sample criterion~\eqref{eq:inference-sample-criterion}.
We call each event-time vector $t\in\mathcal T_n$ a sample completion.
Section~\ref{subsubsec:sample-placements} defines the blocks $B_k$, the indices $k_i^{\mathrm{first}}$, and the tail intervals $B_k^{\mathrm{tail}}$ illustrated in Fig.~\ref{fig:sample-blocks}.
We first record the sample properties used in the proofs.
We then prove Theorem~\ref{thm:sample-separation} and Proposition~\ref{prop:sample-direct-endpoint} and explain how to implement Algorithm~\ref{alg:lower-endpoint-estimator}.

The arguments below use the following properties of the sample:
\begin{enumerate}[label=(D\arabic*), ref=(D\arabic*)]
    \item\label{cond:sample-event-times} Observed event times before $\tau$ are distinct.
    \item\label{cond:sample-scores} Scores are distinct.
    \item\label{cond:sample-event-censoring} No observed censoring time equals another individual's observed event time before $\tau$.
\end{enumerate}
Under Assumptions~\ref{assump:event-time-continuity} and~\ref{assump:score-continuity}, these properties hold almost surely.
To see this, fix $Q\in\mathcal Q(P)$.
On $\{\Delta=1\}$ we have $Y=T$, so Assumption~\ref{assump:event-time-continuity} gives $P(Y=y,\Delta=1)\le Q(T=y)=0$ for every $y$.
For $i\ne j$, independence across individuals then gives $P(Y_j=Y_i,\Delta_j=1\mid O_i)=0$; this yields~\ref{cond:sample-event-times} when $\Delta_i=1$ and~\ref{cond:sample-event-censoring} when $\Delta_i=0$.
Likewise, Assumption~\ref{assump:score-continuity} and independence give $P(R_j=R_i\mid O_i)=0$, which yields~\ref{cond:sample-scores}.
Since there are finitely many pairs,~\ref{cond:sample-event-times}--\ref{cond:sample-event-censoring} hold simultaneously almost surely.
Under~\ref{cond:sample-event-times}, $\mathcal T_n$ is nonempty, since its fixed components before $\tau$ are distinct and the other components can be placed at or after $\tau$.
Ties among censoring times are allowed; they do not affect the blocks, whose endpoints are observed event times.

\begin{proof}[Proof of Theorem~\ref{thm:sample-separation}]
    We work on the event where~\ref{cond:sample-event-times}--\ref{cond:sample-event-censoring} hold, which has probability one and does not depend on $z$, and we fix $z\in[0,1]$.
    We prove two statements.
    First, every $t\in\mathcal T_n$ satisfies
    \[
        \begin{aligned}
            \sum_{i\ne j}\ell_z(t_i,R_i;t_j,R_j)
             & \ge\sum_{i\ne j}\ell_z^{\mathrm{FF}}(O_i,O_j)+n\sum_{i\in\mathcal M}L_{i,z}^{\mathrm{pre}}                              \\
             & \quad+\min_{0\le m\le M}\biggl\{n\sum_{i\in\mathcal M_m}d_{i,z}-z\biggl(\binom M2-\binom{m}{2}\biggr)\biggr\}.
        \end{aligned}
    \]
    Second, for each $m$, the vector $t^{(m)}$ constructed in the theorem lies in $\mathcal T_n$ and satisfies
    \[
        \begin{aligned}
            \sum_{i\ne j}\ell_z(t^{(m)}_i,R_i;t^{(m)}_j,R_j)
             & =\sum_{i\ne j}\ell_z^{\mathrm{FF}}(O_i,O_j)+n\sum_{i\in\mathcal M}L_{i,z}^{\mathrm{pre}} \\
             & \quad+n\sum_{i\in\mathcal M_m}d_{i,z}-z\biggl(\binom M2-\binom{m}{2}\biggr).
        \end{aligned}
    \]
    For an $m$ that minimizes the right-hand side, the two statements give~\eqref{eq:sample-separation}, and $t^{(m)}$ is a minimizing vector.

    To prove the first statement, fix $t\in\mathcal T_n$.
    As in~\eqref{eq:pair-type-decomposition}, the pair sum splits into pairs of fixed individuals, mixed pairs, and pairs of early-censored individuals:
    \begin{equation}\label{eq:sample-pair-sum-split}
        \begin{aligned}
            \sum_{i\ne j}\ell_z(t_i,R_i;t_j,R_j)
             & =\sum_{i\ne j}\ell_z^{\mathrm{FF}}(O_i,O_j)
            +\sum_{i\in\mathcal M}\sum_{j\notin\mathcal M}\ell_z^{\mathrm{mix}}(t_i,R_i;O_j)                       \\
             & \quad+\sum_{i,j\in\mathcal M,\ i\ne j}\ell_z(t_i,R_i;t_j,R_j).
        \end{aligned}
    \end{equation}
    By~\eqref{eq:mixed-pair-contribution}, $\ell_z^{\mathrm{mix}}(t,r;O_j)=0$ for every $j\in\mathcal M$.
    Hence the inner sum of the second term equals the first term $\sum_{j\ne i}\ell_z^{\mathrm{mix}}(t_i,R_i;O_j)$ of $nL_{i,z}(t_i)$ in~\eqref{eq:sample-individual-contribution}.
    For $i\in\mathcal M$, we have $t_i>Y_i$.
    If $t_i<\tau$, then $t_i\ne b_k$ for every $k$, because $b_k=Y_j=t_j$ for a fixed individual $j$ and the components of $t$ before $\tau$ are distinct.
    Hence either $t_i\ge\tau$ or $t_i\in B_{k_i}=(b_{k_i-1},b_{k_i})$ for exactly one block, and in the latter case $b_{k_i}>t_i>Y_i$ gives $k_i\ge k_i^{\mathrm{first}}$.
    The mixed-pair contributions of $i$ depend only on this classification:
    \[
        \sum_{j\notin\mathcal M}\ell_z^{\mathrm{mix}}(t_i,R_i;O_j)
        =
        \begin{cases}
            \sum_{j\notin\mathcal M}\ell_z^{\mathrm{mix}}(s,R_i;O_j)\ \text{for every }s\in B_{k_i}^{\mathrm{tail}}, & t_i\in B_{k_i}, \\
            nL_{i,z}^{\mathrm{post}},                                                                     & t_i\ge\tau.
        \end{cases}
    \]
    The first case holds because the first term of $L_{i,z}(t)$ in~\eqref{eq:sample-individual-contribution} is constant within $B_{k_i}$, as shown in Section~\ref{subsec:estimators}, and its right-hand side is the first term of $nL_{i,z}(k_i)$ in~\eqref{eq:sample-block-costs}.
    The second case is~\eqref{eq:sample-moving-difference}, whose value is the same for every time at or after $\tau$.

    We now bound the third term of~\eqref{eq:sample-pair-sum-split} below.
    Let $\mathcal M^{\mathrm{post}}=\{i\in\mathcal M:t_i\ge\tau\}$.
    By the definition $\ell_z(t,r;t',r')=A_\tau(t,t')(\mathbf1\{r>r'\}-z)$, the third term splits into a numerator part and a denominator part:
    \[
        \sum_{i,j\in\mathcal M,\ i\ne j}\ell_z(t_i,R_i;t_j,R_j)
        =\sum_{i,j\in\mathcal M,\ i\ne j}A_\tau(t_i,t_j)\mathbf1\{R_i>R_j\}
        -z\sum_{i,j\in\mathcal M,\ i\ne j}A_\tau(t_i,t_j).
    \]
    For the denominator part, take $i\ne j$ in $\mathcal M$.
    If $t_i<\tau$ or $t_j<\tau$, the two times differ, so $A_\tau(t_i,t_j)+A_\tau(t_j,t_i)=1$; if $t_i,t_j\ge\tau$, both terms are zero.
    Counting unordered pairs gives
    \[
        \sum_{i,j\in\mathcal M,\ i\ne j}A_\tau(t_i,t_j)=\binom M2-\binom{\#\mathcal M^{\mathrm{post}}}2.
    \]
    For the numerator part, as in~\ref{item:numerator-bound}, we count only the pairs that are concordant for every event time of $j$ consistent with its censoring time $Y_j$.
    If $t_i\in B_{k_i}$, $k_i<k_j^{\mathrm{first}}$, and $R_i>R_j$, then
    \[
        t_i<b_{k_i}\le Y_j<t_j,
    \]
    so $A_\tau(t_i,t_j)\mathbf1\{R_i>R_j\}=1$ wherever $i$ lies in $B_{k_i}$ and wherever $j$ is placed, including at or after $\tau$.
    If individual 1 in Fig.~\ref{fig:sample-blocks} is placed in $B_1$, then $t_1<b_1<Y_2<t_2$ wherever individual 2 is placed, so the pair is concordant if $R_1>R_2$.
    Each such pair is counted once, for its earlier member $i$, and the other terms of the numerator part are nonnegative, so
    \[
        \sum_{i,j\in\mathcal M,\ i\ne j}A_\tau(t_i,t_j)\mathbf1\{R_i>R_j\}
        \ge\sum_{i\in\mathcal M\setminus\mathcal M^{\mathrm{post}}}\#\{j\in\mathcal M:k_j^{\mathrm{first}}>k_i,\ R_j<R_i\}.
    \]
    The summand on the right is the second term of $nL_{i,z}(k_i)$ in~\eqref{eq:sample-block-costs}.
    By the previous paragraph, the mixed-pair contributions of $i$ are the first term of $nL_{i,z}(k_i)$ if $i\notin\mathcal M^{\mathrm{post}}$ and $nL_{i,z}^{\mathrm{post}}$ if $i\in\mathcal M^{\mathrm{post}}$.
    Substituting these bounds into~\eqref{eq:sample-pair-sum-split}, and then using $L_{i,z}(k_i)\ge L_{i,z}^{\mathrm{pre}}$ from~\eqref{eq:sample-pre-minimum}, $L_{i,z}^{\mathrm{post}}=L_{i,z}^{\mathrm{pre}}+d_{i,z}$ from~\eqref{eq:sample-moving-difference}, and the choice of $\mathcal M_m$ as the $m$ smallest moving differences with $m=\#\mathcal M^{\mathrm{post}}$, gives
    \[
        \begin{aligned}
            \sum_{i\ne j}\ell_z(t_i,R_i;t_j,R_j)
             & \ge\sum_{i\ne j}\ell_z^{\mathrm{FF}}(O_i,O_j)
            +n\sum_{i\in\mathcal M\setminus\mathcal M^{\mathrm{post}}}L_{i,z}(k_i)
            +n\sum_{i\in\mathcal M^{\mathrm{post}}}L_{i,z}^{\mathrm{post}}                                       \\
             & \quad-z\biggl(\binom M2-\binom{\#\mathcal M^{\mathrm{post}}}2\biggr)                             \\
             & \ge\sum_{i\ne j}\ell_z^{\mathrm{FF}}(O_i,O_j)+n\sum_{i\in\mathcal M}L_{i,z}^{\mathrm{pre}}
            +n\sum_{i\in\mathcal M^{\mathrm{post}}}d_{i,z}
            -z\biggl(\binom M2-\binom{m}2\biggr)                                                                 \\
             & \ge\sum_{i\ne j}\ell_z^{\mathrm{FF}}(O_i,O_j)+n\sum_{i\in\mathcal M}L_{i,z}^{\mathrm{pre}}
            +n\sum_{i\in\mathcal M_m}d_{i,z}
            -z\biggl(\binom M2-\binom{m}2\biggr).
        \end{aligned}
    \]
    The last line is at least its minimum over $m=0,\ldots,M$, which is the right-hand side of the first statement.
    Since $t\in\mathcal T_n$ was arbitrary, this proves the first statement.

    We now prove the second statement.
    Fix $m$.
    The statement has two parts, $t^{(m)}\in\mathcal T_n$ and the equality for its pair sum, and we first prove $t^{(m)}\in\mathcal T_n$.
    For $i\in\mathcal M\setminus\mathcal M_m$, let $k_i$ be the latest block minimizing $L_{i,z}(k)$ over $k\ge k_i^{\mathrm{first}}$.
    By the construction in Theorem~\ref{thm:sample-separation}, the components of $t^{(m)}$ are given by
    \[
        \begin{cases}
            t^{(m)}_i=Y_i,                              & \Delta_i=1,                     \\
            t^{(m)}_i>Y_i,                              & \Delta_i=0,\ Y_i\ge\tau,        \\
            t^{(m)}_i\ge\tau,                           & i\in\mathcal M_m,               \\
            t^{(m)}_i\in B_{k_i}^{\mathrm{tail}}, & i\in\mathcal M\setminus\mathcal M_m,
        \end{cases}
    \]
    and $t^{(m)}_i<t^{(m)}_j$ whenever $i,j\in\mathcal M\setminus\mathcal M_m$, $k_i=k_j$, and $R_i<R_j$.
    The observed events keep $t^{(m)}_i=Y_i$, so by the definition of $\mathcal T_n$ in Section~\ref{subsec:estimators}, $t^{(m)}\in\mathcal T_n$ holds if every censored component is later than its censoring time and the components before $\tau$ are distinct.
    We check these two conditions in turn.
    First, every censored component is later than its censoring time.
    In the second case this holds by construction, and in the third case $t^{(m)}_i\ge\tau>Y_i$ because $i$ is censored before $\tau$.
    In the fourth case, $k_i\ge k_i^{\mathrm{first}}$ gives $Y_i<b_{k_i}$, so either $Y_i\le b_{k_i-1}$ or $Y_i\in B_{k_i}$.
    In both cases $Y_i$ is at most the left endpoint of $B_{k_i}^{\mathrm{tail}}$ in~\eqref{eq:sample-block-tail}, and hence
    \[
        Y_i\le\max\bigl(\{b_{k_i-1}\}\cup\{Y_j:j\in\mathcal M,\ Y_j\in B_{k_i}\}\bigr)<t^{(m)}_i.
    \]
    Second, the components before $\tau$ are distinct.
    Each censoring time in the maximum of~\eqref{eq:sample-block-tail} lies in $B_k$, so for every $k$,
    \[
        \max\bigl(\{b_{k-1}\}\cup\{Y_j:j\in\mathcal M,\ Y_j\in B_k\}\bigr)<b_k,
    \]
    and $B_k^{\mathrm{tail}}$ is a nonempty open interval.
    Since the scores are distinct by~\ref{cond:sample-scores}, distinct times in increasing score order can be chosen in each $B_k^{\mathrm{tail}}$.
    Individuals 2 and 3 in Fig.~\ref{fig:sample-blocks} can both be placed in $B_2^{\mathrm{tail}}=(Y_3,b_2)$, and either event order can be realized there.
    The components before $\tau$ are the observed event times $b_1,\ldots,b_{n_{\mathrm{ee}}}$, which are distinct by~\ref{cond:sample-event-times}, and the components $t^{(m)}_i$ with $i\in\mathcal M\setminus\mathcal M_m$, which lie in the disjoint open blocks and are distinct within each block.
    The open blocks contain no $b_k$, so all these components are distinct, and $t^{(m)}\in\mathcal T_n$.

    It remains to prove the equality for the pair sum of $t^{(m)}$, and for this we compare early-censored individuals by score.
    Let $i,j\in\mathcal M$ with $R_i>R_j$.
    For $\max(k_i^{\mathrm{first}},k_j^{\mathrm{first}})\le k<k'$, and for every $k\ge\max(k_i^{\mathrm{first}},k_j^{\mathrm{first}})$,
    \begin{align}
        L_{i,z}(k')-L_{i,z}(k)             & \le L_{j,z}(k')-L_{j,z}(k),\label{eq:sample-position-score-order}              \\
        L_{i,z}^{\mathrm{post}}-L_{i,z}(k) & \le L_{j,z}^{\mathrm{post}}-L_{j,z}(k).\label{eq:sample-after-tau-score-order}
    \end{align}
    These are the finite-sample counterparts of~\eqref{eq:position-score-order} and~\eqref{eq:after-tau-score-order} in Lemma~\ref{lem:score-ordering}, and we prove them in the same way, by showing that each difference is nonincreasing in the score.
    Consider an early-censored individual with score $r$.
    By~\eqref{eq:sample-block-costs}, moving its event time from $B_k^{\mathrm{tail}}$ to $B_{k'}^{\mathrm{tail}}$ changes the contributions of only two groups of partners $h$:
    \begin{itemize}
        \item fixed partners with an observed event in $[b_k,b_{k'})$: the contribution changes from $\mathbf1\{r>R_h\}-z$ to $\mathbf1\{R_h>r\}-z$;
        \item early-censored partners with $k<k_h^{\mathrm{first}}\le k'$: the count $\mathbf1\{R_h<r\}$ is removed.
    \end{itemize}
    By~\eqref{eq:sample-block-costs} and~\eqref{eq:sample-moving-difference}, moving the event time from $B_k^{\mathrm{tail}}$ to $\tau$ or later changes the contributions of three groups:
    \begin{itemize}
        \item fixed partners with an observed event in $[b_k,\tau)$: the same change as above;
        \item fixed partners with $Y_h\ge\tau$: the contribution $\mathbf1\{r>R_h\}-z$ is removed;
        \item early-censored partners with $k_h^{\mathrm{first}}>k$: the count $\mathbf1\{R_h<r\}$ is removed.
    \end{itemize}
    Each change is nonincreasing in $r$.
    Neither $i$ nor $j$ is among these partners, because $k_i^{\mathrm{first}}\le k$ and $k_j^{\mathrm{first}}\le k$.
    Hence both sides of~\eqref{eq:sample-position-score-order} and of~\eqref{eq:sample-after-tau-score-order} are averages of the same changes evaluated at $R_i$ and at $R_j$, and $R_i>R_j$ gives both inequalities.

    We now show that, in this vector, every concordant pair of early-censored individuals is one of the pairs counted in the second paragraph.
    Let $i,j\in\mathcal M$ with $t_i<t_j$ and $R_i>R_j$, so that the ordered pair $(i,j)$ is concordant.
    If $t_i\ge\tau$, the pair has $A_\tau=0$ and adds nothing, so we may assume that $i$ lies in a block $B_{k_i}$, where $k_i$ is the latest block minimizing $L_{i,z}(k)$.
    Suppose that the pair is not counted, that is, $k_j^{\mathrm{first}}\le k_i$, so that $B_{k_i}$ meets $(Y_j,\tau)$.
    Three cases remain, and each leads to a contradiction.
    \begin{itemize}
        \item If $j$ lies in $B_{k_i}$, the increasing score order within the block gives $R_i<R_j$.
        \item If $j$ lies in a later block $B_{k_j}$, both $k_i$ and $k_j$ are at least $\max(k_i^{\mathrm{first}},k_j^{\mathrm{first}})$.
              The optimality of $k_i$ for $i$,~\eqref{eq:sample-position-score-order}, and the optimality of $k_j$ for $j$ give
              \[
                  0\le L_{i,z}(k_j)-L_{i,z}(k_i)\le L_{j,z}(k_j)-L_{j,z}(k_i)\le0.
              \]
              Hence $k_j$ also minimizes $L_{i,z}(k)$, which contradicts the choice of the latest minimizing block for $i$.
        \item If $j$ lies at or after $\tau$, then $j\in\mathcal M_m$ and $i\notin\mathcal M_m$.
              Since $k_i$ minimizes $L_{i,z}(k)$ and $L_{j,z}(k_i)\ge L_{j,z}^{\mathrm{pre}}$,~\eqref{eq:sample-after-tau-score-order} with $k=k_i$ gives
              \[
                  d_{i,z}=L_{i,z}^{\mathrm{post}}-L_{i,z}(k_i)\le L_{j,z}^{\mathrm{post}}-L_{j,z}(k_i)\le L_{j,z}^{\mathrm{post}}-L_{j,z}^{\mathrm{pre}}=d_{j,z}.
              \]
              Since $\mathcal M_m$ consists of the $m$ smallest moving differences and prefers the higher score among equal values, it contains $i$ whenever it contains $j$.
    \end{itemize}
    Every inequality in the second paragraph is therefore an equality for this vector.
    The count of ordered pairs with $A_\tau=1$ is exact with $\#\mathcal M^{\mathrm{post}}=m$, each individual in a block contributes $nL_{i,z}(k_i)=nL_{i,z}^{\mathrm{pre}}$, each member of $\mathcal M_m$ contributes $nL_{i,z}^{\mathrm{post}}$, and the numerator of early-censored pairs consists of the counted concordances.
    Hence the pair sum equals the terms outside the minimum in~\eqref{eq:sample-separation} plus the expression in braces for this $m$.
    For a minimizing $m$, this vector attains the lower bound, which proves~\eqref{eq:sample-separation} and the last statement of the theorem.
\end{proof}

We next prove Proposition~\ref{prop:sample-direct-endpoint}.
For each $m$, the proof evaluates the pair sum at the vector $t^{(m)}$ from the second statement in the proof of Theorem~\ref{thm:sample-separation} for every $z$ at once.

\begin{proof}[Proof of Proposition~\ref{prop:sample-direct-endpoint}]
    We work on the event where~\ref{cond:sample-event-times}--\ref{cond:sample-event-censoring} hold, which has probability one, and the conclusions below hold for every $z\in[0,1]$ on this event.
    Fix $m\in\{0,\ldots,M\}$, and let $t^{(m)}$ be a vector constructed in Theorem~\ref{thm:sample-separation} at $z=0$.
    We show that $t^{(m)}$ is also a vector constructed in the theorem at every $z\in[0,1]$, and that
    \begin{equation}\label{eq:sample-pair-sum-lines}
        \sum_{i\ne j}\ell_z\bigl(t_i^{(m)},R_i;t_j^{(m)},R_j\bigr)=N_m-zD_m,
        \qquad z\in[0,1].
    \end{equation}
    Minimizing over $m$ then gives~(i), and the sign of $N_m-zD_m$ gives~(ii).

    The construction depends on $z$ only through $L_{i,z}(k)$ and $d_{i,z}$, so we compute how $z$ enters these quantities.
    Fix $i\in\mathcal M$ and a fixed individual $j\notin\mathcal M$, whose event time is $Y_j$ if $\Delta_j=1$ and later than $Y_j\ge\tau$ otherwise.
    For an event time $t$ of $i$, the two orders of the pair give
    \[
        A_\tau(t,t_j)+A_\tau(t_j,t)=
        \begin{cases}
            1,                            & t\in B_k\ \text{for some }k, \\
            \Delta_j\mathbf1\{Y_j<\tau\}, & t\ge\tau.
        \end{cases}
    \]
    In the first case, $t<\tau$ and $t\ne t_j$, because $t_j$ is either an endpoint $b_k$ or at least $\tau$, so exactly one order has its earlier time before $\tau$.
    In the second case, $A_\tau(t,t_j)=0$, and $A_\tau(t_j,t)=1$ exactly when $t_j<\tau$, that is, when $\Delta_j=1$ and $Y_j<\tau$.
    By~\eqref{eq:mixed-pair-contribution}, $\ell_z^{\mathrm{mix}}(t,R_i;O_j)$ adds $-z$ for each of these orders and is zero for $j\in\mathcal M$.
    The second term in~\eqref{eq:sample-block-costs} does not involve $z$, and the sum in~\eqref{eq:sample-moving-difference} runs over the $n_{\mathrm{ee}}$ fixed individuals with $\Delta_j=1$ and $Y_j<\tau$.
    Hence, for every $k\ge k_i^{\mathrm{first}}$,
    \begin{equation}\label{eq:sample-common-shifts}
        \begin{aligned}
            L_{i,z}(k)              & =L_{i,0}(k)-z(n-M)/n,                                                                   \\
            L_{i,z}^{\mathrm{post}} & =L_{i,0}^{\mathrm{post}}-\frac zn\sum_{j\notin\mathcal M}\Delta_j\mathbf1\{Y_j<\tau\}
            =L_{i,0}^{\mathrm{post}}-zn_{\mathrm{ee}}/n,                                                                      \\
            L_{i,z}^{\mathrm{pre}}  & =\min_{k\ge k_i^{\mathrm{first}}}\{L_{i,0}(k)-z(n-M)/n\}=L_{i,0}^{\mathrm{pre}}-z(n-M)/n, \\
            d_{i,z}                 & =L_{i,z}^{\mathrm{post}}-L_{i,z}^{\mathrm{pre}}=d_{i,0}+z(n-M-n_{\mathrm{ee}})/n.
        \end{aligned}
    \end{equation}
    Each shift is the same for every early-censored individual $i$ and every $k\ge k_i^{\mathrm{first}}$.

    The common shifts in~\eqref{eq:sample-common-shifts} preserve every choice in the construction.
    For $i,j\in\mathcal M$,
    \[
        \max\operatorname*{arg\,min}_{k\ge k_i^{\mathrm{first}}}L_{i,z}(k)=\max\operatorname*{arg\,min}_{k\ge k_i^{\mathrm{first}}}L_{i,0}(k),
        \qquad
        d_{i,z}-d_{j,z}=d_{i,0}-d_{j,0}.
    \]
    The first identity shows that the latest minimizing block of each individual does not depend on $z$.
    The second shows that the order of the moving differences and their ties do not depend on $z$, so $\mathcal M_m$, which prefers the higher score among equal values, does not depend on $z$ either.
    The order within each block uses only the scores.
    Hence the components of $t^{(m)}$ satisfy the four cases and the within-block order in the proof of Theorem~\ref{thm:sample-separation} at every $z\in[0,1]$, so $t^{(m)}$ is a vector constructed in the theorem at every $z$.
    The construction leaves the times within each $B_k^{\mathrm{tail}}$ and the times at or after $\tau$ free, but $N_m$ and $D_m$ do not depend on this choice.
    If $s$ and $s'$ are two vectors constructed at $z=0$, both are constructed at every $z$, so by the second statement in the proof of Theorem~\ref{thm:sample-separation} their pair sums equal the same expression for every $z\in[0,1]$.
    By the definition of $\ell_z$, the pair sum at $s$ is an affine function of $z$ with intercept $\sum_{i\ne j}A_\tau(s_i,s_j)\mathbf1\{R_i>R_j\}$ and slope $-\sum_{i\ne j}A_\tau(s_i,s_j)$, and likewise for $s'$.
    Two affine functions that agree on $[0,1]$ have the same intercept and slope, so $s$ and $s'$ give the same $N_m$ and $D_m$.

    We now prove~(i).
    Since $\ell_z(t,r;t',r')=A_\tau(t,t')(\mathbf1\{r>r'\}-z)$, the definitions of $N_m$ and $D_m$ give~\eqref{eq:sample-pair-sum-lines}:
    \[
        \sum_{i\ne j}\ell_z\bigl(t_i^{(m)},R_i;t_j^{(m)},R_j\bigr)
        =\sum_{i\ne j}A_\tau\bigl(t_i^{(m)},t_j^{(m)}\bigr)\mathbf1\{R_i>R_j\}
        -z\sum_{i\ne j}A_\tau\bigl(t_i^{(m)},t_j^{(m)}\bigr)
        =N_m-zD_m.
    \]
    Since $t^{(m)}$ is constructed at $z$, the second statement in the proof of Theorem~\ref{thm:sample-separation} gives
    \[
        N_m-zD_m
        =\sum_{i\ne j}\ell_z^{\mathrm{FF}}(O_i,O_j)+n\sum_{i\in\mathcal M}L_{i,z}^{\mathrm{pre}}
        +n\sum_{i\in\mathcal M_m}d_{i,z}-z\biggl(\binom M2-\binom{m}{2}\biggr).
    \]
    Taking the minimum over $m$ and using~\eqref{eq:inference-sample-criterion} and~\eqref{eq:sample-separation}, we obtain
    \[
        \begin{aligned}
            n(n-1)H_n(z)
             & =\min_{t\in\mathcal T_n}\sum_{i\ne j}\ell_z(t_i,R_i;t_j,R_j)                                         \\
             & =\sum_{i\ne j}\ell_z^{\mathrm{FF}}(O_i,O_j)+n\sum_{i\in\mathcal M}L_{i,z}^{\mathrm{pre}}
            +\min_{0\le m\le M}\biggl\{n\sum_{i\in\mathcal M_m}d_{i,z}-z\biggl(\binom M2-\binom{m}{2}\biggr)\biggr\} \\
             & =\min_{0\le m\le M}(N_m-zD_m),
        \end{aligned}
    \]
    where the infimum in~\eqref{eq:inference-sample-criterion} is a minimum by Theorem~\ref{thm:sample-separation}.
    This proves~(i).

    For~(ii), suppose that $a_-(O_i,O_j)=1$ for some $i\ne j$.
    By~\eqref{eq:sure-possible-pairs}, $\Delta_i=1$ and $Y_i<\tau$, and either $\Delta_j=1$ and $Y_i<Y_j$, or $\Delta_j=0$ and $Y_i\le Y_j$.
    Every $t\in\mathcal T_n$ therefore has $t_i=Y_i<\tau$ and $t_i<t_j$, so $A_\tau(t_i,t_j)=1$.
    Since the indicator in $N_m$ is at most one,
    \[
        D_m\ge A_\tau\bigl(t_i^{(m)},t_j^{(m)}\bigr)=1,
        \qquad
        0\le N_m\le D_m,
        \qquad
        0\le\min_{0\le m\le M}\frac{N_m}{D_m}\le1.
    \]
    To locate the root, we factor out the positive $D_m$ in~(i),
    \[
        n(n-1)H_n(z)=\min_{0\le m\le M}D_m\biggl(\frac{N_m}{D_m}-z\biggr),
    \]
    so each term has the sign of $N_m/D_m-z$.
    If $z$ is below the minimum ratio, every term is positive; if $z$ equals it, every term is nonnegative and the term with an index $m$ attaining the minimum ratio is zero; and if $z$ exceeds it, that term is negative.
    Hence, for $z\in[0,1]$,
    \[
        n(n-1)H_n(z)
        \begin{cases}
            >0, & z<\min_{0\le m\le M}N_m/D_m, \\
            =0, & z=\min_{0\le m\le M}N_m/D_m, \\
            <0, & z>\min_{0\le m\le M}N_m/D_m.
        \end{cases}
    \]
    Thus $\min_{0\le m\le M}N_m/D_m$ is the unique root of $H_n$ on $[0,1]$, which is the lower-bound estimator $\widehat{\underline{\operatorname C}}_\tau$ defined in Section~\ref{subsec:estimators}, and this proves~\eqref{eq:sample-direct-endpoint}.
\end{proof}

Algorithm~\ref{alg:lower-endpoint-estimator} computes the lower-bound estimator~\eqref{eq:sample-direct-endpoint} from the sample, and Proposition~\ref{prop:sample-algorithm} shows that it does so in $O(n\log n)$ operations.
By~\eqref{eq:sample-common-shifts}, the latest minimizing blocks and the order of the moving differences, including ties, are the same at every $z$ as at $z=0$, so the algorithm uses $z=0$.

The algorithm uses the integer counts $N_i^{\mathrm{pre}}=nL_{i,0}^{\mathrm{pre}}$ and $N_i^{\mathrm{post}}=nL_{i,0}^{\mathrm{post}}$, and their difference $\Delta N_i=nd_{i,0}$.

\begin{algorithm}[tb]
    \caption{Computation of the lower-bound estimator}\label{alg:lower-endpoint-estimator}
    \begin{algorithmic}[1]
        \Require sample $(Y_i,\Delta_i,R_i)_{i=1}^n$ with $n\ge2$ satisfying~\ref{cond:sample-event-times}--\ref{cond:sample-event-censoring}, and $\tau$
        \Ensure $\widehat{\underline{\operatorname C}}_\tau$ if $a_-(O_i,O_j)=1$ for some $i\ne j$; otherwise undefined
        \State In one pass, count $n_{\mathrm{ee}}$ and find $\max_jY_j$ and, if $n_{\mathrm{ee}}>0$, $\min\{Y_i:\Delta_i=1,\ Y_i<\tau\}$
        \If{$n_{\mathrm{ee}}=0$}
        \State \Return undefined
        \EndIf
        \If{$\min\{Y_i:\Delta_i=1,\ Y_i<\tau\}\ge\max_jY_j$}
        \State \Return undefined
        \EndIf
        \State Sort the observed event times before $\tau$ as $b_1<\cdots<b_{n_{\mathrm{ee}}}$, and let $R_{b_l}$ be the score of the individual with event time $b_l$
        \State Precompute score ranks and cumulative counts of fixed individuals and of observed events before $\tau$ in score order
        \State Compute $N_{\mathrm{FF}}$ in~\eqref{eq:sample-fixed-concordances}
        \State For $i\in\mathcal M$, set $k_i^{\mathrm{first}}\gets1+\#\{l:b_l<Y_i\}$ by binary search
        \State $W(k)\gets k-1$ for $k=1,\ldots,n_{\mathrm{ee}}+1$
        \For{events at times $b_l$ and individuals $i\in\mathcal M$ in increasing score order}
        \If{the current element is the event at $b_l$}
        \State $W(k)\gets W(k)-2$ for $k>l$
        \Else
        \State $k_i^*\gets$ largest minimizer of $W(k)$ over $k\ge k_i^{\mathrm{first}}$
        \State $N_i^{\mathrm{pre}}\gets\#\{j\notin\mathcal M:R_j<R_i\}+\#\{j\in\mathcal M:R_j<R_i,\ k_j^{\mathrm{first}}>1\}+W(k_i^*)$
        \State $W(k)\gets W(k)-1$ for $k\ge k_i^{\mathrm{first}}$ if $k_i^{\mathrm{first}}>1$
        \EndIf
        \EndFor
        \State $N_i^{\mathrm{post}}\gets\#\{l:R_{b_l}>R_i\}$ and $\Delta N_i\gets N_i^{\mathrm{post}}-N_i^{\mathrm{pre}}$ for $i\in\mathcal M$
        \State Sort $\mathcal M$ by increasing $\Delta N_i$, higher score first among ties
        \State Compute prefix sums of the sorted $\Delta N_i$ and the total $\sum_{i\in\mathcal M}N_i^{\mathrm{pre}}$
        \For{$m=0,\ldots,M$}
        \State $N_m\gets N_{\mathrm{FF}}+\sum_{i\in\mathcal M}N_i^{\mathrm{pre}}+\sum_{i\in\mathcal M_m}\Delta N_i$
        \State $D_m\gets\binom n2-\binom{n-M-n_{\mathrm{ee}}+m}{2}$
        \EndFor
        \State \Return $\min_{0\le m\le M}N_m/D_m$
    \end{algorithmic}
\end{algorithm}

\begin{proposition}\label{prop:sample-algorithm}
    Suppose that a sample of size $n\ge2$ satisfies~\ref{cond:sample-event-times}--\ref{cond:sample-event-censoring}.
    If $a_-(O_i,O_j)=1$ for some $i\ne j$, Algorithm~\ref{alg:lower-endpoint-estimator} returns the lower-bound estimator~\eqref{eq:sample-direct-endpoint}; otherwise it returns undefined.
    In either case, it takes $O(n\log n)$ comparisons and arithmetic operations.
\end{proposition}

\begin{proof}[Proof of Proposition~\ref{prop:sample-algorithm}]

    Algorithm~\ref{alg:lower-endpoint-estimator} passes its two tests exactly when there is an observed event before $\tau$ and the earliest such time is smaller than the largest observed time, which is the condition in Proposition~\ref{prop:sample-direct-endpoint}(ii).
    By~\eqref{eq:sure-possible-pairs}, $a_-(O_i,O_j)=1$ requires $\Delta_i=1$, $Y_i<\tau$, and $Y_i\le Y_j$, with $Y_i<Y_j$ if $\Delta_j=1$.
    Under~\ref{cond:sample-event-times} and~\ref{cond:sample-event-censoring}, an observed event time before $\tau$ equals no other $Y_j$, so
    \[
        \begin{aligned}
            \exists\, i\ne j:\ a_-(O_i,O_j)=1
             & \iff\exists\, i\ne j:\ \Delta_i=1,\ Y_i<\tau,\ Y_i<Y_j                                         \\
             & \iff n_{\mathrm{ee}}>0\ \text{and}\ \min_{i:\,\Delta_i=1,\ Y_i<\tau}Y_i<\max_{1\le j\le n}Y_j.
        \end{aligned}
    \]
    In the last condition, the maximum is attained by an individual other than the one attaining the minimum, because the two values differ.
    When $n_{\mathrm{ee}}=0$, the condition fails without the minimum, and the algorithm returns undefined at its first test.
    One pass over the sample gives $n_{\mathrm{ee}}$ and both extremes, so the tests take $O(n)$ operations.
    Hence Algorithm~\ref{alg:lower-endpoint-estimator} returns undefined exactly when $a_-(O_i,O_j)=0$ for all $i\ne j$.

    For samples that pass the tests, we show that the sweep returns $N_i^{\mathrm{pre}}=nL_{i,0}^{\mathrm{pre}}$ by expressing $nL_{i,0}(k)$ in~\eqref{eq:sample-block-costs} as a count.
    Fix $i\in\mathcal M$ and $k\ge k_i^{\mathrm{first}}$, and take $t\in B_k^{\mathrm{tail}}$.
    A fixed partner with event time $b_l$ is earlier than $t$ when $l<k$ and later when $l\ge k$, and a fixed partner with $Y_j\ge\tau$ is always later.
    Hence, by~\eqref{eq:mixed-pair-contribution} and~\eqref{eq:sample-block-costs},
    \begin{equation*}
        \begin{aligned}
            nL_{i,0}(k) & =\#\{l<k:R_{b_l}>R_i\}+\#\{l\ge k:R_{b_l}<R_i\}+\#\{j\notin\mathcal M:Y_j\ge\tau,\ R_j<R_i\} \\
                       & \quad+\#\{j\in\mathcal M:k_j^{\mathrm{first}}>k,\ R_j<R_i\}.
        \end{aligned}
    \end{equation*}
    The right-hand side is also defined for the blocks $k<k_i^{\mathrm{first}}$, which lie entirely before $Y_i$, and for these blocks we define $nL_{i,0}(k)$ by the right-hand side.
    To compare blocks, it suffices to track the differences from the value at $k=1$.
    At $k=1$ the first count is empty, and the second and third counts together are $\#\{j\notin\mathcal M:R_j<R_i\}$.
    Subtracting the value at $k=1$ from the value at $k$ gives, since the scores are distinct by~\ref{cond:sample-scores},
    \begin{equation}\label{eq:sample-sweep-invariant}
        \begin{aligned}
            n\{L_{i,0}(k)-L_{i,0}(1)\} & =(k-1)-2\#\{l<k:R_{b_l}<R_i\}                                     \\
                                  & \quad-\#\{j\in\mathcal M:R_j<R_i,\ 1<k_j^{\mathrm{first}}\le k\}.
        \end{aligned}
    \end{equation}
    The sweep keeps $W(k)$ equal to the right-hand side of~\eqref{eq:sample-sweep-invariant} immediately before querying $i$, as shown in the next paragraph.
    Then the query of $i$ gives
    \[
        \begin{aligned}
            nL_{i,0}(k)             & =\#\{j\notin\mathcal M:R_j<R_i\}+\#\{j\in\mathcal M:R_j<R_i,\ k_j^{\mathrm{first}}>1\}+W(k),\qquad k\ge k_i^{\mathrm{first}}, \\
            k_i^*                  & =\max\operatorname*{arg\,min}_{k\ge k_i^{\mathrm{first}}}W(k)
            =\max\operatorname*{arg\,min}_{k\ge k_i^{\mathrm{first}}}L_{i,0}(k),                                                                                   \\
            N_i^{\mathrm{pre}} & =nL_{i,0}(k_i^*)
            =\#\{j\notin\mathcal M:R_j<R_i\}+\#\{j\in\mathcal M:R_j<R_i,\ k_j^{\mathrm{first}}>1\}+W(k_i^*),
        \end{aligned}
    \]
    so $k_i^*$ is the latest minimizing block and the value assigned to $N_i^{\mathrm{pre}}$ in Algorithm~\ref{alg:lower-endpoint-estimator} is correct.

    The initialization and the two updates keep $W(k)$ equal to the right-hand side of~\eqref{eq:sample-sweep-invariant} immediately before each query.
    At the start no element has been visited, and $W(k)=k-1$.
    By the two updates in Algorithm~\ref{alg:lower-endpoint-estimator}, each visit changes $W(k)$ by
    \[
        \begin{cases}
            -2\,\mathbf1\{l<k\},                      & \text{at the visit of the event at }b_l,  \\
            -\mathbf1\{1<k_j^{\mathrm{first}}\le k\}, & \text{after the query of }j\in\mathcal M.
        \end{cases}
    \]
    Because the sweep visits elements in increasing score order and the scores are distinct, the elements visited before the query of $i$ are exactly the events and early-censored individuals with scores lower than $R_i$.
    Adding their changes to the initial value gives, immediately before the query of $i$,
    \[
        W(k)=(k-1)-2\#\{l<k:R_{b_l}<R_i\}-\#\{j\in\mathcal M:R_j<R_i,\ 1<k_j^{\mathrm{first}}\le k\},
    \]
    which is the right-hand side of~\eqref{eq:sample-sweep-invariant}.
    Performing the update of $j$ after its query keeps $j$ out of its own count.

    The sweep and the calculation of the moving differences together take $O(n\log n)$ operations.
    The precomputed score ranks and cumulative counts give $\#\{j\notin\mathcal M:R_j<R_i\}$ and, by~\eqref{eq:sample-moving-difference} at $z=0$,
    \[
        \begin{aligned}
            N_i^{\mathrm{post}} & =nL_{i,0}^{\mathrm{post}}=\sum_{j\ne i}\Delta_j\mathbf1\{Y_j<\tau\}\mathbf1\{R_j>R_i\}=\#\{l:R_{b_l}>R_i\},                                \\
            \Delta N_i & =N_i^{\mathrm{post}}-N_i^{\mathrm{pre}}=\#\{l:R_{b_l}>R_i\}-N_i^{\mathrm{pre}},\qquad i\in\mathcal M.
        \end{aligned}
    \]
    A running count of visited early-censored individuals with $k_j^{\mathrm{first}}>1$ gives the remaining count in $N_i^{\mathrm{pre}}$.
    Since $b_k>Y_i$ exactly when $k>\#\{l:b_l<Y_i\}$ by~\ref{cond:sample-event-censoring}, each $k_i^{\mathrm{first}}$ is found by binary search in the sorted event times.
    A segment tree with lazy range additions stores, for each node, the minimum of $W$ and its largest minimizing index, keeping the larger index when two children have the same minimum.
    It answers each range addition and each query in $O(\log n)$ operations.

    Using the same score ranks, we count the concordant pairs of fixed individuals.
    For a pair of fixed individuals with $A_\tau=1$, the earlier member has an observed event before $\tau$, and the later member is any fixed individual with a larger observed time, so
    \begin{equation}\label{eq:sample-fixed-concordances}
        N_{\mathrm{FF}}=\sum_{i\ne j}\ell_0^{\mathrm{FF}}(O_i,O_j)
        =\sum_{i:\,\Delta_i=1,\ Y_i<\tau}\#\{j\notin\mathcal M:Y_j>Y_i,\ R_j<R_i\}.
    \end{equation}
    To evaluate this sum, first insert all fixed individuals with $Y_j\ge\tau$ into a Fenwick tree~\parencite{1994Fenwick_NewDataStructure}, which stores cumulative counts by score rank.
    Then process only the observed events before $\tau$, in decreasing time order, querying the number of inserted individuals with lower score before inserting each event.
    When the event of $i$ is queried, the tree contains exactly the fixed individuals with $Y_j>Y_i$, so the sum of the queries is $N_{\mathrm{FF}}$, and the procedure takes $O(n\log n)$ operations.

    The counts computed above give $N_m$ and $D_m$, from which Algorithm~\ref{alg:lower-endpoint-estimator} obtains the lower-bound estimate.
    Sorting $\mathcal M$ by increasing $\Delta N_i=nd_{i,0}$, with the higher score first among ties, puts the members of the set $\mathcal M_m$ of Theorem~\ref{thm:sample-separation} at $z=0$ in the first $m$ positions.
    For the numerator, the second statement in the proof of Theorem~\ref{thm:sample-separation} at $z=0$ and~\eqref{eq:sample-pair-sum-lines} give
    \[
        \begin{aligned}
            N_m & =\sum_{i\ne j}\ell_0\bigl(t_i^{(m)},R_i;t_j^{(m)},R_j\bigr)
            =N_{\mathrm{FF}}+\sum_{i\in\mathcal M\setminus\mathcal M_m}N_i^{\mathrm{pre}}+\sum_{i\in\mathcal M_m}N_i^{\mathrm{post}} \\
                & =N_{\mathrm{FF}}+\sum_{i\in\mathcal M}N_i^{\mathrm{pre}}+\sum_{i\in\mathcal M_m}\Delta N_i.
        \end{aligned}
    \]
    For the denominator, the individuals placed at or after $\tau$ in $t^{(m)}$ are the $n-M-n_{\mathrm{ee}}$ fixed individuals with $Y_i\ge\tau$ and the $m$ members of $\mathcal M_m$.
    Every other pair has at least one time before $\tau$, and the components before $\tau$ are distinct, so exactly one of its two orders has $A_\tau=1$:
    \[
        \begin{aligned}
            A_\tau\bigl(t_i^{(m)},t_j^{(m)}\bigr)+A_\tau\bigl(t_j^{(m)},t_i^{(m)}\bigr)  & =\mathbf1\bigl\{\min\bigl(t_i^{(m)},t_j^{(m)}\bigr)<\tau\bigr\},\qquad i<j, \\
            D_m=\sum_{i<j}\mathbf1\bigl\{\min\bigl(t_i^{(m)},t_j^{(m)}\bigr)<\tau\bigr\} & =\binom n2-\binom{n-M-n_{\mathrm{ee}}+m}{2}.
        \end{aligned}
    \]
    After the moving differences are sorted, $\sum_{i\in\mathcal M_m}\Delta N_i$ is the $m$th prefix sum, so all $M+1$ values of $N_m$, $D_m$, and $N_m/D_m$ take $O(M+1)$ further operations.
    By Proposition~\ref{prop:sample-direct-endpoint}(ii), every $D_m$ is positive, and the returned value $\min_{0\le m\le M}N_m/D_m$ is the lower-bound estimator~\eqref{eq:sample-direct-endpoint}.
    Together with the tests, the sorting, the sweep, and the count of $N_{\mathrm{FF}}$, Algorithm~\ref{alg:lower-endpoint-estimator} takes $O(n\log n)$ operations.
\end{proof}

\subsection{Proofs of consistency and asymptotic normality}\label{app:asymptotic-details}
Using the sample criterion of Appendix~\ref{app:sample-computation}, we now prove the consistency and asymptotic normality of the endpoint estimators in Theorems~\ref{thm:endpoint-consistency} and~\ref{thm:endpoint-asymptotic-normality} for a fixed observed-data distribution $P$.
We work with the lower-bound estimator; the upper-bound estimator is one minus the lower-bound estimator computed with the reversed scores, so its results follow from those for the lower bound.
Assumption~\ref{assump:event-time-continuity} is imposed throughout this subsection.

Both proofs compare the roots of the population and sample criteria.
With the lower bound $\underline\theta_0$ and its estimator $\widehat{\underline\theta}$ from Section~\ref{subsec:asymptotics}, let $H$ be the bound function in~\eqref{eq:sharp-root-function}, and let $H_n$ be the sample criterion in~\eqref{eq:inference-sample-criterion}.
Then
\[
    H(\underline\theta_0)=0,\qquad H_n(\widehat{\underline\theta})=0\quad\text{whenever $\widehat{\underline\theta}$ is defined}.
\]
Each feasible sample completion gives a pair average of the form
\[
    U_n(h)=\frac{1}{n(n-1)}\sum_{i\ne j}h(O_i,O_j)
\]
over ordered pairs of distinct observations.

The proofs also share the empirical counterparts of the placement contributions in Section~\ref{subsec:optimizing-event-time-placements}.
For a function $h$ of one observation, write $P_nh=n^{-1}\sum_{i=1}^nh(O_i)$, and write $P_n\{\cdot\}$ for the empirical frequency of an event.
For $z\in[0,1]$, the empirical counterparts of $L_z$ and $L_z^{\mathrm{post}}$ are
\[
    \begin{aligned}
        \widehat L_z(t,r)               & =P_n\ell_z^{\mathrm{mix}}(t,r;\cdot)
        +P_n\{I_{\mathrm{ec}}=1,Y>t,R<r\},                                                                       \\
        \widehat L_z^{\mathrm{post}}(r) & =P_n\bigl[\Delta\mathbf1\{Y<\tau\}\bigl(\mathbf1\{R>r\}-z\bigr)\bigr].
    \end{aligned}
\]
As for $L_z$ in Section~\ref{subsec:optimizing-event-time-placements}, $\widehat L_z(t,r)$ and its integrand are evaluated at $t=\tau$ by the left limit and at the lower endpoint $t=y$ of a feasible interval by the right limit.

Lemma~\ref{lem:pointwise-criterion} shows that $H_n(z)$ converges to $H(z)$ at each fixed $z$, using the uniform convergence of the empirical placement contributions in Lemma~\ref{lem:uniform-contributions}.
The proof of Theorem~\ref{thm:endpoint-consistency} extends this convergence to all $z$ and obtains consistency of $\widehat{\underline\theta}$ without uniqueness of an optimal completion.

The asymptotic normality proof combines Lemma~\ref{lem:root-expansion}, Proposition~\ref{prop:bound-function-derivative}, and Lemma~\ref{lem:sample-criterion-linearization}.
Table~\ref{tab:asymptotic-lemma-map} summarizes the results for both proofs.

\begin{table}[tb]
    \centering\footnotesize
    \caption{Intermediate results supporting the asymptotic properties of the endpoint estimators in the main text.}
    \label{tab:asymptotic-lemma-map}
    \renewcommand{\arraystretch}{1.12}
    \begin{tabular}{@{}lp{.24\linewidth}p{.55\linewidth}@{}}
        \toprule
        \textbf{Result} & \textbf{Main-text location}                                                                                                                                                                                                                                                                                                                                                             & \textbf{Role in the proof} \\
        \midrule
        Lemma~\ref{lem:uniform-contributions}
                        & \raggedright Section~\ref{subsec:asymptotics}\newline Theorem~\ref{thm:endpoint-consistency}
                        & \raggedright Shows, for each fixed $z$, that the empirical placement contributions $\widehat L_z$ and $\widehat L_z^{\mathrm{post}}$ converge uniformly to $L_z$ and $L_z^{\mathrm{post}}$ almost surely, by finite bracketing numbers and a countable supremum. Lemma~\ref{lem:pointwise-criterion} uses this convergence, and the proof of Lemma~\ref{lem:position-approximation} reuses its measurability argument. \tabularnewline
        Lemma~\ref{lem:pointwise-criterion}
                        & \raggedright Section~\ref{subsec:asymptotics}\newline Theorem~\ref{thm:endpoint-consistency}, \eqref{eq:sample-separation}, \eqref{eq:separation}
                        & \raggedright Shows that $H_n(z)\to H(z)$ almost surely for each fixed $z$ by comparing the three terms of~\eqref{eq:sample-separation} and~\eqref{eq:separation}. The proof of Theorem~\ref{thm:endpoint-consistency} extends this convergence to all $z$ through the Lipschitz continuity of $H_n$ and $H$. \tabularnewline
        Lemma~\ref{lem:root-expansion}
                        & \raggedright Theorem~\ref{thm:endpoint-asymptotic-normality}(i)\newline Theorem~\ref{thm:variance} and Corollary~\ref{cor:endpoint-covariance-consistency} (denominator consistency)
                        & \raggedright Gives the root bounds in~\eqref{eq:root-sandwich} when the root exists and both sample denominators are positive. At an interior $\underline\theta_0$, local uniform convergence of $H_n$ in probability, root consistency, and $H'(\underline\theta_0)=-D^*<0$ give convergence of both denominators to $D^*$. If $\sqrt nH_n(\underline\theta_0)=O_p(1)$, then $\sqrt n(\widehat{\underline\theta}-\underline\theta_0)=\sqrt nH_n(\underline\theta_0)/D^*+o_p(1)$. \tabularnewline
        Proposition~\ref{prop:bound-function-derivative}
                        & \raggedright Section~\ref{subsec:asymptotics}\newline Theorem~\ref{thm:endpoint-asymptotic-normality}, $D^*$ in~\eqref{eq:normality-kernel-definitions}
                        & \raggedright Shows that $H$ is differentiable at $\underline\theta_0$ with $H'(\underline\theta_0)=-D^*$ and $D^*\ge\underline d(P)>0$, which gives the negative derivative required by Lemma~\ref{lem:root-expansion}. \tabularnewline
        Lemma~\ref{lem:position-approximation}
                        & \raggedright Theorem~\ref{thm:endpoint-asymptotic-normality}(i)
                        & \raggedright Shows that evaluating the contribution before $\tau$ at $t_i^*$ weakly increases each early-censored individual's contribution relative to its minimum over the tails $B_k^{\mathrm{tail}}$ with $k\ge k_i^{\mathrm{first}}$, almost surely. The sum of these increases divided by $n$ is $o_p(n^{-1/2})$. Lemma~\ref{lem:sample-criterion-linearization} uses both bounds. \tabularnewline
        Lemma~\ref{lem:selection-approximation}
                        & \raggedright Theorem~\ref{thm:endpoint-asymptotic-normality}(i)
                        & \raggedright Shows that, with the contributions before $\tau$ evaluated at $t_i^*$, the sample objective for the group selected by the population rule for placement at or after $\tau$ exceeds the sample minimum by at most $O_p(n^{-1})$. Lemma~\ref{lem:sample-criterion-linearization} uses this bound. \tabularnewline
        Lemma~\ref{lem:sample-criterion-linearization}
                        & \raggedright Theorem~\ref{thm:endpoint-asymptotic-normality}(i), \eqref{eq:lower-endpoint-expansion}
                        & \raggedright Combines Lemmas~\ref{lem:position-approximation} and~\ref{lem:selection-approximation} to approximate $H_n(\underline\theta_0)$ by the pair average $U_n(\ell^*)$, with $\ell^*$ in~\eqref{eq:normality-kernel-definitions}, up to $o_p(n^{-1/2})$. The proof of Theorem~\ref{thm:endpoint-asymptotic-normality} uses the Hoeffding expansion of $U_n(\ell^*)$ in the root expansion of Lemma~\ref{lem:root-expansion} to obtain the first-order expansion in~\eqref{eq:lower-endpoint-expansion}. \tabularnewline
        \bottomrule
    \end{tabular}
\end{table}

The proof of Theorem~\ref{thm:endpoint-consistency} compares $H_n(z)$ and $H(z)$ at each fixed $z$ through~\eqref{eq:sample-separation} and~\eqref{eq:separation}.
Both write the criterion as the sum of three terms: the term for pairs of fixed individuals, the term for the individual minima before $\tau$, and the minimum over the number or fraction of early-censored individuals placed at or after $\tau$.
The individual minima are infima of the placement contributions, so we first show that the empirical placement contributions converge uniformly.
\begin{lemma}\label{lem:uniform-contributions}
    Suppose that Assumptions~\ref{assump:event-time-continuity} and~\ref{assump:score-continuity} hold, and fix $z\in[0,1]$.
    Then
    \begin{equation}\label{eq:uniform-empirical-contributions}
        \sup_{\substack{0\le t<\tau\\ r\in\mathbb R}}\bigl|\widehat L_z(t,r)-L_z(t,r)\bigr|
        +\sup_{r\in\mathbb R}\bigl|\widehat L_z^{\mathrm{post}}(r)-L_z^{\mathrm{post}}(r)\bigr|\to0
        \qquad\text{almost surely}.
    \end{equation}
\end{lemma}

\begin{proof}[Proof of Lemma~\ref{lem:uniform-contributions}]

    We first prove the convergence outer almost surely, by Theorem~2.4.1 of \textcite{1996VanDerVaart_WeakConvergenceEmpirical}, the uniform strong law for classes with finite bracketing numbers.
    For a measurable function $f$ of one observation, write $Pf$ for its expectation under $P$.
    The space $L_1(P)$ consists of the measurable functions $f$ of one observation with $P|f|<\infty$, and the $L_1(P)$ distance between $f$ and $g$ is $P|f-g|$.
    For $\varphi^-\le\varphi^+$ in $L_1(P)$, the bracket $[\varphi^-,\varphi^+]$ is the set of functions $f$ with $\varphi^-\le f\le\varphi^+$ pointwise, and its width is the $L_1(P)$ distance $P(\varphi^+-\varphi^-)$ between its endpoints.
    For a class $\mathcal F$ of measurable functions of one observation and $\varepsilon>0$, the bracketing number $N_{[\,]}(\varepsilon,\mathcal F,L_1(P))$ is the minimum number of brackets of width less than $\varepsilon$ needed to cover $\mathcal F$.
    Theorem~2.4.1 states that if $N_{[\,]}(\varepsilon,\mathcal F,L_1(P))<\infty$ for every $\varepsilon>0$, then
    \[
        \sup_{f\in\mathcal F}|P_nf-Pf|\to0\qquad\text{outer almost surely}.
    \]

    Both $\widehat L_z$ and $\widehat L_z^{\mathrm{post}}$ are empirical averages of functions of one observation $o'=(y',\delta',x')$ with $r'=\widehat r(x')$.
    For $0\le t<\tau$, the conditions $t<\tau$ and $y'<\tau$ in~\eqref{eq:mixed-pair-contribution} follow from $t<y'$ and $y'<t$, respectively.
    Expanding the products, the integrands of $\widehat L_z(t,r)$ and $\widehat L_z^{\mathrm{post}}(r)$ are
    \begin{equation}\label{eq:contribution-integrands}
        \begin{aligned}
             & \ell_z^{\mathrm{mix}}(t,r;o')+I_{\mathrm{ec}}(o')\mathbf1\{y'>t,\ r'<r\}                                    \\
             & \quad=\{1-I_{\mathrm{ec}}(o')\}\mathbf1\{y'>t\}\mathbf1\{r'<r\}-z\{1-I_{\mathrm{ec}}(o')\}\mathbf1\{y'>t\}  \\
             & \qquad+\{1-I_{\mathrm{ec}}(o')\}\mathbf1\{y'<t\}\mathbf1\{r'>r\}-z\{1-I_{\mathrm{ec}}(o')\}\mathbf1\{y'<t\} \\
             & \qquad+I_{\mathrm{ec}}(o')\mathbf1\{y'>t\}\mathbf1\{r'<r\},                                                 \\
             & \delta'\mathbf1\{y'<\tau\}(\mathbf1\{r'>r\}-z)
            =\delta'\mathbf1\{y'<\tau\}\mathbf1\{r'>r\}-z\,\delta'\mathbf1\{y'<\tau\}.
        \end{aligned}
    \end{equation}
    Let $\mathcal F$ be the class of the functions in~\eqref{eq:contribution-integrands} indexed by $0\le t<\tau$ and $r\in\mathbb R$.
    The population contributions $L_z(t,r)$ and $L_z^{\mathrm{post}}(r)$ are the expectations of the same functions under $P$, so both suprema in~\eqref{eq:uniform-empirical-contributions} are at most $\sup_{f\in\mathcal F}|P_nf-Pf|$.
    Each integrand lies in $[-1,1]$, because the events $\{I_{\mathrm{ec}}=1\}$, $\{I_{\mathrm{ec}}=0,\ y'>t\}$, and $\{I_{\mathrm{ec}}=0,\ y'<t\}$ are disjoint; hence $\mathcal F\subset L_1(P)$.
    It therefore suffices to show that $N_{[\,]}(\varepsilon,\mathcal F,L_1(P))<\infty$ for every $\varepsilon>0$.

    To check this condition, we look at the terms of~\eqref{eq:contribution-integrands}.
    Each term in~\eqref{eq:contribution-integrands} is $1$ or $-z$ times a product of three factors, one from each group below:
    \[
        \underbrace{1-I_{\mathrm{ec}}(o'),\ \ I_{\mathrm{ec}}(o'),\ \ \delta'\mathbf1\{y'<\tau\}}_{\text{free of $t$ and $r$}},
        \qquad
        \underbrace{\mathbf1\{y'>t\},\ \ \mathbf1\{y'<t\},\ \ 1}_{\text{depending on $t$}},
        \qquad
        \underbrace{\mathbf1\{r'<r\},\ \ \mathbf1\{r'>r\},\ \ 1}_{\text{depending on $r$}}.
    \]
    The indicators in the second and third groups are half-line indicators: each indicates that $y'$ or $r'$ lies in a half-line, such as $(t,\infty)$ or $(-\infty,r)$.
    Only the half-line indicators depend on $t$ or $r$, so we check the condition in two steps.
    The next paragraph covers the half-line indicators by finitely many brackets of width at most $1/K$, for each integer $K\ge2$.
    The paragraph after that combines these brackets into finitely many brackets of width at most $10/K$ that cover $\mathcal F$.

    In the first step, cut points at quantiles bracket the half-line indicators in the terms of~\eqref{eq:contribution-integrands}.
    For an integer $K\ge2$, let $q_j=\inf\{y:P(Y\le y)\ge j/K\}$ be the $j/K$ quantile of the observed time $Y$ under $P$ for $j=1,\ldots,K-1$, and set $q_0=-\infty$ and $q_K=\infty$.
    We bracket the indicators $\mathbf1\{y'>t\}$ and $\mathbf1\{y'\ge t\}$, as functions of $o'$, for every $t\in\mathbb R$.
    Every $t\in\mathbb R$ either equals some $q_j$ or lies strictly between consecutive cut points.
    If $t=q_j$, the indicators $\mathbf1\{y'>t\}$ and $\mathbf1\{y'\ge t\}$ are brackets of width zero.
    If $q_{j-1}<t<q_j$,
    \[
        \mathbf1\{y'\ge q_j\}\le\mathbf1\{y'>t\}\le\mathbf1\{y'\ge t\}\le\mathbf1\{y'>q_{j-1}\}.
    \]
    The quantile satisfies $P(Y<q_j)\le j/K$, since $P(Y\le y)<j/K$ for every $y<q_j$, and $P(Y\le q_{j-1})\ge(j-1)/K$ by right continuity, so the width of this bracket is
    \[
        P(q_{j-1}<Y<q_j)=P(Y<q_j)-P(Y\le q_{j-1})\le\frac jK-\frac{j-1}K=\frac1K.
    \]
    This bound holds even if $Y$ has atoms, because an atom at $q_j$ is an endpoint of the brackets on both sides and does not enter their widths.
    Hence the $K$ brackets $[\mathbf1\{y'\ge q_j\},\mathbf1\{y'>q_{j-1}\}]$ and the $2(K-1)$ brackets of width zero cover $\mathbf1\{y'>t\}$ and $\mathbf1\{y'\ge t\}$ for all $t$.
    Since $\mathbf1\{y'<t\}=1-\mathbf1\{y'\ge t\}$ and $\mathbf1\{y'\le t\}=1-\mathbf1\{y'>t\}$, the brackets $[1-\varphi^+,1-\varphi^-]$ cover these indicators with the same widths.
    In the same way, the quantiles of the score $R$ under $P$ give finitely many brackets of width at most $1/K$ that cover $\mathbf1\{r'<r\}$ and $\mathbf1\{r'>r\}$ for all $r\in\mathbb R$.

    In the second step, we combine these brackets.
    Products and linear combinations of bracketed functions are bracketed, with widths bounded by those of the factors.
    For a product, let $0\le\varphi_k^-\le f_k\le\varphi_k^+\le1$ for $k=1,2$.
    Then $\varphi_1^-\varphi_2^-\le f_1f_2\le\varphi_1^+\varphi_2^+$, and
    \[
        \varphi_1^+\varphi_2^+-\varphi_1^-\varphi_2^-
        =\varphi_1^+(\varphi_2^+-\varphi_2^-)+\varphi_2^-(\varphi_1^+-\varphi_1^-)
        \le(\varphi_2^+-\varphi_2^-)+(\varphi_1^+-\varphi_1^-).
    \]
    Multiplying a bracket by a fixed indicator gives a bracket whose width is not larger.
    For a linear combination $\sum_kc_kf_k$ with $f_k\in[\varphi_k^-,\varphi_k^+]$ and real coefficients $c_k$, write $c_k^+=\max(c_k,0)$ and $c_k^-=\max(-c_k,0)$; then
    \[
        \sum_k(c_k^+\varphi_k^--c_k^-\varphi_k^+)
        \le\sum_kc_kf_k
        \le\sum_k(c_k^+\varphi_k^+-c_k^-\varphi_k^-),
    \]
    and the width of this bracket is $\sum_k|c_k|P(\varphi_k^+-\varphi_k^-)$.
    In~\eqref{eq:contribution-integrands}, each integrand has at most five terms with $|c_k|\le1$, and each term has at most two half-line factors, each in a bracket of width at most $1/K$.
    Hence each integrand lies in a bracket of width at most $10/K$, determined by the brackets chosen for its half-line factors from the finite lists above.
    Taking $K>10/\varepsilon$, these finitely many brackets have width less than $\varepsilon$ and cover $\mathcal F$, so $N_{[\,]}(\varepsilon,\mathcal F,L_1(P))<\infty$ for every $\varepsilon>0$.
    Theorem~2.4.1 then gives
    \[
        \sup_{\substack{0\le t<\tau\\ r\in\mathbb R}}\bigl|\widehat L_z(t,r)-L_z(t,r)\bigr|
        +\sup_{r\in\mathbb R}\bigl|\widehat L_z^{\mathrm{post}}(r)-L_z^{\mathrm{post}}(r)\bigr|\to0
    \]
    outer almost surely.

    The suprema in the preceding display are measurable, so the convergence holds almost surely.
    Indeed,
    \[
        \begin{aligned}
            \sup_{\substack{0\le t<\tau\\ r\in\mathbb R}}\bigl|\widehat L_z(t,r)-L_z(t,r)\bigr|
             & =\sup_{\substack{t\in(\mathbb Q\cup\{Y_1,\ldots,Y_n\})\cap[0,\tau)\\ r\in\mathbb Q\cup\{R_1,\ldots,R_n\}}}
            \bigl|\widehat L_z(t,r)-L_z(t,r)\bigr|,                                                                          \\
            \sup_{r\in\mathbb R}\bigl|\widehat L_z^{\mathrm{post}}(r)-L_z^{\mathrm{post}}(r)\bigr|
             & =\sup_{r\in\mathbb Q\cup\{R_1,\ldots,R_n\}}\bigl|\widehat L_z^{\mathrm{post}}(r)-L_z^{\mathrm{post}}(r)\bigr|.
        \end{aligned}
    \]
    If $t$ is not a sample time, $\widehat L_z(\cdot,r)$ is constant on an interval to the right of $t$; if $r$ is not a sample score, $\widehat L_z(t,\cdot)$ and $\widehat L_z^{\mathrm{post}}$ are constant near $r$.
    The population $L_z$ is right continuous in $t$ by Lemma~\ref{lem:optimal-positions} and, by Assumption~\ref{assump:score-continuity}, continuous in $r$ uniformly in $t$; by the same assumption, $L_z^{\mathrm{post}}$ is continuous in $r$.
    Hence the differences at any $(t,r)$ and at any $r$ are limits of differences at points of the countable sets, approached from the right in $t$ and from either side in $r$.
    The right-hand sides are suprema of countably many measurable functions of the sample, which proves~\eqref{eq:uniform-empirical-contributions}.
\end{proof}

The uniform convergence in Lemma~\ref{lem:uniform-contributions} controls the individual contributions in the second and third terms of~\eqref{eq:sample-separation} and~\eqref{eq:separation}.
With it, $H_n(z)$ converges to $H(z)$ at each fixed $z$.
\begin{lemma}\label{lem:pointwise-criterion}
    Suppose that Assumptions~\ref{assump:event-time-continuity}--\ref{assump:sure-pairs} hold, and fix $z\in[0,1]$.
    Then $H_n(z)\to H(z)$ almost surely.
\end{lemma}

\begin{proof}[Proof of Lemma~\ref{lem:pointwise-criterion}]

    We compare $H_n(z)$ and $H(z)$ term by term.
    Dividing~\eqref{eq:sample-separation} by $n^2$ gives, almost surely,
    \begin{equation}\label{eq:sample-three-terms}
        \begin{aligned}
            \Bigl(1-\frac1n\Bigr)H_n(z)
            ={} & \Bigl(1-\frac1n\Bigr)U_n(\ell_z^{\mathrm{FF}})
            +\frac1n\sum_{i\in\mathcal M}L_{i,z}^{\mathrm{pre}}                    \\
                & +\min_{0\le m\le M}\biggl\{\frac1n\sum_{i\in\mathcal M_m}d_{i,z}
            -\frac z{n^2}\biggl(\binom M2-\binom m2\biggr)\biggr\};
        \end{aligned}
    \end{equation}
    the factor $1-1/n$ appears because $U_n$ averages over the $n(n-1)$ ordered pairs of distinct observations.
    In the separation formula~\eqref{eq:separation} of Theorem~\ref{thm:sharp-cindex-bounds}(i), let $u=1-p_{\mathrm{pre}}$ be the fraction of early-censored individuals whose event times are placed at or after $\tau$.
    With $G_z$ from Section~\ref{subsec:optimizing-event-time-placements}, the theorem gives
    \begin{equation}\label{eq:population-three-terms}
        H(z)=\mathbb E_{P\otimes P}[\ell_z^{\mathrm{FF}}(O,O')]
        +\begin{cases}
            0, & p_{\mathrm{ec}}=0, \\[3pt]
            \mathbb E_P[I_{\mathrm{ec}}(O)L_z^{\mathrm{pre}}(Y,R)]+\min_{0\le u\le1}G_z(u),
               & p_{\mathrm{ec}}>0.
        \end{cases}
    \end{equation}
    Here $I_{\mathrm{ec}}L_z^{\mathrm{pre}}$ is set to zero when $I_{\mathrm{ec}}=0$, and it is a bounded measurable function by Lemma~\ref{lem:optimal-positions}.
    Since $|\ell_z|\le1$, we have $|H_n(z)|\le1$ and
    \[
        \Bigl|H_n(z)-\Bigl(1-\frac1n\Bigr)H_n(z)\Bigr|=\frac{|H_n(z)|}n\le\frac1n,
    \]
    so the factor $1-1/n$ does not affect the limit.
    In both cases, the first terms converge by the strong law of large numbers for U-statistics with bounded kernels:
    \[
        \Bigl(1-\frac1n\Bigr)U_n(\ell_z^{\mathrm{FF}})\to\mathbb E_{P\otimes P}[\ell_z^{\mathrm{FF}}(O,O')]
        \qquad\text{almost surely}.
    \]
    If $p_{\mathrm{ec}}=0$, then almost surely $M=0$ for every $n$, so the second and third terms of~\eqref{eq:sample-three-terms} are zero and $H_n(z)\to H(z)$ almost surely.
    It remains to show, for $p_{\mathrm{ec}}>0$, that the second and third terms of~\eqref{eq:sample-three-terms} converge to those of~\eqref{eq:population-three-terms}.
    The second term averages the smallest contributions $L_{i,z}^{\mathrm{pre}}$ before $\tau$, which we compare with $L_z^{\mathrm{pre}}$ in the next two paragraphs.
    The third term minimizes sums of the moving differences $d_{i,z}$, which we compare with $\min_{0\le u\le1}G_z(u)$ through the empirical quantile function of the moving differences in the last two paragraphs.

    For the second and third terms, we first transfer the convergence in Lemma~\ref{lem:uniform-contributions} to the individual minima of the contributions before $\tau$ and to the moving differences that appear in~\eqref{eq:sample-separation} and~\eqref{eq:separation}.
    For $0\le y<\tau$ and $r\in\mathbb R$, the empirical counterparts of $L_z^{\mathrm{pre}}$ and $d_z$ in Section~\ref{subsec:optimizing-event-time-placements} are
    \[
        \widehat L_z^{\mathrm{pre}}(y,r)=\inf_{y\le t\le\tau}\widehat L_z(t,r),\qquad
        \widehat d_z(y,r)=\widehat L_z^{\mathrm{post}}(r)-\widehat L_z^{\mathrm{pre}}(y,r),
    \]
    with the endpoint values defined at the beginning of this subsection.
    The endpoint values are one-sided limits of values at $y<t<\tau$, and $\widehat L_z(\cdot,r)$ is constant between consecutive sample times.
    Together with Theorem~\ref{thm:sharp-cindex-bounds}(i) for the population infimum, this gives
    \[
        \begin{aligned}
            \widehat L_z^{\mathrm{pre}}(y,r)
             & =\inf_{y<t<\tau}\widehat L_z(t,r)
            =\inf_{t\in(\mathbb Q\cup\{Y_1,\ldots,Y_n\})\cap(y,\tau)}\widehat L_z(t,r), \\
            L_z^{\mathrm{pre}}(y,r)
             & =\inf_{y<t<\tau}L_z(t,r).
        \end{aligned}
    \]
    The countable infimum is a measurable function of the sample and $(y,r)$, and $L_z^{\mathrm{pre}}$ is measurable by Lemma~\ref{lem:optimal-positions}.
    Over the common set $(y,\tau)$, the two infima differ by at most the supremum of the difference, so for $0\le y<\tau$ and $r\in\mathbb R$,
    \begin{equation}\label{eq:minimum-errors}
        \begin{aligned}
            \bigl|\widehat L_z^{\mathrm{pre}}(y,r)-L_z^{\mathrm{pre}}(y,r)\bigr|
             & \le\sup_{\substack{0\le t<\tau                                                               \\ r'\in\mathbb R}}\bigl|\widehat L_z(t,r')-L_z(t,r')\bigr|, \\
            \bigl|\widehat d_z(y,r)-d_z(y,r)\bigr|
             & \le\sup_{r'\in\mathbb R}\bigl|\widehat L_z^{\mathrm{post}}(r')-L_z^{\mathrm{post}}(r')\bigr|
            +\bigl|\widehat L_z^{\mathrm{pre}}(y,r)-L_z^{\mathrm{pre}}(y,r)\bigr|.
        \end{aligned}
    \end{equation}
    Next, for $i\in\mathcal M$, we show that $\widehat L_z^{\mathrm{pre}}(Y_i,R_i)$ and $\widehat d_z(Y_i,R_i)$ are within $1/n$ of the quantities $L_{i,z}^{\mathrm{pre}}$ and $d_{i,z}$ of Section~\ref{subsec:estimators}.
    For $i\in\mathcal M$, the $i$th observation adds nothing to $\widehat L_z(t,R_i)$ for $t>Y_i$ or to $\widehat L_z^{\mathrm{post}}(R_i)$, because $I_{\mathrm{ec}}(O_i)=1$ and $\Delta_i=0$.
    Comparing with~\eqref{eq:sample-individual-contribution} and~\eqref{eq:sample-moving-difference} gives
    \[
        \widehat L_z(t,R_i)=L_{i,z}(t)\quad(Y_i<t<\tau),\qquad
        \widehat L_z^{\mathrm{post}}(R_i)=L_{i,z}^{\mathrm{post}}.
    \]
    In Section~\ref{subsec:estimators}, for each $k\ge k_i^{\mathrm{first}}$, the minimum of $L_{i,z}(t)$ over $B_k\cap(Y_i,\infty)$ is attained on $B_k^{\mathrm{tail}}$, so~\eqref{eq:sample-pre-minimum} gives
    \[
        L_{i,z}^{\mathrm{pre}}
        =\min_{k\ge k_i^{\mathrm{first}}}L_{i,z}(k)
        =\inf_{\substack{Y_i<t<\tau                                                                   \\ t\notin\{Y_j:\Delta_j=1\}}}L_{i,z}(t).
    \]
    The infimum defining $\widehat L_z^{\mathrm{pre}}(Y_i,R_i)$ also includes the observed event times $Y_j\in(Y_i,\tau)$.
    At such a time, properties~\ref{cond:sample-event-times} and~\ref{cond:sample-event-censoring} of Appendix~\ref{app:sample-computation} leave only $\ell_z^{\mathrm{mix}}(t,R_i;O_j)$ able to differ from its right-hand limit, and by~\eqref{eq:mixed-pair-contribution}
    \[
        \ell_z^{\mathrm{mix}}(t,R_i;O_j)=
        \begin{cases}
            0,                     & t=Y_j,      \\
            \mathbf1\{R_j>R_i\}-z, & Y_j<t<\tau.
        \end{cases}
    \]
    Since the sample times are finitely many, the right-hand limit at $Y_j$ is a limit of values at times other than observed event times, so
    \[
        L_{i,z}(Y_j)
        =\lim_{t\downarrow Y_j}L_{i,z}(t)-\frac1n\bigl(\mathbf1\{R_j>R_i\}-z\bigr)
        \ge\lim_{t\downarrow Y_j}L_{i,z}(t)-1/n
        \ge L_{i,z}^{\mathrm{pre}}-1/n.
    \]
    A larger set gives a smaller infimum, so $L_{i,z}^{\mathrm{pre}}-1/n\le\widehat L_z^{\mathrm{pre}}(Y_i,R_i)\le L_{i,z}^{\mathrm{pre}}$.
    With $\widehat L_z^{\mathrm{post}}(R_i)=L_{i,z}^{\mathrm{post}}$, this gives, almost surely,
    \begin{equation}\label{eq:block-errors}
        0\le L_{i,z}^{\mathrm{pre}}-\widehat L_z^{\mathrm{pre}}(Y_i,R_i)\le\frac1n,\qquad
        \Bigl|d_{i,z}-\widehat d_z(Y_i,R_i)\Bigr|\le\frac1n,\qquad i\in\mathcal M.
    \end{equation}

    The preceding bounds reduce the second term to an average of a bounded measurable function of individual observations.
    Since $P_n(I_{\mathrm{ec}}L_z^{\mathrm{pre}})=n^{-1}\sum_{i\in\mathcal M}L_z^{\mathrm{pre}}(Y_i,R_i)$,~\eqref{eq:block-errors} and~\eqref{eq:minimum-errors} give
    \[
        \begin{aligned}
             & \Bigl|\frac1n\sum_{i\in\mathcal M}L_{i,z}^{\mathrm{pre}}-\mathbb E_P[I_{\mathrm{ec}}L_z^{\mathrm{pre}}]\Bigr| \\
             & \quad\le\frac1n\sum_{i\in\mathcal M}\Bigl|L_{i,z}^{\mathrm{pre}}-L_z^{\mathrm{pre}}(Y_i,R_i)\Bigr|
            +\bigl|(P_n-P)(I_{\mathrm{ec}}L_z^{\mathrm{pre}})\bigr|                                                                  \\
             & \quad\le\frac Mn\biggl\{\frac1n+\sup_{\substack{0\le y<\tau                                                           \\ r\in\mathbb R}}
            \bigl|\widehat L_z^{\mathrm{pre}}(y,r)-L_z^{\mathrm{pre}}(y,r)\bigr|\biggr\}
            +\bigl|(P_n-P)(I_{\mathrm{ec}}L_z^{\mathrm{pre}})\bigr|,
        \end{aligned}
    \]
    which tends to zero almost surely by~\eqref{eq:minimum-errors}, Lemma~\ref{lem:uniform-contributions}, and the strong law of large numbers.

    For the third term, we first show that the empirical quantile function of the moving differences converges in $L_1(0,1)$.
    By the strong law, $M/n=P_nI_{\mathrm{ec}}\to p_{\mathrm{ec}}>0$ almost surely, so $M\ge1$ for all large $n$.
    Let $\widetilde F_z$ be the empirical distribution function of the values $d_z(Y_i,R_i)$, $i\in\mathcal M$, and let $(\widetilde F_z)^{-1}$ be its quantile function, defined as in~\eqref{eq:conditional-moving-quantile}.
    For each rational $a$, the strong law gives
    \[
        \widetilde F_z(a)=\frac{P_n\{I_{\mathrm{ec}}=1,\ d_z(Y,R)\le a\}}{P_nI_{\mathrm{ec}}}
        \to\frac{P\{I_{\mathrm{ec}}(O)=1,\ d_z(Y,R)\le a\}}{p_{\mathrm{ec}}}=F_z(a)
    \]
    almost surely.
    The rationals are countable, so this holds for all rational $a$ on one event of probability one, and monotonicity extends it to every continuity point of $F_z$, hence to almost every $a$.
    The values lie in $[-2,2]$: $L_z(t,r)$ and $L_z^{\mathrm{post}}(r)$ are expectations under $P$ of the integrands in~\eqref{eq:contribution-integrands}, which lie in $[-1,1]$ by the proof of Lemma~\ref{lem:uniform-contributions}, so
    \[
        \bigl|L_z^{\mathrm{pre}}(y,r)\bigr|\le1,\qquad
        \bigl|L_z^{\mathrm{post}}(r)\bigr|\le1,\qquad
        \bigl|d_z(y,r)\bigr|\le2,\qquad
        0\le y<\tau,\quad r\in\mathbb R.
    \]
    For each of the two distribution functions, $\mathbf1\{(F_z)^{-1}(v)\le a\}=\mathbf1\{v\le F_z(a)\}$ for $0<v<1$, and likewise for $\widetilde F_z$.
    Integrating the difference of these indicators over $0<v<1$ and $-2\le a\le2$ in either order gives the equality below, and bounded convergence gives
    \[
        \int_0^1\bigl|(\widetilde F_z)^{-1}(v)-(F_z)^{-1}(v)\bigr|\,dv
        =\int_{-2}^2\bigl|\widetilde F_z(a)-F_z(a)\bigr|\,da\to0
    \]
    almost surely.

    We use this $L_1$ convergence to compare the third term of~\eqref{eq:sample-three-terms} with $\min_{0\le u\le1}G_z(u)$.
    We approximate the sample objective on $[0,1]$ by replacing $d_{i,z}$ with $d_z(Y_i,R_i)$ and dropping the finite-sample correction of the pair count:
    \[
        \widetilde G_z(u)=\frac Mn\int_0^u(\widetilde F_z)^{-1}(v)\,dv-\frac z2\Bigl(\frac Mn\Bigr)^2(1-u^2),\qquad0\le u\le1.
    \]
    In~\eqref{eq:sample-three-terms}, $\mathcal M_m$ consists of the $m$ members of $\mathcal M$ with the smallest $d_{i,z}$, so both $\sum_{i\in\mathcal M_m}d_{i,z}$ and
    \[
        M\int_0^{m/M}(\widetilde F_z)^{-1}(v)\,dv
        =\min_{\substack{\mathcal M'\subseteq\mathcal M\\ \#\mathcal M'=m}}\sum_{i\in\mathcal M'}d_z(Y_i,R_i),\qquad m=0,\ldots,M,
    \]
    are minima of sums over subsets of size $m$.
    Replacing each value changes such a minimum by at most $m$ times the largest change, even if the minimizing subset changes.
    Hence~\eqref{eq:block-errors} and~\eqref{eq:minimum-errors} give the first line below, and the second line rewrites the pair count:
    \[
        \begin{aligned}
             & \Bigl|\frac1n\sum_{i\in\mathcal M_m}d_{i,z}-\frac Mn\int_0^{m/M}(\widetilde F_z)^{-1}(v)\,dv\Bigr| \\
             & \qquad\le\frac mn\biggl\{\frac1n+\sup_{\substack{0\le y<\tau                                               \\ r\in\mathbb R}}\bigl|\widehat d_z(y,r)-d_z(y,r)\bigr|\biggr\}, \\
             & \frac1{n^2}\biggl(\binom M2-\binom m2\biggr)
            =\frac12\Bigl(\frac Mn\Bigr)^2\Bigl\{1-\Bigl(\frac mM\Bigr)^2\Bigr\}-\frac M{2n^2}\Bigl(1-\frac mM\Bigr).
        \end{aligned}
    \]
    Since $m\le M\le n$, the first line is at most $1/n$ plus the supremum, and the correction $zM(1-m/M)/(2n^2)$ in the second is at most $1/(2n)$; hence
    \[
        \max_{0\le m\le M}\biggl|\frac1n\sum_{i\in\mathcal M_m}d_{i,z}
        -\frac z{n^2}\biggl(\binom M2-\binom m2\biggr)-\widetilde G_z\Bigl(\frac mM\Bigr)\biggr|
        \le\frac2n+\sup_{\substack{0\le y<\tau                                                                \\ r\in\mathbb R}}\bigl|\widehat d_z(y,r)-d_z(y,r)\bigr|.
    \]
    Next, $\widetilde G_z$ is Lipschitz, because $|(\widetilde F_z)^{-1}|\le2$ and $|u^2-u'^2|\le2|u-u'|$:
    \[
        \bigl|\widetilde G_z(u)-\widetilde G_z(u')\bigr|
        \le\Bigl\{2\frac Mn+z\Bigl(\frac Mn\Bigr)^2\Bigr\}|u-u'|
        \le\frac{3M}n|u-u'|,\qquad u,u'\in[0,1].
    \]
    Every $u\in[0,1]$ lies within $1/M$ of a grid point $m/M$, which gives the first line below.
    Replacing $(\widetilde F_z)^{-1}$ and $M/n$ by $(F_z)^{-1}$ and $p_{\mathrm{ec}}$, and using $|(F_z)^{-1}|\le2$ and $0\le1-u^2\le1$, gives the second:
    \[
        \begin{aligned}
            0 & \le\min_{0\le m\le M}\widetilde G_z\Bigl(\frac mM\Bigr)-\min_{0\le u\le1}\widetilde G_z(u)\le\frac3n, \\
            \sup_{0\le u\le1}\bigl|\widetilde G_z(u)-G_z(u)\bigr|
              & \le\frac Mn\int_0^1\bigl|(\widetilde F_z)^{-1}(v)-(F_z)^{-1}(v)\bigr|\,dv
            +2\Bigl|\frac Mn-p_{\mathrm{ec}}\Bigr|
            +\frac z2\Bigl|\Bigl(\frac Mn\Bigr)^2-p_{\mathrm{ec}}^2\Bigr|.
        \end{aligned}
    \]
    The triangle inequality and the three bounds give
    \[
        \begin{aligned}
             & \biggl|\min_{0\le m\le M}\biggl\{\frac1n\sum_{i\in\mathcal M_m}d_{i,z}
            -\frac z{n^2}\biggl(\binom M2-\binom m2\biggr)\biggr\}-\min_{0\le u\le1}G_z(u)\biggr| \\
             & \qquad\le\frac5n+\sup_{\substack{0\le y<\tau                                       \\ r\in\mathbb R}}\bigl|\widehat d_z(y,r)-d_z(y,r)\bigr|
            +\sup_{0\le u\le1}\bigl|\widetilde G_z(u)-G_z(u)\bigr|.
        \end{aligned}
    \]
    The first supremum tends to zero almost surely by~\eqref{eq:minimum-errors} and Lemma~\ref{lem:uniform-contributions}, and the second by the $L_1(0,1)$ convergence of the quantile functions and $M/n\to p_{\mathrm{ec}}$.
    Hence the third term of~\eqref{eq:sample-three-terms} converges to $\min_{0\le u\le1}G_z(u)$, and together with the first two terms this proves the lemma.
\end{proof}

\begin{proof}[Proof of Theorem~\ref{thm:endpoint-consistency}]

    We prove that, almost surely,
    \[
        \begin{aligned}
             & \sup_{0\le z\le1}\bigl|H_n(z)-H(z)\bigr|\to0, \\
             & \widehat{\underline\theta}\to\underline\theta_0,\qquad
               \widehat{\overline\theta}\to\overline\theta_0.
        \end{aligned}
    \]
    Starting from the pointwise convergence in Lemma~\ref{lem:pointwise-criterion}, we first prove uniform convergence of the criterion.
    We then use the uniform error to establish consistency of the lower-bound estimator and apply the lower-bound argument to the reversed score to establish consistency of the upper-bound estimator.

    We use a common Lipschitz bound for $H_n$ and $H$ to obtain uniform convergence from pointwise convergence.
    By Proposition~\ref{prop:sample-direct-endpoint}(i), $H_n$ is the minimum of finitely many affine functions of $z$ with slopes $-D_m/\{n(n-1)\}$ in $[-1,0]$, since $D_m$ counts ordered pairs with $A_\tau=1$.
    Lemma~\ref{lem:root-characterization} gives the corresponding increment bounds for $H$ in~\eqref{eq:root-decrease}.
    Thus, for $0\le z_1<z_2\le1$,
    \[
        -(z_2-z_1)\le H_n(z_2)-H_n(z_1)\le0,\qquad
        -(z_2-z_1)\le H(z_2)-H(z_1)\le0.
    \]
    By Lemma~\ref{lem:pointwise-criterion}, there is an event of probability one on which $H_n(z)\to H(z)$ for every $z\in\mathbb Q\cap[0,1]$.
    On this event, comparing each $z$ with a grid point $k/K$ within distance $1/K$ gives, for every integer $K\ge1$,
    \[
        \sup_{0\le z\le1}\bigl|H_n(z)-H(z)\bigr|
        \le\max_{0\le k\le K}\Bigl|H_n\Bigl(\frac kK\Bigr)-H\Bigl(\frac kK\Bigr)\Bigr|+\frac2K.
    \]
    For fixed $K$, the maximum on the right tends to zero as $n\to\infty$.
    Letting $K\to\infty$ then proves uniform convergence.
    For each fixed $z$, $H_n(z)$ is measurable by~\eqref{eq:sample-configuration-lines} because the pair counts $N_m$ and $D_m$ are obtained by finitely many comparisons of observed times, censoring indicators, and scores.
    By continuity in $z$, the supremum equals the supremum over $\mathbb Q\cap[0,1]$ and is therefore measurable.

    The sample root exists for all sufficiently large $n$ almost surely, and the uniform error above controls its distance from $\underline\theta_0$.
    The ordered-pair average $U_n(a_-)$ is a $U$-statistic with bounded symmetric kernel $\{a_-(o,o')+a_-(o',o)\}/2$.
    By the strong law for $U$-statistics \parencite[Theorem~3.1]{2018Janson_RenewalTheoryAsymmetric} and Assumption~\ref{assump:sure-pairs},
    \[
        U_n(a_-)\to\mathbb E_{P\otimes P}[a_-(O,O')]=\underline d(P)>0
    \]
    almost surely.
    Thus, almost surely, $U_n(a_-)>0$ for all sufficiently large $n$, so each such sample contains a pair with $a_-(O_i,O_j)=1$ for some $i\ne j$.
    Proposition~\ref{prop:sample-direct-endpoint}(ii) then gives a unique root $\widehat{\underline\theta}\in[0,1]$ of $H_n$.
    To bound the distance between the roots by the uniform error, apply~\eqref{eq:root-decrease} and use $H(\underline\theta_0)=H_n(\widehat{\underline\theta})=0$ to obtain
    \[
        \underline d(P)\bigl|\widehat{\underline\theta}-\underline\theta_0\bigr|
        \le\bigl|H(\widehat{\underline\theta})\bigr|
        =\bigl|H(\widehat{\underline\theta})-H_n(\widehat{\underline\theta})\bigr|
        \le\sup_{0\le z\le1}\bigl|H_n(z)-H(z)\bigr|\to0,
    \]
    so $\widehat{\underline\theta}\to\underline\theta_0$ almost surely.

    To prove consistency of the upper-bound estimator, we apply the preceding argument, including Lemmas~\ref{lem:uniform-contributions} and~\ref{lem:pointwise-criterion}, to the reversed score $-\widehat r$.
    Assumptions~\ref{assump:event-time-continuity} and~\ref{assump:sure-pairs} do not depend on the score.
    Assumption~\ref{assump:score-continuity} also holds for the reversed score because
    \[
        P\{-\widehat r(X)=r\}=P\{\widehat r(X)=-r\}=0
        \qquad\text{for every }r\in\mathbb R.
    \]
    By the lower-bound argument and Theorem~\ref{thm:sharp-cindex-bounds}(i), the lower-bound estimator computed with $-\widehat r$ converges almost surely to the infimum below.
    Using the definition of the upper-bound estimator in Section~\ref{subsec:estimators} and the population identity in~\eqref{eq:upper-endpoint-score-reversal}, we obtain
    \[
        \widehat{\overline\theta}
        =1-\widehat{\underline{\operatorname C}}_\tau(-\widehat r)
        \to1-\inf_{Q\in\mathcal Q(P)}\operatorname C_\tau(Q;-\widehat r)
        =\overline\theta_0
    \]
    almost surely.
\end{proof}

Theorem~\ref{thm:endpoint-consistency} gives uniform convergence of $H_n$ to $H$ and consistency of $\widehat{\underline\theta}$.
To prove asymptotic normality, we first relate the scaled root error $\sqrt n(\widehat{\underline\theta}-\underline\theta_0)$ to the fluctuation $\sqrt nH_n(\underline\theta_0)$ of the sample criterion at the population root.
Lemma~\ref{lem:root-expansion} gives this relation through a finite-sample bound and the derivative $H'(\underline\theta_0)=-D^*<0$.
Proposition~\ref{prop:bound-function-derivative} establishes the derivative, and Lemma~\ref{lem:sample-criterion-linearization} approximates $H_n(\underline\theta_0)$ by a $U$-statistic with a fixed kernel.
The proof of Theorem~\ref{thm:endpoint-asymptotic-normality} uses the first-order projection of that $U$-statistic and the central limit theorem.

For $z\in[0,1]$, take a sample completion $\widehat t^z$ attaining $H_n(z)$, which exists almost surely by Theorem~\ref{thm:sample-separation}.
Its denominator is the average of $A_\tau$ over ordered pairs of distinct individuals,
\begin{equation*}
    \widehat D_z=\frac{1}{n(n-1)}\sum_{i\ne j}A_\tau(\widehat t^z_i,\widehat t^z_j).
\end{equation*}
For the probability statements below, a measurable choice of $\widehat D_z$ is obtained by taking the smallest minimizing index $m$ in~\eqref{eq:sample-configuration-lines} and setting $\widehat D_z=D_m/\{n(n-1)\}$.

\begin{lemma}\label{lem:root-expansion}
    On any sample for which $\widehat{\underline\theta}$ is defined and $\widehat D_{\underline\theta_0},\widehat D_{\widehat{\underline\theta}}>0$, the minimizing completions at $\underline\theta_0$ and $\widehat{\underline\theta}$ give
    \begin{equation}
        \frac{H_n(\underline\theta_0)}{\widehat D_{\widehat{\underline\theta}}}\le\widehat{\underline\theta}-\underline\theta_0\le\frac{H_n(\underline\theta_0)}{\widehat D_{\underline\theta_0}}.
        \label{eq:root-sandwich}
    \end{equation}
    Suppose further that $\underline\theta_0\in(0,1)$, $H_n\to H$ uniformly on a neighborhood of $\underline\theta_0$ in probability, $\widehat{\underline\theta}\to\underline\theta_0$ in probability, and $H$ is differentiable at $\underline\theta_0$ with $H'(\underline\theta_0)=-D^*<0$.
    Then $\widehat D_{\underline\theta_0}\to D^*$ and $\widehat D_{\widehat{\underline\theta}}\to D^*$ in probability, and if $\sqrt nH_n(\underline\theta_0)=O_p(1)$,
    \[
        \sqrt n(\widehat{\underline\theta}-\underline\theta_0)=\frac{\sqrt nH_n(\underline\theta_0)}{D^*}+o_p(1).
    \]
\end{lemma}

\Needspace{4\baselineskip}
\begin{proof}[Proof of Lemma~\ref{lem:root-expansion}]

    To bound the root error, we use the supporting lines from the minimizing sample completions at $\underline\theta_0$ and $\widehat{\underline\theta}$.
    Evaluating a minimizing completion at $z$ as a candidate at $z'$ gives
    \begin{equation}\label{eq:sample-criterion-support}
        H_n(z')\le H_n(z)-(z'-z)\widehat D_z.
    \end{equation}
    Applying~\eqref{eq:sample-criterion-support} in both directions and using $H_n(\widehat{\underline\theta})=0$ gives
    \[
        \begin{aligned}
            H_n(\underline\theta_0)&\le(\widehat{\underline\theta}-\underline\theta_0)\widehat D_{\widehat{\underline\theta}}
                && (z=\widehat{\underline\theta},\ z'=\underline\theta_0),\\
            (\widehat{\underline\theta}-\underline\theta_0)\widehat D_{\underline\theta_0}&\le H_n(\underline\theta_0)
                && (z=\underline\theta_0,\ z'=\widehat{\underline\theta}).
        \end{aligned}
    \]
    Dividing by the positive denominators gives~\eqref{eq:root-sandwich}.

    To show convergence of the two denominators, we use~\eqref{eq:sample-criterion-support} to bound $\widehat D_{z_n}$ by difference quotients of $H_n$.
    Let $z_n\xrightarrow{p}\underline\theta_0$ and let $I\subseteq[0,1]$ be the neighborhood on which $H_n$ converges uniformly in probability.
    For every sufficiently small fixed $h>0$, the points $z_n$ and $z_n\pm h$ lie in $I$ with probability tending to one.
    On this event, applying~\eqref{eq:sample-criterion-support} at $z_n$ gives
    \begin{equation}\label{eq:sample-denominator-quotients}
        \frac{H_n(z_n-h)-H_n(z_n)}{h}\le\widehat D_{z_n}\le\frac{H_n(z_n)-H_n(z_n+h)}{h}.
    \end{equation}
    For fixed $h$, replacing $H_n$ by $H$ changes each quotient by at most $2\sup_{z\in I}|H_n(z)-H(z)|/h=o_p(1)$.
    Since $H$ is continuous by Lemma~\ref{lem:root-characterization}, the left and right bounds converge in probability to
    \[
        \frac{H(\underline\theta_0-h)-H(\underline\theta_0)}{h}
        \qquad\text{and}\qquad
        \frac{H(\underline\theta_0)-H(\underline\theta_0+h)}{h},
    \]
    respectively.
    Both population quotients approach $D^*=-H'(\underline\theta_0)$ as $h\downarrow0$.
    For any $\varepsilon>0$, choose $h$ so both are within $\varepsilon/2$ of $D^*$, and then use the fixed-$h$ convergence in~\eqref{eq:sample-denominator-quotients} to obtain $\widehat D_{z_n}\xrightarrow{p}D^*$.
    Taking $z_n=\underline\theta_0$ and $z_n=\widehat{\underline\theta}$ proves convergence of both denominators.

    \Needspace{6\baselineskip}
    To obtain the first-order expansion, we compare the scaled root error with $\sqrt nH_n(\underline\theta_0)/D^*$.
    By~\eqref{eq:root-sandwich},
    \[
        \left|\sqrt n(\widehat{\underline\theta}-\underline\theta_0)-\frac{\sqrt nH_n(\underline\theta_0)}{D^*}\right|
        \le
        |\sqrt nH_n(\underline\theta_0)|
        \max_{z\in\{\underline\theta_0,\widehat{\underline\theta}\}}
        \left|\frac{1}{\widehat D_z}-\frac{1}{D^*}\right|.
    \]
    The right-hand side is $o_p(1)$ because $\sqrt nH_n(\underline\theta_0)=O_p(1)$ and both denominators converge in probability to $D^*>0$.
\end{proof}

To establish the derivative condition in Lemma~\ref{lem:root-expansion}, we use the uniqueness of the optimal placement fraction.
In~\ref{item:fraction-minimization} of Section~\ref{subsec:optimizing-event-time-placements}, the objective $G_{\underline\theta_0}(u)$ is minimized over $u=1-p_{\mathrm{pre}}\in[0,1]$, the fraction of early-censored individuals placed at or after $\tau$.
For $p_{\mathrm{ec}}>0$ and $\underline\theta_0\in(0,1)$, the objective is strictly convex because the integral of the nondecreasing quantile function is convex in $u$ and the quadratic term has second derivative $\underline\theta_0 p_{\mathrm{ec}}^2>0$.
Its unique minimizer is $1-p_{\mathrm{pre}}^*$.
\begin{proposition}\label{prop:bound-function-derivative}
    Suppose that Assumptions~\ref{assump:score-continuity} and~\ref{assump:sure-pairs} hold, $p_{\mathrm{ec}}>0$, and $\underline\theta_0\in(0,1)$.
    Then $H$ is differentiable at $\underline\theta_0$ with $H'(\underline\theta_0)=-D^*$, where
    \[
        D^*=\frac12\Bigl[1-\bigl\{P(Y\ge\tau)+p_{\mathrm{ec}}(1-p_{\mathrm{pre}}^*)\bigr\}^2\Bigr].
    \]
    In particular, $D^*\ge\underline d(P)>0$.
\end{proposition}

\Needspace{3\baselineskip}
\begin{proof}[Proof of Proposition~\ref{prop:bound-function-derivative}]

    We first show that the fraction placed before $\tau$ converges to $p_{\mathrm{pre}}^*$ along completions whose criterion at $\underline\theta_0$ approaches $H(\underline\theta_0)$.
    At $z=\underline\theta_0$, the fixed-fraction lower bound~\eqref{eq:fraction-completion-bound} of Lemma~\ref{lem:completion-bound} gives, for every $K\in\mathcal K_0(P)$,
    \begin{equation}\label{eq:fraction-objective-bound}
        \begin{aligned}
            N(K)-\underline\theta_0D(K)\ge{}&
            \mathbb E_{P\otimes P}[\ell_{\underline\theta_0}^{\mathrm{FF}}(O,O')]
            +\mathbb E_{P}\bigl[I_{\mathrm{ec}}(O)L_{\underline\theta_0}^{\mathrm{pre}}(Y,R)\bigr]\\
            &+G_{\underline\theta_0}\{1-p_{\mathrm{pre}}(K)\}.
        \end{aligned}
    \end{equation}
    By the separation formula~\eqref{eq:separation}, the right-hand side of~\eqref{eq:fraction-objective-bound} equals $H(\underline\theta_0)$ when $p_{\mathrm{pre}}(K)$ is replaced by $p_{\mathrm{pre}}^*$.
    Subtracting that minimum gives
    \[
        0\le G_{\underline\theta_0}\{1-p_{\mathrm{pre}}(K)\}-G_{\underline\theta_0}(1-p_{\mathrm{pre}}^*)
        \le N(K)-\underline\theta_0D(K)-H(\underline\theta_0).
    \]
    As the right-hand side tends to zero, continuity of $G_{\underline\theta_0}$ and uniqueness of its minimizer on the compact interval $[0,1]$ imply $p_{\mathrm{pre}}(K)\to p_{\mathrm{pre}}^*$.

    To turn this convergence of placement fractions into convergence of denominators, we express $D(K)$ in terms of $p_{\mathrm{pre}}(K)$.
    For two independent draws from $P(do)K_o(dt)$ with $K\in\mathcal K_0(P)$, event times coincide before $\tau$ with probability zero.
    Almost surely, exactly one of $A_\tau(T,T')$ and $A_\tau(T',T)$ equals one if at least one event occurs before $\tau$, and both are zero otherwise.
    By exchangeability, the expectations of the two indicators both equal $D(K)$.
    An event time is at or after $\tau$ either when $Y\ge\tau$ or when the individual is early censored and $K$ places its event at or after $\tau$.
    These disjoint cases have probabilities $P(Y\ge\tau)$ and $p_{\mathrm{ec}}\{1-p_{\mathrm{pre}}(K)\}$, respectively.
    Using independence to compute the probability that both event times are at or after $\tau$, we obtain
    \begin{equation}\label{eq:completion-denominator-fraction}
        D(K)=\frac12\Bigl[1-\bigl\{P(Y\ge\tau)+p_{\mathrm{ec}}\{1-p_{\mathrm{pre}}(K)\}\bigr\}^2\Bigr].
    \end{equation}
    Hence~\eqref{eq:completion-denominator-fraction} gives $D(K)\to D^*$ whenever $N(K)-\underline\theta_0 D(K)\to H(\underline\theta_0)$.
    Such sequences exist by Lemma~\ref{lem:approximating-completions}, and every member satisfies $D(K)\ge\underline d(P)$, proving $D^*\ge\underline d(P)>0$.

    The denominator convergence just proved lets us bound the difference quotient from below on the right of $\underline\theta_0$ and from above on the left.
    Let $z_k\in[0,1]$ tend to $\underline\theta_0$ with $z_k\ne\underline\theta_0$.
    By the definition of $H(z_k)$ as an infimum, take $K_k\in\mathcal K_0(P)$ with $N(K_k)-z_kD(K_k)\le H(z_k)+(z_k-\underline\theta_0)^2$.
    Evaluating the same completion at $\underline\theta_0$ gives
    \begin{equation}\label{eq:near-optimal-quotient}
        \begin{aligned}
            H(\underline\theta_0)
             & \le N(K_k)-\underline\theta_0 D(K_k)
            =N(K_k)-z_kD(K_k)+(z_k-\underline\theta_0)D(K_k)                \\
             & \le H(z_k)+(z_k-\underline\theta_0)^2+(z_k-\underline\theta_0)D(K_k).
        \end{aligned}
    \end{equation}
    Using $D(K_k)\le 1$ and the Lipschitz bound for $H$ in~\eqref{eq:root-decrease}, we obtain
    \[
        0\le N(K_k)-\underline\theta_0D(K_k)-H(\underline\theta_0)\le 2|z_k-\underline\theta_0|+(z_k-\underline\theta_0)^2.
    \]
    The criterion of $K_k$ at $\underline\theta_0$ therefore converges to $H(\underline\theta_0)$, and $D(K_k)\to D^*$ by~\eqref{eq:completion-denominator-fraction} and the convergence of its placement fraction.
    Rearranging~\eqref{eq:near-optimal-quotient} and dividing by $z_k-\underline\theta_0$ gives $-D(K_k)-(z_k-\underline\theta_0)$ as a lower bound for the difference quotient if $z_k>\underline\theta_0$ and an upper bound if $z_k<\underline\theta_0$.
    This bound tends to $-D^*$.

    \Needspace{4\baselineskip}
    To obtain the reverse bounds, take the sequence $K'_m$ from Lemma~\ref{lem:approximating-completions} at $z=\underline\theta_0$ and $p_{\mathrm{pre}}=p_{\mathrm{pre}}^*$.
    Since its criterion at $\underline\theta_0$ converges to $H(\underline\theta_0)$ and its denominators converge to $D^*$, evaluating this sequence at any fixed $z\in[0,1]$ gives
    \[
        H(z)\le \lim_{m\to\infty}\{N(K'_m)-zD(K'_m)\}=H(\underline\theta_0)-(z-\underline\theta_0)D^*.
    \]
    This gives the upper bound on right difference quotients and the lower bound on left difference quotients.
    Together with the preceding bounds, it proves $H'(\underline\theta_0)=-D^*$.
\end{proof}

Beyond the differentiability established in Proposition~\ref{prop:bound-function-derivative}, asymptotic normality requires Assumptions~\ref{assump:unique-position} and~\ref{assump:threshold-density}, which concern the optimal positions and the distribution of moving differences near the threshold for placement after $\tau$.
These assumptions concern the observed-data distribution and are not used for the identification results.
The arguments also use the absence of atoms in censoring times before $\tau$ specified in Assumption~\ref{assump:censoring-continuity}.

Under these additional assumptions, the limiting variance is expressed through pair contributions under the limiting optimal order in Theorem~\ref{thm:endpoint-asymptotic-normality}.
This variance is the same as if the limiting optimal order were known.
Let $\mathcal M^{\mathrm{after}}=\{o:I_{\mathrm{ec}}(o)=1,\ d_{\underline\theta_0}(y,r)<d^{\mathrm{cut}}\}$.
Using $A^*$ from that theorem, we recall the pair criterion and influence function for use in the proofs:
\begin{equation}\label{eq:limiting-kernel}
    \ell^*(o,o')=A^*(o,o')(\mathbf1\{r>r'\}-\underline\theta_0),\qquad
    \operatorname{IF}^{\mathrm{lower}}(o)
    =\frac{\mathbb E[\ell^*(o,O')+\ell^*(O',o)]}{D^*}.
\end{equation}

The limiting kernel in~\eqref{eq:limiting-kernel} remains well defined when optimal positions have atoms because it uses an order rather than tied event times.
Placing individuals with the same position at the same event time would remove their pairs from the comparison, so the order uses the position and then the score, and the position $t^*=\tau$ means just before $\tau$, which differs from placement in $\mathcal M^{\mathrm{after}}$.
By independence, an optimal position strictly below $\tau$ almost surely differs from another individual's observed event or censoring time, since both distributions have no atoms below $\tau$ under Assumptions~\ref{assump:event-time-continuity} and~\ref{assump:censoring-continuity}.
In a finite sample, arbitrarily small shifts can realize the prescribed order, with positions indexed by $\tau$ placed strictly before $\tau$.

We first evaluate the effect of fixing the positions before $\tau$ at their population optima.
Lemma~\ref{lem:selection-approximation} then bounds the effect of choosing the set placed at or after $\tau$ once these positions are fixed.
For $i\in\mathcal M$, write $t_i^*=t^*(Y_i,R_i)$ and use $\widehat L_{\underline\theta_0}$ defined at the beginning of this subsection.
The block tails in~\eqref{eq:sample-block-tail} give the criterion in~\eqref{eq:sample-block-costs}: $\widehat L_{\underline\theta_0}(t,R_i)=L_{i,\underline\theta_0}(k)$ for $t\in B_k^{\mathrm{tail}}$ and $k\ge k_i^{\mathrm{first}}$.
The self term in $\widehat L_{\underline\theta_0}(t,R_i)$ is zero for $i\in\mathcal M$, since $I_{\mathrm{ec}}(O_i)=1$ and $\mathbf1\{R_i<R_i\}=0$.
\begin{lemma}\label{lem:position-approximation}
    Under Assumptions~\ref{assump:event-time-continuity}--\ref{assump:unique-position}, almost surely,
    \[
        \widehat L_{\underline\theta_0}(t_i^*,R_i)\ge L_{i,\underline\theta_0}^{\mathrm{pre}}
        \qquad\text{for every }i\in\mathcal M.
    \]
    Moreover,
    \[
        \frac1n\sum_{i\in\mathcal M}\Bigl\{\widehat L_{\underline\theta_0}(t_i^*,R_i)-L_{i,\underline\theta_0}^{\mathrm{pre}}\Bigr\}=o_p(n^{-1/2}),
    \]
    where the sum includes all early-censored individuals, including those placed at or after $\tau$.
\end{lemma}

\Needspace{3\baselineskip}
\begin{proof}[Proof of Lemma~\ref{lem:position-approximation}]

    To control the differences between the empirical and population placement contributions, define
    \begin{equation*}
    \begin{aligned}
        \mathbb G_n(t,r)&=\sqrt n\{\widehat L_{\underline\theta_0}(t,r)-L_{\underline\theta_0}(t,r)\},\quad 0\le t\le\tau,\\
        \mathbb G_n^{\mathrm{post}}(r)&=\sqrt n\{\widehat L_{\underline\theta_0}^{\mathrm{post}}(r)-L_{\underline\theta_0}^{\mathrm{post}}(r)\}.
    \end{aligned}
    \end{equation*}
    The first process is indexed by the functions
    \begin{equation*}
    \begin{aligned}
    o'\longmapsto{}&\{1-I_{\mathrm{ec}}(o')\}\bigl[
       A_\tau(t,y')(\mathbf1\{r>r'\}-\underline\theta_0)\\
       &\qquad+A_\tau(y',t)(\mathbf1\{r'>r\}-\underline\theta_0)\bigr]\\
       &+I_{\mathrm{ec}}(o')\mathbf1\{y'>t\}\mathbf1\{r'<r\},
       \qquad 0\le t\le\tau,\ r\in\mathbb R,
    \end{aligned}
    \end{equation*}
    where the integrand at $t=\tau$ is defined by its left limit.
    Let $\mathcal F$ consist of these functions and the functions $o'\mapsto\delta'\mathbf1\{y'<\tau\}(\mathbf1\{r'>r\}-\underline\theta_0)$, $r\in\mathbb R$, which index $\mathbb G_n^{\mathrm{post}}$.

    Half-line indicators have polynomial covering numbers, and finite sums and products of uniformly bounded functions preserve such bounds by taking products of finite covers.
    Thus $\mathcal F$ has a finite uniform entropy integral and a bounded, square-integrable envelope.

    To apply Theorem~2.5.2 of \textcite{1996VanDerVaart_WeakConvergenceEmpirical}, we also verify $P$-measurability of the classes of differences $f-g$ with $\|f-g\|_{P,2}<\delta$ for every $\delta>0$, and of all squared differences $(f-g)^2$, for $f,g\in\mathcal F$.
    As in the proof of Lemma~\ref{lem:uniform-contributions}, for a finite sample use rational time and score indices together with the observed time boundaries below $\tau$, the observed scores, and the endpoints $0$ and $\tau$.
    When an index is a boundary, retain it exactly. Inside a cell between boundaries, approximate it by rational indices in the same cell, where the function agrees on every sample point.
    Moreover, the integrands are continuous in their indices in $L_2(P)$ because $R$ has no atoms and the time comparisons can change only at observed times below $\tau$, which have no atoms. The left limit at $\tau$ gives this continuity also at that endpoint.
    When $\|f-g\|_{P,2}<\delta$, sufficiently close approximants therefore preserve this strict constraint, as well as the evaluations on the sample.
    The same grid gives measurable suprema for squared differences by keeping both function values on the sample.
    This verifies the measurability conditions, so $\mathcal F$ is $P$-Donsker, giving weak convergence and $L_2(P)$ asymptotic equicontinuity.
    In particular, $\sup_{t\in[0,\tau],r}|\mathbb G_n(t,r)|=O_p(1)$ and $\sup_r|\mathbb G_n^{\mathrm{post}}(r)|=O_p(1)$.

    For the before-horizon part of this process, $L_2(P)$ equicontinuity also controls nearby times uniformly in score.
    The squared distance between the integrands at $(t,r)$ and $(t',r)$ is bounded by a constant times $P\{\min(t,t')\le Y\le\max(t,t'),\,Y<\tau\}$.
    Only observed times below $\tau$ enter this probability because the integrand at $\tau$ uses the left limit.
    The absence of atoms in these times makes the probability tend to zero uniformly as $|t-t'|\to0$.
    The same grid as above gives a measurable supremum over $|t-t'|<\eta$, since this strict inequality is preserved by sufficiently close approximants.
    Consequently, with
    \[
      \omega_n(\eta)=\sup_{\substack{r\in\mathbb R,\ t,t'\in[0,\tau]\\|t-t'|<\eta}}
        |\mathbb G_n(t,r)-\mathbb G_n(t',r)|,
      \qquad
      \lim_{\eta\downarrow0}\limsup_{n\to\infty}P\{\omega_n(\eta)>\varepsilon\}=0
    \]
    for every $\varepsilon>0$; the after-horizon process $\mathbb G_n^{\mathrm{post}}$ does not enter this modulus.

    Before using this modulus, we compare each population-optimal position with $L_{i,\underline\theta_0}^{\mathrm{pre}}$, the minimum over the tails $B_k^{\mathrm{tail}}$ with $k\ge k_i^{\mathrm{first}}$.
    If $t_i^*<\tau$, it almost surely differs from every other individual's observed event time by independence and the absence of atoms in observed event times.
    Within the block containing $t_i^*$, moving toward its tail keeps the mixed contribution constant and can only decrease the early-censored term.
    At $t_i^*=Y_i$, the mixed contribution is continuous there almost surely and the early-censored term is right-continuous, so the right-limit convention gives the same comparison.
    If $t_i^*=\tau$, its left-limit contribution is the contribution on the last block tail.
    Thus the empirical contribution at $t_i^*$ is at least $L_{i,\underline\theta_0}^{\mathrm{pre}}$, giving the individual lower bound.

    To bound each individual's position loss from above, compare $t_i^*$ with a point $\widetilde t_i$ attaining $L_{i,\underline\theta_0}^{\mathrm{pre}}$.
    In a fixed enumeration of the rational numbers, take the first point in a tail $B_k^{\mathrm{tail}}$ with $k\ge k_i^{\mathrm{first}}$ attaining that minimum. This is a measurable choice because the tails are open and nonempty, and minimizing the finitely many block contributions is measurable.
    Since $\widehat L_{\underline\theta_0}(\widetilde t_i,R_i)=L_{i,\underline\theta_0}^{\mathrm{pre}}$ and $L_{\underline\theta_0}(t_i^*,R_i)\le L_{\underline\theta_0}(\widetilde t_i,R_i)$, subtracting the population contributions gives
    \begin{equation}\label{eq:position-loss-bound}
        \widehat L_{\underline\theta_0}(t_i^*,R_i)-L_{i,\underline\theta_0}^{\mathrm{pre}}
        \le n^{-1/2}\{\mathbb G_n(t_i^*,R_i)-\mathbb G_n(\widetilde t_i,R_i)\}.
    \end{equation}

    To use $\omega_n(\eta)$ in~\eqref{eq:position-loss-bound}, we show that only a vanishing fraction of the sample has $|\widetilde t_i-t_i^*|\ge\eta$.
    For each fixed $\eta>0$, continuity of the population contribution, compactness, and Assumption~\ref{assump:unique-position} give
    \begin{equation}\label{eq:position-gap}
       \inf_{\substack{t\in[y,\tau]\\|t-t^*(y,r)|\ge\eta}}
       \{L_{\underline\theta_0}(t,r)-L_{\underline\theta_0}^{\mathrm{pre}}(y,r)\}>0
       \quad\text{almost surely on }\{I_{\mathrm{ec}}=1\},
    \end{equation}
    with the infimum of the empty set equal to $+\infty$.
    This infimum is measurable: take rational points in the constrained interval and its measurable endpoints $y,\tau,t^*(y,r)\pm\eta$ when feasible, using continuity and Lemma~\ref{lem:optimal-positions}.
    The individual lower bound gives $\widehat L_{\underline\theta_0}(\widetilde t_i,R_i)\le\widehat L_{\underline\theta_0}(t_i^*,R_i)$.
    Consequently the difference $L_{\underline\theta_0}(\widetilde t_i,R_i)-L_{\underline\theta_0}(t_i^*,R_i)$ is at most $2\sup_{t\in[0,\tau],r}|\widehat L_{\underline\theta_0}(t,r)-L_{\underline\theta_0}(t,r)|$. The same comparison holds at every point of a tail $B_k^{\mathrm{tail}}$ with $k\ge k_i^{\mathrm{first}}$ attaining $L_{i,\underline\theta_0}^{\mathrm{pre}}$.
    For any fixed $\delta>0$, this uniform bound is at most $\delta$ with probability tending to one.
    On that event, if $|\widetilde t_i-t_i^*|\ge\eta$, the infimum in~\eqref{eq:position-gap} at $(Y_i,R_i)$ is at most $\delta$.
    By the strong law, the number of early-censored individuals satisfying this last inequality divided by $n$ converges to the probability of that joint event.
    This probability tends to zero as $\delta\downarrow0$ by~\eqref{eq:position-gap}.
    Hence
    \[
      \frac1n\#\{i\in\mathcal M:|\widetilde t_i-t_i^*|\ge\eta\}=o_p(1).
    \]

    Summing~\eqref{eq:position-loss-bound} now bounds the average position loss.
    For $|\widetilde t_i-t_i^*|<\eta$, the process difference is at most $\omega_n(\eta)$. For the remaining individuals it is at most twice the supremum of $|\mathbb G_n|$.
    This gives
    \begin{equation*}
    \begin{aligned}
      &\frac1{\sqrt n}\sum_{i\in\mathcal M}\Bigl\{\widehat L_{\underline\theta_0}(t_i^*,R_i)-L_{i,\underline\theta_0}^{\mathrm{pre}}\Bigr\}\\
      &\quad\le\frac Mn\omega_n(\eta)\\
       &\qquad+2\sup_{t\in[0,\tau],r}|\mathbb G_n(t,r)|\,
       \frac1n\#\{i\in\mathcal M:|\widetilde t_i-t_i^*|\ge\eta\}.
    \end{aligned}
    \end{equation*}
    For any fixed $\eta$ the term involving the exceptional count is $o_p(1)$.
    Letting first $n\to\infty$ and then $\eta\downarrow0$, the modulus term also vanishes in probability because $M/n\le1$.
    The individual lower bound makes the average nonnegative, so these upper bounds give the stated $o_p(n^{-1/2})$ rate.
\end{proof}

\Needspace{4\baselineskip}
With the positions before $\tau$ held at $t_i^*$, the remaining choice is which early-censored individuals to place at or after $\tau$.
For a candidate set $\mathcal A\subset\mathcal M$, we replace the set-dependent pair count $\binom{\#\mathcal A}{2}$ by $(\#\mathcal A)^2/2$, which changes the normalized objective by at most $\underline\theta_0/(2n)$.
The resulting terms that depend on the set are
\[
    Q_n(\mathcal A)=
    \frac1n\sum_{i\in\mathcal A}
    \{\widehat L_{\underline\theta_0}^{\mathrm{post}}(R_i)-\widehat L_{\underline\theta_0}(t_i^*,R_i)\}
    +\frac{\underline\theta_0(\#\mathcal A)^2}{2n^2}.
\]
The population rule selects $\mathcal M_n^{\mathrm{after},*}=\{i\in\mathcal M:d_{\underline\theta_0}(Y_i,R_i)<d^{\mathrm{cut}}\}$ in the sample.
The next lemma bounds how much the objective can decrease by replacing this set with a minimizer of $Q_n$.

\begin{lemma}\label{lem:selection-approximation}
    Under the assumptions of Theorem~\ref{thm:endpoint-asymptotic-normality},
    \begin{equation}\label{eq:set-loss}
        0\le Q_n(\mathcal M_n^{\mathrm{after},*})-\min_{\mathcal A\subset\mathcal M}Q_n(\mathcal A)
        =O_p(n^{-1}).
    \end{equation}
\end{lemma}

\Needspace{3\baselineskip}
\begin{proof}[Proof of Lemma~\ref{lem:selection-approximation}]
    We first bound the error in the empirical moving differences using the uniform estimates in the proof of Lemma~\ref{lem:position-approximation}.
    Since $L_{\underline\theta_0}(t_i^*,R_i)=L_{\underline\theta_0}^{\mathrm{pre}}(Y_i,R_i)$, the maximum error satisfies
    \[
        \begin{aligned}
            e_n &=
            \max_{i\in\mathcal M}\left|
            \widehat L_{\underline\theta_0}^{\mathrm{post}}(R_i)-\widehat L_{\underline\theta_0}(t_i^*,R_i)
            -d_{\underline\theta_0}(Y_i,R_i)\right|\\
            &\le \sup_r|\widehat L_{\underline\theta_0}^{\mathrm{post}}(r)-L_{\underline\theta_0}^{\mathrm{post}}(r)|
            +\sup_{t\in[0,\tau],r}|\widehat L_{\underline\theta_0}(t,r)-L_{\underline\theta_0}(t,r)|
            =O_p(n^{-1/2}),
        \end{aligned}
    \]
    with $e_n=0$ if $\mathcal M$ is empty.

    The population cutoff relates the moving differences to the fraction placed at or after $\tau$.
    Let $x^*=p_{\mathrm{ec}}(1-p_{\mathrm{pre}}^*)$ be that fraction among all individuals.
    By Assumption~\ref{assump:threshold-density}, $F_{\underline\theta_0}$ is continuous and strictly increasing near $d^{\mathrm{cut}}$, so the conditional probability of $d_{\underline\theta_0}(Y,R)<d^{\mathrm{cut}}$ among early-censored individuals is $1-p_{\mathrm{pre}}^*$.
    Thus $\#\mathcal M_n^{\mathrm{after},*}/n$ is a mean of independent indicators with expectation $x^*$ and satisfies
    \[
        \frac{\#\mathcal M_n^{\mathrm{after},*}}{n}-x^*=O_p(n^{-1/2}).
    \]
    At the interior minimizer $u=1-p_{\mathrm{pre}}^*$ of $G_{\underline\theta_0}(u)$ in~\ref{item:fraction-minimization}, the derivative of the quantile integral is its integrand at $u$ because the quantile function is continuous there.
    The first-order condition gives $d^{\mathrm{cut}}+\underline\theta_0x^*=0$.

    Using this first-order condition, we subtract $d^{\mathrm{cut}}$ from each moving difference and complete the square in the placement fractions.
    For every $\mathcal A\subset\mathcal M$,
    \begin{equation}\label{eq:set-selection-decomposition}
        \begin{aligned}
            Q_n(\mathcal A)-Q_n(\mathcal M_n^{\mathrm{after},*})
            ={}&\frac1n\sum_{i\in\mathcal M}
            \bigl(\mathbf1\{i\in\mathcal A\}-\mathbf1\{i\in\mathcal M_n^{\mathrm{after},*}\}\bigr)\\
            &\qquad\quad{}\times
            \{\widehat L_{\underline\theta_0}^{\mathrm{post}}(R_i)-\widehat L_{\underline\theta_0}(t_i^*,R_i)-d^{\mathrm{cut}}\}\\
            &+\frac{\underline\theta_0}{2}\left\{
            \left(\frac{\#\mathcal A}{n}-x^*\right)^2
            -\left(\frac{\#\mathcal M_n^{\mathrm{after},*}}{n}-x^*\right)^2
            \right\}.
        \end{aligned}
    \end{equation}

    A summand in~\eqref{eq:set-selection-decomposition} can be negative only if the empirical moving difference would reverse the population threshold decision.
    An added individual has population moving difference at least $d^{\mathrm{cut}}$ and a removed individual has population moving difference below $d^{\mathrm{cut}}$.
    In either case a negative summand requires $|d_{\underline\theta_0}(Y_i,R_i)-d^{\mathrm{cut}}|\le e_n$, and its absolute contribution to the average is at most $e_n/n$.

    The empirical fraction in this band is $O_p(n^{-1/2})$.
    On $e_n\le K/\sqrt n$, the band is contained in the fixed band of radius $K/\sqrt n$.
    The expected sample fraction of early-censored individuals in that fixed band is $O(n^{-1/2})$ for fixed $K$ by the local density bound, so Markov's inequality gives the same order in probability.
    Since $e_n=O_p(n^{-1/2})$, the probability of $e_n>K/\sqrt n$ can be made arbitrarily small for all sufficiently large $n$ by taking $K$ large.

    Dropping the nonnegative square for $\mathcal A$ in~\eqref{eq:set-selection-decomposition} gives, for every candidate set,
    \[
        \begin{aligned}
            Q_n(\mathcal M_n^{\mathrm{after},*})-Q_n(\mathcal A)
            \le{}& e_n P_n\{I_{\mathrm{ec}}=1,\ |d_{\underline\theta_0}(Y,R)-d^{\mathrm{cut}}|\le e_n\}\\
                &+\frac{\underline\theta_0}{2}
                \left(\frac{\#\mathcal M_n^{\mathrm{after},*}}{n}-x^*\right)^2
                =O_p(n^{-1}).
        \end{aligned}
    \]
    The minimum is over finitely many measurable values and includes $Q_n(\mathcal M_n^{\mathrm{after},*})$, so this uniform bound proves~\eqref{eq:set-loss}.
\end{proof}

With the position and set selection bounds in place, we approximate the sample criterion at $\underline\theta_0$ by the pair average with the fixed kernel $\ell^*$.
\begin{lemma}\label{lem:sample-criterion-linearization}
    Under the assumptions of Theorem~\ref{thm:endpoint-asymptotic-normality}, $H_n(\underline\theta_0)=U_n(\ell^*)+o_p(n^{-1/2})$.
\end{lemma}

\Needspace{3\baselineskip}
\begin{proof}[Proof of Lemma~\ref{lem:sample-criterion-linearization}]

    To obtain the lower bound on $U_n(\ell^*)-H_n(\underline\theta_0)$, we construct a vector in $\mathcal T_n$ giving the pair indicators of the limiting order.
    For an observed event, set $t_i=Y_i$. For an individual censored at or after $\tau$, take $t_i>Y_i$.
    For $i\in\mathcal M_n^{\mathrm{after},*}$, take $t_i>\tau$.
    The relative order of two times at or after $\tau$ has no effect on $A_\tau$.

    For the remaining early-censored individuals, choose times in $(t_i^*,t_i^*+\varepsilon)$ if $t_i^*<\tau$ and in $(\tau-\varepsilon,\tau)$ if $t_i^*=\tau$.
    For sufficiently small $\varepsilon>0$, the intervals for distinct minimizing positions are disjoint and ordered, lie below $\tau$, and contain no observed times.
    Such a choice exists because the sample is finite. The observed times below $\tau$ that differ from a minimizing position are separated from it by a positive distance. An observed time equal to a position below $\tau$ is the left endpoint of its interval.
    In the interval for $t_i^*=\tau$, also take $\varepsilon<\tau-Y_i$ for every individual in that group, so all chosen times exceed the individual's censoring time.
    For $t_i^*<\tau$, the chosen time exceeds $Y_i$ because $t_i^*\ge Y_i$.
    Within each group with a shared minimizing position, assign distinct times in increasing score order.
    By independence and the absence of atoms in observed times below $\tau$ under Assumptions~\ref{assump:event-time-continuity} and~\ref{assump:censoring-continuity}, almost surely a minimizing position below $\tau$ differs from every other individual's observed time.
    The constructed vector therefore reproduces $A^*(O_i,O_j)$ for all $i\ne j$ and satisfies the requirements of $\mathcal T_n$. Hence $H_n(\underline\theta_0)\le U_n(\ell^*)$.

    For the upper bound, we express both criteria on the $n^{-2}$ scale.
    This multiplies each original pair average by $1-1/n$. All pair contributions have absolute value at most one, so the change is at most $1/n$ uniformly over feasible vectors and for the limiting order.
    As in Lemma~\ref{lem:selection-approximation}, we replace the set-dependent term $\underline\theta_0\binom{\#\mathcal A}{2}/n^2$ by $\underline\theta_0(\#\mathcal A)^2/(2n^2)$, a change of at most $\underline\theta_0/(2n)$.
    These uniform bounds also apply to the minimum over feasible choices.
    Theorem~\ref{thm:sample-separation} then gives
    \[
        \begin{aligned}
            H_n(\underline\theta_0)={} & \frac1{n^2}\sum_{i\ne j}\ell_{\underline\theta_0}^{\mathrm{FF}}(O_i,O_j)
            -\frac{\underline\theta_0}{n^2}\binom M2+\frac1n\sum_{i\in\mathcal M}L_{i,\underline\theta_0}^{\mathrm{pre}}\\
            &+\min_{\mathcal A\subset\mathcal M}\left\{\frac1n\sum_{i\in\mathcal A}
            \left(\widehat L_{\underline\theta_0}^{\mathrm{post}}(R_i)-L_{i,\underline\theta_0}^{\mathrm{pre}}\right)
            +\frac{\underline\theta_0(\#\mathcal A)^2}{2n^2}\right\}
            +O(n^{-1}).
        \end{aligned}
    \]

    To write the limiting-order average on the same scale, first consider its numerator for pairs of early-censored individuals.
    For $i\in\mathcal M\setminus\mathcal M_n^{\mathrm{after},*}$ and $j\in\mathcal M$ with $j\ne i$, we have
    \[
        A^*(O_i,O_j)\mathbf1\{R_i>R_j\}
        =\mathbf1\{Y_j>t_i^*,\ R_j<R_i\}.
    \]
    Both sides vanish unless $R_i>R_j$.
    If $Y_j>t_i^*$, the constructed times satisfy $t_i<Y_j<t_j$, so $j$ follows $i$.
    If $Y_j\le t_i^*$, Lemma~\ref{lem:score-ordering} implies that $j$ is placed before $\tau$ and $t_j^*\le t_i^*$.
    When the positions are equal, the lower score puts $j$ first.
    The selection rule in that lemma agrees almost surely with the strict cutoff here, since Assumption~\ref{assump:threshold-density} rules out mass at $d^{\mathrm{cut}}$.
    Individuals in $\mathcal M_n^{\mathrm{after},*}$ give no numerator contribution as the first member of a pair of early-censored individuals.

    The construction preserves the comparisons with fixed individuals, using the left limit when $t_i^*=\tau$.
    For each early-censored individual placed before $\tau$, the mixed-pair contributions and the numerator just computed sum to its contribution $\widehat L_{\underline\theta_0}(t_i^*,R_i)$ on the $n^{-1}$ scale used for one individual's partners.
    For placement at or after $\tau$, the mixed-pair contribution is $\widehat L_{\underline\theta_0}^{\mathrm{post}}(R_i)$.
    The self term in $\widehat L_{\underline\theta_0}(t_i^*,R_i)$ vanishes because $I_{\mathrm{ec}}(O_i)=1$ and $\mathbf1\{R_i<R_i\}=0$, and the self term in $\widehat L_{\underline\theta_0}^{\mathrm{post}}(R_i)$ vanishes because $\Delta_i=0$.
    For pairs of early-censored individuals, the denominator counts one order per unordered pair unless both are placed at or after $\tau$. Its contribution to the criterion is
    \[
        -\frac{\underline\theta_0}{n^2}\left\{\binom M2-\binom{\#\mathcal M_n^{\mathrm{after},*}}2\right\}.
    \]
    Applying the same quadratic approximation to the set-dependent term now gives
    \[
        \begin{aligned}
            U_n(\ell^*)={} & \frac1{n^2}\sum_{i\ne j}\ell_{\underline\theta_0}^{\mathrm{FF}}(O_i,O_j)
            -\frac{\underline\theta_0}{n^2}\binom M2+\frac1n\sum_{i\in\mathcal M}\widehat L_{\underline\theta_0}(t_i^*,R_i)\\
            &+Q_n(\mathcal M_n^{\mathrm{after},*})+O(n^{-1}),
        \end{aligned}
    \]
    where $Q_n$ is the objective in Lemma~\ref{lem:selection-approximation}.

    Subtracting these displays cancels the fixed-pair term and $-\underline\theta_0\binom M2/n^2$.
    The difference between the sums over all early-censored individuals is the average position loss of Lemma~\ref{lem:position-approximation}.
    That lemma also gives the individual inequality
    \begin{equation*}
        \widehat L_{\underline\theta_0}^{\mathrm{post}}(R_i)-\widehat L_{\underline\theta_0}(t_i^*,R_i)
        \le \widehat L_{\underline\theta_0}^{\mathrm{post}}(R_i)-L_{i,\underline\theta_0}^{\mathrm{pre}}.
    \end{equation*}
    Thus for each set the objective $Q_n(\mathcal A)$ is no greater than the corresponding objective in the display for $H_n(\underline\theta_0)$, and the same is true of their minima.
    Since the minimum for $H_n(\underline\theta_0)$ is subtracted, using $\min_{\mathcal A\subset\mathcal M}Q_n(\mathcal A)$ in its place gives
    \begin{equation}\label{eq:linearization-decomposition}
        \begin{aligned}
            0\le U_n(\ell^*)-H_n(\underline\theta_0)
            \le{} & \frac1n\sum_{i\in\mathcal M}\Bigl\{\widehat L_{\underline\theta_0}(t_i^*,R_i)-L_{i,\underline\theta_0}^{\mathrm{pre}}\Bigr\}\\
            &+Q_n(\mathcal M_n^{\mathrm{after},*})-\min_{\mathcal A\subset\mathcal M}Q_n(\mathcal A)
             +O(n^{-1}).
        \end{aligned}
    \end{equation}

    The first term on the right of~\eqref{eq:linearization-decomposition} is $o_p(n^{-1/2})$ by Lemma~\ref{lem:position-approximation}, and the difference of the two set objectives is $O_p(n^{-1})$ by~\eqref{eq:set-loss}.
    Together with the $O(n^{-1})$ remainder and the lower bound, these rates give $U_n(\ell^*)-H_n(\underline\theta_0)=o_p(n^{-1/2})$.
\end{proof}

\Needspace{3\baselineskip}
\begin{proof}[Proof of Theorem~\ref{thm:endpoint-asymptotic-normality}]

    To obtain the first-order term of $H_n(\underline\theta_0)$, we first show that $\ell^*$ has mean zero.
    Use the completions $K_\delta$ of Lemma~\ref{lem:approximating-completions} at $z=\underline\theta_0$ and $p_{\mathrm{pre}}=p_{\mathrm{pre}}^*$, and let $T_\delta,T'_\delta$ be the times constructed for independent observations and independent auxiliary variables.
    By Assumption~\ref{assump:unique-position}, the minimizing position used for an early-censored individual is $t^*$ almost surely.
    Assumption~\ref{assump:threshold-density} excludes mass at the cutoff among early-censored individuals, so the selected set of the lemma agrees almost surely with $\mathcal M^{\mathrm{after}}$.
    For two unselected early-censored individuals, the pair order converges as in~\eqref{eq:completed-time-order}.
    For a mixed pair with a fixed event before $\tau$, independence and event-time continuity exclude equality of that event time with the minimizing position.
    An unselected position $t^*=\tau$ is approached from below. The completions therefore preserve which individuals are before $\tau$, giving the same indicators across the horizon and zero indicators when both individuals are at or after $\tau$.
    Hence $A_\tau(T_\delta,T'_\delta)$ converges almost surely to $A^*(O,O')$.
    By bounded convergence, the limiting criterion in~\eqref{eq:attaining-limit} and the separation formula~\eqref{eq:separation} at the optimal fraction give
    \[
        \mathbb E_{P\otimes P}[\ell^*(O,O')]
        =\lim_{\delta\downarrow0}\{N(K_\delta)-\underline\theta_0D(K_\delta)\}
        =H(\underline\theta_0)=0.
    \]

    The ordered-pair average $U_n(\ell^*)$ equals the $U$-statistic over unordered pairs with symmetric kernel $\{\ell^*(o,o')+\ell^*(o',o)\}/2$.
    Since this kernel has mean zero, its first projection is
    \[
        \frac12\mathbb E_{O'\sim P}[\ell^*(o,O')+\ell^*(O',o)]
        =\frac{D^*}{2}\operatorname{IF}^{\mathrm{lower}}(o).
    \]
    The Hoeffding decomposition for a kernel of order two gives twice this projection in the first-order term. Its bounded degenerate remainder is $O_p(n^{-1})$ before scaling.
    Consequently,
    \[
        \sqrt nU_n(\ell^*)
        =\frac{D^*}{\sqrt n}\sum_{i=1}^n\operatorname{IF}^{\mathrm{lower}}(O_i)+o_p(1).
    \]
    Lemma~\ref{lem:sample-criterion-linearization} transfers this expansion to $\sqrt nH_n(\underline\theta_0)$.
    The influences are independent, centered, and bounded, so $\sqrt nH_n(\underline\theta_0)=O_p(1)$.

    To apply Lemma~\ref{lem:root-expansion}, first note that $U_n(a_-)\to\underline d(P)>0$ almost surely, as shown in the proof of Theorem~\ref{thm:endpoint-consistency}.
    Thus almost surely, for all sufficiently large $n$, $U_n(a_-)>0$ and Proposition~\ref{prop:sample-direct-endpoint}(ii) gives a unique root $\widehat{\underline\theta}$.
    On these samples, every completion counts each ordered pair for which $a_-=1$, so $\widehat D_z\ge U_n(a_-)>0$ for every $z\in[0,1]$, including $\underline\theta_0$ and $\widehat{\underline\theta}$.
    For convergence in distribution, the estimator can be assigned any fixed value on samples without a defined root, since their probability tends to zero.

    Theorem~\ref{thm:endpoint-consistency} gives uniform convergence of $H_n$ to $H$ and consistency of the root.
    Assumption~\ref{assump:threshold-density} gives $\underline\theta_0\in(0,1)$, and Proposition~\ref{prop:bound-function-derivative} gives $H'(\underline\theta_0)=-D^*<0$.
    Together with $\sqrt nH_n(\underline\theta_0)=O_p(1)$, these conditions give
    \[
        \sqrt n(\widehat{\underline\theta}-\underline\theta_0)
        =\frac{\sqrt nH_n(\underline\theta_0)}{D^*}+o_p(1)
        =\frac1{\sqrt n}\sum_{i=1}^n\operatorname{IF}^{\mathrm{lower}}(O_i)+o_p(1)
    \]
    by Lemma~\ref{lem:root-expansion}.
    The central limit theorem gives the lower-endpoint normal limit in~\eqref{eq:lower-endpoint-expansion} with variance $\operatorname{Var}\{\operatorname{IF}^{\mathrm{lower}}(O)\}$.

    When the assumptions also hold for $-\widehat r$, apply the lower-endpoint expansion to that prediction function.
    The population upper endpoint and its estimator are each one minus the corresponding lower endpoint for $-\widehat r$. Subtracting gives the minus sign in $\operatorname{IF}^{\mathrm{upper}}$.
    Stack the two influences for each observation in the common evaluation sample.
    The multivariate central limit theorem for the bounded independent vectors $\operatorname{IF}(O_i)$ gives~\eqref{eq:joint-endpoint-normality} with covariance $\Sigma=\operatorname{Var}\{\operatorname{IF}(O)\}$.
    A direction with zero limiting variance has a point-mass limit, so the joint limit also holds for singular $\Sigma$.
\end{proof}

\Needspace{4\baselineskip}
For the separate case $p_{\mathrm{ec}}=0$, suppose Assumptions~\ref{assump:event-time-continuity}--\ref{assump:sure-pairs} hold.
Almost surely there are no early-censored individuals, so all relevant pair orders are fixed by the observations.
Events before $\tau$ occur at $Y$, and every other individual is at or after $\tau$.
The fixed-pair formula in Theorem~\ref{thm:sharp-cindex-bounds}(i) then gives the common identified value as the ratio of the corresponding population numerator and denominator.
By Theorem~\ref{thm:sample-separation} and score reversal, the two endpoint estimators coincide almost surely whenever the denominator is positive. Their common value is
\[
    \widehat{\underline\theta}=
    \frac{\displaystyle\frac1{n(n-1)}\sum_{i\ne j}
        A_\tau(Y_i,Y_j)\mathbf1\{R_i>R_j\}}
    {\displaystyle\frac1{n(n-1)}\sum_{i\ne j}
        A_\tau(Y_i,Y_j)}.
\]
The numerator and denominator converge almost surely to their respective population values, and the limiting denominator is at least $\underline d(P)>0$.
The two bounded kernels have joint Hoeffding expansions. The delta method for their ratio gives an asymptotically normal estimator of the common identified value, with a possibly zero limiting variance.

\begingroup
\setlength{\emergencystretch}{1em}
\subsection{Proofs for confidence intervals and model comparison}\label{app:confidence-proofs}

We first establish consistency of the endpoint variance and covariance estimators based on the individual influences estimated from the sample assignments.

\Needspace{3\baselineskip}
\begin{proof}[Proof of Theorem~\ref{thm:variance}]

    As in the proof of Theorem~\ref{thm:endpoint-asymptotic-normality}, $U_n(a_-)>0$ almost surely for all sufficiently large $n$. On this event the root $\widehat{\underline\theta}$ exists and $\widehat D\ge U_n(a_-)>0$.
    Below we work on these samples, with arbitrary fixed values for the estimates on the complementary event for the convergence statements.
    We split the influence estimation error into the error from averaging the fixed kernel within each row and the error from replacing the limiting order by the sample assignment.

    \Needspace{3\baselineskip}
    For the first error, define the row average using the fixed kernel and the population denominator,
    \[
        \widetilde{\operatorname{IF}}_i^{\mathrm{lower}}
        =\frac1{(n-1)D^*}\sum_{j\ne i}
        \{\ell^*(O_i,O_j)+\ell^*(O_j,O_i)\}.
    \]
    Conditional on $O_i$, its mean is $\operatorname{IF}^{\mathrm{lower}}(O_i)$ and its variance is at most $C/(n-1)$ for a constant $C$ independent of $n$, since the other observations are conditionally independent and the kernel is bounded.
    Averaging the expectations of the squared errors and applying Markov's inequality gives
    \[
        \frac1n\sum_{i=1}^n\{\widetilde{\operatorname{IF}}_i^{\mathrm{lower}}
        -\operatorname{IF}^{\mathrm{lower}}(O_i)\}^2\xrightarrow{p}0.
    \]

    To control the error from estimating the order, use the assignment $\widehat t$ defined in Section~\ref{subsec:confidence-intervals}.
    Let $m$ be the minimizing index used to choose $\widehat t$, so the selected set is $\mathcal M_m$, and let $N_+=\#\{i:Y_i\ge\tau\}+m$ be the total number placed at or after $\tau$.
    The smallest minimizing index is a measurable choice among finitely many ratios. Given $m$, the selected set and the prescribed block order determine the pair indicators.
    Each unordered pair with at least one time before $\tau$ contributes one ordered pair to the denominator, and pairs with both times at or after $\tau$ contribute zero. Hence
    \[
        \widehat D=\frac12\left\{1-\frac{N_+(N_+-1)}{n(n-1)}\right\}.
    \]
    The denominator convergence in Lemma~\ref{lem:root-expansion} applies to the chosen minimizing assignment, since the difference-quotient bounds hold for each minimizing assignment.
    Up to $O(n^{-1})$, the denominator is $\{1-(N_+/n)^2\}/2$, so the formula for $D^*$ in Proposition~\ref{prop:bound-function-derivative} gives
    \[
        \frac{N_+}{n}\xrightarrow{p}P(Y\ge\tau)+p_{\mathrm{ec}}(1-p_{\mathrm{pre}}^*).
    \]
    The law of large numbers for $\mathbf1\{Y_i\ge\tau\}$ therefore gives $m/n\xrightarrow{p}p_{\mathrm{ec}}(1-p_{\mathrm{pre}}^*)$.

    To compare which individuals are selected, we first bound the error in the empirical moving differences at the estimated root.
    Lemma~\ref{lem:uniform-contributions} gives the uniform convergence of the empirical contributions at $\underline\theta_0$. The bound extends to $t=\tau$ by the left-limit convention.
    Both $\widehat L_z(t,r)$ and $\widehat L^{\mathrm{post}}_z(r)$ are Lipschitz in $z$ uniformly in their arguments, so consistency of $\widehat{\underline\theta}$ gives
    \[
        \begin{aligned}
            &\sup_{0\le t\le\tau,\,r}|\widehat L_{\widehat{\underline\theta}}(t,r)-L_{\underline\theta_0}(t,r)|\\
            &\qquad+\sup_r|\widehat L_{\widehat{\underline\theta}}^{\mathrm{post}}(r)-L_{\underline\theta_0}^{\mathrm{post}}(r)|=o_p(1).
        \end{aligned}
    \]
    For $i\in\mathcal M$, $L_{i,\widehat{\underline\theta}}^{\mathrm{pre}}$ is the minimum of $\widehat L_{\widehat{\underline\theta}}(\cdot,R_i)$ over the tails $B_k^{\mathrm{tail}}$ with $k\ge k_i^{\mathrm{first}}$.
    The individual comparison in Lemma~\ref{lem:position-approximation} holds for any $z$ by the same block argument, so this empirical minimum is at most $\widehat L_{\widehat{\underline\theta}}(t_i^*,R_i)$.
    Conversely the population contribution at every feasible time is at least $L_{\underline\theta_0}^{\mathrm{pre}}(Y_i,R_i)$.
    Thus the error in the minimum is bounded by the first supremum, and the error in the contribution after $\tau$ is bounded by the second supremum. Using~\eqref{eq:sample-moving-difference}, we obtain
    \[
        \max_{i\in\mathcal M}\bigl|d_{i,\widehat{\underline\theta}}-d_{\underline\theta_0}(Y_i,R_i)\bigr|=o_p(1),
    \]
    with the maximum error taken as zero if $\mathcal M$ is empty.
    On the event that this maximum is at most $\delta>0$, the set $\{i\in\mathcal M:d_{i,\widehat{\underline\theta}}<d^{\mathrm{cut}}\}$ differs from $\mathcal M_n^{\mathrm{after},*}$ only for individuals whose population moving difference is within $\delta$ of $d^{\mathrm{cut}}$.
    Applying the law of large numbers with fixed $\delta$ and then letting $\delta\downarrow0$ shows that the proportion of such differences tends to zero in probability, because there is no mass at the cutoff by Assumption~\ref{assump:threshold-density}.
    The empirical cutoff set and $\mathcal M_m$ are initial segments of the same ordered list of empirical moving differences, with the score rule of Theorem~\ref{thm:sample-separation} for ties.
    Hence the size of their symmetric difference is the absolute difference in their sizes.
    Their sizes divided by $n$ both converge to $p_{\mathrm{ec}}(1-p_{\mathrm{pre}}^*)$, using the law of large numbers for the population cutoff set.
    Consequently $\#\bigl(\mathcal M_m\mathbin{\triangle}\mathcal M_n^{\mathrm{after},*}\bigr)/n=o_p(1)$, where $\triangle$ denotes symmetric difference.

    For an early-censored individual placed before $\tau$, let $\widehat k_i$ be the largest index minimizing $L_{i,\widehat{\underline\theta}}(k)$ over $k\ge k_i^{\mathrm{first}}$.
    At each point $t\in B_{\widehat k_i}^{\mathrm{tail}}$, the empirical contribution attains the minimum. The same comparison with $t_i^*$ gives
    \[
        0\le L_{\underline\theta_0}(t,R_i)-L_{\underline\theta_0}^{\mathrm{pre}}(Y_i,R_i)
        \le 2\sup_{0\le s\le\tau,\,r}|\widehat L_{\widehat{\underline\theta}}(s,r)-L_{\underline\theta_0}(s,r)|.
    \]
    For each fixed $\eta>0$, the population gap in~\eqref{eq:position-gap} is strictly positive at distance at least $\eta$ from the unique minimizing position.
    The right-hand side tends to zero in probability, so the law-of-large-numbers argument in Lemma~\ref{lem:position-approximation} shows that only $o_p(n)$ individuals placed before $\tau$ have $|\widehat t_i-t_i^*|\ge\eta$.

    Fix $\eta>0$ and exclude pairs involving an individual whose placement relative to $\tau$ disagrees with the limiting placement, or an early-censored individual placed before $\tau$ whose sample position differs from $t_i^*$ by at least $\eta$.
    The fraction of excluded ordered pairs is $o_p(1)$, since each excluded individual belongs to at most $2(n-1)$ ordered pairs.
    Among the remaining pairs, those with both positions at or after $\tau$ or just one position before $\tau$ have the same indicators in both orders.
    Comparisons between two fixed events before $\tau$ also agree.
    An ordering disagreement with a fixed event requires its observed event time to be within $\eta$ of the other individual's $t^*$.
    An ordering disagreement for two early-censored individuals with different optimal positions requires $0<|t_i^*-t_j^*|<2\eta$.
    The population probabilities of these two bands tend to zero as $\eta\downarrow0$: the first by independence and the absence of atoms in observed event times and the second by continuity of probability for decreasing events.

    For two remaining early-censored individuals placed before $\tau$ with $t_i^*=t_j^*$ and $R_i>R_j$, the limiting order puts $j$ first.
    If the sample puts $i$ first, then $\widehat k_i<\widehat k_j$ because the ordering within each block is by increasing score.
    If $k_j^{\mathrm{first}}\le\widehat k_i$, both $\widehat k_i$ and $\widehat k_j$ are at least $\max(k_i^{\mathrm{first}},k_j^{\mathrm{first}})$. By optimality and~\eqref{eq:sample-position-score-order},
    \[
        \begin{aligned}
            0 &\le L_{i,\widehat{\underline\theta}}(\widehat k_j)-L_{i,\widehat{\underline\theta}}(\widehat k_i)\\
              &\le L_{j,\widehat{\underline\theta}}(\widehat k_j)-L_{j,\widehat{\underline\theta}}(\widehat k_i)\le0.
        \end{aligned}
    \]
    This would make $\widehat k_j$ a later minimizing block for $i$. Thus $\widehat k_i<k_j^{\mathrm{first}}$, so $\widehat t_i<b_{\widehat k_i}\le Y_j$.
    Since $\widehat t_i$ is within $\eta$ of $t_i^*$ and $Y_j\le t_j^*$, a reversal requires $t_i^*-\eta<Y_j\le t_j^*=t_i^*$.
    Its population probability tends to zero as $\eta\downarrow0$ by independence and Assumption~\ref{assump:censoring-continuity}, since $Y_j<\tau$ for an early-censored individual.
    For each fixed $\eta$, the observed proportions of pairs in these bands converge to their probabilities by the law of large numbers for bounded pair kernels.
    Together with the excluded pairs, letting $\eta\downarrow0$ then shows that the fraction of ordered non-diagonal pairs for which an indicator in either order disagrees is $o_p(1)$.

    Write $\ell_{ij}^*=\ell^*(O_i,O_j)$. Subtracting the two row averages gives
    \[
        \begin{aligned}
            \widehat{\operatorname{IF}}_i^{\mathrm{lower}}
            -\widetilde{\operatorname{IF}}_i^{\mathrm{lower}}
            ={}&\frac1{(n-1)\widehat D}
            \sum_{j\ne i}(\widehat\ell_{ij}+\widehat\ell_{ji}-\ell_{ij}^*-\ell_{ji}^*)\\
            &+\left(\frac1{\widehat D}-\frac1{D^*}\right)
            \frac1{n-1}\sum_{j\ne i}(\ell_{ij}^*+\ell_{ji}^*).
        \end{aligned}
    \]
    If both indicators agree for a pair, the absolute difference in the sum of its two contributions is at most $2|\widehat{\underline\theta}-\underline\theta_0|$. Otherwise it is bounded by four.
    On $\widehat D>D^*/2$, the absolute difference of the inverse denominators is at most $2|\widehat D-D^*|/(D^*)^2$.
    Applying Jensen's inequality to the first row average and using boundedness for the second gives, for a constant $C$ independent of $n$,
    \[
        \begin{aligned}
            &\frac1n\sum_{i=1}^n
            \{\widehat{\operatorname{IF}}_i^{\mathrm{lower}}
            -\widetilde{\operatorname{IF}}_i^{\mathrm{lower}}\}^2\\
            &\quad\le C\left\{
            \frac{\#\{(i,j):i\ne j,\ \text{an indicator differs in either order}\}}{n(n-1)}
            +|\widehat{\underline\theta}-\underline\theta_0|^2+|\widehat D-D^*|^2
            \right\}\xrightarrow{p}0.
        \end{aligned}
    \]
    The event $\widehat D>D^*/2$ has probability tending to one by Lemma~\ref{lem:root-expansion}.

    Combining the two mean-square bounds proves the first assertion of~\eqref{eq:projection-consistency}.
    By Cauchy--Schwarz, the first sample moments differ by at most the square root of the mean-square error.
    For the second moments, factor the difference of squares and use Cauchy--Schwarz again. The mean square of the sum of the two influences is bounded in probability by the boundedness of the population influence and the mean-square error.
    Thus the estimated first and second moments have the same limits as the corresponding population-influence sample moments.
    The law of large numbers then gives convergence of the centered sample variance to $\operatorname{Var}\{\operatorname{IF}^{\mathrm{lower}}(O)\}$.
\end{proof}

\Needspace{3\baselineskip}
\begin{proof}[Proof of Corollary~\ref{cor:endpoint-covariance-consistency}]

    The event $U_n(a_-)>0$ is common to the original and reversed scores because $a_-$ depends only on the observed times and event indicators.
    As in the proof of Theorem~\ref{thm:variance}, this event occurs almost surely for all sufficiently large $n$ and ensures that both roots exist and both denominators are positive.
    For the convergence statements, assign fixed values to the estimates on the complementary event.

    Apply Theorem~\ref{thm:variance} to $\widehat r$ and $-\widehat r$ on the same evaluation sample, retaining the same observation index $i$ for both applications.
    For the upper component, both the estimated and population influences are the negatives of the lower-endpoint influences for $-\widehat r$, so their squared error equals the corresponding squared error for that reversed-score lower endpoint.
    Adding the two components gives
    \[
        e_n:=\frac1n\sum_{i=1}^n\|\widehat{\operatorname{IF}}_i-\operatorname{IF}(O_i)\|^2\xrightarrow{p}0.
    \]

    Let $\Sigma_n^0$ be the sample covariance in~\eqref{eq:estimated-endpoint-covariance} computed with $\operatorname{IF}(O_i)$ in place of $\widehat{\operatorname{IF}}_i$.
    Write $v_i$ for $\operatorname{IF}(O_i)$ centered at its sample mean and $w_i$ for the error $\widehat{\operatorname{IF}}_i-\operatorname{IF}(O_i)$ centered at the mean of the errors.
    Expanding the centered products gives
    \[
        \widehat\Sigma-\Sigma_n^0
        =\frac1n\sum_{i=1}^n\left(w_iw_i^\top+v_iw_i^\top+w_iv_i^\top\right).
    \]
    Centering can only reduce each average squared norm. Since $\|vw^\top\|_F=\|v\|\|w\|$ for the Frobenius norm, the triangle and Cauchy--Schwarz inequalities give
    \[
        \|\widehat\Sigma-\Sigma_n^0\|_F
        \le e_n+2\sqrt{e_n}\left\{\frac1n\sum_{i=1}^n\|\operatorname{IF}(O_i)\|^2\right\}^{1/2}=o_p(1).
    \]
    The law of large numbers for the first and second moments of the bounded vectors $\operatorname{IF}(O_i)$ gives $\Sigma_n^0\xrightarrow{p}\Sigma$. The bound then gives $\widehat\Sigma\xrightarrow{p}\Sigma$, including when $\Sigma$ is singular.
\end{proof}

\Needspace{3\baselineskip}
\begin{proof}[Proof of Proposition~\ref{prop:set-ci}]

    We first express coverage as two inequalities for the standardized endpoint errors.
    By the proof of Theorem~\ref{thm:endpoint-asymptotic-normality}, a pair with $a_-=1$ exists with probability tending to one and ensures that both sample roots exist.
    Corollary~\ref{cor:endpoint-covariance-consistency} and Assumption~\ref{assump:nondegenerate} imply that both estimated variances are positive with probability tending to one.
    On the intersection of these events, $\widehat\rho\in[-1,1]$ because $\widehat\Sigma$ is a sample covariance matrix.
    The score-reversal construction in Section~\ref{subsec:estimators} makes the estimated lower endpoint at most the estimated upper endpoint, since the two score evaluations at any feasible assignment are complements almost surely.
    The critical value is positive, as shown below, so the interval extends outward from these endpoints.

    The lower endpoint is covered from below if $\widehat{\underline\theta}-c_{1-\alpha}(\widehat\rho)\widehat{\underline\sigma}/\sqrt n\le\underline\theta_0$.
    This bounds $\sqrt n(\widehat{\underline\theta}-\underline\theta_0)/\widehat{\underline\sigma}$ from above by the critical value.
    The upper endpoint is covered from above if $\widehat{\overline\theta}+c_{1-\alpha}(\widehat\rho)\widehat{\overline\sigma}/\sqrt n\ge\overline\theta_0$.
    This bounds $-\sqrt n(\widehat{\overline\theta}-\overline\theta_0)/\widehat{\overline\sigma}$ from above by the same value.
    Thus coverage of the closed interval $[\underline\theta_0,\overline\theta_0]$ is equivalent to
    \begin{equation}\label{eq:set-ci-coverage-event}
        \max\biggl\{\frac{\sqrt n(\widehat{\underline\theta}-\underline\theta_0)}{\widehat{\underline\sigma}},\
        -\frac{\sqrt n(\widehat{\overline\theta}-\overline\theta_0)}{\widehat{\overline\sigma}}\biggr\}
        \le c_{1-\alpha}(\widehat\rho).
    \end{equation}

    To control the estimated critical value, let $M_\rho=\max\{\underline Z,-\overline Z\}$, with $(\underline Z,\overline Z)$ defined in Section~\ref{subsec:confidence-intervals}.
    Here $\rho$ is the correlation of $(\underline Z,\overline Z)$, so the correlation of the two variables entering the maximum is $-\rho$.
    For independent standard normals $N_1,N_2$, use the representation
    \[
        M_\rho\overset{d}{=}\max\{N_1,-\rho N_1-\sqrt{1-\rho^2}N_2\}.
    \]
    The distribution function of $M_\rho$ is continuous because each marginal is continuous and a maximum can equal a specified value only if a marginal equals it.
    Also $P(M_\rho\le0)\le P(N_1\le0)=1/2<1-\alpha$, so the critical value is positive.
    For $|\rho|<1$, the bivariate density is positive and the distribution function of the maximum is strictly increasing.
    At $\rho=1$, $M_\rho$ has the law of $|N_1|$, and at $\rho=-1$ it has the law of $N_1$. Both distribution functions are strictly increasing near their positive $1-\alpha$ quantiles.
    For any sequence of correlations tending to $\rho$, the maxima in the displayed representation converge almost surely using the same $N_1,N_2$. Their distribution functions therefore converge at each point.
    For any sufficiently small $\varepsilon>0$, the distribution function at $c_{1-\alpha}(\rho)-\varepsilon$ and at $c_{1-\alpha}(\rho)+\varepsilon$ strictly brackets $1-\alpha$.
    The same inequalities eventually hold along the sequence, so its critical values converge to $c_{1-\alpha}(\rho)$.

    Corollary~\ref{cor:endpoint-covariance-consistency} gives consistency of the standard deviations and $\widehat\rho$ under Assumption~\ref{assump:nondegenerate}, so $c_{1-\alpha}(\widehat\rho)\xrightarrow{p}c_{1-\alpha}(\rho)$.
    For the limit calculations, assign fixed values to the standardized errors and the critical value on the exceptional samples.
    Theorem~\ref{thm:endpoint-asymptotic-normality}(ii) and Slutsky's theorem give convergence of the signed, standardized endpoint errors in~\eqref{eq:set-ci-coverage-event} to $(\underline Z,-\overline Z)$.
    By continuity of the maximum and another application of Slutsky's theorem, the maximum on the left minus the critical value on the right converges in distribution to $M_\rho-c_{1-\alpha}(\rho)$.
    This limit has no atom at zero and has probability $1-\alpha$ of being at most zero.
    The event on which the interval is undefined by the displayed formula has probability tending to zero, so~\eqref{eq:set-ci-coverage-event} gives the stated coverage limit.
\end{proof}

\begin{proof}[Proof of Proposition~\ref{prop:regret-bound}]

    Fix a common distribution $Q\in\mathcal Q(P)$ and a model $j$.
    By Theorem~\ref{thm:sharp-cindex-bounds}(ii) applied to $\widehat r_k$ and $\widehat r_j$, every $k\ne j$ satisfies
    \[
        \operatorname C_{\tau,k}(Q)-\operatorname C_{\tau,j}(Q)
        \le\overline{\operatorname C}_{\tau,k}(P)-\underline{\operatorname C}_{\tau,j}(P).
    \]
    The difference for $k=j$ is zero. Taking the maximum of zero and the differences for the competitors gives
    \[
        \begin{aligned}
            \operatorname{Reg}_j(Q)
            &=\max\Bigl\{0,\ \max_{k\ne j}\bigl[\operatorname C_{\tau,k}(Q)-\operatorname C_{\tau,j}(Q)\bigr]\Bigr\}\\
            &\le\max\Bigl\{0,\ \max_{k\ne j}
                \bigl[\overline{\operatorname C}_{\tau,k}(P)-\underline{\operatorname C}_{\tau,j}(P)\bigr]\Bigr\}
             =\overline{\operatorname{Reg}}_j(P).
        \end{aligned}
    \]
\end{proof}

\Needspace{3\baselineskip}
\begin{proof}[Proof of Proposition~\ref{prop:simultaneous-limits}]

    As in the proof of Corollary~\ref{cor:endpoint-covariance-consistency}, $U_n(a_-)>0$ ensures that all roots and influence estimates exist for all models and their reversed scores. This event has probability tending to one.
    The limits in~\eqref{eq:bonferroni-limits} allow zero estimated standard deviations. For standardization, let $\mathcal G_n$ be the event that $U_n(a_-)>0$ and all $2J$ estimated standard deviations are positive.
    For fixed $J$, Corollary~\ref{cor:endpoint-covariance-consistency} and Assumption~\ref{assump:nondegenerate} give $P(\mathcal G_n)\to1$.

    On $\mathcal G_n$, the two inequalities below characterize failure of the lower and upper limits for model $j$, respectively.
    \[
        \frac{\sqrt n\{\widehat{\underline{\operatorname C}}_{\tau,j}
            -\underline{\operatorname C}_{\tau,j}(P)\}}{\widehat{\underline\sigma}_j}
        >c_{\alpha,J},\qquad
        \frac{\sqrt n\{\widehat{\overline{\operatorname C}}_{\tau,j}
            -\overline{\operatorname C}_{\tau,j}(P)\}}{\widehat{\overline\sigma}_j}
        <-c_{\alpha,J}.
    \]
    Each standardized error converges marginally to a standard normal distribution by Theorem~\ref{thm:endpoint-asymptotic-normality}(ii), Corollary~\ref{cor:endpoint-covariance-consistency}, and Slutsky's theorem, with arbitrary fixed values assigned off $\mathcal G_n$ for these limits.
    As $c_{\alpha,J}=z_{1-\alpha/(2J)}$, each failure event intersected with $\mathcal G_n$ has probability tending to $\alpha/(2J)$.
    Therefore
    \[
        \begin{aligned}
        P(\mathcal E_n^c)\le{}&P(\mathcal G_n^c)\\
        &+\sum_{j=1}^J\Bigl[
            P\bigl(\mathcal G_n\cap\{\underline L_j>\underline{\operatorname C}_{\tau,j}(P)\}\bigr)
           +P\bigl(\mathcal G_n\cap\{\overline{\operatorname C}_{\tau,j}(P)>\overline U_j\}\bigr)
        \Bigr].
        \end{aligned}
    \]
    For fixed $P$, $J$, and $\alpha$, the right-hand side converges to $\alpha$, giving the claimed lower bound on simultaneous coverage.

    On $\mathcal E_n$, each competitor gap is bounded by $\overline U_k-\underline L_j$. Taking the maximum with zero and applying Proposition~\ref{prop:regret-bound} gives
    \[
        \operatorname{Reg}_j(Q)\le\overline{\operatorname{Reg}}_j(P)
        \le\max\Bigl\{0,\ \max_{1\le k\le J,\,k\ne j}(\overline U_k-\underline L_j)\Bigr\}
    \]
    for every $j$ and every $Q\in\mathcal Q(P)$ on the same event.
    Thus the bound also holds there for a model selected using the evaluation sample.
\end{proof}

\endgroup

\end{document}